\documentclass[12pt]{article}

\usepackage{amsmath}
\usepackage[dvipsnames]{xcolor}
\usepackage{jheppub, amsmath,amssymb,amsfonts,amsxtra, mathrsfs, makeidx,graphics,graphicx,amsthm,epsfig, bm,longtable,float, color,mathtools,xfrac,footnote,rotating, lscape, makecell, environ,mathtools, empheq, ytableau,booktabs}
\usepackage{cancel}
\usepackage{tikz}

\usepackage{amsmath,amssymb,tikz,booktabs,array,needspace,xcolor,adjustbox}
\IfFileExists{caption.sty}
  {\usepackage[font=small,labelfont=bf]{caption}}
  {\providecommand{\captionof}[2]{\refstepcounter{#1}\par\vspace{2pt}%
     {\small\noindent\textbf{\csname #1name\endcsname~\csname the#1\endcsname:} #2\par}}}
\definecolor{Adec}{HTML}{D97706}
\definecolor{Confinement}{HTML}{003F5C}
\definecolor{survivingsinglet}{RGB}{0,105,95}
\newcommand{\Nt}{\tilde N}
\newcommand{\qt}{\tilde q}
\newcommand{\tqt}{\hat q}
\newcommand{\pt}{\tilde p}
\newcommand{\tpt}{\hat p}

\DeclareMathOperator{\SU}{SU}
\DeclareMathOperator{\UU}{U}

\title{From the balcony to the stage:\\ 3d $D_{k+2}$ two-node dualities}

\author[a]{Antonio Amariti,}	
\author[a,b]{Chiara Mascherpa}

\affiliation[a]{INFN, Sezione di Milano, Via Celoria 16, I-20133 Milano, Italy}
\affiliation[b]{Dipartimento di Fisica, Università degli studi di Milano, Via Celoria 16, I-20133}

\emailAdd{antonio.amariti@mi.infn.it}
\emailAdd{chiara.mascherpa@mi.infn.it}

\abstract{
We discuss a 3d $\mathcal N=2$ duality involving $\mathrm{U}(N_1)\times \mathrm{U}(N_2)$ gauge theories with adjoints, fundamentals and  bifundamentals and a $D_{k+2}$-type superpotential.
We derive the identity between the squashed three-sphere partition functions through sequential deconfinement and elementary dualities, for general $k$ in an explicit domain of ranks.  In addition we derive these identities  by combining other dualities and Higgs flows, extending the domain of validity to larger sets of ranks. We conclude the analysis by studying the dualities from the perspective of circle reduction from four dimensions, where the dualities have an HW realization in terms of intersecting branes.
 }

\begin{document}
\maketitle
\flushbottom
\allowdisplaybreaks


\section{Introduction}\label{sec:intro}

The study of the IR dynamics of supersymmetric gauge theories has been largely driven by the discovery of IR dualities, which relate different gauge theories flowing to the same low-energy physics. In four-dimensional theories with four supercharges, the prototypical example is Seiberg duality for SQCD~\cite{Seiberg:1994pq}, subsequently extended to other gauge groups~\cite{Intriligator:1995id,Intriligator:1995ne,Intriligator:1995ff}. Analogous dualities have been found in three dimensions, including Aharony duality for unitary and symplectic SQCD and its generalizations with Chern--Simons interactions~\cite{Aharony:1997gp,Giveon:2008zn,Benini:2011mf}. Their resemblance to the four-dimensional dualities has a dynamical explanation through the ARSW reduction on a circle~\cite{Aharony:2013dha,Aharony:2013kma}. Including the nonperturbative effects generated on the circle and taking suitable real mass flows allows us to derive three-dimensional dualities from four-dimensional ones.

In four dimensions, Seiberg duality has been generalized to theories with more elaborate matter content and superpotential interactions. Among these generalizations, SQCD with one or two adjoint chiral multiplets provides families of dualities whose structure depends on the adjoint superpotential. The one-adjoint theory with a monomial superpotential admits Kutasov--Schwimmer--Seiberg (KSS) duality~\cite{Kutasov:1995ve,Kutasov:1995np,Kutasov:1995ss}, while adding a second adjoint leads to further examples~\cite{Brodie:1996vx}. The relevant adjoint superpotential deformations organize the corresponding fixed points according to the ADE classification of singularities~\cite{Arnold:1972ADE,Intriligator:2003mi,Intriligator:2016sgx}. Related dualities also involve symmetric and antisymmetric tensors, extending this structure to a broader class of gauge theories~\cite{Leigh:1995qp,Intriligator:1995ax,Brodie:1996xm}.

Adding tensor matter raises the question of whether these dualities can themselves be derived from SQCD dualities. The deconfinement technique provides a way to address this question. A tensor field is represented as a composite of a confining gauge theory, allowing us to replace the original theory by a quiver and apply known dualities to its gauge nodes. This approach was introduced in the 1990s and used to derive dualities for theories with antisymmetric matter~\cite{Berkooz:1995km,Pouliot:1995me}. More recently, deconfinement and successive dualizations have developed into a systematic program of \emph{dualities from dualities}. Applications include three-dimensional quiver dualities and sequential deconfinement~\cite{Pasquetti:2019uop,Pasquetti:2019tix,Benvenuti:2020gvy,Benvenuti:2020wpc}, four-dimensional dualities with tensor matter~\cite{Bottini:2022vpy,Bajeot:2022lah}, and dualities for orthogonal, symplectic and unitary theories with rank-two tensors~\cite{Benvenuti:2021nwt,Amariti:2022wae,Amariti:2023wts,Amariti:2024gco,Amariti:2025lem}. These constructions show how dualities involving tensor matter can follow from a smaller set of SQCD dualities.

Applying this program to adjoint SQCD with a polynomial superpotential requires a confining description that reproduces both the adjoint and its interaction. Earlier constructions developed sequential deconfinement for three-dimensional adjoint SQCD with vanishing superpotential~\cite{Benvenuti:2020gvy}. The required construction for a monomial adjoint superpotential was obtained more recently by using a linear quiver that confines to an adjoint of a unitary symmetry with this interaction~\cite{Benvenuti:2024glr,Hwang:2024hhy}. Gauging that symmetry gives a deconfined description of three-dimensional unitary adjoint SQCD, including the adjoint trace. This construction yields a derivation of Kim--Park (KP) duality~\cite{Kim:2013cma} from elementary dualities. KP duality extends Aharony duality to adjoint matter and is the three-dimensional counterpart of KSS duality, as can also be understood through the ARSW reduction~\cite{Nii:2014jsa,Amariti:2014iza}.

We can then ask whether the same method applies to other SQCD-like dualities. In our previous work on the three-dimensional reduction of the mezzanine and balcony models, we encountered confining theories with two unitary gauge groups and established their confinement by tensor deconfinement~\cite{Amariti:2026pqh}. These theories belong to the product-group models that appear in the four-dimensional classification of dualities with tensor matter~\cite{Intriligator:1995ax,Brodie:1996vx,Brodie:1996xm}. In the terminology of that classification, the \emph{stage} models have two gauge groups, while the \emph{orchestra}, \emph{mezzanine} and \emph{balcony} models have a single gauge group with different tensor representations. Their A- and D-type labels refer to the superpotential families and their relations under superpotential deformations. The confining two-node theories therefore provide a setting in which to extend adjoint deconfinement beyond a single gauge node.

A recent application of this strategy concerns the three-dimensional counterpart of the Intriligator--Leigh--Strassler (ILS) two-node duality~\cite{Intriligator:1995ax,Fang:2026ddf}. The electric theory contains two unitary gauge groups, fundamental and antifundamental flavors, and bifundamental fields interacting through a polynomial superpotential. Its magnetic description was constructed using elementary dualities and adjoint deconfinement, with partition-function checks for several ranks and polynomial degrees~\cite{Fang:2026ddf}. This extends the application of the method to two-node theories with nonzero magnetic ranks.

The corresponding question for the D-type stage models is whether the confining dualities established in our previous work extend to generic ranks and can also be derived from elementary dualities. In this paper we address this question for three-dimensional theories with two unitary gauge groups, an adjoint on each node, fundamental and antifundamental flavors, and a bifundamental pair. The adjoints interact through monomial superpotentials and cubic couplings to the bifundamentals. These are the three-dimensional counterparts of the four-dimensional product-group theories of~\cite{Brodie:1996vx,Brodie:1996xm}. The electric monopoles appear as gauge singlets in the magnetic theory and flip the magnetic monopoles. We refer to these fields as monopole flippers. We construct their magnetic description, including the mesons and three towers of monopole flippers, and derive the matching of the squashed three-sphere partition functions~\cite{Kapustin:2009kz,Jafferis:2010un,Hama:2010av,Hama:2011ea}, including the background contact phase. The confining theory studied in~\cite{Amariti:2026pqh} is recovered when both magnetic ranks vanish. Our analysis complements earlier studies of three-dimensional dualities with tensor matter and, in particular, single-node D-type superpotentials~\cite{Kapustin:2011vz,Hwang:2018uyj,Amariti:2022iaz,Amariti:2022lbw}.

Our first derivation uses tensor deconfinement and elementary dualities. We work out the first two nontrivial cases explicitly and extend the construction to arbitrary polynomial degree in a specified domain of ranks. For a quartic adjoint superpotential, we give both a short sequence, completed by a confining identity, and a longer sequence using repeated adjoint deconfinement along the lines of~\cite{Fang:2026ddf}.

Our second derivation applies three KP dualities followed by Higgsing, implementing in three dimensions the nodewise construction of~\cite{Fang:2026ivp}. We compose the resulting integral identities and obtain the two-node identity for positive electric and nonnegative magnetic ranks.

We further study the ARSW reduction of the four-dimensional duality. At the level of localization, this relates the superconformal index to the three-sphere partition function~\cite{Dolan:2011rp,Gadde:2011ia,Imamura:2011uw}. We gauge the baryonic symmetries and include the trace components of the adjoints on both sides. Assuming the resulting four-dimensional index identity, we introduce the FI terms following the ARSW prescription and perform the reduction. A subsequent real mass flow, evaluated in a specified magnetic vacuum, reproduces the three-dimensional meson and monopole contributions and the background contact phase. The confining two-node sector encountered in~\cite{Amariti:2026pqh} reappears in this calculation. We also discuss the brane interpretation of the flow and of the three monopole towers, building on the four-dimensional brane construction and its relation to the ARSW reduction~\cite{Brodie:1997sz,Amariti:2015yea,Amariti:2015mva,Amariti:2016kat,Amariti:2025gca}.

The partition-function identities provide an exact test of the duality. Further dynamical questions concern the complete quantum chiral ring, the monopole interactions and the IR behavior of the adjoint traces. The nilpotent-direction test of~\cite{Bryan:2025fxk} raises a related puzzle for the single-node D-type theories. We discuss its assumptions and its possible extension to the two-node models in the conclusions.

The paper is organized as follows. Section~\ref{sec:duality} presents the duality and the partition-function identity, and section~\ref{sec:tools} collects the elementary dualities and deconfinement formulas. Sections~\ref{sec:tensordeconf} and~\ref{sec:higgsing} contain the two derivations. Section~\ref{sec:4d3d} discusses the ARSW reduction and its brane interpretation, and section~\ref{sec:concl} presents the open questions. The appendices contain our integral conventions, the detailed deconfinement sequences, the Higgsing residues and the calculation of the background contact phase in the real mass flow.

\section{The 3d duality}\label{sec:duality}\label{sec:setup}

The electric theory is a three-dimensional $\mathcal N=2$ gauge theory with gauge group $\UU(N_1)\times \UU(N_2)$. The two nodes carry reducible adjoint chiral multiplets, denoted by $X_1$ and $X_2$, respectively.\footnote{The trace components of the electric and magnetic adjoints can be flipped by adding $\beta_i\mathrm{Tr}_iX_i$ and $\tilde\beta_i\mathrm{Tr}_iy_i$ to the respective superpotentials. These flips multiply both sides of the partition-function identities by the same factors, leaving the identities unchanged. For simplicity, we do not distinguish between the theories with and without these trace flips in the rest of the paper.} The two nodes are connected by bifundamentals $f,\tilde f$. The first node has $f_1$ fundamental and antifundamental flavors $(Q,\tilde Q)$, and the second has $f_2$ flavors $(P,\tilde P)$.

With $\mathrm{Tr}_i$ denoting the color trace at node $i$, the superpotential is
\begin{equation}\label{eq:Wel}
W_{\rm el}
=\mathrm{Tr}_1 X_1^{k+1}
+(-1)^{k+1}\mathrm{Tr}_2 X_2^{k+1}
+\mathrm{Tr}_1(X_1f\tilde f)
+\mathrm{Tr}_2(X_2\tilde f f).
\end{equation}
We consider $k\geq2$, because for $k=1$ the adjoints are massive and integrating them out gives a theory studied in~\cite{Fang:2026ddf}. The relative sign of the two adjoint polynomials follows the convention of~\cite{Brodie:1996vx}.

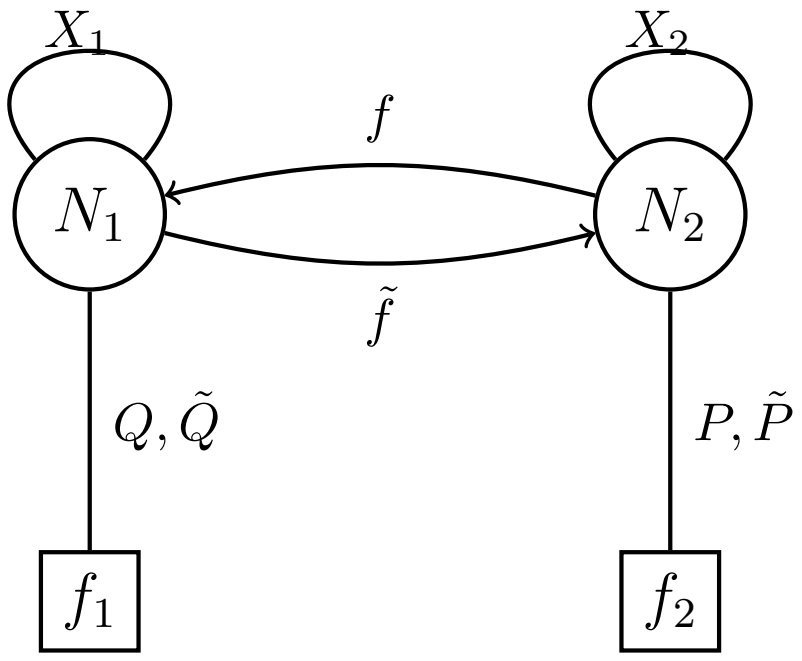
\begin{figure}[htbp]\centering
\begin{tikzpicture}[x=1.6cm,y=1.6cm,baseline=0pt]
\node[circle,draw,thick,minimum size=22pt] (n1) at (0,0) {$N_1$};
\draw[thick] (n1.north west) .. controls +(-0.5,0.6) and +(0.5,0.6) .. (n1.north east);
\node at (-0.05,0.75) {\footnotesize $X_1$};
\node[draw,thick,minimum size=16pt] (f1) at (0,-1.6) {$f_1$};
\draw[thick] (f1)--(n1) node[midway,right] {\footnotesize $Q,\tilde Q$};
\node[circle,draw,thick,minimum size=22pt] (n2) at (2.4,0) {$N_2$};
\draw[thick] (n2.north west) .. controls +(-0.5,0.6) and +(0.5,0.6) .. (n2.north east);
\node at (2.35,0.75) {\footnotesize $X_2$};
\node[draw,thick,minimum size=16pt] (f2) at (2.4,-1.6) {$f_2$};
\draw[thick] (f2)--(n2) node[midway,right] {\footnotesize $P,\tilde P$};
\draw[thick,->] (n2) to[bend right=14] node[midway,above] {\footnotesize $f$} (n1);
\draw[thick,->] (n1) to[bend right=14] node[midway,below] {\footnotesize $\tilde f$} (n2);
\end{tikzpicture}
\caption{The electric quiver. Circles denote gauge nodes and squares denote flavor nodes.
The arrows give the orientation of the bifundamentals. Each vertical line carries a fundamental and an
antifundamental.}\label{fig:elquiver}
\end{figure}

The magnetic theory has gauge group $\UU(\Nt_1)\times \UU(\Nt_2)$, where
\begin{equation}\label{eq:dualranks}
\Nt_1=2kf_1+kf_2-N_1,
\qquad
\Nt_2=kf_1+2kf_2-N_2.
\end{equation}
Its charged matter consists of adjoints $y_1,y_2$, bifundamentals $g,\tilde g$, and fundamental  and antifundamental flavors, respectively $\tqt,\tpt$ and $\qt,\pt$.

The magnetic theory also contains elementary meson singlets
\begin{equation}
\begin{aligned}
&M^{(1)}_{j,ac},\ M^{(2)}_{j,bd},
&&j=0,\ldots,2k-1,\\
&M^{(12)}_{j,ab},\ M^{(21)}_{j,ba},
&&j=0,\ldots,k-1,
\end{aligned}
\end{equation}
and $6k$ monopole flippers
\begin{equation}
\sigma^\pm_{(1,0),j},
\qquad
\sigma^\pm_{(0,1),j},
\qquad
\sigma^\pm_{(1,1),j},
\qquad j=0,\ldots,k-1.
\end{equation}
The subscripts $(1,0)$, $(0,1)$ and $(1,1)$ denote minimal monopole flux on the first node, on the second node and on both nodes, respectively. The superscript $\pm$ specifies the flux sign; in the mixed sector, the two nodes carry flux of the same sign.

Writing $r_j=2k-1-j$ and $\ell_j=k-1-j$, the candidate magnetic superpotential is
\begin{equation}\label{eq:Wmag}
\begin{aligned}
W_{\rm mag}={}&
\mathrm{Tr}_1 y_1^{k+1}
+(-1)^{k+1}\mathrm{Tr}_2 y_2^{k+1}
+\mathrm{Tr}_1(y_1g\tilde g)
+\mathrm{Tr}_2(y_2\tilde g g)
\\
&+\sum_{j=0}^{2k-1}
\big[
M^{(1)}_{j,ac}\,\qt_a y_1^{r_j}\tqt_c
+M^{(2)}_{j,bd}\,\pt_b y_2^{r_j}\tpt_d
\big]
\\
&+\sum_{j=0}^{k-1}
\big[
M^{(12)}_{j,ab}\,\qt_a y_1^{\ell_j}g\tpt_b
+M^{(21)}_{j,ba}\,\pt_b y_2^{\ell_j}\tilde g\tqt_a
\big]
\\
&+\sum_{j=0}^{k-1}
\sum_{(m_1,m_2)\in\mathcal M}
\sum_{s=\pm1}
\sigma^s_{(m_1,m_2),j}\,
\hat V^s_{(m_1,m_2);k-1-j},
\end{aligned}
\end{equation}
where $\mathcal M\equiv\{(1,0),(0,1),(1,1)\}$.
The operator $\hat V^s_{(m_1,m_2);r}$ denotes a magnetic monopole with GNO sign $s$ and total adjoint dressing degree $r$. For flux on a single node, the dressing uses the adjoint component along the unbroken Abelian factor at that node.

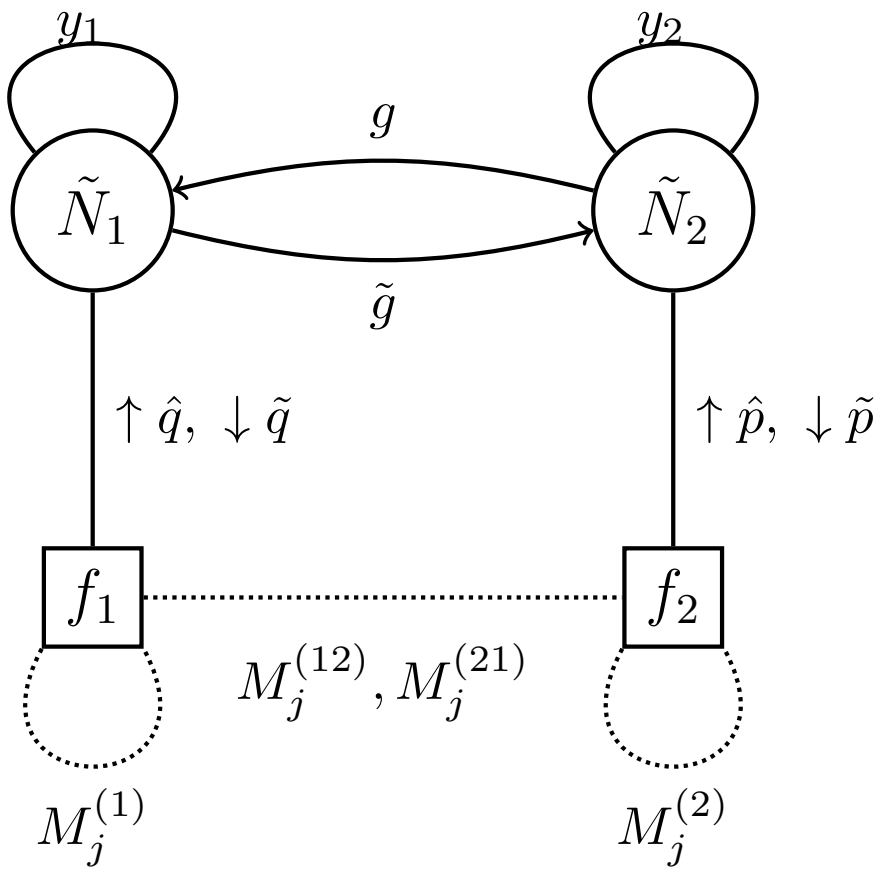
\begin{figure}[htbp]\centering
\begin{tikzpicture}[x=1.6cm,y=1.6cm,baseline=0pt]
\node[circle,draw,thick,minimum size=22pt] (n1) at (0,0) {$\Nt_1$};
\draw[thick] (n1.north west) .. controls +(-0.5,0.6) and +(0.5,0.6) .. (n1.north east);
\node at (-0.05,0.75) {\footnotesize $y_1$};
\node[draw,thick,minimum size=16pt] (f1) at (0,-1.6) {$f_1$};
\draw[thick] (f1)--(n1) node[midway,right] {\footnotesize $\uparrow\hat q,\ \downarrow\tilde q$};
\node[circle,draw,thick,minimum size=22pt] (n2) at (2.4,0) {$\Nt_2$};
\draw[thick] (n2.north west) .. controls +(-0.5,0.6) and +(0.5,0.6) .. (n2.north east);
\node at (2.35,0.75) {\footnotesize $y_2$};
\node[draw,thick,minimum size=16pt] (f2) at (2.4,-1.6) {$f_2$};
\draw[thick] (f2)--(n2) node[midway,right] {\footnotesize $\uparrow\hat p,\ \downarrow\tilde p$};
\draw[thick,->] (n2) to[bend right=14] node[midway,above] {\footnotesize $g$} (n1);
\draw[thick,->] (n1) to[bend right=14] node[midway,below] {\footnotesize $\tilde g$} (n2);
\draw[thick,densely dotted] (f1.east)--(f2.west);
\node at (1.2,-1.95) {\footnotesize $M^{(12)}_j,M^{(21)}_j$};
\draw[thick,densely dotted] (f1.south west) .. controls +(-0.35,-0.65) and +(0.35,-0.65) .. (f1.south east);
\node at (0,-2.55) {\footnotesize $M^{(1)}_j$};
\draw[thick,densely dotted] (f2.south west) .. controls +(-0.35,-0.65) and +(0.35,-0.65) .. (f2.south east);
\node at (2.4,-2.55) {\footnotesize $M^{(2)}_j$};
\end{tikzpicture}
\caption{The magnetic quiver. The arrows between the gauge nodes give the directions of
$g$ and $\tilde g$. On the flavor lines, upward arrows denote the columns $\tqt,\tpt$ and
downward arrows the rows $\qt,\pt$. The dotted loops denote the same-node mesons
$M^{(1)}_j,M^{(2)}_j$. The dotted line between flavor nodes denotes $M^{(12)}_j,M^{(21)}_j$.
The charge table also lists the monopole flippers.}\label{fig:magquiver}
\end{figure}

The elementary magnetic mesons have the quantum numbers of the electric operators
\begin{equation}\label{eq:mesonmap}
\begin{aligned}
\tilde Q_cX_1^jQ_a
&\longleftrightarrow M^{(1)}_{j,ac},
&
\tilde P_dX_2^jP_b
&\longleftrightarrow M^{(2)}_{j,bd},
&&0\leq j<2k,
\\
\tilde P_b\tilde f X_1^jQ_a
&\longleftrightarrow M^{(12)}_{j,ab},
&
\tilde Q_a fX_2^jP_b
&\longleftrightarrow M^{(21)}_{j,ba},
&&0\leq j<k.
\end{aligned}
\end{equation}
The bifundamental F-term equation gives $\tilde fX_1=-X_2\tilde f$. Consequently,
\begin{equation}\label{eq:mixedmesontransport}
\tilde P_b\tilde fX_1^jQ_a
=(-1)^j\tilde P_bX_2^j\tilde fQ_a.
\end{equation}
The adjoint insertions in a mixed meson can therefore be placed at either node, with the sign absorbed into its normalization.

The monopole flippers correspond to dressed electric monopoles,
\begin{equation}\label{eq:monopolemap}
\begin{aligned}
V^\pm_{(1,0)}\hat X_1^{\,j}
&\longleftrightarrow \sigma^\pm_{(1,0),j},
\\
V^\pm_{(0,1)}\hat X_2^{\,j}
&\longleftrightarrow \sigma^\pm_{(0,1),j},
\\
V^\pm_{(1,1)}\hat X_1^{\,j}
&\longleftrightarrow \sigma^\pm_{(1,1),j},
\qquad 0\leq j<k.
\end{aligned}
\end{equation}
We denote by $\hat X_i$ the component of the electric adjoint along the Abelian factor selected by the flux at node $i$. In the mixed-flux sector we choose to use the node-$1$ adjoint component to dress the monopole.

An electric monopole has charges given by the traces of its GNO fluxes at the two nodes. The singlets $\sigma^\pm$ carry the charges of the corresponding electric monopoles. Magnetic GNO fluxes have the opposite topological charges. The superscript on $\hat V^\pm$ in~\eqref{eq:Wmag} denotes its magnetic GNO sign, so each coupling $\sigma^\pm\hat V^\pm$ is topologically neutral.

The gauge representations and the baryonic and topological charges are
\begin{center}
\begin{tabular}{@{}lcccccc@{}}
\toprule
 & $\UU(N_1)$ & $\UU(N_2)$
 & $\UU(1)_{B_1}$ & $\UU(1)_{B_2}$
 & $\UU(1)_{\eta_1}$ & $\UU(1)_{\eta_2}$\\
\midrule
$X_1$ & adj & $\cdot$ & $0$ & $0$ & $0$ & $0$\\
$X_2$ & $\cdot$ & adj & $0$ & $0$ & $0$ & $0$\\
$f$ & $\square$ & $\overline{\square}$ & $0$ & $0$ & $0$ & $0$\\
$\tilde f$ & $\overline{\square}$ & $\square$ & $0$ & $0$ & $0$ & $0$\\
$Q_a$ & $\square$ & $\cdot$ & $+1$ & $0$ & $0$ & $0$\\
$\tilde Q_c$ & $\overline{\square}$ & $\cdot$ & $-1$ & $0$ & $0$ & $0$\\
$P_b$ & $\cdot$ & $\square$ & $0$ & $+1$ & $0$ & $0$\\
$\tilde P_d$ & $\cdot$ & $\overline{\square}$ & $0$ & $-1$ & $0$ & $0$\\
\bottomrule
\end{tabular}
\end{center}
and
\begin{center}
\begin{tabular}{@{}lcccccc@{}}
\toprule
 & $\UU(\Nt_1)$ & $\UU(\Nt_2)$
 & $\UU(1)_{B_1}$ & $\UU(1)_{B_2}$
 & $\UU(1)_{\eta_1}$ & $\UU(1)_{\eta_2}$\\
\midrule
$y_1$ & adj & $\cdot$ & $0$ & $0$ & $0$ & $0$\\
$y_2$ & $\cdot$ & adj & $0$ & $0$ & $0$ & $0$\\
$g$ & $\square$ & $\overline{\square}$ & $0$ & $0$ & $0$ & $0$\\
$\tilde g$ & $\overline{\square}$ & $\square$ & $0$ & $0$ & $0$ & $0$\\
$\qt_a$ & $\overline{\square}$ & $\cdot$ & $-1$ & $0$ & $0$ & $0$\\
$\tqt_c$ & $\square$ & $\cdot$ & $+1$ & $0$ & $0$ & $0$\\
$\pt_b$ & $\cdot$ & $\overline{\square}$ & $0$ & $-1$ & $0$ & $0$\\
$\tpt_d$ & $\cdot$ & $\square$ & $0$ & $+1$ & $0$ & $0$\\
$M^{(1)}_{j,ac}$ & $\cdot$ & $\cdot$ & $0$ & $0$ & $0$ & $0$\\
$M^{(2)}_{j,bd}$ & $\cdot$ & $\cdot$ & $0$ & $0$ & $0$ & $0$\\
$M^{(12)}_{j,ab}$ & $\cdot$ & $\cdot$ & $+1$ & $-1$ & $0$ & $0$\\
$M^{(21)}_{j,ba}$ & $\cdot$ & $\cdot$ & $-1$ & $+1$ & $0$ & $0$\\
$\sigma^\pm_{(1,0),j}$ & $\cdot$ & $\cdot$ & $0$ & $0$ & $\pm1$ & $0$\\
$\sigma^\pm_{(0,1),j}$ & $\cdot$ & $\cdot$ & $0$ & $0$ & $0$ & $\pm1$\\
$\sigma^\pm_{(1,1),j}$ & $\cdot$ & $\cdot$ & $0$ & $0$ & $\pm1$ & $\pm1$\\
\bottomrule
\end{tabular}
\end{center}
The baryonic charges provide a convenient convention for matching the background masses. The diagonal baryonic transformation acts on the electric matter as the common gauge center. Its background dependence will be accounted for by the contact phase below.

With the polynomial couplings nonzero, the superpotential fixes the manifest adjoint $R$-charges to
\begin{equation}\label{eq:adjointR}
R(X_i)=R(y_i)=\frac{2}{k+1}.
\end{equation}
The trace components require a separate dynamical qualification. At positive electric ranks, $\mathrm{Tr}_iX_i$ are gauge invariant. For $k\geq2$, the classical F-term equations at the origin contain no linear terms in the fields and hence do not remove either trace. A nontrivial scalar chiral primary in a unitary three-dimensional $\mathcal N=2$ SCFT obeys $\Delta=R\geq1/2$, with equality corresponding to a free chiral multiplet~\cite{Cordova:2016emh}. At $k=3$, a trace that survives as a primary with the charge in~\eqref{eq:adjointR} must therefore be free. For $k\geq4$, that assignment lies below the bound. Determining the IR theory then requires establishing whether an accidental symmetry changes the exact $R$-charge, a superpotential coupling flows to zero, or a quantum relation removes the operator~\cite{Safdi:2012re}. The same qualification applies to the magnetic traces at positive magnetic ranks.

We now state the identity between the squashed three-sphere partition functions. Appendix~\ref{app:A} defines the localization integral~\eqref{eq:twonodepartition}, the hyperbolic gamma function and the integration conventions. We use the parameters $\omega$ and $\tau_k\equiv\omega/(k+1)$, following the conventions in~\eqref{eq:homogeneousconventions}. The mass parameters include the trial $R$-charges and are complexified accordingly. The identity uses the adjoint determinants with trial mass $2\tau_k$, including the neutral trace factors.

The electric adjoints have mass $2\tau_k$, and the bifundamentals have mass $k\tau_k$. The masses of $Q_a,\tilde Q_a,P_b,\tilde P_b$ are $\mu_a,\nu_a,\mu'_b,\nu'_b$, respectively. We denote the axial mass sums by
\begin{equation}\label{eq:M12}
\mathcal M_1=\frac12\sum_{a=1}^{f_1}(\mu_a+\nu_a),
\qquad
\mathcal M_2=\frac12\sum_{b=1}^{f_2}(\mu'_b+\nu'_b).
\end{equation}
The electric FI parameters are $\eta_1,\eta_2$, and the magnetic FI parameters are $-\eta_1,-\eta_2$.

The magnetic adjoints and bifundamentals have the same masses as their electric counterparts. The magnetic quark masses are
\begin{equation}\label{eq:dualquarks}
\begin{aligned}
\tilde\mu_a&=(2-k)\tau_k-\nu_a,
&
\tilde\nu_a&=(2-k)\tau_k-\mu_a,
\\
\tilde\mu'_b&=(2-k)\tau_k-\nu'_b,
&
\tilde\nu'_b&=(2-k)\tau_k-\mu'_b.
\end{aligned}
\end{equation}
Here $\tilde\mu,\tilde\nu,\tilde\mu',\tilde\nu'$ are the masses of $\tqt,\qt,\tpt,\pt$, respectively. In our integral convention a column of mass $m$ contributes $\Gamma_h(m-x)$, while a row contributes $\Gamma_h(m+x)$. These assignments make the total mass of each mesonic superpotential coupling equal to $2\omega$.

The elementary magnetic mesons contribute
\begin{equation}\label{eq:mesons}
\begin{aligned}
\mathcal S_{\rm mes}={}&
\prod_{j=0}^{2k-1}
\prod_{a,c=1}^{f_1}
\Gamma_h\big(\mu_a+\nu_c+2j\tau_k\big)
\prod_{b,d=1}^{f_2}
\Gamma_h\big(\mu'_b+\nu'_d+2j\tau_k\big)
\\
&\times
\prod_{j=0}^{k-1}
\prod_{a=1}^{f_1}\prod_{b=1}^{f_2}
\Gamma_h\big(\mu_a+\nu'_b+(k+2j)\tau_k\big)
\Gamma_h\big(\mu'_b+\nu_a+(k+2j)\tau_k\big).
\end{aligned}
\end{equation}
These arguments follow directly from the electric operators in~\eqref{eq:mesonmap}.

Denoting the masses of the bare electric monopoles by $\mu^s_{(m_1,m_2)}$, we write
\begin{equation}\label{eq:mu}
\begin{aligned}
\mu^s_{(1,0)}
&=s\frac{\eta_1}{2}
+f_1\omega-\mathcal M_1
+(N_2-2N_1+2)\tau_k,
\\
\mu^s_{(0,1)}
&=s\frac{\eta_2}{2}
+f_2\omega-\mathcal M_2
+(N_1-2N_2+2)\tau_k,
\\
\mu^s_{(1,1)}
&=s\frac{\eta_1+\eta_2}{2}
+(f_1+f_2)\omega-\mathcal M_1-\mathcal M_2
-(N_1+N_2-2)\tau_k,
\qquad s=\pm1.
\end{aligned}
\end{equation}
Each adjoint insertion adds $2\tau_k$. The monopole flippers therefore contribute
\begin{equation}\label{eq:monopoles}
\mathcal S_{\rm mon}
=
\prod_{j=0}^{k-1}
\prod_{s=\pm1}
\Gamma_h\big(\mu^s_{(1,0)}+2j\tau_k\big)
\Gamma_h\big(\mu^s_{(0,1)}+2j\tau_k\big)
\Gamma_h\big(\mu^s_{(1,1)}+2j\tau_k\big).
\end{equation}

Writing the baryonic mass sums as
\begin{equation}\label{eq:baryonicmasses}
\mathcal B_1=\sum_{a=1}^{f_1}(\mu_a-\nu_a),
\qquad
\mathcal B_2=\sum_{b=1}^{f_2}(\mu'_b-\nu'_b),
\end{equation}
the partition-function identity is
\begin{equation}\label{eq:mainidentity}
\begin{aligned}
Z_{\rm el}
&=e^{\frac{i\pi\Phi_{\rm bg}}{\omega_1\omega_2}}\,
\mathcal S_{\rm mes}\,\mathcal S_{\rm mon}\,Z_{\rm mag},
\\
\Phi_{\rm bg}
&=-\frac{k}{2}
\big[
(2\eta_1+\eta_2)\mathcal B_1
+(\eta_1+2\eta_2)\mathcal B_2
\big].
\end{aligned}
\end{equation}
Here $Z_{\rm mag}$ includes the charged magnetic matter, while the elementary singlets are accounted for by $\mathcal S_{\rm mes}$ and $\mathcal S_{\rm mon}$. The FI and background contact phases use the normalization specified in Appendix~\ref{app:A}.

The background phase makes the identity compatible with the diagonal baryonic transformation. Shifting the fundamental mass parameters at both nodes by $s$ and the antifundamental mass parameters by $-s$ translates the integration variables by $s$. In units of $i\pi/(\omega_1\omega_2)$, the electric FI exponent changes by $-s\sum_i\eta_iN_i$, while the magnetic FI exponent changes by $s\sum_i\eta_i\Nt_i$. Using~\eqref{eq:dualranks}, the background phase changes by $-s\sum_i\eta_i(N_i+\Nt_i)$, giving the same transformation on both sides.

We derive~\eqref{eq:mainidentity} by tensor deconfinement in the rank domains specified in section~\ref{sec:tensordeconf}. The KP duality and Higgsing derivation in section~\ref{sec:higgsing} establishes the identity for positive electric and nonnegative magnetic ranks, including the case in which one node has no external flavors. Section~\ref{sec:4d3d} relates this identity to the ARSW reduction under the assumptions stated there.

\section{Duality moves and partition-function identities}\label{sec:tools}

In this section we present the elementary dualities and deconfinement moves that we combine to derive the two-node duality. We write the corresponding partition-function identities using the integral conventions of Appendix~\ref{app:A} and specify the quiver conventions used in the graphical derivations.

The tensor-deconfinement derivation proceeds by combining two integral transformations, which we call basic moves. Each move can be used in either direction. Aharony duality includes a confining limit that we use in reverse to deconfine an adjoint. The second transformation replaces an adjoint with a polynomial superpotential by a confining quiver tail, whose confinement implements the inverse move. We keep track of the singlet contributions to the partition function and background contact phases at every application.

\begin{enumerate}

\item \textit{First move: Aharony duality and Aharony deconfinement.}

Aharony duality relates a $\UU(N)$ gauge theory with $N_f$ fundamentals and $N_f$ antifundamentals to a $\UU(N_f-N)$ theory with dual flavors, elementary mesons and two monopole flippers~\cite{Aharony:1997gp,Benini:2011mf}. The electric flavor masses are $\mu_a,\nu_a$, and the FI parameter is $\eta$. The magnetic flavor masses are $\omega-\nu_a,\omega-\mu_a$, and the magnetic FI parameter is $-\eta$.

The mesons contribute $\prod_{a,b=1}^{N_f}\Gamma_h(\mu_a+\nu_b)$. The two monopole flippers contribute
\begin{equation}\label{eq:aharony}
\Gamma_h\left(
\pm\frac{\eta}{2}
+\omega(N_f-N+1)
-\frac12\sum_{a=1}^{N_f}(\mu_a+\nu_a)
\right).
\end{equation}
These singlets couple to the magnetic monopoles in the superpotential. The identity also contains the background contact phase~\cite{Amariti:2014lla}
\begin{equation}\label{eq:aharonyphase}
\exp\left[
-\frac{i\pi\eta}{2\omega_1\omega_2}
\sum_{a=1}^{N_f}(\mu_a-\nu_a)
\right].
\end{equation}

The contact phase determines the transformation of the neighboring FI parameters when a flavor symmetry is gauged. A pair of bifundamentals with masses $u+\sigma_i$ and $u-\sigma_i$ contributes
\begin{equation}\label{eq:aharonygaugedphase}
\exp\left[
-\frac{i\pi\eta}{\omega_1\omega_2}\sum_i\sigma_i
\right].
\end{equation}
The FI parameter of the neighboring node therefore shifts by $+\eta$. The contribution depending only on external flavor masses is included in the final background contact phase.

The confining case $N_f=N$ gives a description in terms of mesons and monopoles. We use this identity in reverse, with additional monopole flippers, to deconfine an adjoint~\cite{Fang:2026ddf}. We refer to this application as Aharony deconfinement.

An adjoint of mass $2k\tau_k$ at a $\UU(N)$ node is replaced by an auxiliary $\UU(N)$ node connected to it by a pair of bifundamentals of mass $k\tau_k$. The new node has FI parameter $\gamma$, and the FI parameter of the original node shifts by $-\gamma$. The auxiliary node has $N$ fundamental and antifundamental flavors, so its monopole mass parameters are
\begin{equation}\label{eq:adeconfcorrect}
\omega-Nk\tau_k\pm\frac{\gamma}{2}.
\end{equation}
The theory includes two singlets $S_\pm$ coupled to these monopoles,
\begin{equation}\label{eq:adeconfflips}
W_{\rm aux}
=S_+\mathfrak M_++S_-\mathfrak M_-,
\qquad
m_{S_\pm}
=2\omega-m_{\mathfrak M_\pm}
=\omega+Nk\tau_k\mp\frac{\gamma}{2}.
\end{equation}

The confining description explains the role of the flips. The quarks of the auxiliary node form a meson $M=q\tilde q$, which transforms as an adjoint of the original $\UU(N)$ node. The confined monopole fields are denoted by $v_\pm$, and the superpotential is
\begin{equation}\label{eq:adeconfWconf}
W_{\rm conf}
=v_+v_-\det M+S_+v_++S_-v_-.
\end{equation}
The pairs $(S_+,v_+)$ and $(S_-,v_-)$ are massive. The F-term equations for $S_\pm$ set $v_\pm=0$, and the F-term equations for $v_\pm$ then set $S_\pm=0$. Integrating out these pairs leaves the adjoint meson $M$.

The flipping fields contribute
\begin{equation}\label{eq:adeconfsingletdet}
Z_{S_+,S_-}
=\Gamma_h\bigl(\omega+Nk\tau_k\pm\frac{\gamma}{2}\bigr).
\end{equation}
These contributions cancel those of the confined monopoles by the reflection formula~\eqref{eq:mass}, with $\gamma$ arbitrary. These singlets and their contributions to the partition function are included at every application of Aharony deconfinement.

\item \textit{Second move: adjoint deconfinement and confinement.}

The second move replaces an adjoint $\Phi$ of $\UU(N)$, with mass $2\tau_k$ and a degree-$(k+1)$ polynomial superpotential, by a confining linear quiver~\cite{Benvenuti:2024glr,Hwang:2024hhy}. The rank decomposition $N=kq+\ell$, with $0\leq\ell<k$, determines the tail
$C_k[\UU(N)]=\UU(N_1^{\mathrm{tail}})-\cdots-\UU(N_{k-1}^{\mathrm{tail}})-\UU(N)$, whose internal ranks are
\begin{equation}\label{eq:tail}
N_j^{\mathrm{tail}}=jq+[j-k+\ell]_+,
\qquad j=1,\ldots,k-1.
\end{equation}
Here $[a]_+=\max(a,0)$, and the terminal $\UU(N)$ symmetry is gauged when the tail is attached to the original quiver.

The tail bifundamentals have mass $\tau_k$, and the tail adjoints have mass $2k\tau_k$. Each internal node has FI parameter $4\tau_k$, except the node $j=k-\ell$ when $\ell\neq0$, whose FI parameter is $2(2-k)\tau_k$. The FI parameter of the terminal $\UU(N)$ node shifts by $-2((N-1)\bmod k)\tau_k$.

The tail superpotential contains cubic adjoint--bifundamental interactions and monopole terms. For $\ell\neq0$, these terms include the positive elementary monopoles and the negative monopole extended across the entire tail. For $\ell=0$, the negative extended monopole appears with one adjoint insertion, and a singlet flips the undressed negative extended monopole~\cite{Benvenuti:2024glr}.

The integral identity also accounts for the trace operators. The tail reproduces the adjoint determinant with $\mathrm{Tr}\,\Phi^j$, for $j=1,\ldots,\min(\ell,k-\ell)$, flipped. The contributions of these operators restore the adjoint partition function,
\begin{equation}\label{eq:deconfsinglets}
Z[\,\UU(N),\Phi\,]
=
\prod_{j=1}^{\min(\ell,k-\ell)}
\Gamma_h(2j\tau_k)\,
Z[\,\UU(N)+C_k[\UU(N)]\,].
\end{equation}
Confining the tail applies the same identity in the opposite direction.

The case $\ell=0$ requires specifying the normalization of the tail kernel. The standard $C_k[\SU(N)]$ kernel contains an extended-monopole flipper of mass $2k\tau_k$. The kernel with this singlet contribution omitted is denoted by $Z_{\rm bare}$ and satisfies
\begin{equation}
\Gamma_h(2k\tau_k)\,Z_{\rm bare}
=
Z_{\rm adj}^{\SU(N)}
=
\frac{Z_{\rm adj}^{\UU(N)}}{\Gamma_h(2\tau_k)}.
\end{equation}
The reflection formula~\eqref{eq:mass} then gives $Z_{\rm bare}=Z_{\rm adj}^{\UU(N)}$. We use this normalization for the tail kernel in~\eqref{eq:deconfsinglets} when $\ell=0$, for which the prefactor is an empty product. The integral equality with this normalization leaves the physical operator map and the precise superpotential, including possible multi-trace interactions, to be determined separately.

The tensor-deconfinement derivation uses this identity at $N\geq k+1$, within the domain of the induction of~\cite{Benvenuti:2024glr}. Appendix~\ref{app:B1} supplies the smaller-rank evaluations needed for the short derivation at $k=3$.

\end{enumerate}

The basic moves admit a quiver representation. Each graphical transformation represents an integral identity, including the singlet contributions to the partition function and background contact phases. The diagrams, together with their ranks, FI parameters and mass assignments, therefore provide a graphical derivation of the partition-function identity. We use the following conventions.

\begin{itemize}
\item Each gauge node is labelled by a letter, with its rank and FI parameter listed in the accompanying table.

\item Each line represents a pair of conjugate fundamental or bifundamental fields.

\item A small solid loop attached to a gauge node denotes an adjoint of mass $2\tau_k$, while a dashed loop denotes an adjoint of mass $2k\tau_k$.

\item Dashed lines on and between flavor boxes represent mesons.

\item The node colors identify the move applied at the next step. Light blue denotes Aharony duality, orange denotes Aharony deconfinement, and red denotes adjoint deconfinement through a quiver tail. Dark blue denotes confinement, with the surviving node in dark blue and the confined tail nodes in a paler shade.

\item Adjoints of mass $\omega$ are omitted from the drawings, since their one-loop determinant equals one by~\eqref{eq:mass} and $\Gamma_h(\omega)=1$.

\item The monopole contributions that survive in the final identity are shown in green. The contributions of monopole flippers introduced at intermediate steps and subsequently canceled by the reflection formula~\eqref{eq:mass} are shown in black. The colors used for mesons follow a separate convention.

\item The two monopole flippers required by Aharony deconfinement are omitted from the drawings and included among the singlet contributions. Their couplings are given in~\eqref{eq:adeconfflips}.
\end{itemize}

The field masses follow from the basic moves described above. Each caption specifies the step number and the move that produced the diagram. The accompanying tables collect the ranks, FI parameters and singlet factors generated at each step. The background contact phases are included explicitly when composing the integral identities represented by the diagrams.

\section{First derivation: tensor deconfinement}\label{sec:tensordeconf}

This section derives the partition-function identity \eqref{eq:mainidentity} using only the moves of
section~\ref{sec:tools}. First we work out the case $k=2$. Then we provide two derivations for $k=3$: a
short one and a longer one, which generalizes to arbitrary $k$. The generic-$k$ composition,
together with the resulting massive fields, concludes the section.

\subsection{The case $k=2$}\label{sec:k2}

For $k=2$, we have that $\tau_2=\omega/3$, which implies that both the adjoints and the bifundamentals have mass $2\tau_2=k\tau_2$. We illustrate the derivation taking  $N_1=2q_1+1$ and $N_2=2q_2$; the other parities are analogous. The steps are:
\begin{enumerate}\itemsep1pt
\item For $k=2$, the tail consists of a single node. Our choice $N_1=2q_1+1$ gives $\UU(q_1)_0$; for $N_1=2q_1$, the tail is $\UU(q_1)_{4\tau_2}$ and the FI parameter of the original node shifts by $-2\tau_2$.
\item Aharony duality is then applied to $\UU(N_1)$, to the tail node, to $\UU(N_2)$, and again to the first
node; the meson $\tilde f f$ generated in the first step has mass $2k\tau_k$ and gives a mass to $X_2$.
\item The node $\UU(2f_1+f_2-q_1-1)_0$, corresponding to the dual of the original $\UU(N_2)$ node, is now the $C_2$ tail of $\UU(\Nt_1)=\UU(4f_1+2f_2-2q_1-1)$, and its
confinement generates an adjoint of $\UU(\Nt_1)$, which becomes massive with the meson generated at step (8).
\item The adjoint of $\UU(2f_1+2q_2-2q_1-1)_{\eta_2}$ is deconfined and dualized twice, giving
$\UU(\Nt_2)_{-\eta_2}$ and leaving $\UU(3f_1+3f_2-q_1-q_2-1)_0$ with a $2k\tau_k$ adjoint, attached to both
magnetic nodes.
\item The last step is special to $k=2$: the rank of the remaining node is $\lfloor(\Nt_1+\Nt_2)/2\rfloor$
and its FI is $0$, so it is the $C_2$ tail of a $\UU(\Nt_1+\Nt_2)$ node, of which only
$\UU(\Nt_1)\times \UU(\Nt_2)$ is gauged. Confining the tail produces an adjoint of $\UU(\Nt_1+\Nt_2)$ with mass
$2\tau_2$, which decomposes into $y_1$, $y_2$ and a bifundamental pair; the bifundamentals come out with
the correct mass $k\tau_k$ only because $2\tau_k=k\tau_k$ at $k=2$. This step also contributes
$\Gamma_h(2k\tau_k)$, the flip of the trace of the $\UU(\Nt_1+\Nt_2)$ adjoint.
\end{enumerate}

The sequence is shown below, with the ranks and the FI parameters at each step collected in
table~\ref{tab:k2steps}.

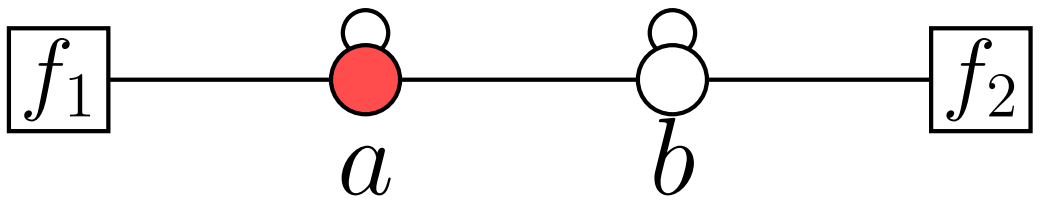
\begin{center}\begin{minipage}[t]{0.49\textwidth}\centering
\adjustbox{max width=\linewidth,max height=4.2cm}{\begin{tikzpicture}[x=1cm,y=1cm,every node/.style={font=\scriptsize}]
\draw[thick] (0.00,-0.00)--(2.03,0.00);
\draw[thick] (6.10,-0.00)--(4.06,0.00);
\draw[thick] (2.03,0.00)--(4.06,0.00);
\draw[thick,fill=white] (2.03,0.31) circle (0.15);
\node[circle,draw,thick,fill=red!70,minimum size=13pt,inner sep=0pt] at (2.03,0.00) {};
\node[anchor=south,inner sep=1pt,font=\LARGE] at (2.03,-0.80) {$a$};
\draw[thick,fill=white] (4.06,0.31) circle (0.15);
\node[circle,draw,thick,fill=white,minimum size=13pt,inner sep=0pt] at (4.06,0.00) {};
\node[anchor=south,inner sep=1pt,font=\LARGE] at (4.06,-0.80) {$b$};
\node[draw,thick,fill=white,inner sep=2pt,font=\Large] at (0.00,-0.00) {$f_1$};
\node[draw,thick,fill=white,inner sep=2pt,font=\Large] at (6.10,-0.00) {$f_2$};
\end{tikzpicture}}\\[2pt]{\small (0) electric theory}\end{minipage}\hfill\begin{minipage}[t]{0.49\textwidth}\centering
\adjustbox{max width=\linewidth,max height=4.2cm}
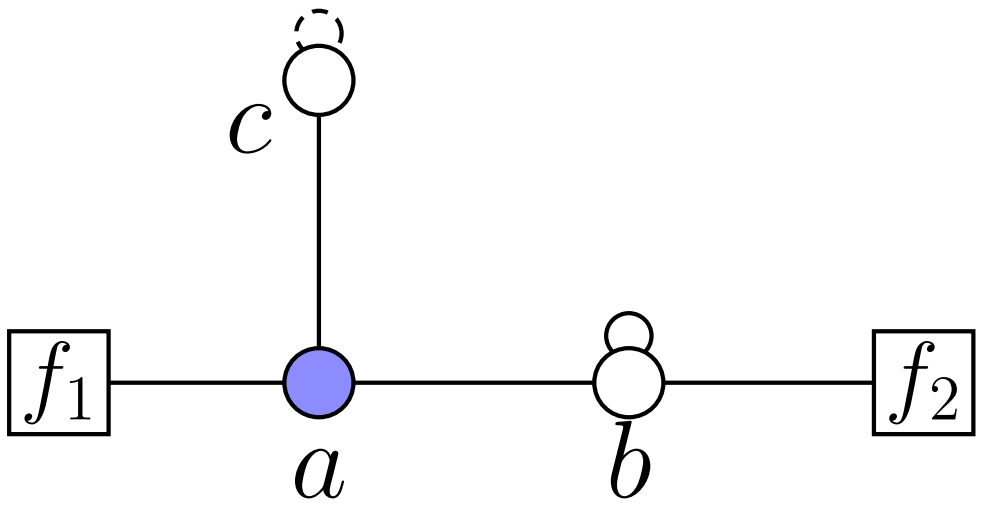
{\begin{tikzpicture}[x=1cm,y=1cm,every node/.style={font=\scriptsize}]
\draw[thick] (0.00,0.00)--(1.72,0);
\draw[thick] (5.72,0.00)--(3.77,0);
\draw[thick] (1.72,0)--(3.77,0);
\draw[thick] (1.72,0)--(1.72,2);
\node[circle,draw,thick,fill=blue!45,minimum size=13pt,inner sep=0pt] at (1.72,0) {};
\node[anchor=south,inner sep=1pt,font=\LARGE] at (1.72,-0.80) {$a$};
\draw[thick,fill=white] (3.77,0.31) circle (0.15);
\node[circle,draw,thick,fill=white,minimum size=13pt,inner sep=0pt] at (3.77,0) {};
\node[anchor=south,inner sep=1pt,font=\LARGE] at (3.77,-0.80) {$b$};
\draw[thick,densely dashed,fill=white] (1.72,2.31) circle (0.15);
\node[circle,draw,thick,fill=white,minimum size=13pt,inner sep=0pt] at (1.72,2) {};
\node[anchor=east,inner sep=1pt,font=\LARGE] at (1.45,1.68) {$c$};
\node[draw,thick,fill=white,inner sep=2pt,font=\Large] at (0.00,0.00) {$f_1$};
\node[draw,thick,fill=white,inner sep=2pt,font=\Large] at (5.72,0.00) {$f_2$};
\end{tikzpicture}}\\[2pt]{\small (1) deconfinement of the adjoint of $a$}\end{minipage}\end{center}
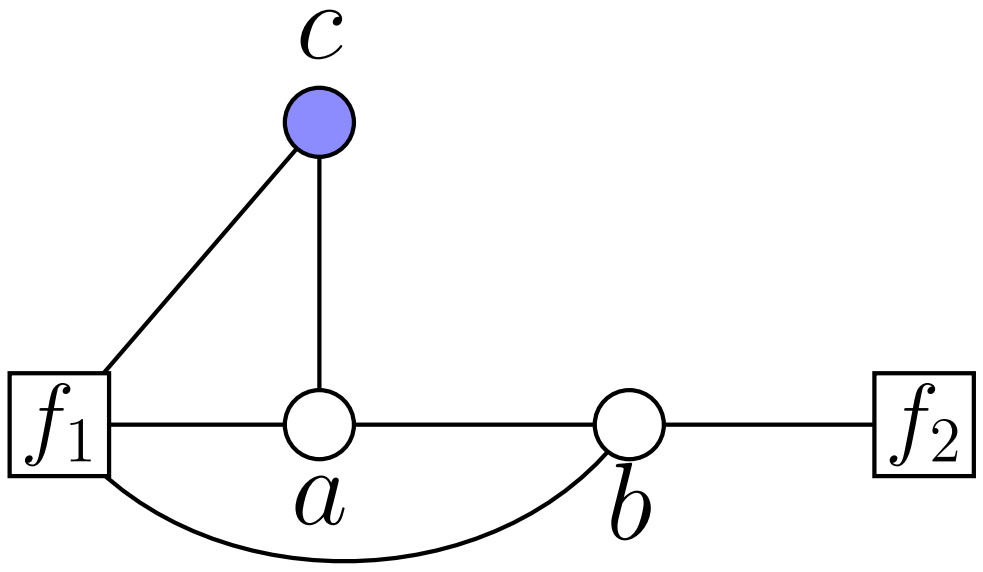
\begin{center}\begin{minipage}[t]{0.49\textwidth}\centering
\adjustbox{max width=\linewidth,max height=4.2cm}{\begin{tikzpicture}[x=1cm,y=1cm,every node/.style={font=\scriptsize}]

\draw[thick] (0.00,0.00)--(1.72,0);
\draw[thick] (5.72,0.00)--(3.77,0);
\draw[thick] (1.72,0)--(3.77,0);
\draw[thick] (1.72,0)--(1.72,2);
\draw[thick] (0,0)--(1.72,2);
\draw[thick] (0,0) to[out=-55,in=-125] (3.77,0);
\node[circle,draw,thick,fill=white,minimum size=13pt,inner sep=0pt] at (1.72,0) {};
\node[anchor=south,inner sep=1pt,font=\LARGE] at (1.72,-0.70) {$a$};
\node[circle,draw,thick,fill=white,minimum size=13pt,inner sep=0pt] at (3.77,0) {};
\node[anchor=south,inner sep=1pt,font=\LARGE] at (3.77,-0.80) {$b$};
\node[circle,draw,thick,fill=blue!45,minimum size=13pt,inner sep=0pt] at (1.72,2) {};
\node[anchor=north,inner sep=1pt,font=\LARGE] at (1.72,2.78) {$c$};
\node[draw,thick,fill=white,inner sep=2pt,font=\Large] at (0.00,0.00) {$f_1$};
\node[draw,thick,fill=white,inner sep=2pt,font=\Large] at (5.72,0.00) {$f_2$};
\end{tikzpicture}}\\[2pt]{\small (2) Aharony on $a$}\end{minipage}\hfill\begin{minipage}[t]{0.49\textwidth}\centering
\adjustbox{max width=\linewidth,max height=4.2cm}
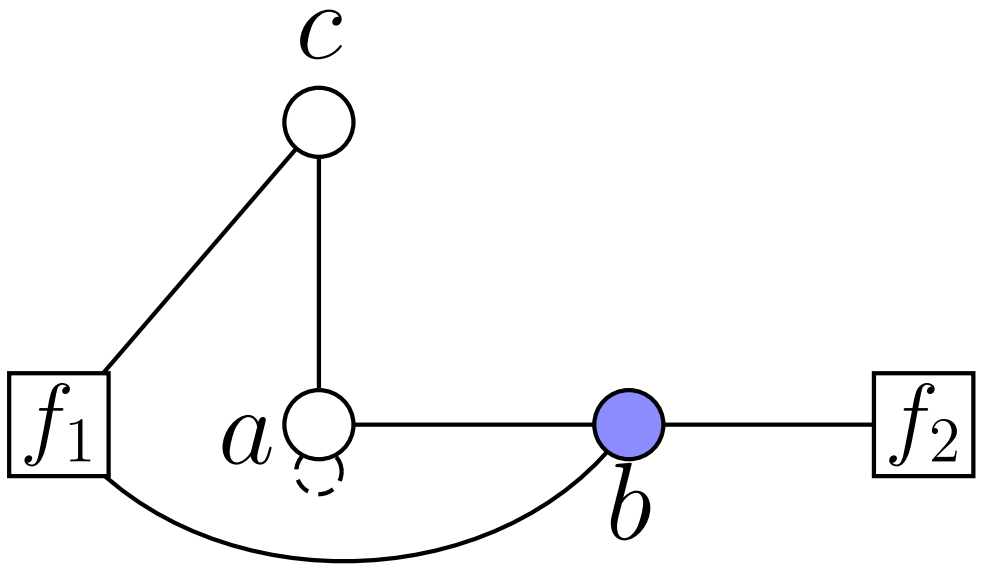
{\begin{tikzpicture}[x=1cm,y=1cm,every node/.style={font=\scriptsize}]
\draw[thick] (5.72,0.00)--(3.77,0);
\draw[thick] (1.72,0)--(3.77,0);
\draw[thick] (1.72,0)--(1.72,2);
\draw[thick] (0,0)--(1.72,2);
\draw[thick] (0,0) to[out=-55,in=-125] (3.77,0);

\draw[thick,densely dashed,fill=white] (1.72,-0.31) circle (0.15);
\node[circle,draw,thick,fill=white,minimum size=13pt,inner sep=0pt] at (1.72,0) {};
\node[anchor=east,inner sep=1pt,font=\LARGE] at (1.47,-0.1) {$a$};
\node[circle,draw,thick,fill=blue!45,minimum size=13pt,inner sep=0pt] at (3.77,0) {};
\node[anchor=south,inner sep=1pt,font=\LARGE] at (3.77,-0.80) {$b$};
\node[circle,draw,thick,fill=white,minimum size=13pt,inner sep=0pt] at (1.72,2) {};
\node[anchor=north,inner sep=1pt,font=\LARGE] at (1.72,2.78) {$c$};
\node[draw,thick,fill=white,inner sep=2pt,font=\Large] at (0.00,0.00) {$f_1$};
\node[draw,thick,fill=white,inner sep=2pt,font=\Large] at (5.72,0.00) {$f_2$};
\end{tikzpicture}}\\[2pt]{\small (3) Aharony on $c$}\end{minipage}\end{center}
\begin{center}\begin{minipage}[t]{0.49\textwidth}\centering
\adjustbox{max width=\linewidth,max height=4.2cm}
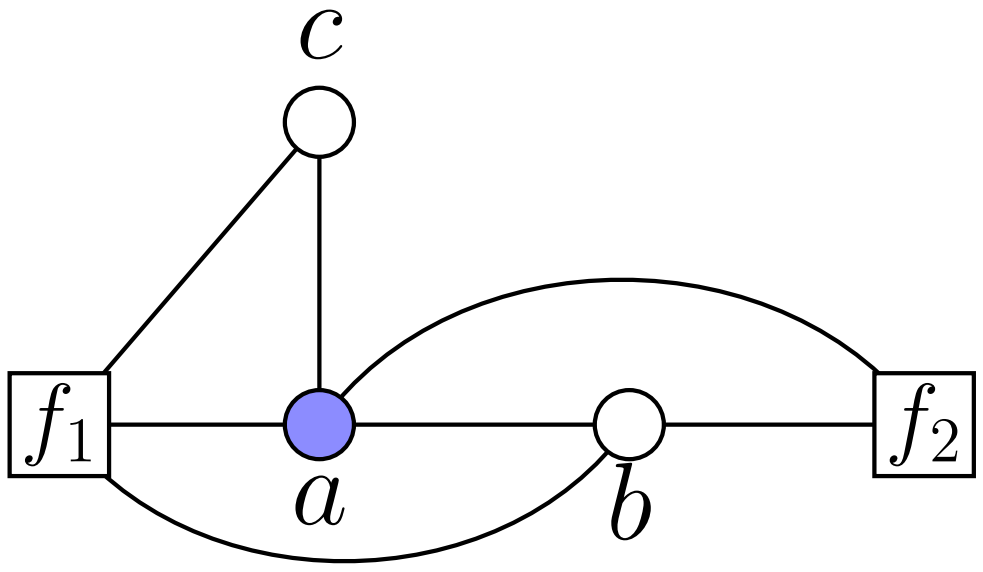
{\begin{tikzpicture}[x=1cm,y=1cm,every node/.style={font=\scriptsize}]

\draw[thick] (0.00,0.00)--(1.72,0);
\draw[thick] (5.72,0.00)--(3.77,0);
\draw[thick] (1.72,0)--(3.77,0);
\draw[thick] (1.72,0)--(1.72,2);
\draw[thick] (0,0)--(1.72,2);
\draw[thick] (0,0) to[out=-55,in=-125] (3.77,0);
\draw[thick] (1.72,0) to[out=55,in=125] (5.72,0);

\node[circle,draw,thick,fill=blue!45,minimum size=13pt,inner sep=0pt] at (1.72,0) {};
\node[anchor=south,inner sep=1pt,font=\LARGE] at (1.72,-0.70) {$a$};
\node[circle,draw,thick,fill=white,minimum size=13pt,inner sep=0pt] at (3.77,0) {};
\node[anchor=south,inner sep=1pt,font=\LARGE] at (3.77,-0.80) {$b$};
\node[circle,draw,thick,fill=white,minimum size=13pt,inner sep=0pt] at (1.72,2) {};
\node[anchor=north,inner sep=1pt,font=\LARGE] at (1.72,2.78) {$c$};
\node[draw,thick,fill=white,inner sep=2pt,font=\Large] at (0.00,0.00) {$f_1$};
\node[draw,thick,fill=white,inner sep=2pt,font=\Large] at (5.72,0.00) {$f_2$};
\end{tikzpicture}}\\[2pt]{\small (4) Aharony on $b$}\end{minipage}\hfill\begin{minipage}[t]{0.49\textwidth}\centering
\adjustbox{max width=\linewidth,max height=4.2cm}
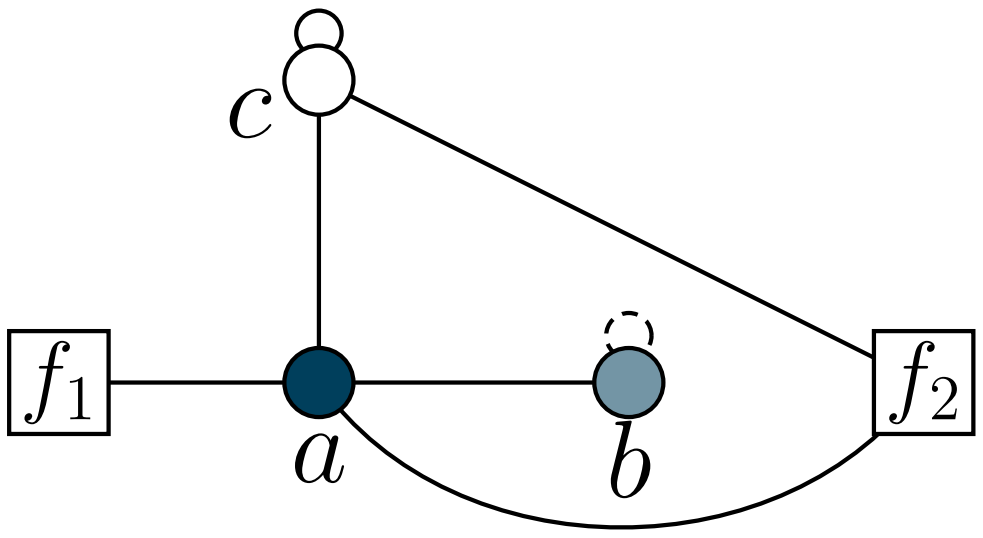
{\begin{tikzpicture}[x=1cm,y=1cm,every node/.style={font=\scriptsize}]

\draw[thick] (0.00,0.00)--(1.72,0);
\draw[thick] (1.72,0)--(3.77,0);
\draw[thick] (1.72,0)--(1.72,2);
\draw[thick] (5.72,0.00)--(1.72,2);
\draw[thick] (1.72,0) to[out=-55,in=-125] (5.72,0);

\node[circle,draw,thick,fill=Confinement,minimum size=13pt,inner sep=0pt] at (1.72,0) {};
\node[anchor=south,inner sep=1pt,font=\LARGE] at (1.72,-0.70) {$a$};
\draw[thick,densely dashed,fill=white] (3.77,0.31) circle (0.15);
\node[circle,draw,thick,fill=Confinement!55,minimum size=13pt,inner sep=0pt] at (3.77,0) {};
\node[anchor=south,inner sep=1pt,font=\LARGE] at (3.77,-0.80) {$b$};
\draw[thick,fill=white] (1.72,2.31) circle (0.15);
\node[circle,draw,thick,fill=white,minimum size=13pt,inner sep=0pt] at (1.72,2) {};
\node[anchor=east,inner sep=1pt,font=\LARGE] at (1.45,1.78) {$c$};
\node[draw,thick,fill=white,inner sep=2pt,font=\Large] at (0.00,0.00) {$f_1$};
\node[draw,thick,fill=white,inner sep=2pt,font=\Large] at (5.72,0.00) {$f_2$};
\end{tikzpicture}}\\[2pt]{\small (5) Aharony on $a$}\end{minipage}\end{center}
\begin{center}\begin{minipage}[t]{0.49\textwidth}\centering
\adjustbox{max width=\linewidth,max height=4.2cm}
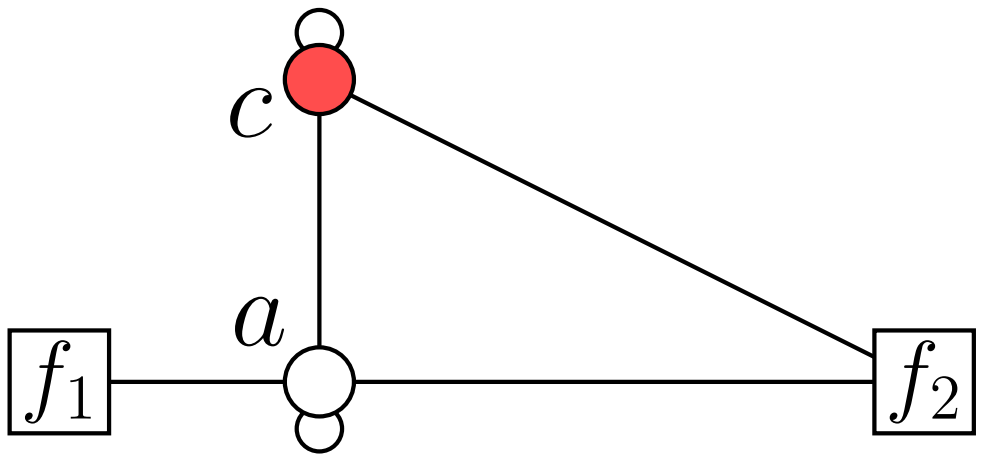
{\begin{tikzpicture}[x=1cm,y=1cm,every node/.style={font=\scriptsize}]

\draw[thick] (0.00,0.00)--(1.72,0);
\draw[thick] (1.72,0)--(5.72,0.00);
\draw[thick] (1.72,0)--(1.72,2);
\draw[thick] (5.72,0.00)--(1.72,2);

\draw[thick,fill=white] (1.72,-0.31) circle (0.15);
\node[circle,draw,thick,fill=white,minimum size=13pt,inner sep=0pt] at (1.72,0) {};
\node[anchor=south,inner sep=1pt,font=\LARGE] at (1.32,0.20) {$a$};
\draw[thick,fill=white] (1.72,2.31) circle (0.15);
\node[circle,draw,thick,fill=red!70,minimum size=13pt,inner sep=0pt] at (1.72,2) {};
\node[anchor=east,inner sep=1pt,font=\LARGE] at (1.45,1.78) {$c$};
\node[draw,thick,fill=white,inner sep=2pt,font=\Large] at (0.00,0.00) {$f_1$};
\node[draw,thick,fill=white,inner sep=2pt,font=\Large] at (5.72,0.00) {$f_2$};
\end{tikzpicture}}\\[2pt]{\small (6) confinement on $a$}\end{minipage}\hfill\begin{minipage}[t]{0.49\textwidth}\centering
\adjustbox{max width=\linewidth,max height=4.2cm}
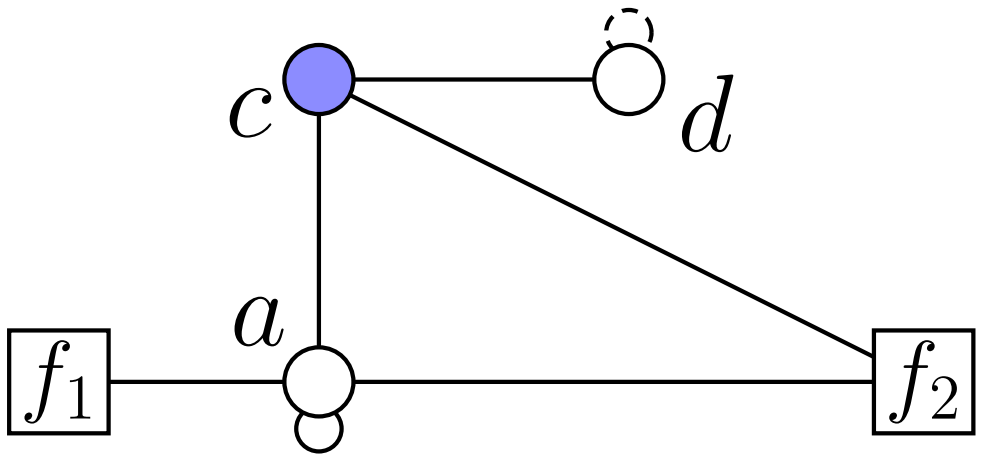
{\begin{tikzpicture}[x=1cm,y=1cm,every node/.style={font=\scriptsize}]

\draw[thick] (0.00,0.00)--(1.72,0);
\draw[thick] (1.72,0)--(5.72,0.00);
\draw[thick] (1.72,0)--(1.72,2);
\draw[thick] (5.72,0.00)--(1.72,2);
\draw[thick] (3.77,2)--(1.72,2);

\draw[thick,fill=white] (1.72,-0.31) circle (0.15);
\node[circle,draw,thick,fill=white,minimum size=13pt,inner sep=0pt] at (1.72,0) {};
\node[anchor=south,inner sep=1pt,font=\LARGE] at (1.32,0.20) {$a$};
\node[circle,draw,thick,fill=blue!45,minimum size=13pt,inner sep=0pt] at (1.72,2) {};
\node[anchor=east,inner sep=1pt,font=\LARGE] at (1.45,1.78) {$c$};
\draw[thick,densely dashed,fill=white] (3.77,2.31) circle (0.15);
\node[circle,draw,thick,fill=white,minimum size=13pt,inner sep=0pt] at (3.77,2) {};
\node[anchor=west,inner sep=1pt,font=\LARGE] at (4.05,1.78) {$d$};
\node[draw,thick,fill=white,inner sep=2pt,font=\Large] at (0.00,0.00) {$f_1$};
\node[draw,thick,fill=white,inner sep=2pt,font=\Large] at (5.72,0.00) {$f_2$};
\end{tikzpicture}}\\[2pt]{\small (7) deconfinement of the adjoint of $c$}\end{minipage}\end{center}
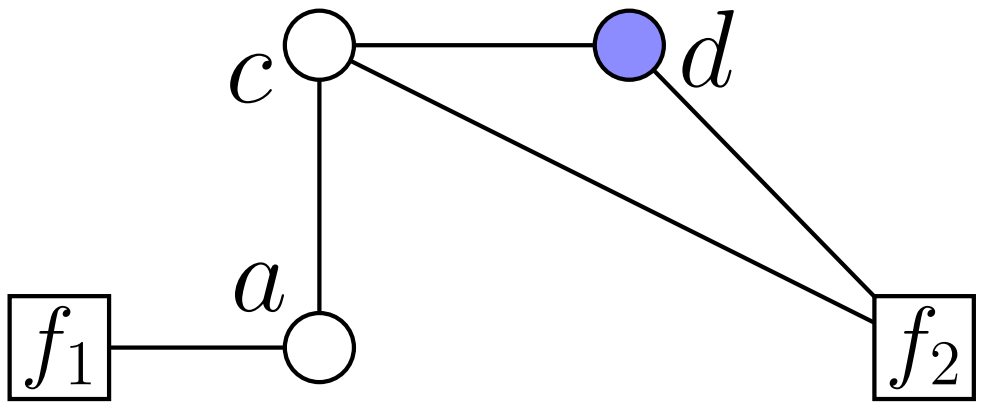
\begin{center}\begin{minipage}[t]{0.49\textwidth}\centering
\adjustbox{max width=\linewidth,max height=4.2cm}{\begin{tikzpicture}[x=1cm,y=1cm,every node/.style={font=\scriptsize}]

\draw[thick] (0.00,0.00)--(1.72,0);
\draw[thick] (1.72,0)--(1.72,2);
\draw[thick] (5.72,0.00)--(1.72,2);
\draw[thick] (3.77,2)--(1.72,2);
\draw[thick] (3.77,2)--(5.72,0);

\node[circle,draw,thick,fill=white,minimum size=13pt,inner sep=0pt] at (1.72,0) {};
\node[anchor=south,inner sep=1pt,font=\LARGE] at (1.32,0.20) {$a$};
\node[circle,draw,thick,fill=white,minimum size=13pt,inner sep=0pt] at (1.72,2) {};
\node[anchor=east,inner sep=1pt,font=\LARGE] at (1.45,1.78) {$c$};
\node[circle,draw,thick,fill=blue!45,minimum size=13pt,inner sep=0pt] at (3.77,2) {};
\node[anchor=west,inner sep=1pt,font=\LARGE] at (4.05,1.98) {$d$};
\node[draw,thick,fill=white,inner sep=2pt,font=\Large] at (0.00,0.00) {$f_1$};
\node[draw,thick,fill=white,inner sep=2pt,font=\Large] at (5.72,0.00) {$f_2$};
\end{tikzpicture}}\\[2pt]{\small (8) Aharony on $c$}\end{minipage}\hfill\begin{minipage}[t]{0.49\textwidth}\centering
\adjustbox{max width=\linewidth,max height=4.2cm}
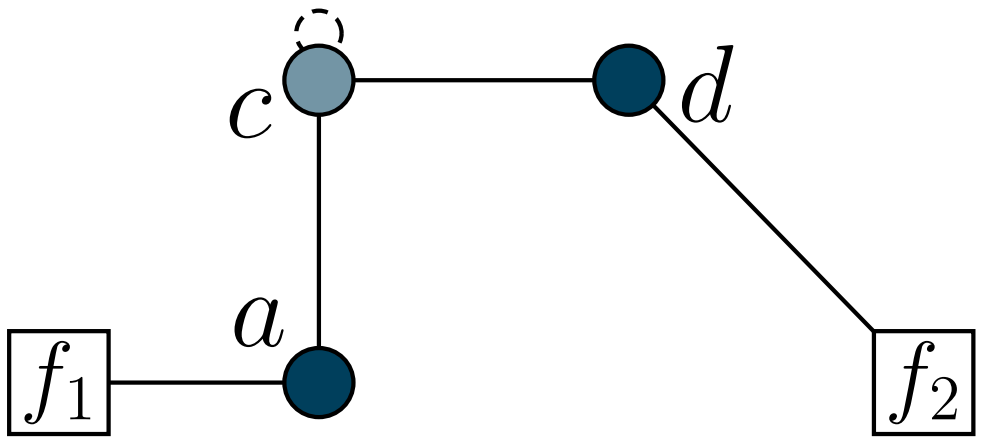
{\begin{tikzpicture}[x=1cm,y=1cm,every node/.style={font=\scriptsize}]

\draw[thick] (0.00,0.00)--(1.72,0);
\draw[thick] (1.72,0)--(1.72,2);
\draw[thick] (3.77,2)--(1.72,2);
\draw[thick] (3.77,2)--(5.72,0);

\node[circle,draw,thick,fill=Confinement,minimum size=13pt,inner sep=0pt] at (1.72,0) {};
\node[anchor=south,inner sep=1pt,font=\LARGE] at (1.32,0.20) {$a$};
\draw[thick,densely dashed,fill=white] (1.72,2.31) circle (0.15);
\node[circle,draw,thick,fill=Confinement!55,minimum size=13pt,inner sep=0pt] at (1.72,2) {};
\node[anchor=east,inner sep=1pt,font=\LARGE] at (1.45,1.78) {$c$};
\node[circle,draw,thick,fill=Confinement,minimum size=13pt,inner sep=0pt] at (3.77,2) {};
\node[anchor=west,inner sep=1pt,font=\LARGE] at (4.05,1.98) {$d$};
\node[draw,thick,fill=white,inner sep=2pt,font=\Large] at (0.00,0.00) {$f_1$};
\node[draw,thick,fill=white,inner sep=2pt,font=\Large] at (5.72,0.00) {$f_2$};
\end{tikzpicture}}\\[2pt]{\small (9) Aharony on $d$}\end{minipage}\end{center}
\begin{center}\begin{minipage}[t]{0.49\textwidth}\centering
\adjustbox{max width=\linewidth,max height=4.2cm}
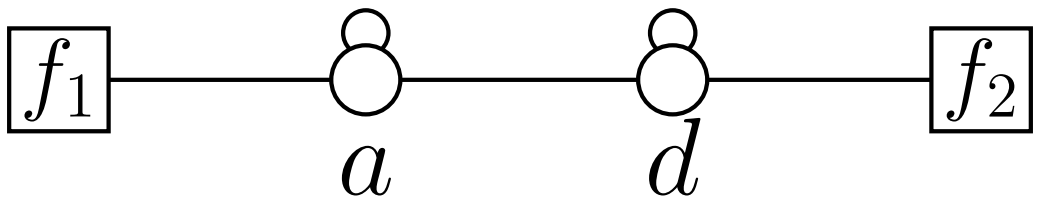
{\begin{tikzpicture}[x=1cm,y=1cm,every node/.style={font=\scriptsize}]
\draw[thick] (0.00,-0.00)--(2.03,0.00);
\draw[thick] (6.10,-0.00)--(4.06,0.00);
\draw[thick] (2.03,0.00)--(4.06,0.00);
\draw[thick,fill=white] (2.03,0.31) circle (0.15);
\node[circle,draw,thick,fill=white,minimum size=13pt,inner sep=0pt] at (2.03,0.00) {};
\node[anchor=south,inner sep=1pt,font=\LARGE] at (2.03,-0.80) {$a$};
\draw[thick,fill=white] (4.06,0.31) circle (0.15);
\node[circle,draw,thick,fill=white,minimum size=13pt,inner sep=0pt] at (4.06,0.00) {};
\node[anchor=south,inner sep=1pt,font=\LARGE] at (4.06,-0.80) {$d$};
\node[draw,thick,fill=white,inner sep=2pt,font=\Large] at (0.00,0.00) {$f_1$};
\node[draw,thick,fill=white,inner sep=2pt,font=\Large] at (6.10,-0.00) {$f_2$};
\end{tikzpicture}}\\[2pt]{\small (10) confinement of $c$ into $y_1,y_2$ and bifundamentals}\end{minipage}\end{center}
\paragraph{Singlets.} The move leading to each step produces the factors listed below. The contributions that survive in the final identity are written in green. This list does not include the flavour mesons represented by arrows. The factors are
{\footnotesize\begin{itemize}\itemsep0pt\parskip0pt
\item[(1)] $\Gamma_h\big(2\tau_k\big)$
\item[(2)] \textcolor{survivingsinglet}{$\bm{{\Gamma_h\big(f_1\omega-\mathcal M_1+(-4q_1+2q_2)\tau_k\pm \tfrac{1}{2}\eta_1\big)}}$}
\item[(3)] \textcolor{survivingsinglet}{$\bm{{\Gamma_h\big(f_1\omega-\mathcal M_1+(-4q_1+2q_2+2)\tau_k\pm \tfrac{1}{2}\eta_1\big)}}$}
\item[(4)] \textcolor{survivingsinglet}{$\bm{{\Gamma_h\big(f_1\omega+f_2\omega-\mathcal M_1-\mathcal M_2+(-2q_1-2q_2+1)\tau_k\pm (\tfrac{1}{2}\eta_1+\tfrac{1}{2}\eta_2)\big)}}$}
\item[(5)] \textcolor{survivingsinglet}{$\bm{{\Gamma_h\big(f_1\omega+f_2\omega-\mathcal M_1-\mathcal M_2+(-2q_1-2q_2+3)\tau_k\pm (\tfrac{1}{2}\eta_1+\tfrac{1}{2}\eta_2)\big)}}$}
\item[(6)] $\Gamma_h\big(4\tau_k\big)$, cancelling the factor of step (1).
\item[(7)] $\Gamma_h\big(2\tau_k\big)$
\item[(8)] \textcolor{survivingsinglet}{$\bm{{\Gamma_h\big(f_2\omega-\mathcal M_2+(2q_1-4q_2+3)\tau_k\pm \tfrac{1}{2}\eta_2\big)}}$}
\item[(9)] \textcolor{survivingsinglet}{$\bm{{\Gamma_h\big(f_2\omega-\mathcal M_2+(2q_1-4q_2+5)\tau_k\pm \tfrac{1}{2}\eta_2\big)}}$}
\item[(10)] $\Gamma_h\big(4\tau_k\big)$, cancelling the trace-restoration factor of step (7).
\end{itemize}}

\needspace{18\baselineskip}
\begin{center}\footnotesize
\setlength{\tabcolsep}{2.5pt}
\begin{tabular}{@{}lllll@{}}
\toprule
step & $a$ & $b$ & $c$ & $d$ \\
\midrule
(0) & \begin{tabular}[t]{@{}l@{}}$\UU(2q_1+1)$\\[-1pt]{\scriptsize$\eta_1$}\end{tabular} & \begin{tabular}[t]{@{}l@{}}$\UU(2q_2)$\\[-1pt]{\scriptsize$\eta_2$}\end{tabular} &  &  \\[2pt]
(1) & \begin{tabular}[t]{@{}l@{}}$\UU(2q_1+1)$\\[-1pt]{\scriptsize$\eta_1$}\end{tabular} & \begin{tabular}[t]{@{}l@{}}$\UU(2q_2)$\\[-1pt]{\scriptsize$\eta_2$}\end{tabular} & \begin{tabular}[t]{@{}l@{}}$\UU(q_1)$\\[-1pt]{\scriptsize$0$}\end{tabular} &  \\[2pt]
(2) & \begin{tabular}[t]{@{}l@{}}$\UU(f_1-q_1+2q_2-1)$\\[-1pt]{\scriptsize$-\eta_1$}\end{tabular} & \begin{tabular}[t]{@{}l@{}}$\UU(2q_2)$\\[-1pt]{\scriptsize$\eta_1+\eta_2$}\end{tabular} & \begin{tabular}[t]{@{}l@{}}$\UU(q_1)$\\[-1pt]{\scriptsize$\eta_1$}\end{tabular} &  \\[2pt]
(3) & \begin{tabular}[t]{@{}l@{}}$\UU(f_1-q_1+2q_2-1)$\\[-1pt]{\scriptsize$0$}\end{tabular} & \begin{tabular}[t]{@{}l@{}}$\UU(2q_2)$\\[-1pt]{\scriptsize$\eta_1+\eta_2$}\end{tabular} & \begin{tabular}[t]{@{}l@{}}$\UU(2f_1-2q_1+2q_2-1)$\\[-1pt]{\scriptsize$-\eta_1$}\end{tabular} &  \\[2pt]
(4) & \begin{tabular}[t]{@{}l@{}}$\UU(f_1-q_1+2q_2-1)$\\[-1pt]{\scriptsize$\eta_1+\eta_2$}\end{tabular} & \begin{tabular}[t]{@{}l@{}}$\UU(2f_1+f_2-q_1-1)$\\[-1pt]{\scriptsize$-\eta_1-\eta_2$}\end{tabular} & \begin{tabular}[t]{@{}l@{}}$\UU(2f_1-2q_1+2q_2-1)$\\[-1pt]{\scriptsize$-\eta_1$}\end{tabular} &  \\[2pt]
(5) & \begin{tabular}[t]{@{}l@{}}$\UU(4f_1+2f_2-2q_1-1)$\\[-1pt]{\scriptsize$-\eta_1-\eta_2$}\end{tabular} & \begin{tabular}[t]{@{}l@{}}$\UU(2f_1+f_2-q_1-1)$\\[-1pt]{\scriptsize$0$}\end{tabular} & \begin{tabular}[t]{@{}l@{}}$\UU(2f_1-2q_1+2q_2-1)$\\[-1pt]{\scriptsize$\eta_2$}\end{tabular} &  \\[2pt]
(6) & \begin{tabular}[t]{@{}l@{}}$\UU(4f_1+2f_2-2q_1-1)$\\[-1pt]{\scriptsize$-\eta_1-\eta_2$}\end{tabular} &  & \begin{tabular}[t]{@{}l@{}}$\UU(2f_1-2q_1+2q_2-1)$\\[-1pt]{\scriptsize$\eta_2$}\end{tabular} &  \\[2pt]
(7) & \begin{tabular}[t]{@{}l@{}}$\UU(4f_1+2f_2-2q_1-1)$\\[-1pt]{\scriptsize$-\eta_1-\eta_2$}\end{tabular} &  & \begin{tabular}[t]{@{}l@{}}$\UU(2f_1-2q_1+2q_2-1)$\\[-1pt]{\scriptsize$\eta_2$}\end{tabular} & \begin{tabular}[t]{@{}l@{}}$\UU(f_1-q_1+q_2-1)$\\[-1pt]{\scriptsize$0$}\end{tabular} \\[2pt]
(8) & \begin{tabular}[t]{@{}l@{}}$\UU(4f_1+2f_2-2q_1-1)$\\[-1pt]{\scriptsize$-\eta_1$}\end{tabular} &  & \begin{tabular}[t]{@{}l@{}}$\UU(3f_1+3f_2-q_1-q_2-1)$\\[-1pt]{\scriptsize$-\eta_2$}\end{tabular} & \begin{tabular}[t]{@{}l@{}}$\UU(f_1-q_1+q_2-1)$\\[-1pt]{\scriptsize$\eta_2$}\end{tabular} \\[2pt]
(9) & \begin{tabular}[t]{@{}l@{}}$\UU(4f_1+2f_2-2q_1-1)$\\[-1pt]{\scriptsize$-\eta_1$}\end{tabular} &  & \begin{tabular}[t]{@{}l@{}}$\UU(3f_1+3f_2-q_1-q_2-1)$\\[-1pt]{\scriptsize$0$}\end{tabular} & \begin{tabular}[t]{@{}l@{}}$\UU(2f_1+4f_2-2q_2)$\\[-1pt]{\scriptsize$-\eta_2$}\end{tabular} \\[2pt]
(10) & \begin{tabular}[t]{@{}l@{}}$\UU(4f_1+2f_2-2q_1-1)$\\[-1pt]{\scriptsize$-\eta_1$}\end{tabular} &  &  & \begin{tabular}[t]{@{}l@{}}$\UU(2f_1+4f_2-2q_2)$\\[-1pt]{\scriptsize$-\eta_2$}\end{tabular} \\[2pt]
\bottomrule
\end{tabular}
\end{center}
\vspace{-8pt}
\captionof{table}{Ranks and FI parameters along the $k=2$ sequence. Each row is one step of the quivers above and each column is a gauge node, named as in the figures: an entry is the node $\UU(\cdot)$ with its FI parameter on the second line, and an empty entry means that the node is not present at that step. The FI parameters are those of section~\ref{sec:setup}: $\eta_1$ and $\eta_2$ belong to the two electric nodes $\UU(N_1)_{\eta_1}$ and $\UU(N_2)_{\eta_2}$, and $\tau_k=\omega/(k+1)$ is the mass unit of \eqref{eq:homogeneousconventions}. The moves are in the captions of the quivers, where they are named by the node they act on, and the singlets they produce are listed before the table; in each quiver the coloured node is the one acted upon in the following step, so that step $(0)$, the electric theory, carries no move and already shows in red the adjoint to be deconfined.}\label{tab:k2steps}
\medskip

\paragraph{Monopoles.} The singlets produced at steps (2) and (3) give the two dressed monopoles of each
sign on the first electric node; steps (4) and (5) supply the mixed-flux tower, and steps (8) and (9)
supply the tower of the second node. These twelve singlets remain in the magnetic description. The
neutral trace factors play a different role: those of steps (1) and (6) cancel, as do those of steps (7)
and (10), since $2\tau_k+4\tau_k=2\omega$ at $k=2$. Together with the surviving mesons, the three monopole
towers reproduce \eqref{eq:mainidentity}.

\subsection{$k=3$: a short sequence}\label{sec:k3problem}

The same sequence is now repeated at $k=3$, choosing $N_1=3q_1+1$ and $N_2=3q_2+2$ as the explicit example. Appendix~\ref{app:B2} treats arbitrary values of the electric ranks modulo $k$. The sequence leaves two additional gauge nodes between the magnetic nodes. The local confining identity of Appendix~\ref{app:B1} removes these two nodes and reproduces the matter fields and singlets of the magnetic theory. The steps
are:
\begin{enumerate}\itemsep0pt
\item The adjoint $X_1$ is deconfined.
\item Duality is then applied to $\UU(N_1)$, $\UU(N_2)$, the two tail nodes, $\UU(N_1)$ again, and the first
tail node again.
\item The new tail on $\UU(\Nt_1)$ is confined.
\item The adjoint that appears on the second node is deconfined, and duality is applied along it.
\end{enumerate}

The sequence is shown below, with its ranks and FI parameters in table~\ref{tab:k3naive}.

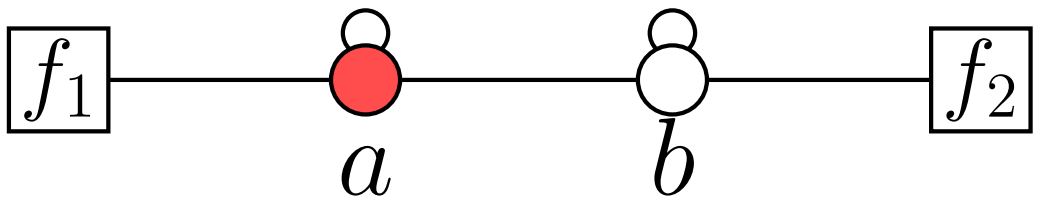
\begin{center}\begin{minipage}[t]{0.49\textwidth}\centering
\adjustbox{max width=\linewidth,max height=4.2cm}{\begin{tikzpicture}[x=1cm,y=1cm,every node/.style={font=\scriptsize}]
\draw[thick] (0.00,-0.00)--(2.03,0.00);
\draw[thick] (6.10,-0.00)--(4.06,0.00);
\draw[thick] (2.03,0.00)--(4.06,0.00);
\draw[thick,fill=white] (2.03,0.31) circle (0.15);
\node[circle,draw,thick,fill=red!70,minimum size=13pt,inner sep=0pt] at (2.03,0.00) {};
\node[anchor=south,inner sep=1pt,font=\LARGE] at (2.03,-0.80) {$a$};
\draw[thick,fill=white] (4.06,0.31) circle (0.15);
\node[circle,draw,thick,fill=white,minimum size=13pt,inner sep=0pt] at (4.06,0.00) {};
\node[anchor=south,inner sep=1pt,font=\LARGE] at (4.06,-0.80) {$b$};
\node[draw,thick,fill=white,inner sep=2pt,font=\Large] at (0.00,-0.00) {$f_1$};
\node[draw,thick,fill=white,inner sep=2pt,font=\Large] at (6.10,-0.00) {$f_2$};
\end{tikzpicture}}\\[2pt]{\small (0) electric theory}\end{minipage}\hfill\begin{minipage}[t]{0.49\textwidth}\centering
\adjustbox{max width=\linewidth,max height=4.2cm}
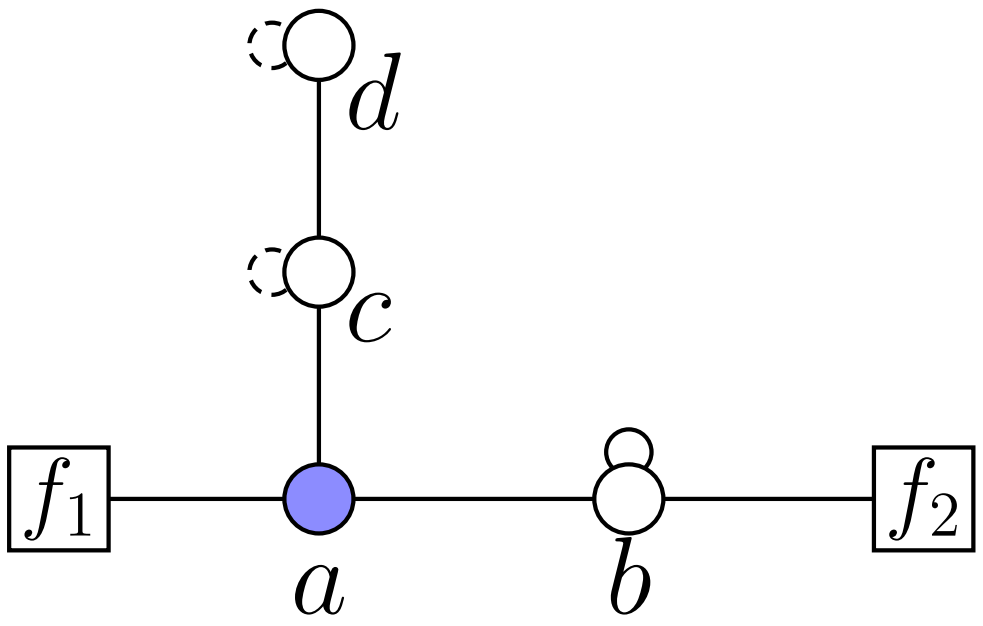
{\begin{tikzpicture}[x=1cm,y=1cm,every node/.style={font=\scriptsize}]
\draw[thick] (0.00,0.00)--(1.72,0);
\draw[thick] (5.72,0.00)--(3.77,0);
\draw[thick] (1.72,0)--(3.77,0);
\draw[thick] (1.72,0)--(1.72,1.5);
\draw[thick] (1.72,1.5)--(1.72,3);
\node[circle,draw,thick,fill=blue!45,minimum size=13pt,inner sep=0pt] at (1.72,0) {};
\node[anchor=south,inner sep=1pt,font=\LARGE] at (1.72,-0.80) {$a$};
\draw[thick,fill=white] (3.77,0.31) circle (0.15);
\node[circle,draw,thick,fill=white,minimum size=13pt,inner sep=0pt] at (3.77,0) {};
\node[anchor=south,inner sep=1pt,font=\LARGE] at (3.77,-0.80) {$b$};
\draw[thick,densely dashed,fill=white] (1.72-0.31,1.5) circle (0.15);
\node[circle,draw,thick,fill=white,minimum size=13pt,inner sep=0pt] at (1.72,1.5) {};
\node[anchor=west,inner sep=1pt,font=\LARGE] at (1.85,1.2) {$c$};
\draw[thick,densely dashed,fill=white] (1.72-0.31,3) circle (0.15);
\node[circle,draw,thick,fill=white,minimum size=13pt,inner sep=0pt] at (1.72,3) {};
\node[anchor=west,inner sep=1pt,font=\LARGE] at (1.85,2.7) {$d$};
\node[draw,thick,fill=white,inner sep=2pt,font=\Large] at (0.00,0.00) {$f_1$};
\node[draw,thick,fill=white,inner sep=2pt,font=\Large] at (5.72,0.00) {$f_2$};
\end{tikzpicture}}\\[2pt]{\small (1) deconfinement of the adjoint of $a$}\end{minipage}\end{center}
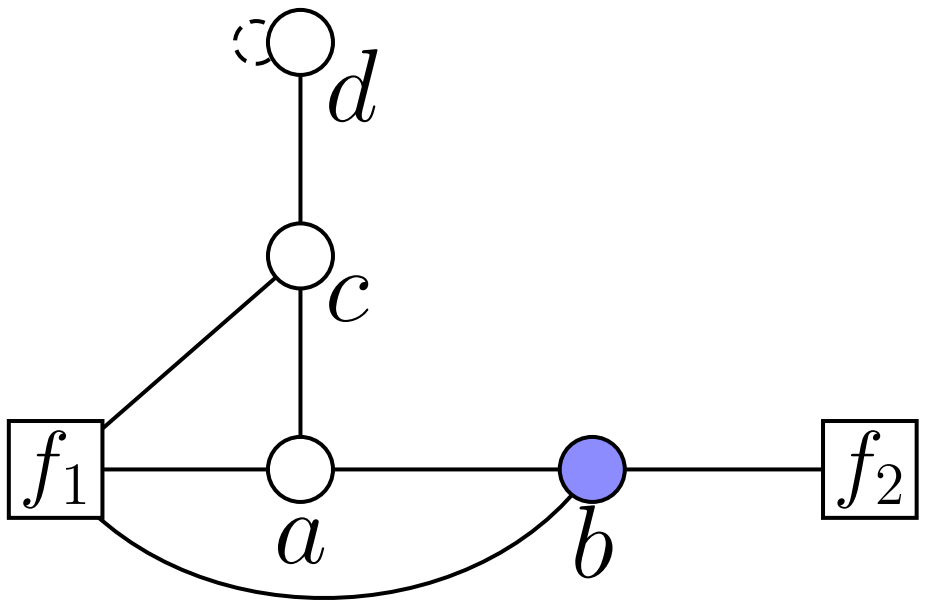
\begin{center}\begin{minipage}[t]{0.49\textwidth}\centering
\adjustbox{max width=\linewidth,max height=4.2cm}{\begin{tikzpicture}[x=1cm,y=1cm,every node/.style={font=\scriptsize}]
\draw[thick] (0.00,0.00)--(1.72,0);
\draw[thick] (5.72,0.00)--(3.77,0);
\draw[thick] (1.72,0)--(3.77,0);
\draw[thick] (1.72,0)--(1.72,1.5);
\draw[thick] (0,0)--(1.72,1.5);
\draw[thick] (1.72,3)--(1.72,1.5);

\draw[thick] (0,0) to[out=-55,in=-125] (3.77,0);
\node[circle,draw,thick,fill=white,minimum size=13pt,inner sep=0pt] at (1.72,0) {};
\node[anchor=south,inner sep=1pt,font=\LARGE] at (1.72,-0.70) {$a$};
\node[circle,draw,thick,fill=blue!45,minimum size=13pt,inner sep=0pt] at (3.77,0) {};
\node[anchor=south,inner sep=1pt,font=\LARGE] at (3.77,-0.80) {$b$};
\node[circle,draw,thick,fill=white,minimum size=13pt,inner sep=0pt] at (1.72,1.5) {};
\node[anchor=west,inner sep=1pt,font=\LARGE] at (1.85,1.2) {$c$};
\draw[thick,densely dashed,fill=white] (1.72-0.31,3) circle (0.15);
\node[circle,draw,thick,fill=white,minimum size=13pt,inner sep=0pt] at (1.72,3) {};
\node[anchor=west,inner sep=1pt,font=\LARGE] at (1.85,2.7) {$d$};
\node[draw,thick,fill=white,inner sep=2pt,font=\Large] at (0.00,0.00) {$f_1$};
\node[draw,thick,fill=white,inner sep=2pt,font=\Large] at (5.72,0.00) {$f_2$};
\end{tikzpicture}}\\[2pt]{\small (2) Aharony on $a$}\end{minipage}\hfill\begin{minipage}[t]{0.49\textwidth}\centering
\adjustbox{max width=\linewidth,max height=4.2cm}
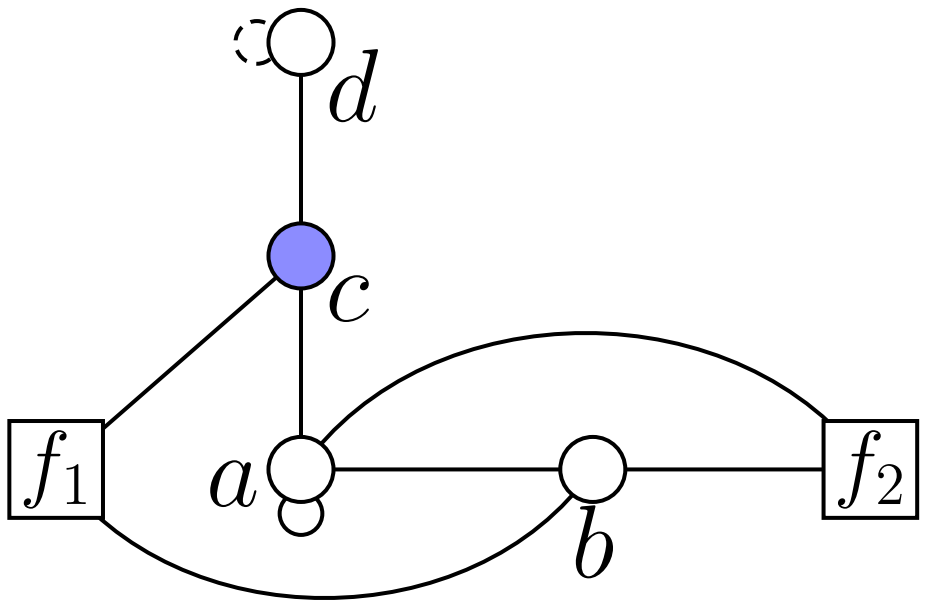
{\begin{tikzpicture}[x=1cm,y=1cm,every node/.style={font=\scriptsize}]

\draw[thick] (5.72,0.00)--(3.77,0);
\draw[thick] (1.72,0)--(3.77,0);
\draw[thick] (1.72,0)--(1.72,1.5);
\draw[thick] (0,0)--(1.72,1.5);
\draw[thick] (1.72,3)--(1.72,1.5);
\draw[thick] (0,0) to[out=-55,in=-125] (3.77,0);
\draw[thick] (1.72,0) to[out=55,in=125] (5.72,0);

\draw[thick,fill=white] (1.72,-0.31) circle (0.15);
\node[circle,draw,thick,fill=white,minimum size=13pt,inner sep=0pt] at (1.72,0) {};
\node[anchor=east,inner sep=1pt,font=\LARGE] at (1.47,-0.1) {$a$};
\node[circle,draw,thick,fill=white,minimum size=13pt,inner sep=0pt] at (3.77,0) {};
\node[anchor=south,inner sep=1pt,font=\LARGE] at (3.77,-0.80) {$b$};
\node[circle,draw,thick,fill=blue!45,minimum size=13pt,inner sep=0pt] at (1.72,1.5) {};
\node[anchor=west,inner sep=1pt,font=\LARGE] at (1.85,1.2) {$c$};
\draw[thick,densely dashed,fill=white] (1.72-0.31,3) circle (0.15);
\node[circle,draw,thick,fill=white,minimum size=13pt,inner sep=0pt] at (1.72,3) {};
\node[anchor=west,inner sep=1pt,font=\LARGE] at (1.85,2.7) {$d$};
\node[draw,thick,fill=white,inner sep=2pt,font=\Large] at (0.00,0.00) {$f_1$};
\node[draw,thick,fill=white,inner sep=2pt,font=\Large] at (5.72,0.00) {$f_2$};
\end{tikzpicture}}\\[2pt]{\small (3) Aharony on $b$}\end{minipage}\end{center}
\begin{center}\begin{minipage}[t]{0.49\textwidth}\centering
\adjustbox{max width=\linewidth,max height=4.2cm}
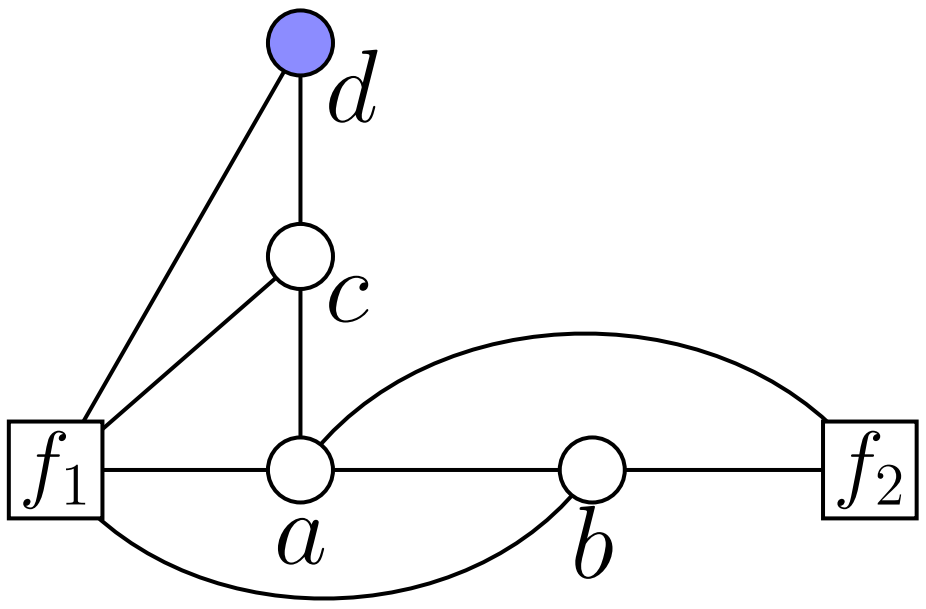
{\begin{tikzpicture}[x=1cm,y=1cm,every node/.style={font=\scriptsize}]
\draw[thick] (0.00,0.00)--(1.72,0);
\draw[thick] (5.72,0.00)--(3.77,0);
\draw[thick] (1.72,0)--(3.77,0);
\draw[thick] (1.72,0)--(1.72,3);
\draw[thick] (0,0)--(1.72,3);
\draw[thick] (0,0)--(1.72,1.5);
\draw[thick] (0,0) to[out=-55,in=-125] (3.77,0);
\draw[thick] (1.72,0) to[out=55,in=125] (5.72,0);

\node[circle,draw,thick,fill=white,minimum size=13pt,inner sep=0pt] at (1.72,0) {};
\node[anchor=south,inner sep=1pt,font=\LARGE] at (1.72,-0.70) {$a$};
\node[circle,draw,thick,fill=white,minimum size=13pt,inner sep=0pt] at (3.77,0) {};
\node[anchor=south,inner sep=1pt,font=\LARGE] at (3.77,-0.80) {$b$};
\node[circle,draw,thick,fill=white,minimum size=13pt,inner sep=0pt] at (1.72,1.5) {};
\node[anchor=west,inner sep=1pt,font=\LARGE] at (1.85,1.2) {$c$};
\node[circle,draw,thick,fill=blue!45,minimum size=13pt,inner sep=0pt] at (1.72,3) {};
\node[anchor=west,inner sep=1pt,font=\LARGE] at (1.85,2.7) {$d$};
\node[draw,thick,fill=white,inner sep=2pt,font=\Large] at (0.00,0.00) {$f_1$};
\node[draw,thick,fill=white,inner sep=2pt,font=\Large] at (5.72,0.00) {$f_2$};
\end{tikzpicture}}\\[2pt]{\small (4) Aharony on $c$}\end{minipage}\hfill\begin{minipage}[t]{0.49\textwidth}\centering
\adjustbox{max width=\linewidth,max height=4.2cm}
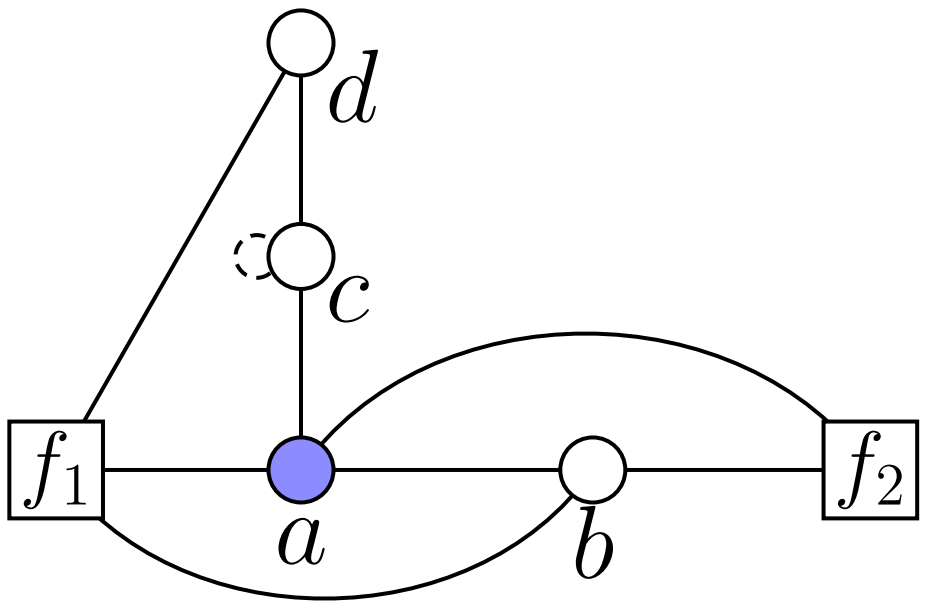
{\begin{tikzpicture}[x=1cm,y=1cm,every node/.style={font=\scriptsize}]

\draw[thick] (0.00,0.00)--(1.72,0);
\draw[thick] (5.72,0.00)--(3.77,0);
\draw[thick] (1.72,0)--(3.77,0);
\draw[thick] (1.72,0)--(1.72,3);
\draw[thick] (0,0)--(1.72,3);
\draw[thick] (0,0) to[out=-55,in=-125] (3.77,0);
\draw[thick] (1.72,0) to[out=55,in=125] (5.72,0);

\node[circle,draw,thick,fill=blue!45,minimum size=13pt,inner sep=0pt] at (1.72,0) {};
\node[anchor=south,inner sep=1pt,font=\LARGE] at (1.72,-0.70) {$a$};
\node[circle,draw,thick,fill=white,minimum size=13pt,inner sep=0pt] at (3.77,0) {};
\node[anchor=south,inner sep=1pt,font=\LARGE] at (3.77,-0.80) {$b$};
\draw[thick,densely dashed,fill=white] (1.72-0.31,1.5) circle (0.15);
\node[circle,draw,thick,fill=white,minimum size=13pt,inner sep=0pt] at (1.72,1.5) {};
\node[anchor=west,inner sep=1pt,font=\LARGE] at (1.85,1.2) {$c$};
\node[circle,draw,thick,fill=white,minimum size=13pt,inner sep=0pt] at (1.72,3) {};
\node[anchor=west,inner sep=1pt,font=\LARGE] at (1.85,2.7) {$d$};
\node[draw,thick,fill=white,inner sep=2pt,font=\Large] at (0.00,0.00) {$f_1$};
\node[draw,thick,fill=white,inner sep=2pt,font=\Large] at (5.72,0.00) {$f_2$};

\end{tikzpicture}}\\[2pt]{\small (5) Aharony on $d$}\end{minipage}\end{center}
\begin{center}\begin{minipage}[t]{0.49\textwidth}\centering
\adjustbox{max width=\linewidth,max height=4.2cm}
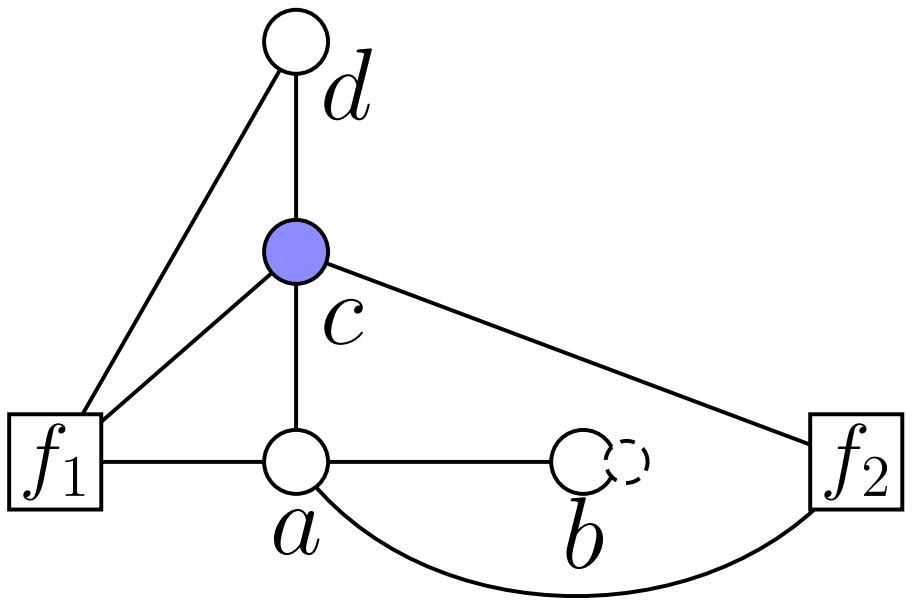
{\begin{tikzpicture}[x=1cm,y=1cm,every node/.style={font=\scriptsize}]

\draw[thick] (0.00,0.00)--(1.72,0);
\draw[thick] (0.00,0.00)--(1.72,1.5);
\draw[thick] (5.72,0.00)--(1.72,1.5);
\draw[thick] (1.72,0)--(3.77,0);
\draw[thick] (1.72,0)--(1.72,3);
\draw[thick] (0,0)--(1.72,3);
\draw[thick] (1.72,0) to[out=-55,in=-125] (5.72,0);

\node[circle,draw,thick,fill=white,minimum size=13pt,inner sep=0pt] at (1.72,0) {};
\node[anchor=south,inner sep=1pt,font=\LARGE] at (1.72,-0.70) {$a$};
\node[circle,draw,thick,fill=white,minimum size=13pt,inner sep=0pt] at (3.77,0) {};
\node[anchor=south,inner sep=1pt,font=\LARGE] at (3.77,-0.80) {$b$};
\draw[thick,densely dashed,fill=white] (3.77+0.31,0) circle (0.15);
\node[circle,draw,thick,fill=blue!45,minimum size=13pt,inner sep=0pt] at (1.72,1.5) {};
\node[anchor=west,inner sep=1pt,font=\LARGE] at (1.85,1.) {$c$};
\node[circle,draw,thick,fill=white,minimum size=13pt,inner sep=0pt] at (1.72,3) {};
\node[anchor=west,inner sep=1pt,font=\LARGE] at (1.85,2.7) {$d$};
\node[draw,thick,fill=white,inner sep=2pt,font=\Large] at (0.00,0.00) {$f_1$};
\node[draw,thick,fill=white,inner sep=2pt,font=\Large] at (5.72,0.00) {$f_2$};

\end{tikzpicture}}\\[2pt]{\small (6) Aharony on $a$}\end{minipage}\hfill\begin{minipage}[t]{0.49\textwidth}\centering
\adjustbox{max width=\linewidth,max height=4.2cm}
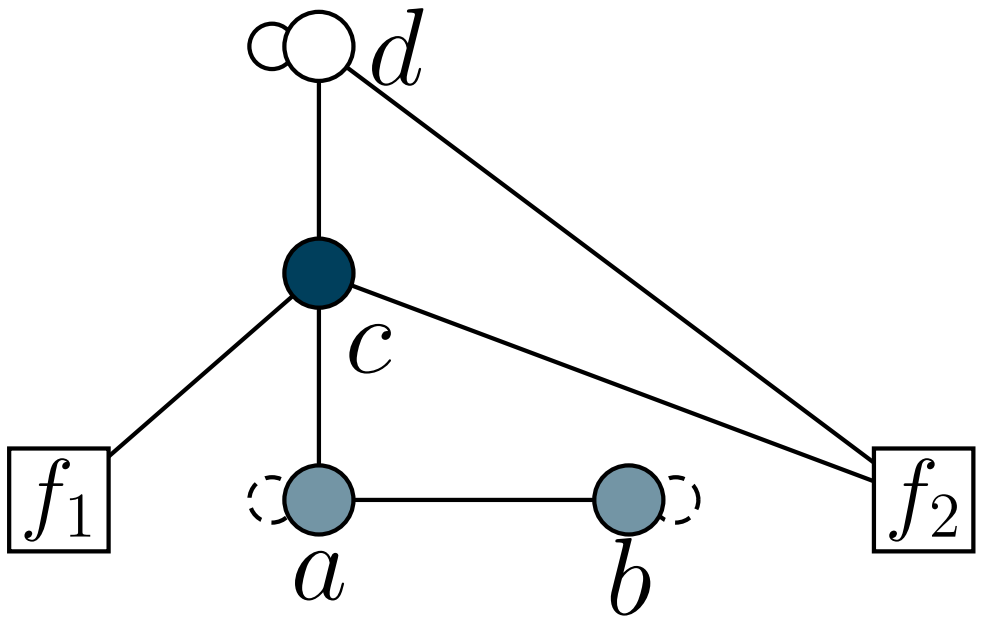
{\begin{tikzpicture}[x=1cm,y=1cm,every node/.style={font=\scriptsize}]

\draw[thick] (0.00,0.00)--(1.72,1.5);
\draw[thick] (5.72,0.00)--(1.72,1.5);
\draw[thick] (1.72,0)--(3.77,0);
\draw[thick] (1.72,0)--(1.72,3);
\draw[thick] (5.72,0)--(1.72,3);

\draw[thick,densely dashed,fill=white] (1.72-0.31,0) circle (0.15);
\node[circle,draw,thick,fill=Confinement!55,minimum size=13pt,inner sep=0pt] at (1.72,0) {};
\node[anchor=south,inner sep=1pt,font=\LARGE] at (1.72,-0.70) {$a$};
\draw[thick,densely dashed,fill=white] (3.77+0.31,0) circle (0.15);
\node[circle,draw,thick,fill=Confinement!55,minimum size=13pt,inner sep=0pt] at (3.77,0) {};
\node[anchor=south,inner sep=1pt,font=\LARGE] at (3.77,-0.80) {$b$};
\node[circle,draw,thick,fill=Confinement,minimum size=13pt,inner sep=0pt] at (1.72,1.5) {};
\node[anchor=west,inner sep=1pt,font=\LARGE] at (1.85,1.) {$c$};
\draw[thick,fill=white] (1.72-0.31,3) circle (0.15);
\node[circle,draw,thick,fill=white,minimum size=13pt,inner sep=0pt] at (1.72,3) {};
\node[anchor=west,inner sep=1pt,font=\LARGE] at (2.,3) {$d$};
\node[draw,thick,fill=white,inner sep=2pt,font=\Large] at (0.00,0.00) {$f_1$};
\node[draw,thick,fill=white,inner sep=2pt,font=\Large] at (5.72,0.00) {$f_2$};

\end{tikzpicture}}\\[2pt]{\small (7) Aharony on $c$}\end{minipage}\end{center}
\begin{center}\begin{minipage}[t]{0.49\textwidth}\centering
\adjustbox{max width=\linewidth,max height=4.2cm}
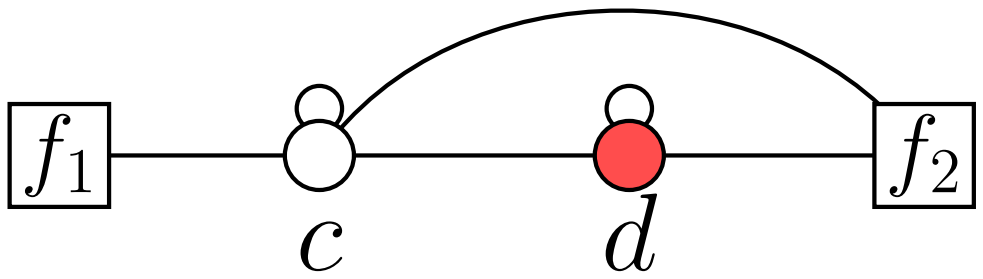
{\begin{tikzpicture}[x=1cm,y=1cm,every node/.style={font=\scriptsize}]

\draw[thick] (0.00,0.00)--(1.72,0);
\draw[thick] (5.72,0.00)--(3.77,0);
\draw[thick] (1.72,0)--(3.77,0);
\draw[thick] (1.72,0) to[out=55,in=125] (5.72,0);

\draw[thick,fill=white] (1.72,0.31) circle (0.15);
\node[circle,draw,thick,fill=white,minimum size=13pt,inner sep=0pt] at (1.72,0) {};
\node[anchor=south,inner sep=1pt,font=\LARGE] at (1.72,-0.80) {$c$};
\draw[thick,fill=white] (3.77,0.31) circle (0.15);
\node[circle,draw,thick,fill=red!70,minimum size=13pt,inner sep=0pt] at (3.77,0) {};
\node[anchor=south,inner sep=1pt,font=\LARGE] at (3.77,-0.80) {$d$};
\node[draw,thick,fill=white,inner sep=2pt,font=\Large] at (0.00,0.00) {$f_1$};
\node[draw,thick,fill=white,inner sep=2pt,font=\Large] at (5.72,0.00) {$f_2$};

\end{tikzpicture}}\\[2pt]{\small (8) confinement on $c$}\end{minipage}\hfill\begin{minipage}[t]{0.49\textwidth}\centering
\adjustbox{max width=\linewidth,max height=4.2cm}
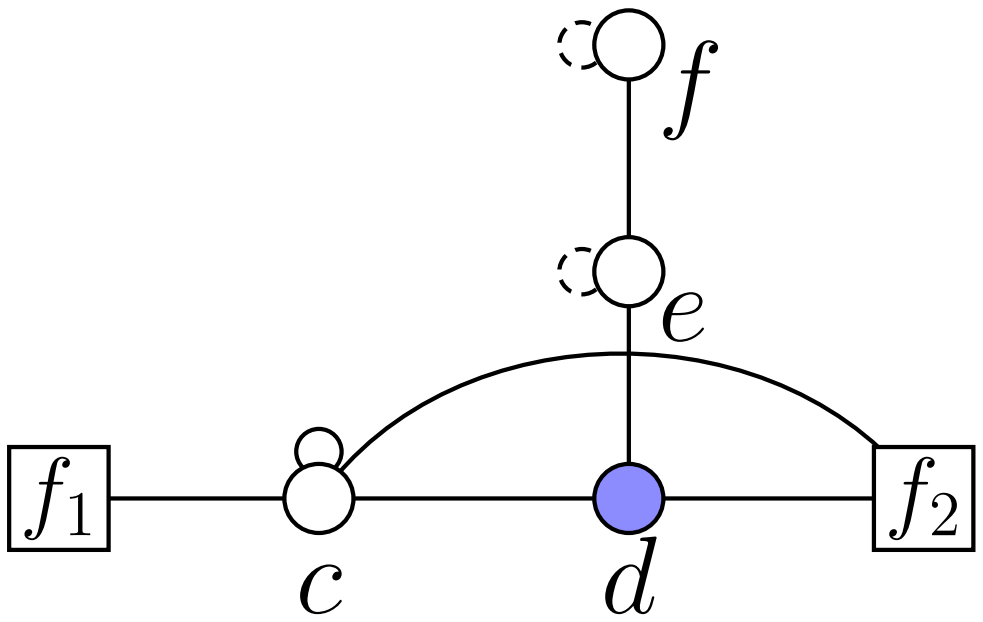
{\begin{tikzpicture}[x=1cm,y=1cm,every node/.style={font=\scriptsize}]

\draw[thick] (0.00,0.00)--(1.72,0);
\draw[thick] (5.72,0.00)--(3.77,0);
\draw[thick] (1.72,0)--(3.77,0);
\draw[thick] (3.77,0)--(3.77,1.5);
\draw[thick] (3.77,1.5)--(3.77,3);
\draw[thick] (1.72,0) to[out=55,in=125] (5.72,0);

\draw[thick,fill=white] (1.72,0.31) circle (0.15);
\node[circle,draw,thick,fill=white,minimum size=13pt,inner sep=0pt] at (1.72,0) {};
\node[anchor=south,inner sep=1pt,font=\LARGE] at (1.72,-0.80) {$c$};
\node[circle,draw,thick,fill=blue!45,minimum size=13pt,inner sep=0pt] at (3.77,0) {};
\node[anchor=south,inner sep=1pt,font=\LARGE] at (3.77,-0.80) {$d$};
\draw[thick,densely dashed,fill=white] (3.77-0.31,1.5) circle (0.15);
\node[circle,draw,thick,fill=white,minimum size=13pt,inner sep=0pt] at (3.77,1.5) {};
\node[anchor=west,inner sep=1pt,font=\LARGE] at (3.92,1.2) {$e$};
\draw[thick,densely dashed,fill=white] (3.77-0.31,3) circle (0.15);
\node[circle,draw,thick,fill=white,minimum size=13pt,inner sep=0pt] at (3.77,3) {};
\node[anchor=west,inner sep=1pt,font=\LARGE] at (3.92,2.7) {$f$};
\node[draw,thick,fill=white,inner sep=2pt,font=\Large] at (0.00,0.00) {$f_1$};
\node[draw,thick,fill=white,inner sep=2pt,font=\Large] at (5.72,0.00) {$f_2$};

\end{tikzpicture}}\\[2pt]{\small (9) deconfinement of the adjoint of $d$}\end{minipage}\end{center}
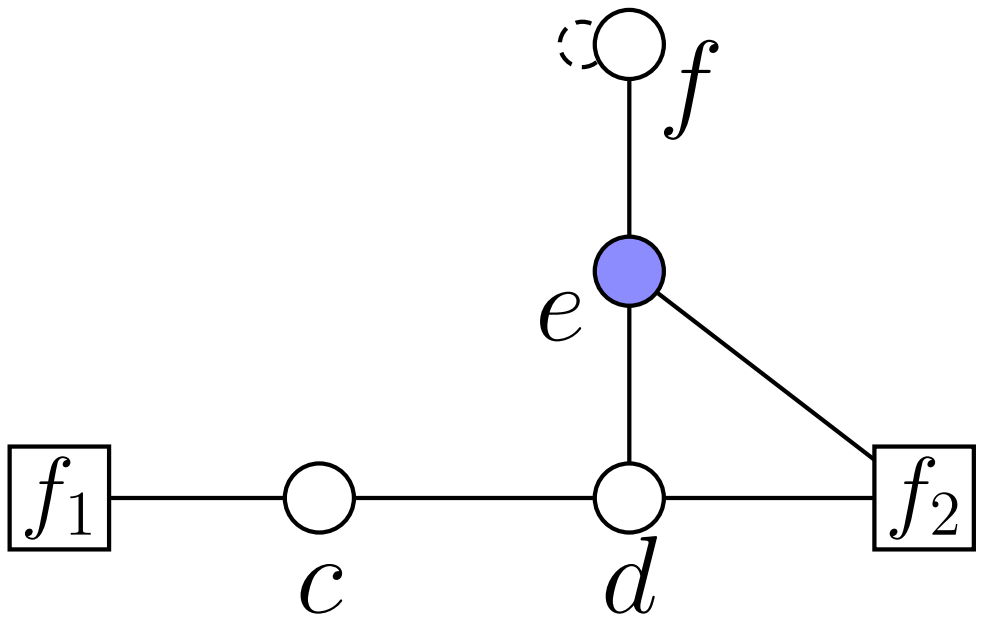
\begin{center}\begin{minipage}[t]{0.49\textwidth}\centering
\adjustbox{max width=\linewidth,max height=4.2cm}{\begin{tikzpicture}[x=1cm,y=1cm,every node/.style={font=\scriptsize}]

\draw[thick] (0.00,0.00)--(1.72,0);
\draw[thick] (5.72,0.00)--(3.77,0);
\draw[thick] (5.72,0.00)--(3.77,1.5);
\draw[thick] (1.72,0)--(3.77,0);
\draw[thick] (3.77,0)--(3.77,1.5);
\draw[thick] (3.77,1.5)--(3.77,3);

\node[circle,draw,thick,fill=white,minimum size=13pt,inner sep=0pt] at (1.72,0) {};
\node[anchor=south,inner sep=1pt,font=\LARGE] at (1.72,-0.80) {$c$};
\node[circle,draw,thick,fill=white,minimum size=13pt,inner sep=0pt] at (3.77,0) {};
\node[anchor=south,inner sep=1pt,font=\LARGE] at (3.77,-0.80) {$d$};
\node[circle,draw,thick,fill=blue!45,minimum size=13pt,inner sep=0pt] at (3.77,1.5) {};
\node[anchor=east,inner sep=1pt,font=\LARGE] at (3.52,1.2) {$e$};
\draw[thick,densely dashed,fill=white] (3.77-0.31,3) circle (0.15);
\node[circle,draw,thick,fill=white,minimum size=13pt,inner sep=0pt] at (3.77,3) {};
\node[anchor=west,inner sep=1pt,font=\LARGE] at (3.92,2.7) {$f$};
\node[draw,thick,fill=white,inner sep=2pt,font=\Large] at (0.00,0.00) {$f_1$};
\node[draw,thick,fill=white,inner sep=2pt,font=\Large] at (5.72,0.00) {$f_2$};

\end{tikzpicture}}\\[2pt]{\small (10) Aharony on $d$}\end{minipage}\hfill\begin{minipage}[t]{0.49\textwidth}\centering
\adjustbox{max width=\linewidth,max height=4.2cm}
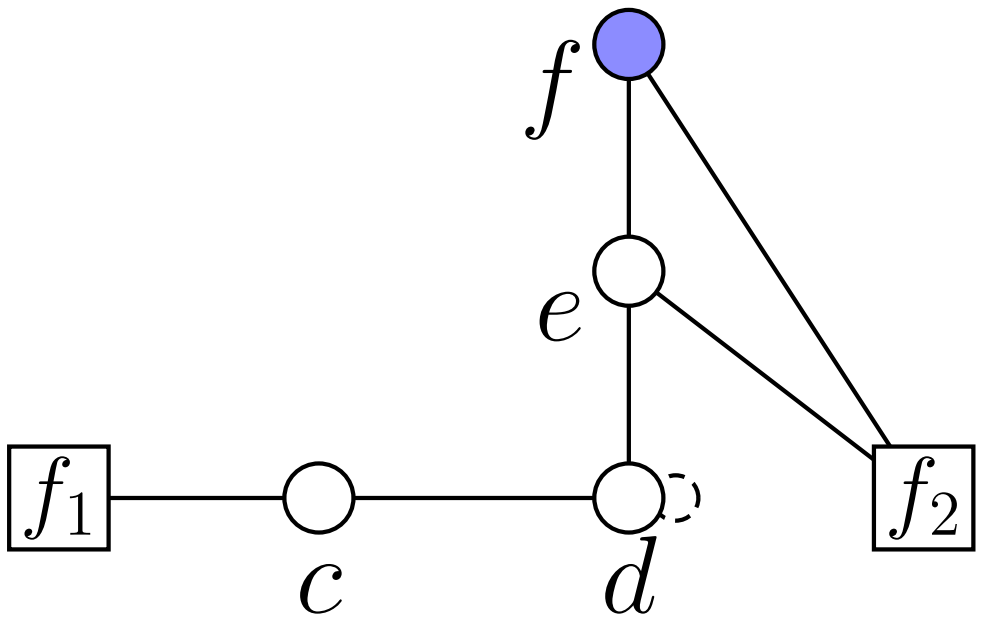
{\begin{tikzpicture}[x=1cm,y=1cm,every node/.style={font=\scriptsize}]

\draw[thick] (0.00,0.00)--(1.72,0);
\draw[thick] (5.72,0.00)--(3.77,3);
\draw[thick] (5.72,0.00)--(3.77,1.5);
\draw[thick] (1.72,0)--(3.77,0);
\draw[thick] (3.77,0)--(3.77,1.5);
\draw[thick] (3.77,1.5)--(3.77,3);

\node[circle,draw,thick,fill=white,minimum size=13pt,inner sep=0pt] at (1.72,0) {};
\node[anchor=south,inner sep=1pt,font=\LARGE] at (1.72,-0.80) {$c$};
\draw[thick,densely dashed,fill=white] (3.77+0.31,0) circle (0.15);
\node[circle,draw,thick,fill=white,minimum size=13pt,inner sep=0pt] at (3.77,0) {};
\node[anchor=south,inner sep=1pt,font=\LARGE] at (3.77,-0.80) {$d$};
\node[circle,draw,thick,fill=white,minimum size=13pt,inner sep=0pt] at (3.77,1.5) {};
\node[anchor=east,inner sep=1pt,font=\LARGE] at (3.52,1.2) {$e$};
\node[circle,draw,thick,fill=blue!45,minimum size=13pt,inner sep=0pt] at (3.77,3) {};
\node[anchor=east,inner sep=1pt,font=\LARGE] at (3.52,2.7) {$f$};
\node[draw,thick,fill=white,inner sep=2pt,font=\Large] at (0.00,0.00) {$f_1$};
\node[draw,thick,fill=white,inner sep=2pt,font=\Large] at (5.72,0.00) {$f_2$};

\end{tikzpicture}}\\[2pt]{\small (11) Aharony on $e$}\end{minipage}\end{center}
\begin{center}\begin{minipage}[t]{0.49\textwidth}\centering
\adjustbox{max width=\linewidth,max height=4.2cm}
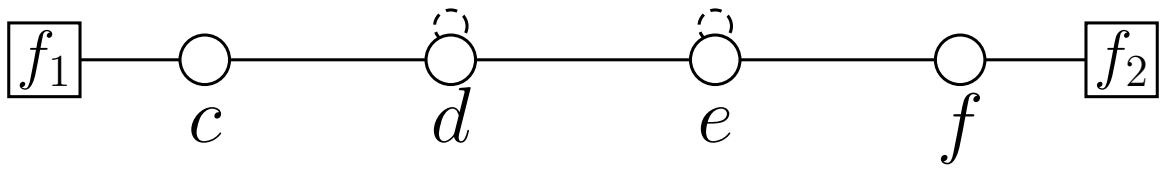
{\begin{tikzpicture}[x=1cm,y=1cm,every node/.style={font=\scriptsize}]
\draw[thick] (0.00,0.00)--(1.48,0.00);
\draw[thick] (9.94,0.00)--(8.45,0.00);
\draw[thick] (3.75,0.00)--(1.48,0.00);
\draw[thick] (3.75,0.00)--(6.19,0.00);
\draw[thick] (8.45,0.00)--(6.19,0.00);
\node[circle,draw,thick,fill=white,minimum size=13pt,inner sep=0pt] at (1.48,0.00) {};
\node[anchor=south,inner sep=1pt,font=\LARGE] at (1.48,-0.8) {$c$};
\draw[thick,densely dashed,fill=white] (3.75,0.00+0.31) circle (0.15);
\node[circle,draw,thick,fill=white,minimum size=13pt,inner sep=0pt] at (3.75,0.00) {};
\node[anchor=south,inner sep=1pt,font=\LARGE] at (3.75,-0.8) {$d$};
\draw[thick,densely dashed,fill=white] (6.19,0.31) circle (0.15);
\node[circle,draw,thick,fill=white,minimum size=13pt,inner sep=0pt] at (6.19,0.00) {};
\node[anchor=south,inner sep=1pt,font=\LARGE] at (6.19,-0.8) {$e$};
\node[circle,draw,thick,fill=white,minimum size=13pt,inner sep=0pt] at (8.45,0.00) {};
\node[anchor=south,inner sep=1pt,font=\LARGE] at (8.45,-1) {$f$};
\node[draw,thick,fill=white,inner sep=2pt,font=\Large] at (0.00,0.00) {$f_1$};
\node[draw,thick,fill=white,inner sep=2pt,font=\Large] at (9.94,0.00) {$f_2$};
\end{tikzpicture}}\\[2pt]{\small (12) Aharony on $f$}\end{minipage}\end{center}
\paragraph{Singlets.} The move leading to each step produces the factors listed below. The contributions that survive in the final identity are written in green. This list does not include the flavour mesons represented by arrows. The factors are
{\footnotesize\begin{itemize}\itemsep0pt\parskip0pt
\item[(1)] $\Gamma_h\big(2\tau_k\big)$
\item[(2)] \textcolor{survivingsinglet}{$\bm{{\Gamma_h\big(f_1\omega-\mathcal M_1+(-6q_1+3q_2+2)\tau_k\pm \tfrac{1}{2}\eta_1\big)}}$}
\item[(3)] \textcolor{survivingsinglet}{$\bm{{\Gamma_h\big(f_1\omega+f_2\omega-\mathcal M_1-\mathcal M_2+(-3q_1-3q_2-1)\tau_k\pm (\tfrac{1}{2}\eta_1+\tfrac{1}{2}\eta_2)\big)}}$}
\item[(4)] \textcolor{survivingsinglet}{$\bm{{\Gamma_h\big(f_1\omega-\mathcal M_1+(-6q_1+3q_2+5)\tau_k\pm (-\tau_k+\tfrac{1}{2}\eta_1)\big)}}$}
\item[(5)] \textcolor{survivingsinglet}{$\bm{{\Gamma_h\big(f_1\omega-\mathcal M_1+(-6q_1+3q_2+5)\tau_k\pm (\tau_k+\tfrac{1}{2}\eta_1)\big)}}$}
\item[(6)] \textcolor{survivingsinglet}{$\bm{{\Gamma_h\big(f_1\omega+f_2\omega-\mathcal M_1-\mathcal M_2+(-3q_1-3q_2+2)\tau_k\pm (-\tau_k+\tfrac{1}{2}\eta_1+\tfrac{1}{2}\eta_2)\big)}}$}
\item[(7)] \textcolor{survivingsinglet}{$\bm{{\Gamma_h\big(f_1\omega+f_2\omega-\mathcal M_1-\mathcal M_2+(-3q_1-3q_2+2)\tau_k\pm (\tau_k+\tfrac{1}{2}\eta_1+\tfrac{1}{2}\eta_2)\big)}}$}
\item[(8)] $\Gamma_h\big(6\tau_k\big)$, cancelling the factor of step (1).
\item[(9)] $\Gamma_h\big(2\tau_k\big)$, cancelled by the $\Gamma_h(6\tau_k)$ factor of the final local confinement in Appendix~\ref{app:B1}.
\item[(10)] \textcolor{survivingsinglet}{$\bm{{\Gamma_h\big(f_2\omega-\mathcal M_2+(3q_1-6q_2-1)\tau_k\pm \tfrac{1}{2}\eta_2\big)}}$}
\item[(11)] \textcolor{survivingsinglet}{$\bm{{\Gamma_h\big(f_2\omega-\mathcal M_2+(3q_1-6q_2+2)\tau_k\pm (-\tau_k+\tfrac{1}{2}\eta_2)\big)}}$}
\item[(12)] \textcolor{survivingsinglet}{$\bm{{\Gamma_h\big(f_2\omega-\mathcal M_2+(3q_1-6q_2+2)\tau_k\pm (\tau_k+\tfrac{1}{2}\eta_2)\big)}}$}
\end{itemize}}

\needspace{18\baselineskip}
\begin{center}\footnotesize
\setlength{\tabcolsep}{2pt}
\begin{tabular}{@{}lllll@{}}
\toprule
step & $a$ & $b$ & $c$ & $d$ \\
\midrule
(0) & \begin{tabular}[t]{@{}l@{}}$\UU(3q_1+1)$\\[-1pt]{\scriptsize$\eta_1$}\end{tabular} & \begin{tabular}[t]{@{}l@{}}$\UU(3q_2+2)$\\[-1pt]{\scriptsize$\eta_2$}\end{tabular} &  &  \\[2pt]
(1) & \begin{tabular}[t]{@{}l@{}}$\UU(3q_1+1)$\\[-1pt]{\scriptsize$\eta_1$}\end{tabular} & \begin{tabular}[t]{@{}l@{}}$\UU(3q_2+2)$\\[-1pt]{\scriptsize$\eta_2$}\end{tabular} & \begin{tabular}[t]{@{}l@{}}$\UU(2q_1)$\\[-1pt]{\scriptsize$-2\tau_k$}\end{tabular} & \begin{tabular}[t]{@{}l@{}}$\UU(q_1)$\\[-1pt]{\scriptsize$4\tau_k$}\end{tabular} \\[2pt]
(2) & \begin{tabular}[t]{@{}l@{}}$\UU(f_1-q_1+3q_2+1)$\\[-1pt]{\scriptsize$-\eta_1$}\end{tabular} & \begin{tabular}[t]{@{}l@{}}$\UU(3q_2+2)$\\[-1pt]{\scriptsize$\eta_1+\eta_2$}\end{tabular} & \begin{tabular}[t]{@{}l@{}}$\UU(2q_1)$\\[-1pt]{\scriptsize$-2\tau_k+\eta_1$}\end{tabular} & \begin{tabular}[t]{@{}l@{}}$\UU(q_1)$\\[-1pt]{\scriptsize$4\tau_k$}\end{tabular} \\[2pt]
(3) & \begin{tabular}[t]{@{}l@{}}$\UU(f_1-q_1+3q_2+1)$\\[-1pt]{\scriptsize$\eta_2$}\end{tabular} & \begin{tabular}[t]{@{}l@{}}$\UU(2f_1+f_2-q_1-1)$\\[-1pt]{\scriptsize$-\eta_1-\eta_2$}\end{tabular} & \begin{tabular}[t]{@{}l@{}}$\UU(2q_1)$\\[-1pt]{\scriptsize$-2\tau_k+\eta_1$}\end{tabular} & \begin{tabular}[t]{@{}l@{}}$\UU(q_1)$\\[-1pt]{\scriptsize$4\tau_k$}\end{tabular} \\[2pt]
(4) & \begin{tabular}[t]{@{}l@{}}$\UU(f_1-q_1+3q_2+1)$\\[-1pt]{\scriptsize$-2\tau_k+\eta_1+\eta_2$}\end{tabular} & \begin{tabular}[t]{@{}l@{}}$\UU(2f_1+f_2-q_1-1)$\\[-1pt]{\scriptsize$-\eta_1-\eta_2$}\end{tabular} & \begin{tabular}[t]{@{}l@{}}$\UU(2f_1-2q_1+3q_2+1)$\\[-1pt]{\scriptsize$2\tau_k-\eta_1$}\end{tabular} & \begin{tabular}[t]{@{}l@{}}$\UU(q_1)$\\[-1pt]{\scriptsize$2\tau_k+\eta_1$}\end{tabular} \\[2pt]
(5) & \begin{tabular}[t]{@{}l@{}}$\UU(f_1-q_1+3q_2+1)$\\[-1pt]{\scriptsize$-2\tau_k+\eta_1+\eta_2$}\end{tabular} & \begin{tabular}[t]{@{}l@{}}$\UU(2f_1+f_2-q_1-1)$\\[-1pt]{\scriptsize$-\eta_1-\eta_2$}\end{tabular} & \begin{tabular}[t]{@{}l@{}}$\UU(2f_1-2q_1+3q_2+1)$\\[-1pt]{\scriptsize$4\tau_k$}\end{tabular} & \begin{tabular}[t]{@{}l@{}}$\UU(3f_1-3q_1+3q_2+1)$\\[-1pt]{\scriptsize$-2\tau_k-\eta_1$}\end{tabular} \\[2pt]
(6) & \begin{tabular}[t]{@{}l@{}}$\UU(4f_1+2f_2-2q_1-1)$\\[-1pt]{\scriptsize$2\tau_k-\eta_1-\eta_2$}\end{tabular} & \begin{tabular}[t]{@{}l@{}}$\UU(2f_1+f_2-q_1-1)$\\[-1pt]{\scriptsize$-2\tau_k$}\end{tabular} & \begin{tabular}[t]{@{}l@{}}$\UU(2f_1-2q_1+3q_2+1)$\\[-1pt]{\scriptsize$2\tau_k+\eta_1+\eta_2$}\end{tabular} & \begin{tabular}[t]{@{}l@{}}$\UU(3f_1-3q_1+3q_2+1)$\\[-1pt]{\scriptsize$-2\tau_k-\eta_1$}\end{tabular} \\[2pt]
(7) & \begin{tabular}[t]{@{}l@{}}$\UU(4f_1+2f_2-2q_1-1)$\\[-1pt]{\scriptsize$4\tau_k$}\end{tabular} & \begin{tabular}[t]{@{}l@{}}$\UU(2f_1+f_2-q_1-1)$\\[-1pt]{\scriptsize$-2\tau_k$}\end{tabular} & \begin{tabular}[t]{@{}l@{}}$\UU(\Nt_1)$\\[-1pt]{\scriptsize$-2\tau_k-\eta_1-\eta_2$}\end{tabular} & \begin{tabular}[t]{@{}l@{}}$\UU(3f_1-3q_1+3q_2+1)$\\[-1pt]{\scriptsize$\eta_2$}\end{tabular} \\[2pt]
(8) &  &  & \begin{tabular}[t]{@{}l@{}}$\UU(\Nt_1)$\\[-1pt]{\scriptsize$-\eta_1-\eta_2$}\end{tabular} & \begin{tabular}[t]{@{}l@{}}$\UU(3f_1-3q_1+3q_2+1)$\\[-1pt]{\scriptsize$\eta_2$}\end{tabular} \\[2pt]
\bottomrule
\end{tabular}

\smallskip
\begin{tabular}{@{}lllll@{}}
\toprule
step & $c$ & $d$ & $e$ & $f$ \\
\midrule
(9) & \begin{tabular}[t]{@{}l@{}}$\UU(\Nt_1)$\\[-1pt]{\scriptsize$-\eta_1-\eta_2$}\end{tabular} & \begin{tabular}[t]{@{}l@{}}$\UU(3f_1-3q_1+3q_2+1)$\\[-1pt]{\scriptsize$\eta_2$}\end{tabular} & \begin{tabular}[t]{@{}l@{}}$\UU(2f_1-2q_1+2q_2)$\\[-1pt]{\scriptsize$-2\tau_k$}\end{tabular} & \begin{tabular}[t]{@{}l@{}}$\UU(f_1-q_1+q_2)$\\[-1pt]{\scriptsize$4\tau_k$}\end{tabular} \\[2pt]
(10) & \begin{tabular}[t]{@{}l@{}}$\UU(\Nt_1)$\\[-1pt]{\scriptsize$-\eta_1$}\end{tabular} & \begin{tabular}[t]{@{}l@{}}$\UU(5f_1+4f_2-2q_1-q_2-2)$\\[-1pt]{\scriptsize$-\eta_2$}\end{tabular} & \begin{tabular}[t]{@{}l@{}}$\UU(2f_1-2q_1+2q_2)$\\[-1pt]{\scriptsize$-2\tau_k+\eta_2$}\end{tabular} & \begin{tabular}[t]{@{}l@{}}$\UU(f_1-q_1+q_2)$\\[-1pt]{\scriptsize$4\tau_k$}\end{tabular} \\[2pt]
(11) & \begin{tabular}[t]{@{}l@{}}$\UU(\Nt_1)$\\[-1pt]{\scriptsize$-\eta_1$}\end{tabular} & \begin{tabular}[t]{@{}l@{}}$\UU(5f_1+4f_2-2q_1-q_2-2)$\\[-1pt]{\scriptsize$-2\tau_k$}\end{tabular} & \begin{tabular}[t]{@{}l@{}}$\UU(4f_1+5f_2-q_1-2q_2-2)$\\[-1pt]{\scriptsize$2\tau_k-\eta_2$}\end{tabular} & \begin{tabular}[t]{@{}l@{}}$\UU(f_1-q_1+q_2)$\\[-1pt]{\scriptsize$2\tau_k+\eta_2$}\end{tabular} \\[2pt]
(12) & \begin{tabular}[t]{@{}l@{}}$\UU(\Nt_1)$\\[-1pt]{\scriptsize$-\eta_1$}\end{tabular} & \begin{tabular}[t]{@{}l@{}}$\UU(5f_1+4f_2-2q_1-q_2-2)$\\[-1pt]{\scriptsize$-2\tau_k$}\end{tabular} & \begin{tabular}[t]{@{}l@{}}$\UU(4f_1+5f_2-q_1-2q_2-2)$\\[-1pt]{\scriptsize$4\tau_k$}\end{tabular} & \begin{tabular}[t]{@{}l@{}}$\UU(\Nt_2)$\\[-1pt]{\scriptsize$-2\tau_k-\eta_2$}\end{tabular} \\[2pt]
\bottomrule
\end{tabular}
\end{center}
\vspace{-8pt}
\captionof{table}{Ranks and FI parameters along the shorter $k=3$ sequence, in the format of table~\ref{tab:k2steps}: each row is one step of the quivers above, each column a gauge node named as in the figures, and an entry is the node $\UU(\cdot)$ with its FI parameter on the second line. Here the nodes $a$ and $b$ are confined at step $(8)$ and the nodes $e$ and $f$ are created at step $(9)$, so the table is split into two bands, each with its own heading, listing only the nodes alive in that range of steps. The moves are in the captions of the quivers, where they are named by the node they act on, and the singlets they produce are listed before the table.}\label{tab:k3naive}
\medskip

At the last quiver the sequence stops short of the magnetic endpoint: the magnetic nodes
$\UU(\Nt_1)_{-\eta_1}$ and $\UU(\Nt_2)_{-\eta_2-2\tau_k}$ are connected through two central nodes,
\[
\UU(5f_1+4f_2-2q_1-q_2-2)_{-2\tau_k}\;-\;\UU(4f_1+5f_2-q_1-2q_2-2)_{4\tau_k},
\]
each with an adjoint of mass $2k\tau_k$ and connected by bifundamentals of mass $\tau_k$. These FIs are
exactly those of a $C_3$ tail, although this sector has flavor groups at both ends. Appendix~\ref{app:B1}
evaluates its partition function by a Higgsing residue of the ordinary $C_3$ identity. The result
produces the two adjoints $y_1,y_2$, a bifundamental pair of mass $3\tau_k$, the required singlet factor,
and the FI shift on the right magnetic node. This identity completes the short derivation without the additional gauge nodes introduced in the longer sequence. Generalizing this construction to higher $k$ is left for future investigations. The local ranks are positive whenever both magnetic ranks are
positive for the chosen ranks modulo $3$; Appendix~\ref{app:B1} gives the exact rank domains in both orientations.
Including explicit zero-rank Aharony identities and the two minimal $C_3$ tails, their union covers every
positive electric and magnetic rank in the class $(N_1,N_2)\equiv(1,2)\pmod{3}$ up to exchange, independently of the long sequence. A full
field-theory interpretation of this local identity is left for future work. At higher $k$ the terminal
quivers change, and finding analogous local identities would be an interesting extension.

\subsection{$k=3$: the long sequence}\label{sec:k3}

The short derivation of section~\ref{sec:k3problem} relies on the local identity of Appendix~\ref{app:B1}, specific to $k=3$. This second derivation uses only the two basic moves of section~\ref{sec:tools} and their inverses.
The strategy follows \cite{Fang:2026ddf}: instead of confining the central
part in one step, the adjoint that appears on a node is repeatedly deconfined, and Aharony duality is then applied successively along the tail. At the next-to-last step an Aharony deconfinement is inserted, which rebuilds
a $C_k$ tail on the starting node; that tail is then confined. We take $k=3$, $N_1=3q_1+1$ and
$N_2=3q_2+2$; Appendix~\ref{app:B2} treats arbitrary values of the electric ranks modulo $k$.

\paragraph{Structure of the derivation.}

At the beginning of loop (b), we deconfine the adjoint of the node whose rank after step (17) is $N_b\equiv14f_1+20f_2-2q_1-9q_2-7$. The figures in Appendix~\ref{app:B1} illustrate the case $N_b=3q_b+2$, for which the confining tail has two nodes of ranks $q_b$ and $2q_b+1$. This is an additional choice for the figures: it does not follow from $N_1=3q_1+1$ and $N_2=3q_2+2$. The other remainders determine different tail ranks and FI parameters through~\eqref{eq:tail}.

In the local calculation with two neighboring blocks, $N$ denotes the rank of the node whose adjoint is deconfined. For generic $k$, its value in loop (b) is $N_b$, defined in~\eqref{eq:globalrankdata}. Writing $N_b=kq_b+\ell_b$, with $0\leq\ell_b<k$, determines the $k-1$ tail ranks through the same formula.

\begin{description}\itemsep2pt
\item[Phase 0] (steps 1--7). $X_1$ is deconfined with $C_3[\UU(N_1)]$. Aharony duality is then applied to
$\UU(N_1)$, $\UU(N_2)$, the two tail nodes, $\UU(N_1)$ again, and the first tail node. The meson $\tilde f f$
gives a mass to $X_2$. At the end $\UU(\Nt_1)=\UU(6f_1+3f_2-3q_1-1)$ carries an exact $C_3$ tail; this tail is
the deconfined $y_1$, and it is not confined until the last phase. The first seven steps are the same as in the short derivation described above.
\item[Loop (a)] (steps 8--17). The adjoint of $\UU(3f_1-3q_1+3q_2+1)$ is deconfined, and Aharony duality is then applied sequentially along the tail until its last node reaches $\UU(\Nt_2)$. An Aharony deconfinement is
then inserted on the next-to-last node with FI parameter $\gamma_1$. Aharony duality is then applied sequentially in the reverse order along the tail and subsequently to $\UU(\Nt_1)$. The new $C_3$ tail is confined, and one more Aharony duality is applied.
\item[Loop (b)] (steps 18--27). The same loop is repeated on $\UU(N_b)$, $N_b=14f_1+20f_2-2q_1-9q_2-7$, which
has received a new $2\tau_k$ adjoint; writing $N_b=3q_b+2$, the intermediate ranks depend on $q_b$. The Aharony deconfinement at step (22) introduces FI parameter $\gamma_2$.
\item[Loop (c)] (steps 28--33). The adjoint is deconfined, and Aharony duality is applied sequentially along the resulting tail. Its last
node reaches rank zero, and the remaining nodes form a $C_3$ tail on a node with a $2k\tau_k$ adjoint.
Confinement and one more Aharony duality remove that node as well. At step (33), the dependence on both $\gamma_1$ and $\gamma_2$ cancels from the surviving gauge FI parameters, singlet contributions and background contact phase.
\item[Final phase] (steps 34--35). Aharony duality is applied to the last node of the tail of loop (b), which
becomes $\UU(\Nt_1)$, and the tail of $y_1$ is confined.
\end{description}

\paragraph{The partition function identity.}

Each step multiplies the partition function by the singlets listed in Appendix~\ref{app:B1}:
\begin{itemize}\itemsep0pt
\item \eqref{eq:aharony} for each Aharony duality;
\item $\Gamma_h(2j\tau_k)$ for each deconfinement and $\Gamma_h(2\omega-2j\tau_k)$ for each confinement;
\item the inverse singlets for each Aharony deconfinement.
\end{itemize}
The contributions of the monopole flippers that survive in the final identity are
\begin{center}\parbox{0.92\textwidth}{\raggedright\small
$\Gamma_h\big(f_1\omega+f_2\omega-\mathcal M_1-\mathcal M_2+(-3q_1-3q_2-1)\tau_k\pm\tfrac{\eta_1+\eta_2}{2}\big)$,
$\Gamma_h\big(f_2\omega-\mathcal M_2+(3q_1-6q_2-1)\tau_k\pm\tfrac{\eta_2}{2}\big)$,
$\Gamma_h\big(f_1\omega-\mathcal M_1+(-6q_1+3q_2+4)\tau_k\pm\tfrac{\eta_1}{2}\big)$,
$\Gamma_h\big(f_1\omega-\mathcal M_1+(-6q_1+3q_2+2)\tau_k\pm\tfrac{\eta_1}{2}\big)$,
$\Gamma_h\big(f_1\omega+f_2\omega-\mathcal M_1-\mathcal M_2+(-3q_1-3q_2+1)\tau_k\pm\tfrac{\eta_1+\eta_2}{2}\big)$,
$\Gamma_h\big(f_2\omega-\mathcal M_2+(3q_1-6q_2+1)\tau_k\pm\tfrac{\eta_2}{2}\big)$,
$\Gamma_h\big(f_1\omega-\mathcal M_1+(-6q_1+3q_2+6)\tau_k\pm\tfrac{\eta_1}{2}\big)$,
$\Gamma_h\big(f_1\omega+f_2\omega-\mathcal M_1-\mathcal M_2+(-3q_1-3q_2+3)\tau_k\pm\tfrac{\eta_1+\eta_2}{2}\big)$,
$\Gamma_h\big(f_2\omega-\mathcal M_2+(3q_1-6q_2+3)\tau_k\pm\tfrac{\eta_2}{2}\big)$
.}\end{center}
The nine pairs of factors listed above reproduce the contributions of the 18 monopole flippers, six for each of the three flux sectors. Each Aharony duality contributes two monopole factors, while Aharony deconfinement contributes the two inverse factors, as discussed in section~\ref{sec:tools}. The meson contributions are not included in this count.

In the following table we collect these factors for each phase of the duality sequence, specifying how many enter the final partition function.
\begin{center}
\begin{tabular}{@{}lcc@{}}
\toprule
Phase & Monopole factors & Factors in the final identity\\
\midrule
Phase 0 & 12 & 12\\
Loop (a) & 16 & 6\\
Loop (b) & 16 & 0\\
Loop (c) & 8 & 0\\
Final phase & 2 & 0\\
\midrule
Total & 54 & 18\\
\bottomrule
\end{tabular}
\end{center}
The 18 factors generated at steps (2)--(7) and (9)--(11) give the three monopole towers in~\eqref{eq:monopoles}. The remaining 36 monopole factors cancel in pairs by the reflection formula~\eqref{eq:mass}. The six factors from steps (12)--(14) cancel the six from steps (19)--(21), and the six from steps (22)--(24) cancel the six from steps (29)--(31). These two cancellations follow from~\eqref{eq:Gforwardproduct} and~\eqref{eq:GKinterval}. The two factors from step (15) cancel those from step (27), the two from step (17) cancel those from step (34), and the two from step (25) cancel those from step (33), with mass parameters given in~\eqref{eq:GextraCE}.

We now consider the additional singlet factors associated with adjoint deconfinement and confinement. At $k=3$, the deconfinement identity~\eqref{eq:deconfsinglets} gives a single factor $\Gamma_h(2\tau_k)$ if the rank is not a multiple of three, and no additional factor otherwise. Adjoint confinement gives the inverse factor $\Gamma_h(6\tau_k)$, which cancels the deconfinement contribution by the reflection formula~\eqref{eq:mass}, because $8\tau_k=2\omega$ at $k=3$.

To count these additional factors, we identify the confinement step that cancels the contribution of each deconfinement step. The contributions from steps (1), (8), (18) and (28) cancel against those from steps (35), (16), (26) and (32), respectively, whenever these factors are present. Steps (1) and (8) always give a factor $\Gamma_h(2\tau_k)$, because the ranks of the corresponding gauge groups are $3q_1+1$ and $3(f_1-q_1+q_2)+1$, respectively. The factors at steps (18) and (28) instead depend on the rank $N_b$, because the gauge groups whose adjoints are deconfined in loops (b) and (c) have the same rank modulo three.

If $N_b$ is a multiple of three, only the first two pairs contribute, giving four additional factors, with the tail normalization of~\eqref{eq:Gzerotrace}. Otherwise, all four pairs contribute, giving eight additional factors, as illustrated in Appendix~\ref{app:B1}.

Including the 54 monopole factors, we obtain a total of 58 factors when $N_b$ is a multiple of three and 62 otherwise. In both cases, 18 monopole factors survive, while the remaining factors cancel in 20 and 22 pairs, respectively.xFor example, $(N_1,N_2;f_1,f_2)=(4,5;1,2)$ gives $N_b=36$ and $(\Nt_1,\Nt_2)=(8,10)$. In all three cases the same 18 monopole contributions to the partition function and the meson contributions in~\eqref{eq:mesons} enter~\eqref{eq:mainidentity}.

\subsection{Generic $k$}\label{sec:generalk}
The sequence of section~\ref{sec:k3} extends to every $k\ge3$ and to arbitrary values of the two electric ranks modulo $k$. The structure of the phases and the loops is the same; only the length of the tail and the rank values change. We derive in Appendix~\ref{app:B2} the partition-function identities for the sequential application of Aharony duality along the tail and for the reconstruction of a confining tail after Aharony deconfinement. We compose these identities for generic $k$ and all values of $\ell$ in~\eqref{eq:tail}, including $\ell=0$. The two Aharony deconfinements introduce free FI parameters $\gamma_1,\gamma_2$. The dependence on $\gamma_1,\gamma_2$ cancels from the gauge FI parameters and the remaining contributions at the final Aharony confinement in loop (c), as shown in Appendix~\ref{app:B2}. The derivation uses the elementary Aharony and confining-tail identities in
the rank domain of~\eqref{eq:Gparentdomain}--\eqref{eq:Gstagedomain} and its exchanged orientation. These conditions ensure that the intermediate gauge ranks are positive and that each confining-tail identity is applied within its domain of validity. They are sufficient conditions for this derivation and are stronger than positivity of the final magnetic ranks.

\paragraph{Exact rank data and joining of the loops.}
Writing $N_i=kq_i+\ell_i$, with $0\le\ell_i<k$, the following rank data are set:
\begin{equation}\label{eq:globalrankdata}
\begin{aligned}
q_0&=2f_1+f_2-q_1,& \Nt_1&=kq_0-\ell_1,\\
\Nt_2&=kf_1+2kf_2-N_2,& N_{\mathrm{tail}}&=\Nt_1-q_0,\\
N_a&=kf_1+N_2-N_1,& q_a&=\left\lfloor N_a/k\right\rfloor,\quad \ell_a=N_a-kq_a,\\
N_{a,k-2}&=\Nt_2+q_a-f_2,& N_a^{\mathrm{rec}}&=kN_{a,k-2}+\ell_a,\\
N_{\mathrm{aux}}&=\Nt_2+2f_1-q_0,& N_b&=N_a^{\mathrm{rec}}+N_{\mathrm{aux}}-f_1,\\
q_b&=\left\lfloor N_b/k\right\rfloor,& \ell_b&=N_b-kq_b,\\
N_{b,k-1}&=N_{\mathrm{aux}}-f_1,& N_{b,k-2}&=N_{b,k-1}+q_b-\Nt_2,\\
N_c&=kN_{b,k-2}+\ell_b,& N_{\mathrm{conf}}&=N_{\mathrm{tail}}+f_1.
\end{aligned}
\end{equation}
All gauge ranks are denoted by $N$, while $q_i,q_0,q_a,q_b$ are integer parameters determining the tail ranks. The ranks $N_a,N_b,N_c$ belong to the gauge groups whose adjoints are deconfined at the beginning of loops (a), (b), and (c), respectively. The other intermediate ranks have the following roles:
\begin{center}
\begin{tabular}{@{}p{0.25\linewidth}p{0.70\linewidth}@{}}
\toprule
Rank & Role in the sequence\\
\midrule
$N_{\mathrm{tail}}$ & Rank directly connected to $\UU(\Nt_1)$ in the tail produced by phase 0.\\
$N_{a,k-2}$ & After the dualities along the tail in loop (a), the last two gauge groups have ranks $N_{a,k-2}$ and $N_{a,k-1}=\Nt_2$.\\
$N_a^{\mathrm{rec}}$ & The dualities in reverse order in loop (a) reconstruct a tail attached to $\UU(N_a^{\mathrm{rec}})$.\\
$N_{\mathrm{aux}}$ & At the end of loop (a), the subsequent dualities and reconfinement give $\UU(N_{\mathrm{aux}})$ and $\UU(N_b)$.\\
$N_{b,k-2},N_{b,k-1}$ & Ranks of the last two gauge groups after the dualities along the tail in loop (b). The dualities in reverse order reconstruct a tail attached to $\UU(N_c)$.\\
$N_{\mathrm{conf}}$ & After the dualities along the tail in loop (c), the remaining tail is attached to $\UU(N_{\mathrm{conf}})$. This group subsequently confines because it has $N_{\mathrm{tail}}+f_1=N_{\mathrm{conf}}$ flavors.\\
\bottomrule
\end{tabular}
\end{center}
The ranks in this equation describe the successive configurations of the same duality sequence used at $k=3$. After phase 0, the two nodes have ranks $N_a$ and $\Nt_1$, and the adjoint to be deconfined belongs to $\UU(N_a)$. The first loop gives the ranks $N_{\mathrm{aux}},N_b$, with the adjoint on $\UU(N_b)$, while the second gives $N_c,N_{\mathrm{conf}}$, with the adjoint on $\UU(N_c)$. The ranks $\Nt_2$ and $N_{b,k-1}$ are reached at the last Aharony duality along the tails in the first and second loops, respectively. The integers $q_a,\ell_a$ and $q_b,\ell_b$ specify the tails used to deconfine the adjoints of $\UU(N_a)$ and $\UU(N_b)$, through $N_a=kq_a+\ell_a$ and $N_b=kq_b+\ell_b$. The table below summarizes these configurations and the final confinements.

The sequence has the following exact checkpoints:
\begin{center}
\begin{tabular}{@{}p{0.22\linewidth}p{0.37\linewidth}p{0.35\linewidth}@{}}
\toprule
Phase & Gauge ranks & Gauge group carrying the adjoint\\
\midrule
Phase 0 & $N_a,\Nt_1$ & $\UU(N_a)$\\
End of loop (a) & $N_{\mathrm{aux}},N_b$; the last rank reached along the tail is $\Nt_2$ & $\UU(N_b)$\\
End of loop (b) & $N_c,N_{\mathrm{conf}}$; the ranks $\Nt_2,N_{b,k-1}$ are also present & $\UU(N_c)$\\
Loop (c), after the dualities along the tail & The last magnetic rank is zero; the remaining tail is attached to $\UU(N_{\mathrm{conf}})$ & The adjoint of $\UU(N_{\mathrm{conf}})$ is restored by confinement of this tail\\
Confinement of $\UU(N_{\mathrm{conf}})$ & $N_f=N_{\mathrm{conf}}$, giving magnetic rank zero & None\\
Final phase & $N_{b,k-1}\longmapsto\Nt_1$; the other rank is $\Nt_2$ & $\UU(\Nt_1)$ and $\UU(\Nt_2)$, carrying $y_1,y_2$\\
\bottomrule
\end{tabular}
\end{center}
The joining identities are
\[
 \Nt_1=\Nt_2+k(q_a-f_2)+\ell_a,\qquad
 N_c=kN_{b,k-1}+N_{\mathrm{conf}},\qquad
 N_c\equiv N_{\mathrm{conf}}\equiv\ell_b\pmod{k}.
\]
These relations allow us to apply the rank formulas derived in Appendix~\ref{app:B2} to loops (a), (b) and (c) for generic $k$. The exact tail ranks are $N_j^{\mathrm{tail}}=jq+[j-k+\ell]_+$
throughout; no arithmetic-progression approximation is used.

\paragraph{Prefactors and the resulting identity.}
Phase 0 produces the monopole tower of the first node and the mixed-flux tower. The sequential Aharony dualities along the tail in loop (a) produce the monopole tower of the second node. In loops (a) and (b), Aharony deconfinement and the subsequent Aharony dualities that reconstruct the tail generate the monopole flippers whose contribution is given in~\eqref{eq:GKinterval}. These factors cancel against the monopole contributions from the next sequence of Aharony dualities along the tail by the reflection formula~\eqref{eq:mass}. The monopole contributions from the six remaining Aharony dualities cancel in pairs by the reflection formula~\eqref{eq:mass}, using the mass parameters in~\eqref{eq:GextraCE}. The additional singlet factors produced by deconfinement and confinement depend on the gauge ranks modulo $k$. We write $N_1=kq_1+\ell_1$, $N_a=kq_a+\ell_a$ and $N_b=kq_b+\ell_b$, where $q_1,q_a,q_b$ are integers and $0\leq\ell_1,\ell_a,\ell_b<k$. Thus each $\ell$ specifies the difference between the corresponding rank and the largest multiple of $k$ that does not exceed it.

The table below lists the gauge ranks before adjoint deconfinement and after confinement of the corresponding tail.
\begin{center}
\begin{tabular}{@{}p{0.12\linewidth}p{0.37\linewidth}p{0.43\linewidth}@{}}
\toprule
Phase & Rank before deconfinement & Rank after confinement of the tail\\
\midrule
Phase 0 & $N_1=kq_1+\ell_1$ & $\Nt_1=kq_0-\ell_1$\\
Loop (a) & $N_a=kq_a+\ell_a$ & $N_a^{\mathrm{rec}}=kN_{a,k-2}+\ell_a$\\
Loop (b) & $N_b=kq_b+\ell_b$ & $N_c=kN_{b,k-2}+\ell_b$\\
Loop (c) & $N_c\equiv\ell_b\pmod{k}$ & $N_{\mathrm{conf}}\equiv\ell_b\pmod{k}$\\
\bottomrule
\end{tabular}
\end{center}
In loops (a), (b) and (c), the two ranks in each row therefore have the same value modulo $k$. In phase 0, the corresponding values are $\ell_1$ and $k-\ell_1$ when $\ell_1>0$, and both are zero when $\ell_1=0$.
For a gauge rank $N=kq+\ell$, with $0\leq\ell<k$, the additional singlet factor is
\begin{equation}\label{eq:additionaltailfactor}
\prod_{j=1}^{\min(\ell,k-\ell)}\Gamma_h(2j\tau_k).
\end{equation}
The additional singlets introduced when the adjoint is deconfined add this factor to the partition function. The confining-tail identity contains its inverse. In loops (a), (b) and (c), the two ranks in each row of the table have the same value of $\ell$, so these factors cancel. In phase 0, the values are $\ell_1$ and $k-\ell_1$, which give identical products because the upper bound is unchanged under their exchange. When $\ell_1=0$, both products are empty and equal to one. The meson contributions reproduce~\eqref{eq:mesons}, while the background contact terms give the phase in~\eqref{eq:mainidentity}. The final
FIs are $(-\eta_1,-\eta_2)$.
The composition therefore establishes~\eqref{eq:mainidentity} for every $k\geq3$ and every pair of initial rank residues satisfying the inequalities of Appendix~\ref{app:B2}. These inequalities ensure that the intermediate gauge ranks are positive and that each confining-tail identity is applied to a flavor rank of at least $k+1$. These requirements must hold at each step of the sequence and are stronger than positivity of the final magnetic ranks. Appendix~\ref{app:B1} establishes the short sequence at $k=3$ for electric ranks $N_1=3q_1+1$ and $N_2=3q_2+2$, or with the two electric nodes exchanged. The derivation applies throughout the domain of positive electric and magnetic ranks, including cases with vanishing intermediate ranks.

\subsection{Massive fields and the magnetic superpotential}\label{sec:W}

We identify the massive fields generated along the deconfinement sequence of
sections~\ref{sec:k3} and~\ref{sec:generalk} and compare the charges of the surviving
fields with the interactions in~\eqref{eq:Wmag}. The contributions of massive pairs
cancel by the reflection formula~\eqref{eq:mass}, since their masses sum to $2\omega$.
The relevant fields are:
\begin{itemize}\itemsep1pt
\item At the first step the meson $\tilde f f$ of $\UU(N_1)$ is an adjoint of $\UU(N_2)$ with mass $2k\tau_k$.
Its  coupling to $X_2$ makes both fields massive, and we integrate them out.
\item  During the Aharony dualities along a tail and those that reconstruct it, the meson of mass $2\tau_k$ generated on a tail node couples to the adjoint $Y$ of mass $2k\tau_k$ at the same node. If $b,\tilde b$ denote the incoming bifundamentals, the electric interaction $\mathrm{Tr}(Yb\tilde b)$ becomes the bilinear $\mathrm{Tr}(YM)$ for $M=b\tilde b$. The magnetic meson also has the interaction $\mathrm{Tr}(Mq\tilde q)$ with the dual quarks. The bilinear gives $Y$ and $M$ their mass.
\item At each Aharony deconfinement, the monopoles of the new node are removed by the flips introduced with it.
\end{itemize}

The meson couplings include $M^{(1)}_{j,ac}\,\tilde q_a y_1^{2k-1-j}\hat q_c$ and the analogous terms in~\eqref{eq:Wmag}. Their mass parameters satisfy~\eqref{eq:dualquarks}. We denote the mass parameters of the bare magnetic monopoles $\hat V^\pm_{(1,0)}$ by $\hat\mu^\pm_{(1,0)}$. The corresponding electric mass parameters $\mu^\pm_{(1,0)}$ are defined in~\eqref{eq:mu}. Equations~\eqref{eq:aharony}, \eqref{eq:dualranks} and~\eqref{eq:dualquarks} then give
\begin{equation}
\hat\mu^\pm_{(1,0)}=\mp\tfrac{\eta_1}{2}+f_1\omega-\tfrac12\sum_a(\tilde\mu_a+\tilde\nu_a)+(\Nt_2-2\Nt_1+2)\tau_k,\qquad \mu^\pm_{(1,0)}+\hat\mu^\pm_{(1,0)}=4\tau_k .
\end{equation}
Using $(k+1)\tau_k=\omega$, we find that the following monopole couplings have the required charges:
\begin{equation}
W\supset\sum_{j=0}^{k-1}\sigma^\pm_{(1,0),j}\,\hat V^\pm_{(1,0);k-1-j},\qquad m_{\sigma^\pm_{(1,0),j}}=\mu^\pm_{(1,0)}+2j\tau_k ,
\end{equation}
Here $\hat V_{(1,0);r}$ denotes the monopole dressed by the $r$-th power of the adjoint component along the $\UU(1)$ selected by the magnetic flux. The same charge check applies to monopoles carrying minimal flux on the second node or on both nodes. The mass parameters in~\eqref{eq:mu} and~\eqref{eq:monopoles} show that the monopole flippers $\sigma^\pm_{(1,0),j}$ have the global charges of electric monopoles dressed with $j$ adjoint insertions. Their couplings to magnetic monopoles of complementary dressing degree $k-1-j$ have total mass parameter $4\tau_k+2(k-1)\tau_k=2\omega$. This provides a charge-consistency check of the displayed monopole couplings.

\section{Second derivation: Kim--Park duality and Higgsing}\label{sec:higgsing}

In this section we derive~\eqref{eq:mainidentity} by combining KP duality with Higgsing. We describe the Higgs vacuum and the surviving matter, and implement the three transformations through residues of the KP partition-function identity.

\subsection{Kim--Park duality}

KP duality relates a $\UU(N)$ theory with an adjoint $X$ and $N_f$ fundamental and antifundamental flavors to a $\UU(\widetilde N)$ theory with $\widetilde N=kN_f-N$, an adjoint $Y$ and $N_f$ dual flavors~\cite{Kim:2013cma}. The magnetic theory also contains mesons $\Sigma_j$, corresponding to $\tilde QX^jQ$, and singlets $v_j^\pm$, corresponding to the electric monopoles dressed by $j$ adjoint insertions, with $0\leq j<k$. The superpotentials are
\begin{equation}\label{eq:KPmagneticW}
\begin{aligned}
W_{\rm el}&=\mathrm{Tr}\,X^{k+1},
\\
W_{\rm mag}&=
-\mathrm{Tr}\,Y^{k+1}
+\sum_{j=0}^{k-1}\Sigma_j\,\tilde qY^{k-1-j}q
+\sum_{j=0}^{k-1}\sum_{s=\pm1}
v_j^s\,\widehat V_{k-1-j}^s.
\end{aligned}
\end{equation}
We follow the normalization of~\cite{Kutasov:1995ss}, with opposite coefficients for the electric and magnetic adjoint polynomials. The flavor indices are contracted as in~\eqref{eq:Wmag}. The operator $\widehat V_r^s$ denotes a magnetic monopole of GNO sign $s$ with $r$ adjoint insertions. Its electric topological charge is opposite to that of $v_j^s$, following the convention of section~\ref{sec:duality}.

The corresponding partition-function identity is~\cite{Amariti:2014iza}
\begin{equation}\label{eq:KPpartitionidentity}
\begin{aligned}
Z_{\UU(N)}(\mu,\nu;2\tau_k;\eta)
={}&
e^{-\frac{i\pi k\eta}{2\omega_1\omega_2}
\sum_a(\mu_a-\nu_a)}
\prod_{j=0}^{k-1}\prod_{a,b=1}^{N_f}
\Gamma_h(\mu_a+\nu_b+2j\tau_k)
\\
&\times
\prod_{j=0}^{k-1}\Gamma_h(m_{v_j^+},m_{v_j^-})\,
Z_{\UU(\widetilde N)}
(2\tau_k-\nu,2\tau_k-\mu;2\tau_k;-\eta),
\end{aligned}
\end{equation}
where
\begin{equation}\label{eq:KPpartitionkernel}
\begin{aligned}
Z_{\UU(N)}(\mu,\nu;2\tau_k;\eta)
={} &
\int d\mu_{N}(x)\,
e^{-\frac{i\pi\eta}{\omega_1\omega_2}\sum_i x_i}
\\
&\times \prod_{i,j=1}^{N}\Gamma_h\bigl(2\tau_k+x_i-x_j\bigr)
\prod_{i=1}^{N}\prod_{a=1}^{N_f}
\Gamma_h(\mu_a-x_i,\nu_a+x_i).
\end{aligned}
\end{equation}
The integration measure is defined in~\eqref{eq:measure}. The product over $i,j$ is the adjoint one-loop contribution. The mass parameters of the monopole flippers are
\begin{equation}\label{eq:KPmonopoles}
m_{v_j^\pm}
=
\pm\frac{\eta}{2}
+N_f\omega
-\frac12\sum_{a=1}^{N_f}(\mu_a+\nu_a)
-2(N-1-j)\tau_k,
\qquad 0\leq j<k.
\end{equation}

\subsection{Kim--Park duality followed by Higgsing}

We apply KP duality to the $\UU(N_1)$ node of the quiver in section~\ref{sec:duality}. The $f_1$ fundamental and antifundamental flavors, together with the bifundamentals connecting $\UU(N_1)$ to $\UU(N_2)$, give $f_1+N_2$ flavors for the duality. The magnetic node therefore has rank $k(f_1+N_2)-N_1$.

The mesons separate according to whether their quarks belong to the external flavors or to the bifundamentals. We denote the bifundamental mesons by $\Sigma^{00}_j=\tilde fX_1^jf$. The cubic terms in~\eqref{eq:Wel} become
\begin{equation}\label{eq:KPlinearmesons}
\mathrm{Tr}_2\bigl(\Sigma^{00}_1+X_2\Sigma^{00}_0\bigr).
\end{equation}
The linear term in $\Sigma^{00}_1$ requires a nonzero VEV for a magnetic meson and triggers Higgsing.

We denote the adjoint of the dualized node by $Y$ and its bifundamentals with $\UU(N_2)$ by $u,\tilde u$.The KP meson couplings and the electric interactions in~\eqref{eq:Wel} give the following terms involving $\Sigma^{00}_j$:
\begin{equation}\label{eq:KPmesoncouplings}
W\supset
\sum_{j=0}^{k-1}
\mathrm{Tr}_2\!\left(
\Sigma^{00}_j\,\tilde uY^{k-1-j}u
\right)
+\mathrm{Tr}_2\!\left(\Sigma^{00}_1+X_2\Sigma^{00}_0\right).
\end{equation}
The F-term equation for $\Sigma^{00}_j$ is therefore
\begin{equation}\label{eq:KPSigmaFterms}
\tilde uY^{k-1-j}u
+\delta_{j,1}\mathbf1_{N_2}
+\delta_{j,0}X_2=0,
\qquad 0\leq j<k.
\end{equation}
Setting $s=k-1-j$ gives~\eqref{eq:KPmomentssec5}.

\begin{equation}\label{eq:KPmomentssec5}
\tilde uY^{\,s}u
=
-\delta_{s,k-2}\mathbf1_{N_2}
-\delta_{s,k-1}X_2,
\qquad 0\leq s\leq k-1.
\end{equation}
The F-term equations at $X_2=0$ admit a Higgs vacuum that reduces the magnetic gauge rank by $(k-1)N_2$, as in~\cite{Fang:2026ivp}. The ranks before and after Higgsing are
\begin{equation}\label{eq:KPlocalranks}
N_1^{\rm KP}=k(f_1+N_2)-N_1,
\qquad
N'_1=N_1^{\rm KP}-(k-1)N_2=kf_1+N_2-N_1.
\end{equation}
A complex gauge transformation brings the adjoint VEV to the form
\begin{equation}\label{eq:KPadjointVEV}
\langle Y\rangle
=
\begin{pmatrix}
J_{k-1}\otimes\mathbf1_{N_2} & 0\\
0 & 0_{N'_1}
\end{pmatrix},
\qquad
J_{k-1}
=
\begin{pmatrix}
0 & 1 & & 0\\
  & 0 & \ddots & \\
  &   & \ddots & 1\\
0 &   &        & 0
\end{pmatrix}.
\end{equation}
The matrix $J_{k-1}$ has size $(k-1)\times(k-1)$, with $J_1=(0)$.
The bifundamental VEVs are
\begin{equation}\label{eq:KPquarkVEVs}
\langle u\rangle
=
\begin{pmatrix}
0\\
\vdots\\
\mathbf1_{N_2}\\
0_{N'_1\times N_2}
\end{pmatrix},
\qquad
\langle\tilde u\rangle
=
\begin{pmatrix}
-\mathbf1_{N_2} & 0 & \cdots & 0 &
0_{N_2\times N'_1}
\end{pmatrix}.
\end{equation}
The D-term equations can also be satisfied when the FI parameters vanish.
The unbroken gauge group is $\UU(N'_1)\times \UU(N_2)$. The $\UU(N_2)$ factor acts diagonally on the original second node and the $(k-1)$ blocks of $N_2$ colors in the adjoint VEV. The Higgs vacuum divides the magnetic color space into $k-1$ blocks of dimension $N_2$ and a remaining block of dimension $N'_1$. After fixing the broken complex gauge transformations and imposing the F-term equations for $\Sigma^{00}_j$, we write the shifted magnetic adjoint explicitly. We denote the additional $N_2\times N_2$ fluctuations by $\Phi_i$, with $i=1,\ldots,k-2$. The bifundamentals $c,\tilde c$ have sizes $N_2\times N'_1$ and $N'_1\times N_2$, respectively. We keep $Y$ for the adjoint of the unbroken $\UU(N'_1)$ factor.

The resulting matrix is
\begin{equation}\label{eq:KPshiftedY}
Y\longrightarrow\langle Y\rangle+Y=
\left(
\begin{array}{cccc|c}
0 & \mathbf1_{N_2} & \cdots & 0 & 0\\
\vdots & \ddots & \ddots & \vdots & \vdots\\
0 & \cdots & 0 & \mathbf1_{N_2} & 0\\
\Phi_1 & \cdots & \Phi_{k-2} & X_2 & c\\ \hline
\tilde c & 0 & \cdots & 0 & Y
\end{array}
\right).
\end{equation}
The identity matrices on the superdiagonal reproduce the nilpotent VEV. The last row and column display the surviving adjoint $Y$ and the bifundamentals $c,\tilde c$, while $X_2$ is the adjoint of the diagonal $\UU(N_2)$ factor.

The fields $\Phi_i$ are massive. Their quadratic superpotential pairs $\Phi_i$ with $\Phi_{k-1-i}$, and their F-term equations give
\begin{equation}\label{eq:KPPhiSolution}
\Phi_i=(-1)^{k-1-i}X_2^{\,k-i},
\qquad i=1,\ldots,k-2.
\end{equation}
Integrating out these fields expresses the shifted magnetic adjoint entirely in terms of $X_2,Y,c,\tilde c$. The $k=3$ configuration is
\begin{equation}\label{eq:KPshiftedYk3}
Y\longrightarrow\langle Y\rangle+Y=
\begin{pmatrix}
0 & \mathbf1_{N_2} & 0\\
-X_2^2 & X_2 & c\\
\tilde c & 0 & Y
\end{pmatrix}.
\end{equation}
The $k=2$ case contains no $\Phi_i$ fields and reduces to
\begin{equation}\label{eq:KPshiftedYk2}
Y\longrightarrow\langle Y\rangle+Y=
\begin{pmatrix}
X_2 & c\\
\tilde c & Y
\end{pmatrix}.
\end{equation}
We use $Y$ for the surviving adjoint throughout the following superpotential and discussion.
The mixed mesons contain one external quark and one bifundamental. Those with $j\geq1$ become massive through couplings to the magnetic quark fluctuations on the $(k-1)N_2$ Higgsed colors. Integrating out these pairs leaves the $j=0$ mixed mesons, which form $f_1$ fundamental and antifundamental pairs $S,\tilde S$ of $\UU(N_2)$.
The magnetic quarks on the remaining $N'_1$ colors give $f_1$ fundamental and antifundamental pairs $q,\tilde q$ of $\UU(N'_1)$. The mesons built from two external quarks are denoted by $M_j$.
The superpotential among the surviving fields contains
\begin{equation}\label{eq:KPlocalWsec5}
\begin{aligned}
W_{\rm loc}\supset{}&
-\mathrm{Tr}_1(Y)^{k+1}
+2(-1)^{k+1}\mathrm{Tr}_2X_2^{k+1}
\\
&-(k+1)\mathrm{Tr}_1(Y\tilde c c)
-(k+1)\mathrm{Tr}_2(X_2c\tilde c)
\\
&+\sum_{j=0}^{k-1}
\mathrm{Tr}_{\!f_1}
\bigl(M_j\tilde q(Y)^{k-1-j}q\bigr)
+Scq+\tilde q\tilde c\tilde S.
\end{aligned}
\end{equation}
The coefficients of the flavor couplings are left implicit. The couplings $Scq$ and $\tilde q\tilde c\tilde S$ will account for the massive flavors in the next transformations. The KP duality also supplies its $2k$ monopole flippers.

The partition-function calculation implements this Higgsing through a residue of~\eqref{eq:KPpartitionidentity}. We keep the $\UU(N_2)$ integration variables $y_a$ fixed and regulate the bifundamental masses as
\begin{equation}\label{eq:KPHiggsregulators}
\mu_{f_1+a}
=k\tau_k+y_a+\frac{\varepsilon_a}{2},
\qquad
\nu_{f_1+a}
=k\tau_k-y_a+\frac{\varepsilon_a}{2},
\qquad 1\leq a\leq N_2.
\end{equation}
The diagonal components of $\Sigma^{00}_1$ contribute $\Gamma_h(2\omega+\varepsilon_a)$, which vanishes as $\varepsilon_a\to0$. The magnetic integral develops the compensating poles. The residue selects $k-1$ integration variables for each $y_a$, with successive positions separated by $2\tau_k$, and supplies the factor $\Gamma_h(-\varepsilon_a)$ that cancels the meson zero~\cite{Amariti:2014iza}. Appendix~\ref{app:C} gives the residue calculation.

The vector, adjoint and flavor contributions evaluated at these poles combine into the contribution of a bifundamental pair of mass $k\tau_k$ between the surviving magnetic node and $\UU(N_2)$. The mixed meson contributions with $j\geq1$ cancel against magnetic flavor contributions by the reflection formula~\eqref{eq:mass}. The $j=0$ contributions remain and describe $S,\tilde S$. Summing over the assignments of the $(k-1)N_2$ fixed integration variables leaves the Weyl factor $1/N'_1!$ for the residual integral.

We write the integral at fixed $y$ as
\begin{equation}\label{eq:KPflavorkernel}
\begin{aligned}
\mathcal I_{N_1}(\mu,\nu;y;\eta_1)
={}&
\int d\mu_{N_1}(x)\,
e^{-\frac{i\pi\eta_1}{\omega_1\omega_2}\sum_i x_i}
\prod_{i,j=1}^{N_1}\Gamma_h\bigl(2\tau_k+x_i-x_j\bigr)
\\
&\times \prod_{i=1}^{N_1}\prod_{a=1}^{N_2}\Gamma_h\bigl(k\tau_k\pm(x_i-y_a)\bigr)
\\
&\times
\prod_{i=1}^{N_1}\prod_{\alpha=1}^{f_1}
\Gamma_h(\mu_\alpha-x_i,\nu_\alpha+x_i).
\end{aligned}
\end{equation}
The mass parameters $\mu,\nu$ correspond to the $f_1$ external fundamentals and antifundamentals, while $y$ contains the $N_2$ integration variables of the second node. The measure is defined in~\eqref{eq:measure}.

The singlet and flavor factors produced by the residue are
\begin{equation}\label{eq:KPHiggsfactors}
\begin{aligned}
\mathcal M_{f_1}(\mu,\nu)
&=
\prod_{j=0}^{k-1}
\prod_{\alpha,\beta=1}^{f_1}
\Gamma_h(\mu_\alpha+\nu_\beta+2j\tau_k),
\\
\mathcal V_{N_1,N_2,f_1}(\mu,\nu;\eta_1)
&=
\prod_{j=0}^{k-1}
\Gamma_h\left(
\pm\frac{\eta_1}{2}
+f_1\omega
-\frac12\sum_{\alpha=1}^{f_1}(\mu_\alpha+\nu_\alpha)
+(N_2-2N_1+2+2j)\tau_k
\right),
\\
\mathcal F_{N_2}(\mu,\nu;y)
&=
\prod_{a=1}^{N_2}\prod_{\alpha=1}^{f_1}
\Gamma_h(\mu_\alpha+k\tau_k-y_a,\nu_\alpha+k\tau_k+y_a).
\end{aligned}
\end{equation}
The factors $\mathcal M_{f_1}$ and $\mathcal V_{N_1,N_2,f_1}$ account for the mesons $M_j$ and the monopole flippers. The factor $\mathcal F_{N_2}$ describes the new flavors $S,\tilde S$ of the second node.

The residue of the KP identity gives
\begin{equation}\label{eq:KPHiggsidentitysec5}
\begin{aligned}
\mathcal I_{N_1}(\mu,\nu;y;\eta_1)
={}&
e^{-\frac{i\pi\eta_1}{\omega_1\omega_2}
\left(\sum_{a=1}^{N_2}y_a+\frac{k}{2}\mathcal B_1\right)}
\mathcal M_{f_1}(\mu,\nu)\,
\mathcal V_{N_1,N_2,f_1}(\mu,\nu;\eta_1)
\\
&\times
\mathcal F_{N_2}(\mu,\nu;y)\,
\mathcal I_{N'_1}(2\tau_k-\nu,2\tau_k-\mu;y;-\eta_1),
\end{aligned}
\end{equation}
with $N'_1\geq0$ and $\mathcal B_1=\sum_{\alpha=1}^{f_1}(\mu_\alpha-\nu_\alpha)$, as in~\eqref{eq:baryonicmasses}. The second-node measure, adjoint determinant and external flavor determinants multiply both sides.

The exponential depending on $\sum_a y_a$ shifts the second-node FI parameter by $+\eta_1$. The two FI parameters therefore become $(-\eta_1,\eta_2+\eta_1)$. The bifundamentals $c,\tilde c$ are included in the residual integral through their contribution to the integrand, while $\mathcal F_{N_2}$ supplies the additional flavors of the second node.

\subsection{Three moves and the identity}\label{sec:threeKPmoves}

We apply~\eqref{eq:KPHiggsidentitysec5} first to node $1$, then to node $2$, and finally to node $1$ again. The gauge ranks produced by these three transformations are
\begin{equation}
\begin{aligned}
N^{(1)}&=kf_1+N_2-N_1,\\
N^{(2)}&=k(f_1+f_2)+N^{(1)}-N_2=\Nt_1,\\
N^{(3)}&=kf_2+N^{(2)}-N^{(1)}=\Nt_2.
\end{aligned}
\end{equation}
The final ranks agree with those of the magnetic theory after exchanging the node labels. The following table gives the ranks, number of flavors and FI parameters before and after each transformation. In each pair, the first entry refers to node 1 and the second to node 2.
\begin{center}
\begin{tabular}{ccc}
\toprule
ranks & number of flavors & FI parameters\\
\midrule
$(N_1,N_2)$ & $(f_1,f_2)$ & $(\eta_1,\eta_2)$\\
$(N^{(1)},N_2)$ & $(f_1,f_1+f_2)$ & $(-\eta_1,\eta_1+\eta_2)$\\
$(N^{(1)},N^{(2)})$ & $(f_2,f_1+f_2)$ & $(\eta_2,-\eta_1-\eta_2)$\\
$(N^{(3)},N^{(2)})$ & $(f_2,f_1)$ & $(-\eta_2,-\eta_1)$\\
\bottomrule
\end{tabular}
\end{center}

Before each KP duality we set the common coefficient of the two adjoint--bifundamental couplings to one by rescaling the bifundamentals. The coefficients of the adjoint polynomials, in the order of the nodes in the table, change from $(1,(-1)^{k+1})$ to $(-1,2(-1)^{k+1})$, then to $(1,-2(-1)^{k+1})$, and finally to $(-1,-(-1)^{k+1})$. After exchanging the nodes and rescaling the fields, the adjoint and bifundamental terms reproduce those in~\eqref{eq:Wmag}.

The bifundamentals supply additional flavor pairs in the one-node identity. The electric rank and number of flavors $(N,N_f)$ in the three applications are therefore $(N_1,f_1+N_2)$, $(N_2,f_1+f_2+N^{(1)})$ and $(N^{(1)},f_2+N^{(2)})$.

\paragraph{Massive flavors.}
The couplings $Scq$ and $\tilde q\tilde c\tilde S$ in~\eqref{eq:KPlocalWsec5} become bilinear meson--quark terms under the next duality. The corresponding fields become massive. Their contributions to the partition function cancel by the reflection formula~\eqref{eq:mass}, since their masses sum to $2\omega$.

The remaining flavors after the third transformation have masses $(2-k)\tau_k-\nu$ and $(2-k)\tau_k-\mu$ on the node of rank $N^{(2)}=\Nt_1$, and $(2-k)\tau_k-\nu'$ and $(2-k)\tau_k-\mu'$ on the node of rank $N^{(3)}=\Nt_2$. Exchanging the two node labels reproduces the magnetic ranks and flavor masses of section~\ref{sec:duality}.

\paragraph{Mesons.}
The first transformation produces the first $k$ mesons of node $1$, with adjoint mass contributions $2j\tau_k$, $0\leq j<k$. The second completes this tower with contributions $2(k+j)\tau_k$. It also produces the first $k$ mesons of node $2$, with contributions $2j\tau_k$, and the two mixed towers, with contributions $(k+2j)\tau_k$. The third completes the node-$2$ tower with contributions $2(k+j)\tau_k$. These factors reproduce the two same-node towers of length $2k$ and the two oriented mixed towers of length $k$ in~\eqref{eq:mesons}.

\paragraph{Monopoles.}
The mass parameters of the monopole flippers follow from~\eqref{eq:KPmonopoles}. Their contributions independent of the FI parameters and adjoint dressing are
\begin{align}
C_1&=f_1\omega-\mathcal M_1+(N_2-2N_1+2)\tau_k,\\
C_{12}&=(f_1+f_2)\omega-\mathcal M_1-\mathcal M_2
-(N_1+N_2-2)\tau_k,\\
C_2&=f_2\omega-\mathcal M_2+(N_1-2N_2+2)\tau_k.
\end{align}
The three transformations give masses
\begin{equation}
\begin{aligned}
&C_1+2j\tau_k\pm\frac{\eta_1}{2},
\qquad
C_{12}+2j\tau_k\pm\frac{\eta_1+\eta_2}{2},
\\
&C_2+2j\tau_k\pm\frac{\eta_2}{2},
\qquad 0\leq j<k.
\end{aligned}
\end{equation}
These reproduce the contributions of the $6k$ monopole flippers associated with the first-node, mixed-flux and second-node monopoles in the magnetic theory.

\paragraph{Contact phase.}
The baryonic mass combinations entering the three contact phases are $\mathcal B_1$, $\mathcal B_1+\mathcal B_2$ and $\mathcal B_2$. The common shifts of the fundamental and antifundamental masses leave these combinations unchanged. The terms depending on integration variables give the FI shifts in the table. The remaining terms combine into the background phase of~\eqref{eq:mainidentity}.

The resulting factors reproduce the right-hand side of~\eqref{eq:mainidentity}. The rank domain is determined below.
\subsection{Rank domain}

The first intermediate rank must be nonnegative. The sequence starting from node $1$ requires $N^{(1)}\geq0$. The sequence starting from node $2$ instead has first rank $N_{\mathrm{ex}}^{(1)}=kf_2+N_1-N_2$, and
\begin{equation}
N^{(1)}+N_{\mathrm{ex}}^{(1)}=k(f_1+f_2)>0.
\end{equation}
For positive electric ranks and $f_1+f_2>0$, at least one orientation therefore has a strictly positive first intermediate rank. We choose that orientation so that every node has positive rank when it is dualized. The ranks before and after Higgsing satisfy
\begin{equation}\label{eq:KPrankbeforeafter}
N_1^{\rm KP}=N'_1+(k-1)N_2.
\end{equation}
The transformation reduces to KP duality when the neighboring gauge group is absent. A vanishing residual rank removes the corresponding gauge integration and leaves all singlet contributions in the formula. Combining three applications of~\eqref{eq:KPHiggsidentitysec5} gives~\eqref{eq:mainidentity} for $N_i>0$, $\Nt_i\geq0$ and $f_1+f_2>0$, including the cases in which one node has no external flavors. The deconfinement sequences of section~\ref{sec:tensordeconf} have the stricter rank domains specified there. At $k=1$ the adjoints are massive and the three transformations reduce to the ordinary Aharony sequence.
\section{Third derivation: circle reduction and real mass flow}\label{sec:4d3d}

In this section we complete our analysis by considering the circle reduction of the four-dimensional $D_{k+2}$ two-node duality of~\cite{Brodie:1996vx,Brodie:1996xm}, known as the Stage duality. 
This 4d  duality passed many non  trivial checks and in addition it has a brane interpretation~\cite{Brodie:1997sz}.
However the integral identity relating the superconformal indices has not been proven and here we assume its validity.
Here we show that, after gauging the baryonic symmetries and reducing such a conjectural 4d identity to 3d we arrive, after a real mass flow at the level of the three sphere partition function, to the expected identity proven independently   
sections~\ref{sec:tensordeconf} and~\ref{sec:higgsing}.

\subsection{The duality on the circle}\label{sec:KKbalance}

We consider the four-dimensional $\SU(N_1)\times \SU(N_2)$ theory with a traceless adjoint at each node, a bifundamental and an antibifundamental, and $f_1+1$ fundamental and antifundamental flavors at node $1$ and $f_2+1$ at node $2$. The superpotential is~\eqref{eq:Wel}, with traceless adjoints. The magnetic gauge group is $\SU(\hat N_1)\times \SU(\hat N_2)$, where
\begin{equation}\label{eq:4dmagneticranks}
\begin{aligned}
\hat N_1&=2k(f_1+1)+k(f_2+1)-N_1=\Nt_1+3k,\\
\hat N_2&=k(f_1+1)+2k(f_2+1)-N_2=\Nt_2+3k.
\end{aligned}
\end{equation}
The charged magnetic matter has the same representations as the electric matter. The magnetic theory also contains the meson singlets of~\eqref{eq:mesonmap}, with flavor indices extended to the $f_1+1$ and $f_2+1$ flavors. Their couplings to the magnetic quarks are those of the four-dimensional duality~\cite{Brodie:1996vx,Brodie:1996xm}.

We gauge the two baryonic $\UU(1)$ symmetries that act as the centers of the two gauge groups, obtaining $\UU(N_1)\times \UU(N_2)$ and $\UU(\hat N_1)\times \UU(\hat N_2)$. We also complete each traceless adjoint with its trace component on both sides. The superpotentials keep the same form, with the adjoints now understood as unconstrained matrices; this includes the interactions of their trace components. At the level of the index identity, this completion multiplies both sides by $\Gamma_e((pq)^{\frac{1}{k+1}})^2$.

We express the superconformal indices in terms of the elliptic gamma function
\begin{equation}\label{eq:ellipticgamma}
\Gamma_e(z;p,q)=\prod_{m,n=0}^{\infty}\frac{1-p^{m+1}q^{n+1}z^{-1}}{1-p^mq^nz},\qquad |p|,|q|<1.
\end{equation}
We abbreviate $\Gamma_e(z;p,q)$ to $\Gamma_e(z)$ and use $\Gamma_e(z_1,\ldots,z_\ell)=\prod_{a=1}^{\ell}\Gamma_e(z_a)$. The parameters $\mu,\nu$ and $\mu',\nu'$ are the fundamental and antifundamental fugacities at the two nodes. The superpotential fixes the adjoint and bifundamental fugacities to
\begin{equation}\label{eq:4dtensorfugacities}
(pq)^{\frac{1}{k+1}},\qquad (pq)^{\frac{k}{2(k+1)}},
\end{equation}
respectively.

The electric index is
\begin{equation}\label{eq:4dquiverindex}
\begin{aligned}
&I_{\UU(N_1)\times \UU(N_2)}(\mu;\nu;\mu';\nu')\\
&=\frac{(p;p)_\infty^{N_1+N_2}(q;q)_\infty^{N_1+N_2}\Gamma_e((pq)^{\frac{1}{k+1}})^{N_1+N_2}}{N_1!\,N_2!}\\
&\quad\times\oint\prod_{i=1}^{N_1}\frac{dz_i}{2\pi i z_i}\prod_{j=1}^{N_2}\frac{dw_j}{2\pi i w_j}
\prod_{\substack{i,\ell=1\\i\ne\ell}}^{N_1}\frac{\Gamma_e((pq)^{\frac{1}{k+1}}z_i/z_\ell)}{\Gamma_e(z_i/z_\ell)}
\prod_{\substack{j,\ell=1\\j\ne\ell}}^{N_2}\frac{\Gamma_e((pq)^{\frac{1}{k+1}}w_j/w_\ell)}{\Gamma_e(w_j/w_\ell)}\\
&\quad\times\prod_{i=1}^{N_1}\prod_{j=1}^{N_2}\Gamma_e((pq)^{\frac{k}{2(k+1)}}z_i^{-1}w_j,(pq)^{\frac{k}{2(k+1)}}z_iw_j^{-1})\\
&\quad\times\prod_{i=1}^{N_1}\prod_{a=1}^{f_1+1}\Gamma_e(\mu_a z_i^{-1},\nu_a z_i)
\prod_{j=1}^{N_2}\prod_{b=1}^{f_2+1}\Gamma_e(\mu'_b w_j^{-1},\nu'_b w_j).
\end{aligned}
\end{equation}
Here $(p;p)_\infty=\prod_{n=1}^{\infty}(1-p^n)$, and the integration variables run over unit circles.

We assume the index identity
\begin{equation}\label{eq:4dindexidentity}
\begin{aligned}
&I_{\UU(N_1)\times \UU(N_2)}(\mu;\nu;\mu';\nu')\\
&=\prod_{j=0}^{2k-1}\left[\prod_{a,c=1}^{f_1+1}\Gamma_e(\mu_a\nu_c (pq)^{\frac{j}{k+1}})\prod_{b,d=1}^{f_2+1}\Gamma_e(\mu'_b\nu'_d (pq)^{\frac{j}{k+1}})\right]\\
&\quad\times\prod_{j=0}^{k-1}\prod_{a=1}^{f_1+1}\prod_{b=1}^{f_2+1}\Gamma_e(\mu_a\nu'_b (pq)^{\frac{k+2j}{2(k+1)}},\mu'_b\nu_a (pq)^{\frac{k+2j}{2(k+1)}})\\
&\quad\times I_{\UU(\hat N_1)\times \UU(\hat N_2)}(\tilde\mu;\tilde\nu;\tilde\mu';\tilde\nu'),
\end{aligned}
\end{equation}
where
\begin{equation}\label{eq:4dmagneticfugacities}
\begin{aligned}
\tilde\mu_a&=\frac{(pq)^{\frac{2-k}{2(k+1)}}}{\nu_a},&
\tilde\nu_a&=\frac{(pq)^{\frac{2-k}{2(k+1)}}}{\mu_a},\\
\tilde\mu'_b&=\frac{(pq)^{\frac{2-k}{2(k+1)}}}{\nu'_b},&
\tilde\nu'_b&=\frac{(pq)^{\frac{2-k}{2(k+1)}}}{\mu'_b}.
\end{aligned}
\end{equation}
The prefactors in~\eqref{eq:4dindexidentity} account for the elementary magnetic mesons.

The cancellation of the mixed anomalies between the non-Abelian gauge factors and the $R$-symmetry imposes the balancing conditions
\begin{equation}\label{eq:4dbalancing}
\begin{aligned}
\prod_{a=1}^{f_1+1}\mu_a\nu_a&=(pq)^{f_1+1}\,(pq)^{\frac{N_2-2N_1}{k+1}},\\
\prod_{b=1}^{f_2+1}\mu'_b\nu'_b&=(pq)^{f_2+1}\,(pq)^{\frac{N_1-2N_2}{k+1}}.
\end{aligned}
\end{equation}

We now apply the ARSW reduction to this identity. Denoting the circle radius by $R$, we set
\begin{equation}\label{eq:circleparametrization}
p=e^{2\pi iR\omega_1},\qquad q=e^{2\pi iR\omega_2},\qquad z_i=e^{2\pi iR x_i},\qquad w_j=e^{2\pi iR y_j}.
\end{equation}
We evaluate the flavor arguments of the index at $e^{2\pi iR\mu_a}$, $e^{2\pi iR\nu_a}$, $e^{2\pi iR\mu'_b}$ and $e^{2\pi iR\nu'_b}$. From this point onward, $\mu,\nu,\mu',\nu'$ denote the three-dimensional complex masses. The tensor fugacities become
\begin{equation}\label{eq:circletensorfugacities}
(pq)^{\frac{1}{k+1}}=e^{2\pi iR(2\tau_k)},\qquad (pq)^{\frac{k}{2(k+1)}}=e^{2\pi iRk\tau_k}.
\end{equation}

We take $R\to0$ with the masses and integration variables finite. The elliptic gamma functions reduce according to~\cite{Dolan:2011rp,Gadde:2011ia,Imamura:2011uw}
\begin{equation}\label{eq:elliptictohyperbolic}
\Gamma_e\!\left(e^{2\pi iR z};e^{2\pi iR\omega_1},e^{2\pi iR\omega_2}\right)
\sim\exp\!\left[-\frac{i\pi(z-\omega)}{6R\omega_1\omega_2}\right]\Gamma_h(z).
\end{equation}
The vector contributions give the measures in~\eqref{eq:measure}, while the adjoint and bifundamental contributions reproduce those in~\eqref{eq:twonodepartition}. The trace completion reduces consistently to
\begin{equation}\label{eq:tracecompletionsec6}
\prod_{i,j=1}^{N_1}\Gamma_h(2\tau_k+x_i-x_j)
=\Gamma_h(2\tau_k)\left[
\Gamma_h(2\tau_k)^{N_1-1}
\prod_{i<j}\Gamma_h\bigl(2\tau_k\pm(x_i-x_j)\bigr)
\right],
\end{equation}
where the factor in brackets is the one-loop contribution of the traceless adjoint. The same relation holds at the second node. The divergent prefactors cancel between the two sides of~\eqref{eq:4dindexidentity}.

The four-dimensional balancing conditions become
\begin{equation}\label{eq:balancingsec6}
\begin{aligned}
\sum_{a=1}^{f_1+1}(\mu_a+\nu_a)&=2(f_1+1)\omega-2\tau_k(2N_1-N_2),\\
\sum_{b=1}^{f_2+1}(\mu'_b+\nu'_b)&=2(f_2+1)\omega-2\tau_k(2N_2-N_1).
\end{aligned}
\end{equation}
These are the mass constraints inherited by the three-dimensional theories on the circle.

Following the ARSW prescription~\cite{Aharony:2013dha,Amariti:2026pqh}, we introduce the FI terms in the four-dimensional index before performing the circle reduction. The electric parameters are $\eta_1,\eta_2$, while the magnetic parameters are $-\eta_1,-\eta_2$. The resulting identity includes the background contact phase
\begin{equation}\label{eq:circlebackgroundphase}
\Phi_{\rm bg}=-\frac{k}{2}\left[(2\eta_1+\eta_2)\mathcal B^{\rm UV}_1+(\eta_1+2\eta_2)\mathcal B^{\rm UV}_2\right],
\end{equation}
where the sums in~\eqref{eq:baryonicmasses} now run over all $f_1+1$ and $f_2+1$ flavors.

The resulting partition-function identity is
\begin{equation}\label{eq:effidentitysec6}
\begin{aligned}
&Z^{\rm KK}_{\UU(N_1)\times \UU(N_2)}\big[\mu;\nu;\mu';\nu';\eta_1,\eta_2\big]\\
&\quad=e^{\frac{i\pi\Phi_{\rm bg}}{\omega_1\omega_2}}\mathcal S_{\rm mes}(\mu,\nu;\mu',\nu')\\
&\qquad\quad\times Z^{\rm KK}_{\UU(\hat N_1)\times \UU(\hat N_2)}\big[
(2-k)\tau_k-\nu;(2-k)\tau_k-\mu;\\
&\hspace{52mm}(2-k)\tau_k-\nu';(2-k)\tau_k-\mu';-\eta_1,-\eta_2\big].
\end{aligned}
\end{equation}
Here $Z^{\rm KK}$ is the integral~\eqref{eq:twonodepartition} with adjoint masses $2\tau_k$, bifundamental mass $k\tau_k$ and the balancing conditions~\eqref{eq:balancingsec6}. The meson product~\eqref{eq:mesons} runs over $f_1+1$ and $f_2+1$ flavors. This reduction uses the contributions for which the electric and magnetic gauge holonomies approach the identity as $R\to0$.

The single-node prescription of~\cite{Nii:2014jsa} does not directly determine the KK superpotential of this quiver. The bifundamentals can contribute additional fermion zero modes, whose presence depends on the Coulomb branch VEVs at both nodes, as discussed in~\cite{Csaki:2017cqm}. The mixed-flux KK interaction at vanishing bifundamental VEVs remains undetermined. For $N_1,N_2\geq2$, its charge constraint, with $k-1$ adjoint insertions, follows from the two nodal balancing conditions and introduces no additional constraint on the mass parameters.

\subsection{Real mass flow}

We now perform a real mass flow to obtain the three-dimensional duality with unconstrained flavor masses. We follow this flow at the level of the identity~\eqref{eq:effidentitysec6}, identifying the light fields and unbroken gauge groups from the surviving integrals.

We give opposite large real masses to the last fundamental and antifundamental at each node,
\begin{equation}\label{eq:realmassflowsec6}
\begin{aligned}
\mu_{f_1+1}&\longrightarrow\mu_{f_1+1}-s,&\nu_{f_1+1}&\longrightarrow\nu_{f_1+1}+s,\\
\mu'_{f_2+1}&\longrightarrow\mu'_{f_2+1}-s,&\nu'_{f_2+1}&\longrightarrow\nu'_{f_2+1}+s,\qquad s\to+\infty.
\end{aligned}
\end{equation}
This assignment preserves the two mass sums in~\eqref{eq:balancingsec6}.

We keep the electric integration variables finite. The heavy fundamental and antifundamental are integrated out at each node, leaving the gauge group $\UU(N_1)\times \UU(N_2)$ with $f_1$ and $f_2$ flavors. Their contributions shift the FI parameters to
\begin{equation}\label{eq:etaprimesec6}
\begin{aligned}
\eta'_1&=\eta_1+2\omega-(\mu_{f_1+1}+\nu_{f_1+1}),\\
\eta'_2&=\eta_2+2\omega-(\mu'_{f_2+1}+\nu'_{f_2+1}).
\end{aligned}
\end{equation}
The opposite signs of the heavy masses give no net Chern--Simons level. The masses of the remaining flavors are unconstrained: the two heavy-flavor sums can be chosen to satisfy~\eqref{eq:balancingsec6} for arbitrary light masses.

On the magnetic side, we choose a vacuum in which $\Nt_r$ integration variables remain finite at node $r$, while the other $3k$ integration variables shift by $-s$. We write the magnetic integration variables as
\begin{equation}\label{eq:magneticmassflowsec6}
\big(x_{r,1},\ldots,x_{r,\Nt_r},y_{r,1}-s,\ldots,y_{r,3k}-s\big),\qquad r=1,2,
\end{equation}
with $x_{r,\alpha}$ and $y_{r,a}$ finite. The gauge group breaks to
\begin{equation}\label{eq:magneticflowgroupssec6}
\big[\UU(\Nt_1)\times \UU(\Nt_2)\big]\times\big[\UU(3k)\times \UU(3k)\big].
\end{equation}
The adjoint components connecting the two blocks at each node become massive. The bifundamentals between blocks with the same shift remain light, while those connecting a finite block to a shifted block become massive.

The first quiver has $f_1$ and $f_2$ fundamental and antifundamental flavors, with masses~\eqref{eq:dualquarks}, and the adjoints and bifundamentals of the magnetic theory in section~\ref{sec:duality}. The second quiver has one fundamental and antifundamental at each node, with masses
\begin{equation}\label{eq:displacedflavormassessec6}
\begin{aligned}
&(2-k)\tau_k-\nu_{f_1+1},\qquad(2-k)\tau_k-\mu_{f_1+1},\\
&(2-k)\tau_k-\nu'_{f_2+1},\qquad(2-k)\tau_k-\mu'_{f_2+1}.
\end{aligned}
\end{equation}
These are the magnetic flavors associated with the heavy electric flavors: their large masses cancel the shift of the integration variables in this vacuum. The second quiver also contains an adjoint of mass $2\tau_k$ at each node and a bifundamental pair of mass $k\tau_k$.

The asymptotics~\eqref{eq:asymptotics} determine the FI parameters of both magnetic quivers. The heavy flavor, vector, adjoint and bifundamental contributions combine to give $-\eta'_r$ on both blocks at node $r$, with no induced dynamical Chern--Simons levels. The Weyl factors also separate correctly:
\begin{equation}\label{eq:flowweylfactorssec6}
\frac{1}{\hat N_r!}\binom{\hat N_r}{3k}=\frac{1}{\Nt_r!\,(3k)!}.
\end{equation}
Thus each block has the normalization of~\eqref{eq:measure}.

The elementary mesons with two light flavor indices give the meson contributions to the desired three-dimensional identity. Those with one light and one heavy flavor index become massive. The mesons with two heavy flavor indices remain light and accompany the $\UU(3k)\times \UU(3k)$ quiver.

\subsection{Confinement and the three-dimensional identity}

The massless sector at large values of the vector multiplet scalars is a $\UU(3k)\times \UU(3k)$ quiver with one fundamental and antifundamental flavor at each node. Both magnetic ranks in~\eqref{eq:dualranks} therefore vanish, and the quiver confines. The confining description consists of mesons and three families of monopole flippers.

We denote the heavy electric masses before the flow by
\begin{equation}\label{eq:heavyflavormassessec6}
u_1=\mu_{f_1+1},\qquad v_1=\nu_{f_1+1},\qquad u_2=\mu'_{f_2+1},\qquad v_2=\nu'_{f_2+1}.
\end{equation}
The flavor masses of this quiver are $(2-k)\tau_k-v_r$ and $(2-k)\tau_k-u_r$ at node $r$. For $u_r=v_r$, its partition function is evaluated by the axial-mass confinement identity of~\cite{Amariti:2026pqh}. For general $u_r-v_r$, we use the confining case of~\eqref{eq:mainidentity}, established by the three-dimensional derivations.

The confined mesons pair with the elementary mesons carrying two heavy flavor indices. A confined meson built from a fundamental at node $r$ and an antifundamental at node $i$ has flavor mass $2(2-k)\tau_k-v_r-u_i$. The corresponding elementary meson has flavor mass $u_i+v_r$. The adjoint and bifundamental contributions make their total mass equal to $2\omega$. For same-node mesons, the complementary dressing indices satisfy $j'=2k-1-j$; for mixed mesons, they satisfy $j'=k-1-j$. Indeed,
\begin{equation}\label{eq:flowmesoncancellation}
\begin{aligned}
2(2-k)\tau_k+2(j+j')\tau_k&=2\omega,&&j+j'=2k-1,\\
2(2-k)\tau_k+2k\tau_k+2(j+j')\tau_k&=2\omega,&&j+j'=k-1.
\end{aligned}
\end{equation}
Their contributions cancel by~\eqref{eq:mass}. The remaining elementary mesons are precisely those built from the light flavors, with contribution $\mathcal S_{\rm mes}$ in~\eqref{eq:mesons}.

The confined monopoles supply the three families of singlets in the magnetic theory. We write the heavy-flavor mass combinations as
\begin{equation}\label{eq:flowheavymasscombinations}
d_r=2\omega-u_r-v_r=\eta'_r-\eta_r,\qquad h_r=u_r-v_r,\qquad r=1,2.
\end{equation}
The monopole contribution of the confining quiver is
\begin{equation}\label{eq:confinedmonopolessec6}
\begin{aligned}
\prod_{j=0}^{k-1}\Bigg[&\Gamma_h\!\left(2\tau_k-\frac{d_1}{2}+2j\tau_k\pm\frac{\eta'_1}{2}\right)\\
{}\times&\Gamma_h\!\left(2\tau_k-\frac{d_2}{2}+2j\tau_k\pm\frac{\eta'_2}{2}\right)\\
{}\times&\Gamma_h\!\left(2\tau_k-\frac{d_1+d_2}{2}+2j\tau_k\pm\frac{\eta'_1+\eta'_2}{2}\right)\Bigg].
\end{aligned}
\end{equation}
The magnetic FI parameters are $-\eta'_r$, but reversing their signs exchanges the two factors in each $\Gamma_h(a\pm b)$.

The balancing conditions~\eqref{eq:balancingsec6} express these masses in terms of the light electric flavors:
\begin{equation}\label{eq:flowmonopolecenters}
\begin{aligned}
2\tau_k-\frac{d_1}{2}&=f_1\omega-\mathcal M_1+(N_2-2N_1+2)\tau_k,\\
2\tau_k-\frac{d_2}{2}&=f_2\omega-\mathcal M_2+(N_1-2N_2+2)\tau_k,\\
2\tau_k-\frac{d_1+d_2}{2}&=(f_1+f_2)\omega-\mathcal M_1-\mathcal M_2-(N_1+N_2-2)\tau_k.
\end{aligned}
\end{equation}
Here $\mathcal M_1,\mathcal M_2$ are the light axial mass sums defined in~\eqref{eq:M12}. Thus~\eqref{eq:confinedmonopolessec6} is exactly $\mathcal S_{\rm mon}$ in~\eqref{eq:monopoles}, with FI parameters $\eta'_1,\eta'_2$.

The contact phases also combine into the phase of the light theory. We denote the polynomial in~\eqref{eq:circlebackgroundphase} by $\Phi_{\rm bg}(\eta,\mathcal B)$ when its arguments need to be specified. The baryonic mass sums before the flow are $\mathcal B_r+h_r-2s$, where $\mathcal B_r$ contains only the light flavors. The heavy fields contribute $\exp[i\pi\Delta P/(\omega_1\omega_2)]$ relative to the electric side. After extracting the FI shifts, their asymptotics, evaluated in Appendix~\ref{app:flowphase}, give
\begin{equation}\label{eq:flowheavysum}
\Delta P=-\frac{k}{2}\left[(2d_1+d_2)(\mathcal B_1+h_1)+(d_1+2d_2)(\mathcal B_2+h_2)\right].
\end{equation}
The terms quadratic and linear in $s$ cancel in this difference. The classical FI contribution $-3ks(\eta_1+\eta_2)$ cancels the term linear in $s$ in the UV background phase. Confinement contributes $\Phi_{\rm bg}(-\eta',h)$. The finite terms therefore satisfy
\begin{equation}\label{eq:flowfinalphase}
\Phi_{\rm bg}(\eta,\mathcal B+h)+\Delta P+\Phi_{\rm bg}(-\eta',h)
=\Phi_{\rm bg}(\eta',\mathcal B),
\end{equation}
where $\eta'_r=\eta_r+d_r$ follows from~\eqref{eq:flowheavymasscombinations}.

The surviving gauge integrals, meson and monopole contributions to the partition function, and contact phase therefore reproduce~\eqref{eq:mainidentity}, with electric FI parameters $\eta'_1,\eta'_2$. The same calculation applies when either $\Nt_1$ or $\Nt_2$ vanishes, with the corresponding gauge integral absent.

\subsection{Brane interpretation}

We give a schematic brane interpretation of the circle reduction and the real mass flow, following~\cite{Amariti:2026pqh}, to which we refer for a more detailed discussion. The type IIA configuration of~\cite{Brodie:1997sz} contains D4 branes suspended between three stacks of NS5 branes and D6 branes providing the flavors.

We use coordinates $x^0,\ldots,x^9$ and define
\begin{equation}\label{eq:branecomplexcoordinates}
v=x^4+ix^5,\qquad w=x^8+ix^9.
\end{equation}
An NS5$_\theta$ brane extends along $0123$ and the complex plane $w=\tan\theta\,v$. The NS5 orientation corresponds to $\theta=0$, with worldvolume $012345$, while the NS5$'$ orientation corresponds to the plane $v=0$, with worldvolume $012389$. The configuration contains three stacks, denoted by $A$, $B$ and $C$ in their order along $x^6$. The middle stack $B$ has the NS5 orientation. The outer stacks $A$ and $C$ are rotated by angles $\theta_1$ and $\theta_2$, respectively. The D6 branes extend along $01237$ and the same complex plane as the corresponding outer stack. The orientations and multiplicities are summarized in Table~\ref{tab:IIAbranes}.

\begin{table}[htbp]
\centering
\begin{tabular}{@{}l c c l@{}}
\toprule
brane & multiplicity & directions & complex plane\\
\midrule
NS5$_A$ & $k$ & $0123$ & $w=\tan\theta_1\,v$\\
NS5$_B$ & $k$ & $0123$ & $w=0$\\
NS5$_C$ & $k$ & $0123$ & $w=\tan\theta_2\,v$\\
\addlinespace[5pt]
D4$_{AB}$ & $N_1$ & $01236$ & \\
D4$_{BC}$ & $N_2$ & $01236$ & \\
\addlinespace[5pt]
D6$_A$ & $f_1+1$ & $01237$ & $w=\tan\theta_1\,v$\\
D6$_C$ & $f_2+1$ & $01237$ & $w=\tan\theta_2\,v$\\
\bottomrule
\end{tabular}
\caption{The type IIA configuration. The D4$_{AB}$ and D4$_{BC}$ branes are suspended between stacks $A,B$ and $B,C$, respectively, over finite intervals in $x^6$. The D6$_A$ and D6$_C$ branes intersect the D4 branes on the first and second intervals, respectively.}
\label{tab:IIAbranes}
\end{table}

The two sets of D4 branes give the two gauge factors, while strings connecting them across the middle stack give the bifundamentals. The Hanany--Witten transition reverses the ordering of the fivebrane stacks and the flavor branes. Conservation of their linking numbers gives the magnetic ranks~\eqref{eq:4dmagneticranks}\cite{Hanany:1996ie,Brodie:1997sz}.

We compactify $x^3$ and T-dualize along this direction. The D4 branes become D3 branes along $0126$. The D6 branes become D5 branes extending along $0127$ and the complex planes $w=\tan\theta_1\,v$ and $w=\tan\theta_2\,v$, respectively. The D3 positions on this circle describe the gauge Wilson lines, and the D5 positions describe the flavor Wilson lines. Euclidean D1 branes extending along $x^6$ and the dual circle account for the monopole interactions of the compactified theory~\cite{Amariti:2015yea,Amariti:2015mva,Amariti:2016kat}.

The real mass flow is realized by moving one flavor D5 brane of each type to the point diametrically opposite the origin on the T-dual circle. Following~\cite{Amariti:2015mva}, we call this the mirror point. The electric color D3 branes remain at the origin. In the magnetic configuration, conservation of the linking numbers requires $3k$ D3 branes on each interval at the mirror point. The configuration therefore contains $\UU(\Nt_1)\times \UU(\Nt_2)$ at the origin and $\UU(3k)\times \UU(3k)$, with one flavor per node, at the mirror point.

We take the T-dual radius to be large and apply the confining duality locally to the quiver at the mirror point. This is the brane realization of the double scaling prescription discussed in~\cite{Amariti:2024bdd,Amariti:2025gca,Amariti:2026pqh}. The corresponding Hanany--Witten transition leaves no color D3 branes at the mirror point, since the dual rank on each interval is
\begin{equation}\label{eq:braneconfiningranks}
2k+k-3k=0.
\end{equation}
The mesons of this sector pair with the elementary mesons carrying heavy flavor indices and become massive.

The Euclidean D1 configurations connecting the two positions on the circle describe monopole interactions between the two quivers. After the local confinement at the mirror point, these interactions become couplings between its monopole flippers and the monopoles of the surviving $\UU(\Nt_1)\times \UU(\Nt_2)$ theory. The monopole towers of the first and second nodes and the mixed-flux tower, each with two signs and $k$ adjoint dressings, give the $6k$ singlets in~\eqref{eq:monopoles} and the monopole couplings in~\eqref{eq:Wmag}.

\section{Conclusions}\label{sec:concl}

We have studied a three-dimensional $\mathcal N=2$ duality for $\UU(N_1)\times \UU(N_2)$ quivers with adjoints and a $D_{k+2}$-type superpotential. We derived the partition-function identity by tensor deconfinement in section~\ref{sec:tensordeconf}, under the conditions on intermediate ranks stated explicitly in Appendix~\ref{app:B2}. These conditions ensure that each Aharony duality and confining-tail identity used in the sequence is applicable. An independent derivation combines KP dualities with Higgs flows triggered by linear meson terms. This derivation establishes the identity for positive electric ranks and nonnegative magnetic ranks, without restrictions modulo $k$. We also recovered the identity through the ARSW reduction of the four-dimensional duality~\cite{Brodie:1996vx,Brodie:1996xm}, followed by a real mass flow. This last construction assumes the equality of the four-dimensional superconformal indices.

\begin{itemize}
\item
The first derivation in section~\ref{sec:tensordeconf} combines Aharony duality with the deconfinement of the adjoints into $C_k$ tails~\cite{Benvenuti:2024glr,Hwang:2024hhy} and with the deconfinement of the mesonic adjoints of~\cite{Fang:2026ddf}. We have worked out the cases $k=2$ and $k=3$, and we have proven the identity for generic $k$ in the rank domains specified there. At $k=3$, a shorter version of the sequence ends on a local confining identity, obtained by taking a Higgsing residue of the $C_3$ identity and derived in Appendix~\ref{app:B1}. The longer sequence at $k=3$ extends to generic $k$ using the partition function identities derived in Appendix~\ref{app:B2}. This construction uses the elementary dualities and deconfinement identities already introduced, without assuming additional confining identities.
\item
The second derivation, in section~\ref{sec:higgsing}, combines three applications of KP duality with Higgsing. The linear meson terms determine the magnetic VEVs and the reduction of the gauge ranks. At the level of the partition function, the Higgsing is implemented by the residues evaluated in Appendix~\ref{app:C}. The three transformations reproduce the meson and monopole contributions to the partition function, together with the background contact phase of~\eqref{eq:mainidentity}.
\item
The construction in section~\ref{sec:4d3d} starts from the conjectural identity between the four-dimensional superconformal indices. The ARSW reduction gives a three-dimensional identity subject to two balancing conditions. A real mass flow removes these constraints and separates a magnetic $\UU(3k)\times \UU(3k)$ sector with one flavor per node. Its confinement produces the three families of monopole flippers, while its mesons pair with the elementary mesons carrying heavy flavor indices and become massive. The surviving contributions to the partition function and the finite contact phase reproduce~\eqref{eq:mainidentity}. The brane construction describes the same process through local confinement at the mirror point of the T-dual circle.
\end{itemize}

Several questions remain concerning the infrared dynamics and possible extensions of these dualities.

\paragraph{Superpotential and chiral ring.}
The KP derivation establishes the partition-function identity for positive electric ranks and nonnegative magnetic ranks. The complete quantum superpotential and chiral ring require further analysis, particularly when one or both magnetic ranks vanish.

The gauge-singlet operators $\mathrm{Tr}\,X_1$ and $\mathrm{Tr}\,X_2$ have manifest $R$-charge $2/(k+1)$, which saturates the unitarity bound at $k=3$ and violates it for $k\geq4$. We can remove these operators by introducing singlets $\beta_i$ with superpotential couplings $\beta_i\mathrm{Tr}\,X_i$, and corresponding flips of $\mathrm{Tr}\,y_i$ in the magnetic theory. The flipping fields contribute $\Gamma_h(2\omega-2\tau_k)$ per node. By~\eqref{eq:mass}, this cancels the contribution $\Gamma_h(2\tau_k)$ of each trace component. For positive electric and magnetic gauge ranks, the identity therefore also holds for traceless adjoints, with the same meson and monopole contributions.

\paragraph{Shorter derivations and rank domains.}
The KP derivation covers positive electric and nonnegative magnetic ranks, including a node without external flavors. The tensor-deconfinement derivation has the additional restrictions on intermediate ranks specified in section~\ref{sec:tensordeconf}.

At $k=3$, the shorter sequence ends on the local confining identity derived in Appendix~\ref{app:B1}. This gives a shorter proof throughout the domain of positive electric and magnetic ranks in the residue class considered. For higher $k$, the analogous sequences end with quivers whose partition functions have not yet been evaluated. The corresponding identities could be derived by taking Higgsing residues of known integral identities, as in the $k=3$ case, or by deforming mirror dualities with monopole superpotentials~\cite{Benvenuti:2016wet}. Such identities could provide shorter derivations and extend the rank domain accessible through elementary deconfinement moves. They are not required by the longer sequence, which already applies to generic $k$ in the rank domains of Appendix~\ref{app:B2}.

\paragraph{Partially confining cases.}
The partition-function identity also applies when one magnetic rank vanishes and the other remains positive.

The effective superpotential generated by confinement remains to be determined. The KP construction provides a starting point: the linear meson terms fix the Higgs vacuum, and integrating out the massive fields determines the interactions among the surviving fields. Additional confining interactions require a separate dynamical analysis.

\paragraph{Nilpotent vacua.}
The analysis of~\cite{Bryan:2025fxk} motivates testing the duality along nilpotent directions of the moduli space. The test compares the theories obtained by applying duality before or after Higgsing. This requires identifying the magnetic VEVs that solve the F- and D-term equations and determining the surviving fields and their superpotential. The partition-function identities evaluated at the origin do not determine these vacua.

It would be interesting to perform this analysis for the two-node models, both in four and in three dimensions. In three dimensions, the comparison must also include the monopole operators and their flipping singlets. The Higgsing construction of section~\ref{sec:higgsing} provides a starting point for following these interactions along the duality sequence. Such an analysis could clarify how the derivation from elementary dualities extends away from the origin of the moduli space.

\paragraph{The four-dimensional index.}
The KP derivation suggests an analogous construction of the four-dimensional index identity used in section~\ref{sec:4d3d}. Sequences of Seiberg and KSS dualities, combined with Higgsing, have been used to derive the ILS duality~\cite{Fang:2026ddf}. The construction for quivers with adjoints in~\cite{Fang:2026ivp} provides the corresponding Higgs vacuum and rank transformation.

At the level of the superconformal index, the remaining task is to evaluate the elliptic residues implementing the Higgsing and compose the three transformations, following the three-dimensional calculation of section~\ref{sec:higgsing}. This would derive the two-node index identity from the one-node KSS identity~\cite{Kutasov:2014wwa}. The derivation would remain conditional on the latter, whose general integral identity is conjectural~\cite{Spiridonov:2009za}.

\paragraph{Generalizations.}
The dualities can be extended to $\SU(N_1)\times \SU(N_2)$ gauge groups by gauging the two topological symmetries. This operation leaves the trace components of the adjoints unchanged; traceless adjoints can be obtained by adding the flips discussed above. Real mass flows also provide dualities with Chern--Simons terms and chiral matter content, along the lines of~\cite{Amariti:2020xqm,Amariti:2022lbw}. Further extensions include configurations with orientifolds, as in~\cite{Amariti:2025gca,Amariti:2026pqh}.

The derivations also motivate studying quivers with more gauge nodes. Longer linear quivers give the $A_n$ gauge graphs, while the $D$- and $E$-type graphs of~\cite{Fang:2026ivp} require a trivalent node. It would be interesting to determine whether the elementary dualities and deconfinement identities used here allow to derive their three-dimensional partition-function identities.

A related question concerns the brane realization of the individual steps of these derivations. Identifying the brane moves corresponding to deconfinement and successive dualities could relate the field-theory sequences to the Hanany--Witten transition of~\cite{Brodie:1997sz}, extending the discussion of the ILS case in~\cite{Fang:2026ddf} to generic $k$.

\section*{Acknowledgments}
We thank Sara Pasquetti, Sungjoon Kim and Simone Rota for comments and discussions. C.M. would also like to thank the Instituto de Física Teórica (IFT UAM-CSIC) in Madrid for hospitality during the preparation of this manuscript. This work has been supported in part by the Italian Ministero dell'Istruzione, Universit\`a e Ricerca (MIUR), in part by Istituto Nazionale di Fisica Nucleare (INFN) through the ``Gauge Theories, Strings, Supergravity'' (GSS) research project.

\vspace{1 em}
Generative AI tools developed by OpenAI and Anthropic were used to assist with algebraic calculations and for the preparation of the manuscript. The authors take full responsibility for the content of this work.

\appendix
\section{Partition functions and hyperbolic integral conventions}\label{app:A}

In this appendix we define the squashed three-sphere partition functions and the integral conventions used in the duality identities. We also collect the properties of the hyperbolic gamma function needed for integrating out massive fields, evaluating Higgsing residues and taking real mass limits.

\subsection{Partition functions and notation}

Supersymmetric localization expresses the squashed three-sphere partition function as an integral over the constant modes of the real scalars in the vector multiplets~\cite{Kapustin:2009kz,Jafferis:2010un,Hama:2010av,Hama:2011ea}. The integrand contains the classical FI contributions and the one-loop determinants of the vector and chiral multiplets. The periods $\omega_1,\omega_2$ encode the squashing parameters. We use
\begin{equation}\label{eq:homogeneousconventions}
\omega=\frac{\omega_1+\omega_2}{2},
\qquad
\tau_k=\frac{\omega}{k+1}.
\end{equation}
The chiral determinants are expressed in terms of the hyperbolic gamma function defines as
\begin{equation}\label{eq:gammahproduct}
\Gamma_h(z;\omega_1,\omega_2 )
=
\prod_{p,q=0}^{\infty}{}_{\mathrm{reg}}
\frac{(p+1)\omega_1+(q+1)\omega_2-z}
     {p\omega_1+q\omega_2+z},
\end{equation}
with the normalization of~\cite{Ruijsenaars:1997aqs,vandeBult:2007}.  We abbreviate $\Gamma_h(z;\omega_1,\omega_2)$ as $\Gamma_h(z)$. The mass parameters include the contributions of the trial $R$-charges.

The partition function of the $\UU(N_1)\times \UU(N_2)$ theory takes the form
\begin{equation}\label{eq:twonodepartition}
\begin{aligned}
Z_{\UU(N_1)\times \UU(N_2)}
={}&
\int d\mu_{N_1}(x)\,d\mu_{N_2}(y)\,
e^{-\frac{i\pi}{\omega_1\omega_2}
\left(\eta_1\sum_i x_i+\eta_2\sum_j y_j\right)}
\\
&\times \prod_{i,j=1}^{N_1}\Gamma_h\bigl(2\tau_k+x_i-x_j\bigr)\prod_{i,j=1}^{N_2}\Gamma_h\bigl(2\tau_k+y_i-y_j\bigr)
\\
&\times\prod_{i=1}^{N_1}\prod_{j=1}^{N_2}\Gamma_h\bigl(k\tau_k\pm(x_i-y_j)\bigr)
\\
&\times
\prod_{i=1}^{N_1}\prod_{a=1}^{f_1}
\Gamma_h(\mu_a-x_i,\nu_a+x_i)
\prod_{j=1}^{N_2}\prod_{a=1}^{f_2}
\Gamma_h(\mu'_a-y_j,\nu'_a+y_j),
\end{aligned}
\end{equation}
where $x_i,y_j$ are the integration variables and $\eta_1,\eta_2$ are the FI parameters and the masses of $Q_a,\tilde Q_a,P_a,\tilde P_a$ are $\mu_a,\nu_a,\mu'_a,\nu'_a$, respectively. The superpotential~\eqref{eq:Wel} fixes the adjoint masses to $2\tau_k$ and the common mass of the conjugate bifundamentals to $k\tau_k$.

The adjoint one-loop contribution includes the diagonal components:
\begin{equation}\label{eq:determinants}
\prod_{i,j=1}^N\Gamma_h(2\tau_k+x_i-x_j)
=\Gamma_h(2\tau_k)^N
\prod_{i<j}\Gamma_h\bigl(2\tau_k\pm(x_i-x_j)\bigr).
\end{equation}
The vector multiplet determinant and the Weyl-group factor are included in the measure
\begin{equation}\label{eq:measure}
d\mu_N(u)
=
\frac{1}{N!}
\prod_{i=1}^N\frac{du_i}{\sqrt{-\omega_1\omega_2}}
\prod_{i<j}
\frac{1}{\Gamma_h\bigl(\pm(u_i-u_j)\bigr)}.
\end{equation}
Our shorthand for products of hyperbolic gamma functions is
\begin{equation}\label{eq:gammanotation}
\Gamma_h(a,b)=\Gamma_h(a)\Gamma_h(b),
\qquad
\Gamma_h(a\pm b)=\Gamma_h(a+b)\Gamma_h(a-b).
\end{equation}
We suppress the common factor $1/(\omega_1\omega_2)$ in FI and background contact phases unless displayed explicitly. The hyperbolic gamma-function arguments are not rescaled.

\subsection{Properties of $\Gamma_h$}

The hyperbolic gamma function satisfies the reflection formula
\begin{equation}\label{eq:mass}
\Gamma_h(x)\Gamma_h(2\omega-x)=1.
\end{equation}
The contributions of conjugate fields whose masses sum
to $2\omega$ therefore cancel.
We also use $\Gamma_h(\omega)=1$ in the normalization
of~\cite{vandeBult:2007}. An adjoint of mass $\omega$
then has unit one-loop determinant.

The hyperbolic gamma function has a simple pole at the origin,
with residue
\begin{equation}\label{eq:residueapp}
R_h:=\mathop{\rm Res}_{z=0}\Gamma_h(z)
=-\frac{\sqrt{-\omega_1\omega_2}}{2\pi i}.
\end{equation}
The measure~\eqref{eq:measure} gives unit coefficient
to each contour residue at a factor $\Gamma_h(\alpha-u)$.

The pole at the origin is accompanied by a simple zero
at $z=2\omega$. The reflection formula gives
\begin{equation}\label{eq:zeroat2omega}
\Gamma_h(2\omega+\varepsilon)\Gamma_h(-\varepsilon)=1.
\end{equation}

The large-real-mass asymptotics are
\begin{equation}\label{eq:asymptotics}
\Gamma_h(z)\sim
\zeta^{-\operatorname{sgn}(\operatorname{Re}z)}
\exp\!\left[
\operatorname{sgn}(\operatorname{Re}z)
\frac{i\pi}{2\omega_1\omega_2}(z-\omega)^2
\right],
\qquad |\operatorname{Re}z|\to\infty,
\end{equation}
where $\zeta$ is a phase depending only on
$\omega_1,\omega_2$.

\subsection{Higgsing residues}

The Higgsing residues arise when zeros in the meson contributions are compensated by poles of the gauge integral. The bifundamentals supply $N_2$ additional flavor pairs to the first node. We regulate their mass parameters as
\begin{equation}\label{eq:pinchregulator}
\mu_{f_1+a}=k\tau_k+y_a+\frac{\varepsilon_a}{2},
\qquad
\nu_{f_1+a}=k\tau_k-y_a+\frac{\varepsilon_a}{2},
\qquad a=1,\ldots,N_2.
\end{equation}
The integration variables $y_a$ of the second node are held fixed as $\varepsilon_a\to0$.
The reflection formula~\eqref{eq:zeroat2omega} cancels each meson zero against the corresponding pole.

\section{The $k=3$ derivation step by step}\label{app:B1}

In this appendix we present the $k=3$ deconfinement
sequence of section~\ref{sec:k3} and derive the local
confining identity used in section~\ref{sec:k3problem}.
We take $N_1=3q_1+1$ and $N_2=3q_2+2$.

In loop (b), we deconfine the adjoint of $\UU(N_b)$, where $N_b=14f_1+20f_2-2q_1-9q_2-7$. Writing $N_b=3q_b+\ell_b$, with $q_b=\lfloor N_b/3\rfloor$ and $0\leq\ell_b<3$, equation~\eqref{eq:tail} gives the two internal tail ranks $q_b$ and $2q_b+\max(\ell_b-1,0)$. The figures illustrate $\ell_b=2$, for which the tail consists of $\UU(q_b)$ and $\UU(2q_b+1)$. The same deconfinement identity determines the tail ranks and FI parameters for $\ell_b=0,1$.
The singlet contributions follow the colour conventions
of section~\ref{sec:tools}.
The Aharony deconfinements at steps (12) and (22) introduce the free FI parameters
$\gamma_1$ and $\gamma_2$, respectively, with the flip mass parameters
given in~\eqref{eq:adeconfflips}. The tables follow both parameters
until their dependence cancels at step (33).

The adjoints of mass $2\tau_k$ at steps (14), (20), (24)
and (30) pair with mesons of mass $6\tau_k$ at steps
(15), (21), (25) and (31), respectively, and are integrated
out. Their contributions cancel by the reflection
formula~\eqref{eq:mass}.

\subsection{The thirty-five steps}\label{sec:k3steps}

\begin{center}\begin{minipage}[t]{0.49\textwidth}\centering
\adjustbox{max width=\linewidth,max height=4.2cm}{\begin{tikzpicture}[x=1cm,y=1cm,every node/.style={font=\scriptsize}]

\draw[thick] (0.00,-0.00)--(2.03,0.00);
\draw[thick] (6.10,-0.00)--(4.06,0.00);
\draw[thick] (2.03,0.00)--(4.06,0.00);
\draw[thick,fill=white] (2.03,0.31) circle (0.15);
\node[circle,draw,thick,fill=red!70,minimum size=13pt,inner sep=0pt] at (2.03,0.00) {};
\node[anchor=south,inner sep=1pt,font=\LARGE] at (2.03,-0.80) {$a$};
\draw[thick,fill=white] (4.06,0.31) circle (0.15);
\node[circle,draw,thick,fill=white,minimum size=13pt,inner sep=0pt] at (4.06,0.00) {};
\node[anchor=south,inner sep=1pt,font=\LARGE] at (4.06,-0.80) {$b$};
\node[draw,thick,fill=white,inner sep=2pt,font=\Large] at (0.00,-0.00) {$f_1$};
\node[draw,thick,fill=white,inner sep=2pt,font=\Large] at (6.10,-0.00) {$f_2$};

\end{tikzpicture}}\\[2pt]{\small (0) electric theory}\\[1pt]{\scriptsize\begin{tabular}[t]{@{}r@{: }l@{}}
$a$ & $\UU(3q_1+1)_{\eta_1}$\\
$b$ & $\UU(3q_2+2)_{\eta_2}$\\
\end{tabular}}\end{minipage}\end{center}

\subsection{Phase 0: deconfinement of $X_1$ and successive Aharony dualities}

We deconfine $X_1$ into a $C_3$ tail and apply Aharony
duality in the order shown below. At step (7), one node
has reached the magnetic rank $\Nt_1$.
The singlets generated in these steps form the monopole tower of the first electric node and the mixed-flux tower.

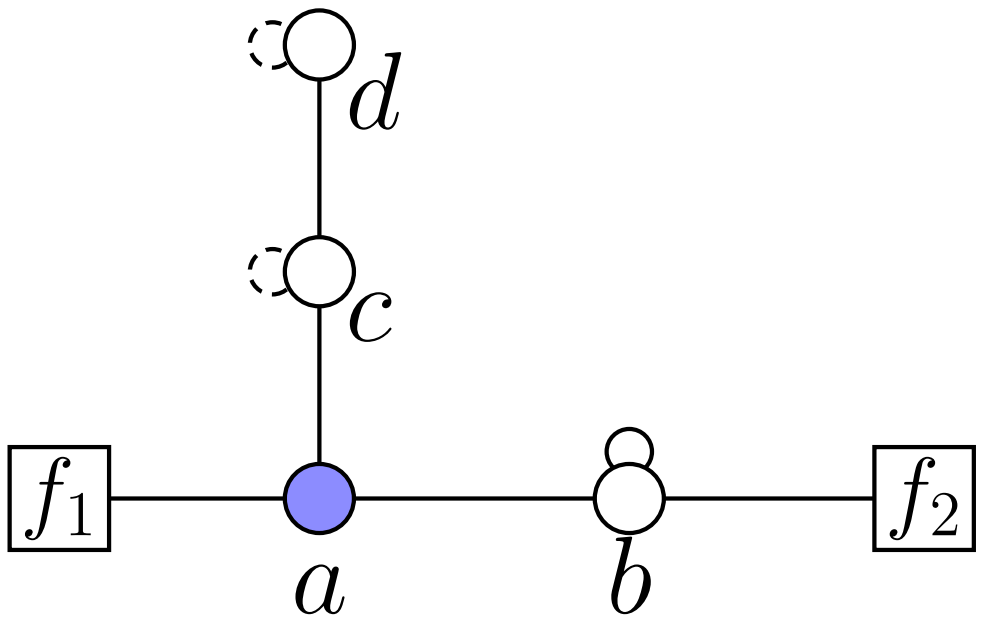
\begin{center}\begin{minipage}[t]{0.49\textwidth}\centering
\adjustbox{max width=\linewidth,max height=4.2cm}{\begin{tikzpicture}[x=1cm,y=1cm,every node/.style={font=\scriptsize}]

\draw[thick] (0.00,0.00)--(1.72,0);
\draw[thick] (5.72,0.00)--(3.77,0);
\draw[thick] (1.72,0)--(3.77,0);
\draw[thick] (1.72,0)--(1.72,1.5);
\draw[thick] (1.72,1.5)--(1.72,3);
\node[circle,draw,thick,fill=blue!45,minimum size=13pt,inner sep=0pt] at (1.72,0) {};
\node[anchor=south,inner sep=1pt,font=\LARGE] at (1.72,-0.80) {$a$};
\draw[thick,fill=white] (3.77,0.31) circle (0.15);
\node[circle,draw,thick,fill=white,minimum size=13pt,inner sep=0pt] at (3.77,0) {};
\node[anchor=south,inner sep=1pt,font=\LARGE] at (3.77,-0.80) {$b$};
\draw[thick,densely dashed,fill=white] (1.72-0.31,1.5) circle (0.15);
\node[circle,draw,thick,fill=white,minimum size=13pt,inner sep=0pt] at (1.72,1.5) {};
\node[anchor=west,inner sep=1pt,font=\LARGE] at (1.85,1.2) {$c$};
\draw[thick,densely dashed,fill=white] (1.72-0.31,3) circle (0.15);
\node[circle,draw,thick,fill=white,minimum size=13pt,inner sep=0pt] at (1.72,3) {};
\node[anchor=west,inner sep=1pt,font=\LARGE] at (1.85,2.7) {$d$};
\node[draw,thick,fill=white,inner sep=2pt,font=\Large] at (0.00,0.00) {$f_1$};
\node[draw,thick,fill=white,inner sep=2pt,font=\Large] at (5.72,0.00) {$f_2$};

\end{tikzpicture}}\\[2pt]{\small (1) deconfinement of the adjoint of $a$}\\[1pt]{\scriptsize\begin{tabular}[t]{@{}r@{: }l@{}}
$a$ & $\UU(3q_1+1)_{\eta_1}$\\
$b$ & $\UU(3q_2+2)_{\eta_2}$\\
$c$ & $\UU(2q_1)_{-2\tau_k}$\\
$d$ & $\UU(q_1)_{4\tau_k}$\\
\end{tabular}}\end{minipage}
\hfill\begin{minipage}[t]{0.49\textwidth}\centering
\adjustbox{max width=\linewidth,max height=4.2cm}
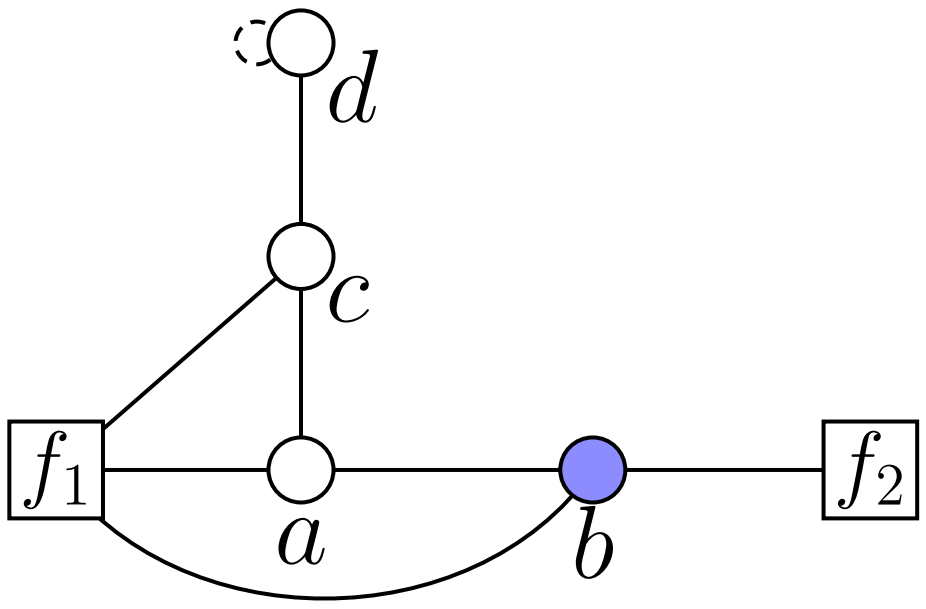
{\begin{tikzpicture}[x=1cm,y=1cm,every node/.style={font=\scriptsize}]

\draw[thick] (0.00,0.00)--(1.72,0);
\draw[thick] (5.72,0.00)--(3.77,0);
\draw[thick] (1.72,0)--(3.77,0);
\draw[thick] (1.72,0)--(1.72,1.5);
\draw[thick] (0,0)--(1.72,1.5);
\draw[thick] (1.72,3)--(1.72,1.5);

\draw[thick] (0,0) to[out=-55,in=-125] (3.77,0);
\node[circle,draw,thick,fill=white,minimum size=13pt,inner sep=0pt] at (1.72,0) {};
\node[anchor=south,inner sep=1pt,font=\LARGE] at (1.72,-0.70) {$a$};
\node[circle,draw,thick,fill=blue!45,minimum size=13pt,inner sep=0pt] at (3.77,0) {};
\node[anchor=south,inner sep=1pt,font=\LARGE] at (3.77,-0.80) {$b$};
\node[circle,draw,thick,fill=white,minimum size=13pt,inner sep=0pt] at (1.72,1.5) {};
\node[anchor=west,inner sep=1pt,font=\LARGE] at (1.85,1.2) {$c$};
\draw[thick,densely dashed,fill=white] (1.72-0.31,3) circle (0.15);
\node[circle,draw,thick,fill=white,minimum size=13pt,inner sep=0pt] at (1.72,3) {};
\node[anchor=west,inner sep=1pt,font=\LARGE] at (1.85,2.7) {$d$};
\node[draw,thick,fill=white,inner sep=2pt,font=\Large] at (0.00,0.00) {$f_1$};
\node[draw,thick,fill=white,inner sep=2pt,font=\Large] at (5.72,0.00) {$f_2$};

\end{tikzpicture}}\\[2pt]{\small (2) Aharony on $a$}\\[1pt]{\scriptsize\begin{tabular}[t]{@{}r@{: }l@{}}
$a$ & $\UU(f_1-q_1+3q_2+1)_{-\eta_1}$\\
$b$ & $\UU(3q_2+2)_{\eta_1+\eta_2}$\\
$c$ & $\UU(2q_1)_{-2\tau_k+\eta_1}$\\
$d$ & $\UU(q_1)_{4\tau_k}$\\
\end{tabular}}\end{minipage}\end{center}

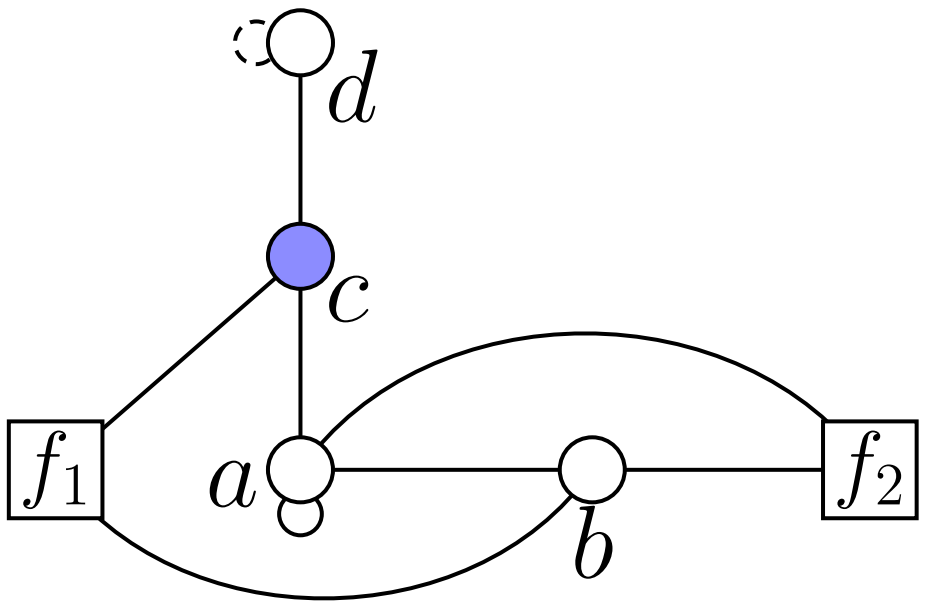
\begin{center}\begin{minipage}[t]{0.49\textwidth}\centering
\adjustbox{max width=\linewidth,max height=4.2cm}{\begin{tikzpicture}[x=1cm,y=1cm,every node/.style={font=\scriptsize}]

\draw[thick] (5.72,0.00)--(3.77,0);
\draw[thick] (1.72,0)--(3.77,0);
\draw[thick] (1.72,0)--(1.72,1.5);
\draw[thick] (0,0)--(1.72,1.5);
\draw[thick] (1.72,3)--(1.72,1.5);
\draw[thick] (0,0) to[out=-55,in=-125] (3.77,0);
\draw[thick] (1.72,0) to[out=55,in=125] (5.72,0);

\draw[thick,fill=white] (1.72,-0.31) circle (0.15);
\node[circle,draw,thick,fill=white,minimum size=13pt,inner sep=0pt] at (1.72,0) {};
\node[anchor=east,inner sep=1pt,font=\LARGE] at (1.47,-0.1) {$a$};
\node[circle,draw,thick,fill=white,minimum size=13pt,inner sep=0pt] at (3.77,0) {};
\node[anchor=south,inner sep=1pt,font=\LARGE] at (3.77,-0.80) {$b$};
\node[circle,draw,thick,fill=blue!45,minimum size=13pt,inner sep=0pt] at (1.72,1.5) {};
\node[anchor=west,inner sep=1pt,font=\LARGE] at (1.85,1.2) {$c$};
\draw[thick,densely dashed,fill=white] (1.72-0.31,3) circle (0.15);
\node[circle,draw,thick,fill=white,minimum size=13pt,inner sep=0pt] at (1.72,3) {};
\node[anchor=west,inner sep=1pt,font=\LARGE] at (1.85,2.7) {$d$};
\node[draw,thick,fill=white,inner sep=2pt,font=\Large] at (0.00,0.00) {$f_1$};
\node[draw,thick,fill=white,inner sep=2pt,font=\Large] at (5.72,0.00) {$f_2$};

\end{tikzpicture}}\\[2pt]{\small (3) Aharony on $b$}\\[1pt]{\scriptsize\begin{tabular}[t]{@{}r@{: }l@{}}
$a$ & $\UU(f_1-q_1+3q_2+1)_{\eta_2}$\\
$b$ & $\UU(2f_1+f_2-q_1-1)_{-\eta_1-\eta_2}$\\
$c$ & $\UU(2q_1)_{-2\tau_k+\eta_1}$\\
$d$ & $\UU(q_1)_{4\tau_k}$\\
\end{tabular}}\end{minipage}
\hfill\begin{minipage}[t]{0.49\textwidth}\centering
\adjustbox{max width=\linewidth,max height=4.2cm}
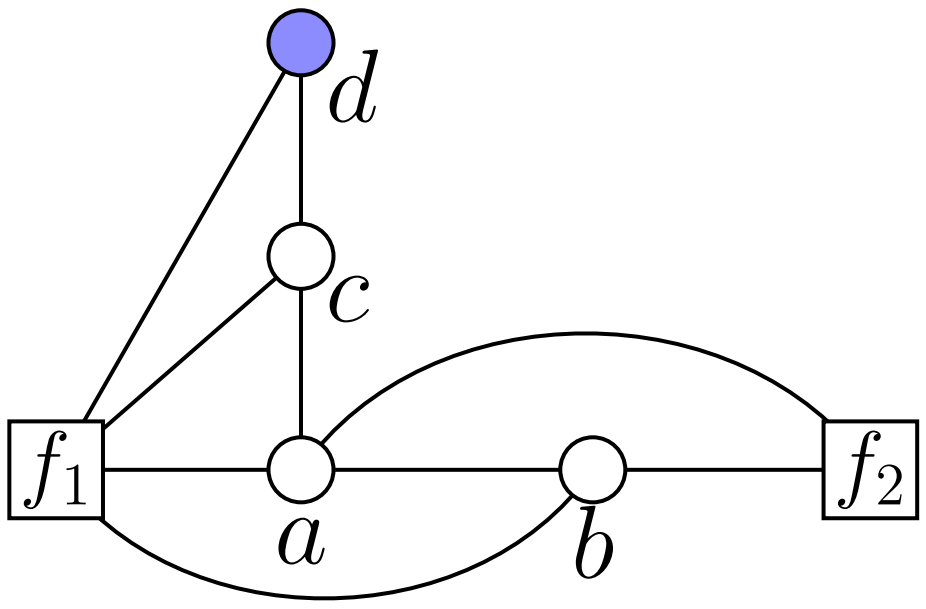
{\begin{tikzpicture}[x=1cm,y=1cm,every node/.style={font=\scriptsize}]

\draw[thick] (0.00,0.00)--(1.72,0);
\draw[thick] (5.72,0.00)--(3.77,0);
\draw[thick] (1.72,0)--(3.77,0);
\draw[thick] (1.72,0)--(1.72,3);
\draw[thick] (0,0)--(1.72,3);
\draw[thick] (0,0)--(1.72,1.5);
\draw[thick] (0,0) to[out=-55,in=-125] (3.77,0);
\draw[thick] (1.72,0) to[out=55,in=125] (5.72,0);

\node[circle,draw,thick,fill=white,minimum size=13pt,inner sep=0pt] at (1.72,0) {};
\node[anchor=south,inner sep=1pt,font=\LARGE] at (1.72,-0.70) {$a$};
\node[circle,draw,thick,fill=white,minimum size=13pt,inner sep=0pt] at (3.77,0) {};
\node[anchor=south,inner sep=1pt,font=\LARGE] at (3.77,-0.80) {$b$};
\node[circle,draw,thick,fill=white,minimum size=13pt,inner sep=0pt] at (1.72,1.5) {};
\node[anchor=west,inner sep=1pt,font=\LARGE] at (1.85,1.2) {$c$};
\node[circle,draw,thick,fill=blue!45,minimum size=13pt,inner sep=0pt] at (1.72,3) {};
\node[anchor=west,inner sep=1pt,font=\LARGE] at (1.85,2.7) {$d$};
\node[draw,thick,fill=white,inner sep=2pt,font=\Large] at (0.00,0.00) {$f_1$};
\node[draw,thick,fill=white,inner sep=2pt,font=\Large] at (5.72,0.00) {$f_2$};

\end{tikzpicture}}\\[2pt]{\small (4) Aharony on $c$}\\[1pt]{\scriptsize\begin{tabular}[t]{@{}r@{: }l@{}}
$a$ & $\UU(f_1-q_1+3q_2+1)_{-2\tau_k+\eta_1+\eta_2}$\\
$b$ & $\UU(2f_1+f_2-q_1-1)_{-\eta_1-\eta_2}$\\
$c$ & $\UU(2f_1-2q_1+3q_2+1)_{2\tau_k-\eta_1}$\\
$d$ & $\UU(q_1)_{2\tau_k+\eta_1}$\\
\end{tabular}}\end{minipage}\end{center}

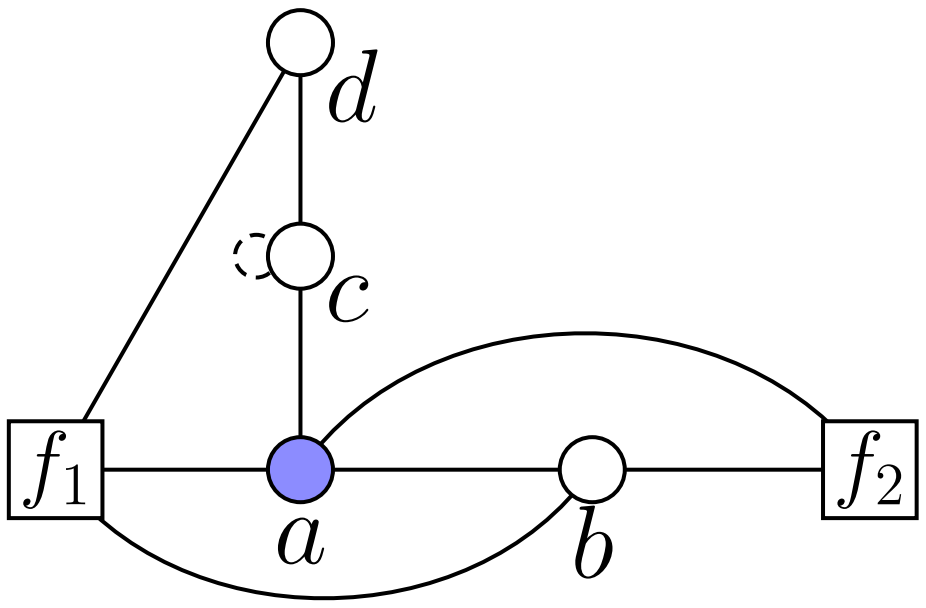
\begin{center}\begin{minipage}[t]{0.49\textwidth}\centering
\adjustbox{max width=\linewidth,max height=4.2cm}{\begin{tikzpicture}[x=1cm,y=1cm,every node/.style={font=\scriptsize}]

\draw[thick] (0.00,0.00)--(1.72,0);
\draw[thick] (5.72,0.00)--(3.77,0);
\draw[thick] (1.72,0)--(3.77,0);
\draw[thick] (1.72,0)--(1.72,3);
\draw[thick] (0,0)--(1.72,3);
\draw[thick] (0,0) to[out=-55,in=-125] (3.77,0);
\draw[thick] (1.72,0) to[out=55,in=125] (5.72,0);

\node[circle,draw,thick,fill=blue!45,minimum size=13pt,inner sep=0pt] at (1.72,0) {};
\node[anchor=south,inner sep=1pt,font=\LARGE] at (1.72,-0.70) {$a$};
\node[circle,draw,thick,fill=white,minimum size=13pt,inner sep=0pt] at (3.77,0) {};
\node[anchor=south,inner sep=1pt,font=\LARGE] at (3.77,-0.80) {$b$};
\draw[thick,densely dashed,fill=white] (1.72-0.31,1.5) circle (0.15);
\node[circle,draw,thick,fill=white,minimum size=13pt,inner sep=0pt] at (1.72,1.5) {};
\node[anchor=west,inner sep=1pt,font=\LARGE] at (1.85,1.2) {$c$};
\node[circle,draw,thick,fill=white,minimum size=13pt,inner sep=0pt] at (1.72,3) {};
\node[anchor=west,inner sep=1pt,font=\LARGE] at (1.85,2.7) {$d$};
\node[draw,thick,fill=white,inner sep=2pt,font=\Large] at (0.00,0.00) {$f_1$};
\node[draw,thick,fill=white,inner sep=2pt,font=\Large] at (5.72,0.00) {$f_2$};

\end{tikzpicture}}\\[2pt]{\small (5) Aharony on $d$}\\[1pt]{\scriptsize\begin{tabular}[t]{@{}r@{: }l@{}}
$a$ & $\UU(f_1-q_1+3q_2+1)_{-2\tau_k+\eta_1+\eta_2}$\\
$b$ & $\UU(2f_1+f_2-q_1-1)_{-\eta_1-\eta_2}$\\
$c$ & $\UU(2f_1-2q_1+3q_2+1)_{4\tau_k}$\\
$d$ & $\UU(3f_1-3q_1+3q_2+1)_{-2\tau_k-\eta_1}$\\
\end{tabular}}\end{minipage}
\hfill\begin{minipage}[t]{0.49\textwidth}\centering
\adjustbox{max width=\linewidth,max height=4.2cm}
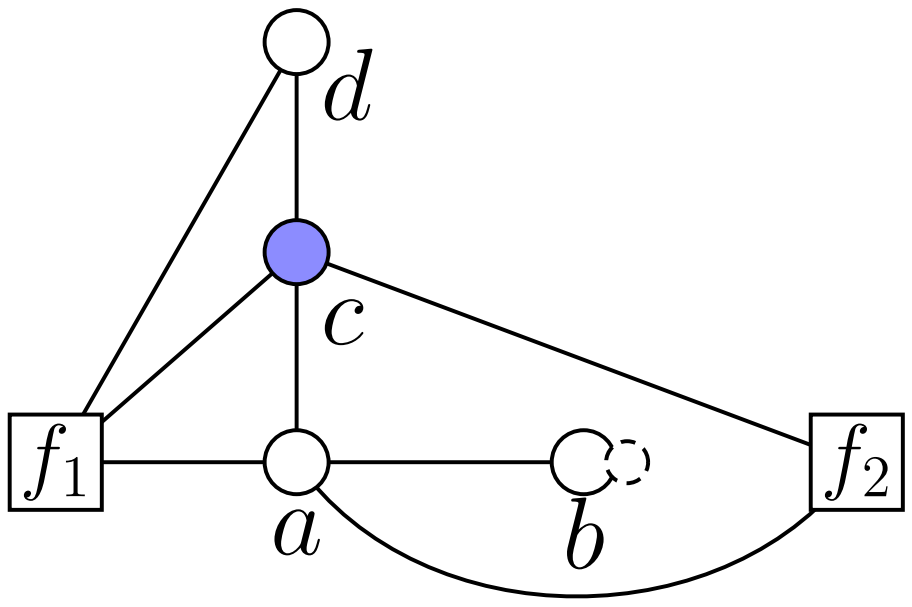
{\begin{tikzpicture}[x=1cm,y=1cm,every node/.style={font=\scriptsize}]

\draw[thick] (0.00,0.00)--(1.72,0);
\draw[thick] (0.00,0.00)--(1.72,1.5);
\draw[thick] (5.72,0.00)--(1.72,1.5);
\draw[thick] (1.72,0)--(3.77,0);
\draw[thick] (1.72,0)--(1.72,3);
\draw[thick] (0,0)--(1.72,3);
\draw[thick] (1.72,0) to[out=-55,in=-125] (5.72,0);

\node[circle,draw,thick,fill=white,minimum size=13pt,inner sep=0pt] at (1.72,0) {};
\node[anchor=south,inner sep=1pt,font=\LARGE] at (1.72,-0.70) {$a$};
\node[circle,draw,thick,fill=white,minimum size=13pt,inner sep=0pt] at (3.77,0) {};
\node[anchor=south,inner sep=1pt,font=\LARGE] at (3.77,-0.80) {$b$};
\draw[thick,densely dashed,fill=white] (3.77+0.31,0) circle (0.15);
\node[circle,draw,thick,fill=blue!45,minimum size=13pt,inner sep=0pt] at (1.72,1.5) {};
\node[anchor=west,inner sep=1pt,font=\LARGE] at (1.85,1.) {$c$};
\node[circle,draw,thick,fill=white,minimum size=13pt,inner sep=0pt] at (1.72,3) {};
\node[anchor=west,inner sep=1pt,font=\LARGE] at (1.85,2.7) {$d$};
\node[draw,thick,fill=white,inner sep=2pt,font=\Large] at (0.00,0.00) {$f_1$};
\node[draw,thick,fill=white,inner sep=2pt,font=\Large] at (5.72,0.00) {$f_2$};

\end{tikzpicture}}\\[2pt]{\small (6) Aharony on $a$}\\[1pt]{\scriptsize\begin{tabular}[t]{@{}r@{: }l@{}}
$a$ & $\UU(4f_1+2f_2-2q_1-1)_{2\tau_k-\eta_1-\eta_2}$\\
$b$ & $\UU(2f_1+f_2-q_1-1)_{-2\tau_k}$\\
$c$ & $\UU(2f_1-2q_1+3q_2+1)_{2\tau_k+\eta_1+\eta_2}$\\
$d$ & $\UU(3f_1-3q_1+3q_2+1)_{-2\tau_k-\eta_1}$\\
\end{tabular}}\end{minipage}\end{center}

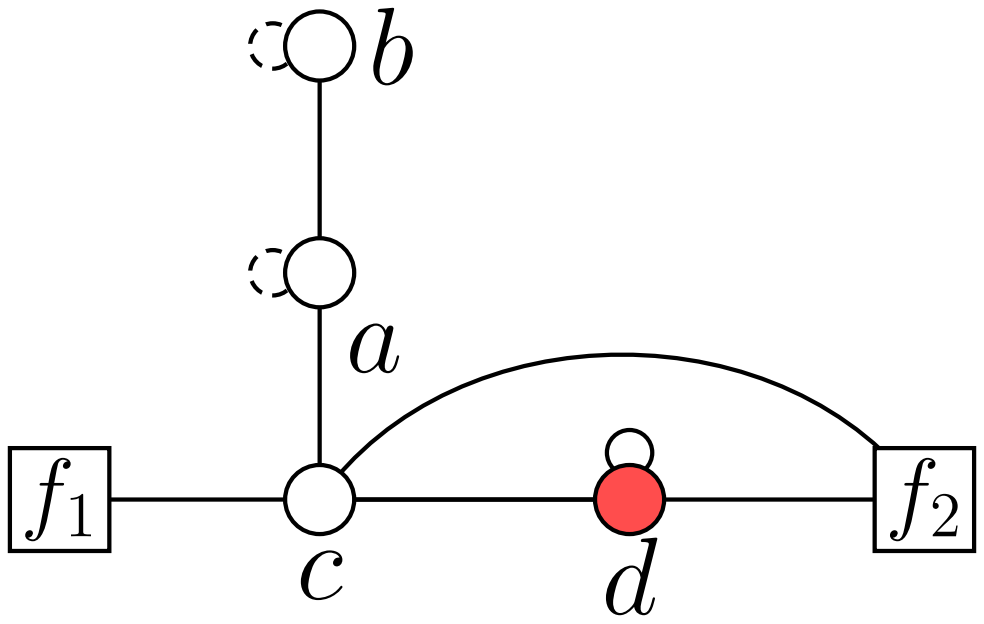
\begin{center}\begin{minipage}[t]{0.49\textwidth}\centering
\adjustbox{max width=\linewidth,max height=4.2cm}{\begin{tikzpicture}[x=1cm,y=1cm,every node/.style={font=\scriptsize}]

\draw[thick] (1.72,0)--(3.77,0);
\draw[thick] (1.72,0)--(1.72,3);
\draw[thick] (5.72,0)--(0,0);
\draw[thick] (1.72,0) to[out=55,in=125] (5.72,0);

\draw[thick,densely dashed,fill=white] (1.72-0.31,1.5) circle (0.15);
\node[circle,draw,thick,fill=white,minimum size=13pt,inner sep=0pt] at (1.72,1.5) {};
\node[anchor=west,inner sep=1pt,font=\LARGE] at (1.85,1.) {$a$};
\draw[thick,densely dashed,fill=white] (1.72-0.31,3) circle (0.15);
\node[circle,draw,thick,fill=white,minimum size=13pt,inner sep=0pt] at (1.72,3) {};
\node[anchor=west,inner sep=1pt,font=\LARGE] at (2.,3) {$b$};
\node[circle,draw,thick,fill=white,minimum size=13pt,inner sep=0pt] at (1.72,0) {};
\node[anchor=south,inner sep=1pt,font=\LARGE] at (1.72,-0.70) {$c$};
\draw[thick,fill=white] (3.77,+0.31) circle (0.15);
\node[circle,draw,thick,fill=red!70,minimum size=13pt,inner sep=0pt] at (3.77,0) {};
\node[anchor=south,inner sep=1pt,font=\LARGE] at (3.77,-0.80) {$d$};
\node[draw,thick,fill=white,inner sep=2pt,font=\Large] at (0.00,0.00) {$f_1$};
\node[draw,thick,fill=white,inner sep=2pt,font=\Large] at (5.72,0.00) {$f_2$};

\end{tikzpicture}}\\[2pt]{\small (7) Aharony on $c$}\\[1pt]{\scriptsize\begin{tabular}[t]{@{}r@{: }l@{}}
$a$ & $\UU(4f_1+2f_2-2q_1-1)_{4\tau_k}$\\
$b$ & $\UU(2f_1+f_2-q_1-1)_{-2\tau_k}$\\
$c$ & $\UU(6f_1+3f_2-3q_1-1)_{-2\tau_k-\eta_1-\eta_2}$\\
$d$ & $\UU(3f_1-3q_1+3q_2+1)_{\eta_2}$\\
\end{tabular}}\end{minipage}\end{center}

\paragraph{Singlet contributions.}
Steps (2), (4) and (5) produce the monopole tower of the first electric node, while steps (3), (6) and (7) produce the mixed-flux tower.
The factor $\Gamma_h(2\tau_k)$ at step (1) restores
the contribution of $\mathrm{Tr}\,X_1$ in the
deconfinement identity~\eqref{eq:deconfsinglets}.
{\footnotesize\begin{itemize}\itemsep0pt\parskip0pt
\item[(1)] $\Gamma_h\big(2\tau_k\big)$
\item[(2)] \textcolor{survivingsinglet}{$\Gamma_h\big(f_1\omega-\mathcal M_1+(-6q_1+3q_2+2)\tau_k\pm \tfrac{1}{2}\eta_1\big)$}
\item[(3)] \textcolor{survivingsinglet}{$\Gamma_h\big(f_1\omega+f_2\omega-\mathcal M_1-\mathcal M_2+(-3q_1-3q_2-1)\tau_k\pm (\tfrac{1}{2}\eta_1+\tfrac{1}{2}\eta_2)\big)$}
\item[(4)] \textcolor{survivingsinglet}{$\Gamma_h\big(f_1\omega-\mathcal M_1+(-6q_1+3q_2+5)\tau_k\pm (-\tau_k+\tfrac{1}{2}\eta_1)\big)$}
\item[(5)] \textcolor{survivingsinglet}{$\Gamma_h\big(f_1\omega-\mathcal M_1+(-6q_1+3q_2+5)\tau_k\pm (\tau_k+\tfrac{1}{2}\eta_1)\big)$}
\item[(6)] \textcolor{survivingsinglet}{$\Gamma_h\big(f_1\omega+f_2\omega-\mathcal M_1-\mathcal M_2+(-3q_1-3q_2+2)\tau_k\pm (-\tau_k+\tfrac{1}{2}\eta_1+\tfrac{1}{2}\eta_2)\big)$}
\item[(7)] \textcolor{survivingsinglet}{$\Gamma_h\big(f_1\omega+f_2\omega-\mathcal M_1-\mathcal M_2+(-3q_1-3q_2+2)\tau_k\pm (\tau_k+\tfrac{1}{2}\eta_1+\tfrac{1}{2}\eta_2)\big)$}
\end{itemize}}

\subsection{Loop (a)}

We deconfine the adjoint generated on node $d$ at step (7) and apply the basic moves in the order shown below.
The sequence produces a node of rank $\Nt_2$ at step (11).
The singlets generated at steps (9), (10) and (11) form the monopole tower of the second electric node.

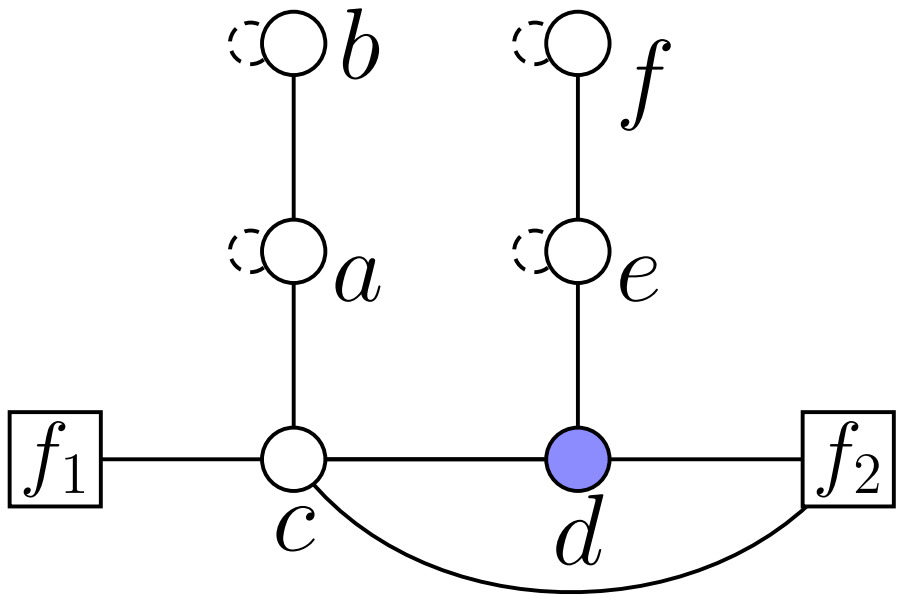
\begin{center}\begin{minipage}[t]{0.49\textwidth}\centering
\adjustbox{max width=\linewidth,max height=4.2cm}{
}\\[2pt]{\small (8) deconfinement of the adjoint of $d$}\\[1pt]{\scriptsize\begin{tabular}[t]{@{}r@{: }l@{}}
$a$ & $\UU(4f_1+2f_2-2q_1-1)_{4\tau_k}$\\
$b$ & $\UU(2f_1+f_2-q_1-1)_{-2\tau_k}$\\
$c$ & $\UU(6f_1+3f_2-3q_1-1)_{-2\tau_k-\eta_1-\eta_2}$\\
$d$ & $\UU(3f_1-3q_1+3q_2+1)_{\eta_2}$\\
$e$ & $\UU(2f_1-2q_1+2q_2)_{-2\tau_k}$\\
$f$ & $\UU(f_1-q_1+q_2)_{4\tau_k}$\\
\end{tabular}}\\[2pt]{\small (9) Aharony on $d$}\\[1pt]{\scriptsize\begin{tabular}[t]{@{}r@{: }l@{}}
$a$ & $\UU(4f_1+2f_2-2q_1-1)_{4\tau_k}$\\
$b$ & $\UU(2f_1+f_2-q_1-1)_{-2\tau_k}$\\
$c$ & $\UU(6f_1+3f_2-3q_1-1)_{-2\tau_k-\eta_1}$\\
$d$ & $\UU(5f_1+4f_2-2q_1-q_2-2)_{-\eta_2}$\\
$e$ & $\UU(2f_1-2q_1+2q_2)_{-2\tau_k+\eta_2}$\\
$f$ & $\UU(f_1-q_1+q_2)_{4\tau_k}$\\
\end{tabular}}\\[2pt]{\small (10) Aharony on $e$}\\[1pt]{\scriptsize\begin{tabular}[t]{@{}r@{: }l@{}}
$a$ & $\UU(4f_1+2f_2-2q_1-1)_{4\tau_k}$\\
$b$ & $\UU(2f_1+f_2-q_1-1)_{-2\tau_k}$\\
$c$ & $\UU(6f_1+3f_2-3q_1-1)_{-2\tau_k-\eta_1}$\\
$d$ & $\UU(5f_1+4f_2-2q_1-q_2-2)_{-2\tau_k}$\\
$e$ & $\UU(4f_1+5f_2-q_1-2q_2-2)_{2\tau_k-\eta_2}$\\
$f$ & $\UU(f_1-q_1+q_2)_{2\tau_k+\eta_2}$\\
\end{tabular}}\\[2pt]{\small (11) Aharony on $f$}\\[1pt]{\scriptsize\begin{tabular}[t]{@{}r@{: }l@{}}
$a$ & $\UU(4f_1+2f_2-2q_1-1)_{4\tau_k}$\\
$b$ & $\UU(2f_1+f_2-q_1-1)_{-2\tau_k}$\\
$c$ & $\UU(6f_1+3f_2-3q_1-1)_{-2\tau_k-\eta_1}$\\
$d$ & $\UU(5f_1+4f_2-2q_1-q_2-2)_{-2\tau_k}$\\
$e$ & $\UU(4f_1+5f_2-q_1-2q_2-2)_{4\tau_k}$\\
$f$ & $\UU(3f_1+6f_2-3q_2-2)_{-2\tau_k-\eta_2}$\\
\end{tabular}%
}\\[2pt]{\small (12) Aharony deconfinement on $e$}\\[1pt]{\scriptsize\begin{tabular}[t]{@{}r@{: }l@{}}
$a$ & $\UU(4f_1+2f_2-2q_1-1)_{4\tau_k}$\\
$b$ & $\UU(2f_1+f_2-q_1-1)_{-2\tau_k}$\\
$c$ & $\UU(6f_1+3f_2-3q_1-1)_{-2\tau_k-\eta_1}$\\
$d$ & $\UU(5f_1+4f_2-2q_1-q_2-2)_{-2\tau_k}$\\
$e$ & $\UU(4f_1+5f_2-q_1-2q_2-2)_{4\tau_k-\gamma_1}$\\
$f$ & $\UU(3f_1+6f_2-3q_2-2)_{-2\tau_k-\eta_2}$\\
$g$ & $\UU(4f_1+5f_2-q_1-2q_2-2)_{\gamma_1}$\\
\end{tabular}}\\[2pt]{\small (13) Aharony on $e$}\\[1pt]{\scriptsize\begin{tabular}[t]{@{}r@{: }l@{}}
$a$ & $\UU(4f_1+2f_2-2q_1-1)_{4\tau_k}$\\
$b$ & $\UU(2f_1+f_2-q_1-1)_{-2\tau_k}$\\
$c$ & $\UU(6f_1+3f_2-3q_1-1)_{-2\tau_k-\eta_1}$\\
$d$ & $\UU(5f_1+4f_2-2q_1-q_2-2)_{2\tau_k-\gamma_1}$\\
$e$ & $\UU(8f_1+10f_2-2q_1-4q_2-4)_{-4\tau_k+\gamma_1}$\\
$f$ & $\UU(3f_1+6f_2-3q_2-2)_{2\tau_k-\eta_2-\gamma_1}$\\
$g$ & $\UU(4f_1+5f_2-q_1-2q_2-2)_{4\tau_k}$\\
\end{tabular}}\\[2pt]{\small (14) Aharony on $d$}\\[1pt]{\scriptsize\begin{tabular}[t]{@{}r@{: }l@{}}
$a$ & $\UU(4f_1+2f_2-2q_1-1)_{4\tau_k}$\\
$b$ & $\UU(2f_1+f_2-q_1-1)_{-2\tau_k}$\\
$c$ & $\UU(6f_1+3f_2-3q_1-1)_{-\eta_1-\gamma_1}$\\
$d$ & $\UU(12f_1+15f_2-3q_1-6q_2-5)_{-2\tau_k+\gamma_1}$\\
$e$ & $\UU(8f_1+10f_2-2q_1-4q_2-4)_{-2\tau_k}$\\
$f$ & $\UU(3f_1+6f_2-3q_2-2)_{4\tau_k-\eta_2-2\gamma_1}$\\
$g$ & $\UU(4f_1+5f_2-q_1-2q_2-2)_{4\tau_k}$\\
\end{tabular}}\\[2pt]{\small (15) Aharony on $c$}\\[1pt]{\scriptsize\begin{tabular}[t]{@{}r@{: }l@{}}
$a$ & $\UU(4f_1+2f_2-2q_1-1)_{4\tau_k-\eta_1-\gamma_1}$\\
$b$ & $\UU(2f_1+f_2-q_1-1)_{-2\tau_k}$\\
$c$ & $\UU(14f_1+20f_2-2q_1-9q_2-7)_{\eta_1+\gamma_1}$\\
$d$ & $\UU(12f_1+15f_2-3q_1-6q_2-5)_{-2\tau_k-\eta_1}$\\
$e$ & $\UU(8f_1+10f_2-2q_1-4q_2-4)_{-2\tau_k}$\\
$f$ & $\UU(3f_1+6f_2-3q_2-2)_{4\tau_k-\eta_1-\eta_2-3\gamma_1}$\\
$g$ & $\UU(4f_1+5f_2-q_1-2q_2-2)_{4\tau_k}$\\
\end{tabular}}\\[2pt]{\small (16) confinement on $d$}\\[1pt]{\scriptsize\begin{tabular}[t]{@{}r@{: }l@{}}
$a$ & $\UU(4f_1+2f_2-2q_1-1)_{4\tau_k-\eta_1-\gamma_1}$\\
$b$ & $\UU(2f_1+f_2-q_1-1)_{-2\tau_k}$\\
$c$ & $\UU(14f_1+20f_2-2q_1-9q_2-7)_{\eta_1+\gamma_1}$\\
$d$ & $\UU(12f_1+15f_2-3q_1-6q_2-5)_{-2\tau_k-\eta_1}$\\
$f$ & $\UU(3f_1+6f_2-3q_2-2)_{4\tau_k-\eta_1-\eta_2-3\gamma_1}$\\
\end{tabular}}\\[2pt]{\small (17) Aharony on $d$}\\[1pt]{\scriptsize\begin{tabular}[t]{@{}r@{: }l@{}}
$a$ & $\UU(4f_1+2f_2-2q_1-1)_{4\tau_k-\eta_1-\gamma_1}$\\
$b$ & $\UU(2f_1+f_2-q_1-1)_{-2\tau_k}$\\
$c$ & $\UU(14f_1+20f_2-2q_1-9q_2-7)_{-2\tau_k+\gamma_1}$\\
$d$ & $\UU(3f_1+5f_2+q_1-3q_2-2)_{2\tau_k+\eta_1}$\\
$f$ & $\UU(3f_1+6f_2-3q_2-2)_{4\tau_k-\eta_1-\eta_2-3\gamma_1}$\\
\end{tabular}}\end{minipage}\end{center}

\paragraph{Singlet contributions.}
The contributions from steps (9), (10) and (11)
complete the monopole factor $\mathcal S_{\rm mon}$
in~\eqref{eq:monopoles}.
The factors at steps (8) and (16) cancel by the
reflection formula~\eqref{eq:mass}, since
$2\tau_k+6\tau_k=2\omega$.
{\footnotesize\begin{itemize}\itemsep0pt\parskip0pt
\item[(8)] $\Gamma_h\big(2\tau_k\big)$
\item[(9)] \textcolor{survivingsinglet}{$\Gamma_h\big(f_2\omega-\mathcal M_2+(3q_1-6q_2-1)\tau_k\pm \tfrac{1}{2}\eta_2\big)$}
\item[(10)] \textcolor{survivingsinglet}{$\Gamma_h\big(f_2\omega-\mathcal M_2+(3q_1-6q_2+2)\tau_k\pm (-\tau_k+\tfrac{1}{2}\eta_2)\big)$}
\item[(11)] \textcolor{survivingsinglet}{$\Gamma_h\big(f_2\omega-\mathcal M_2+(3q_1-6q_2+2)\tau_k\pm (\tau_k+\tfrac{1}{2}\eta_2)\big)$}
\item[(12)] $\Gamma_h\big(\omega+3(4f_1+5f_2-q_1-2q_2-2)\tau_k\pm \tfrac{1}{2}\gamma_1\big)$
\item[(13)] $\Gamma_h\big(3f_1\omega+\tfrac{15}{4}f_2\omega+(-3q_1-6q_2-2)\tau_k\pm \tfrac{1}{2}(4\tau_k-\gamma_1)\big)$
\item[(14)] $\Gamma_h\big(3f_1\omega+\tfrac{15}{4}f_2\omega+(-3q_1-6q_2+1)\tau_k\pm \tfrac{1}{2}(2\tau_k-\gamma_1)\big)$
\item[(15)] $\Gamma_h\big(2f_1\omega+\tfrac{15}{4}f_2\omega+\mathcal M_1+(3q_1-9q_2-2)\tau_k\pm (-\tfrac{1}{2}(\eta_1+\gamma_1))\big)$
\item[(16)] $\Gamma_h\big(6\tau_k\big)$
\item[(17)] $\Gamma_h\big(-f_1\omega+\mathcal M_1+(6q_1-3q_2+3)\tau_k\pm (-\tau_k-\tfrac{1}{2}\eta_1)\big)$
\end{itemize}}

\subsection{Loop (b)}

We repeat the sequence of loop (a) on the node $\UU(N_b)$.
Its adjoint is deconfined into a $C_3$ tail with gauge
groups $\UU(q_b)\times \UU(2q_b+1)$, as follows
from~\eqref{eq:tail} for $N_b=3q_b+2$.

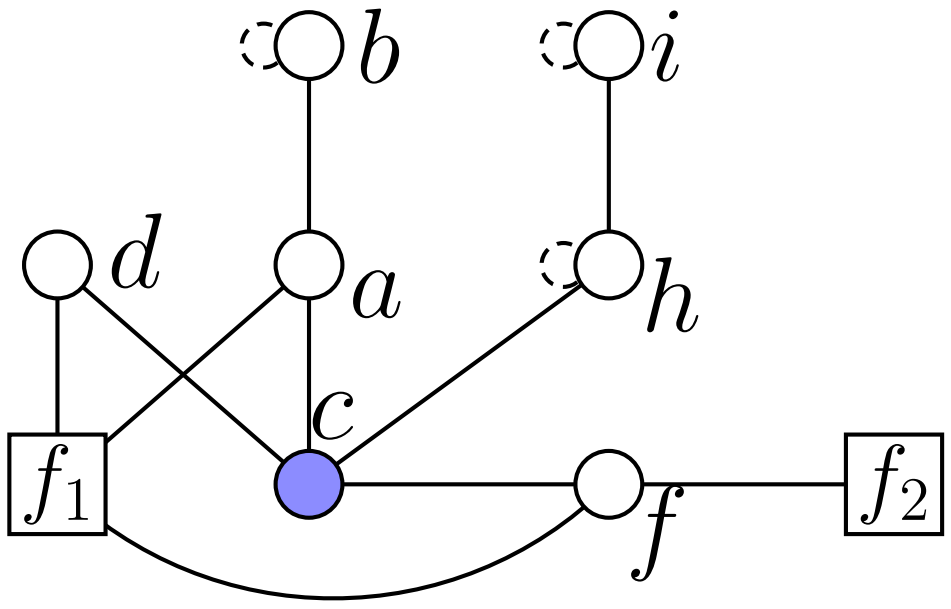
\begin{center}\begin{minipage}[t]{0.49\textwidth}\centering
\adjustbox{max width=\linewidth,max height=4.2cm}{
}\\[2pt]{\small (18) deconfinement of the adjoint of $c$}\\[1pt]{\scriptsize\begin{tabular}[t]{@{}r@{: }l@{}}
$a$ & $\UU(4f_1+2f_2-2q_1-1)_{4\tau_k-\eta_1-\gamma_1}$\\
$b$ & $\UU(2f_1+f_2-q_1-1)_{-2\tau_k}$\\
$c$ & $\UU(14f_1+20f_2-2q_1-9q_2-7)_{-4\tau_k+\gamma_1}$\\
$d$ & $\UU(3f_1+5f_2+q_1-3q_2-2)_{2\tau_k+\eta_1}$\\
$f$ & $\UU(3f_1+6f_2-3q_2-2)_{4\tau_k-\eta_1-\eta_2-3\gamma_1}$\\
$h$ & $\UU(2q_b+1)_{4\tau_k}$\\
$i$ & $\UU(q_b)_{-2\tau_k}$\\
\end{tabular}}\\[2pt]{\small (19) Aharony on $c$}\\[1pt]{\scriptsize\begin{tabular}[t]{@{}r@{: }l@{}}
$a$ & $\UU(4f_1+2f_2-2q_1-1)_{-\eta_1}$\\
$b$ & $\UU(2f_1+f_2-q_1-1)_{-2\tau_k}$\\
$c$ & $\UU(-4f_1-7f_2+q_1+3q_2+2q_b+3)_{4\tau_k-\gamma_1}$\\
$d$ & $\UU(3f_1+5f_2+q_1-3q_2-2)_{-2\tau_k+\eta_1+\gamma_1}$\\
$f$ & $\UU(3f_1+6f_2-3q_2-2)_{-\eta_1-\eta_2-2\gamma_1}$\\
$h$ & $\UU(2q_b+1)_{\gamma_1}$\\
$i$ & $\UU(q_b)_{-2\tau_k}$\\
\end{tabular}}\\[2pt]{\small (20) Aharony on $h$}\\[1pt]{\scriptsize\begin{tabular}[t]{@{}r@{: }l@{}}
$a$ & $\UU(4f_1+2f_2-2q_1-1)_{-\eta_1}$\\
$b$ & $\UU(2f_1+f_2-q_1-1)_{-2\tau_k}$\\
$c$ & $\UU(-4f_1-7f_2+q_1+3q_2+2q_b+3)_{4\tau_k}$\\
$d$ & $\UU(3f_1+5f_2+q_1-3q_2-2)_{-2\tau_k+\eta_1+\gamma_1}$\\
$f$ & $\UU(3f_1+6f_2-3q_2-2)_{-\eta_1-\eta_2-\gamma_1}$\\
$h$ & $\UU(-f_1-f_2+q_1+q_b)_{-\gamma_1}$\\
$i$ & $\UU(q_b)_{-2\tau_k+\gamma_1}$\\
\end{tabular}}\\[2pt]{\small (21) Aharony on $i$}\\[1pt]{\scriptsize\begin{tabular}[t]{@{}r@{: }l@{}}
$a$ & $\UU(4f_1+2f_2-2q_1-1)_{-\eta_1}$\\
$b$ & $\UU(2f_1+f_2-q_1-1)_{-2\tau_k}$\\
$c$ & $\UU(-4f_1-7f_2+q_1+3q_2+2q_b+3)_{4\tau_k}$\\
$d$ & $\UU(3f_1+5f_2+q_1-3q_2-2)_{-2\tau_k+\eta_1+\gamma_1}$\\
$f$ & $\UU(3f_1+6f_2-3q_2-2)_{-2\tau_k-\eta_1-\eta_2}$\\
$h$ & $\UU(-f_1-f_2+q_1+q_b)_{-2\tau_k}$\\
$i$ & $\UU(2f_1+5f_2+q_1-3q_2-2)_{2\tau_k-\gamma_1}$\\
\end{tabular}%
}\\[2pt]{\small (22) Aharony deconfinement on $h$}\\[1pt]{\scriptsize\begin{tabular}[t]{@{}r@{: }l@{}}
$a$ & $\UU(4f_1+2f_2-2q_1-1)_{-\eta_1}$\\
$b$ & $\UU(2f_1+f_2-q_1-1)_{-2\tau_k}$\\
$c$ & $\UU(-4f_1-7f_2+q_1+3q_2+2q_b+3)_{4\tau_k}$\\
$d$ & $\UU(3f_1+5f_2+q_1-3q_2-2)_{-2\tau_k+\eta_1+\gamma_1}$\\
$f$ & $\UU(3f_1+6f_2-3q_2-2)_{-2\tau_k-\eta_1-\eta_2}$\\
$h$ & $\UU(-f_1-f_2+q_1+q_b)_{-2\tau_k-\gamma_2}$\\
$i$ & $\UU(2f_1+5f_2+q_1-3q_2-2)_{2\tau_k-\gamma_1}$\\
$j$ & $\UU(-f_1-f_2+q_1+q_b)_{\gamma_2}$\\
\end{tabular}}\\[2pt]{\small (23) Aharony on $h$}\\[1pt]{\scriptsize\begin{tabular}[t]{@{}r@{: }l@{}}
$a$ & $\UU(4f_1+2f_2-2q_1-1)_{-\eta_1}$\\
$b$ & $\UU(2f_1+f_2-q_1-1)_{-2\tau_k}$\\
$c$ & $\UU(-4f_1-7f_2+q_1+3q_2+2q_b+3)_{2\tau_k-\gamma_2}$\\
$d$ & $\UU(3f_1+5f_2+q_1-3q_2-2)_{-2\tau_k+\eta_1+\gamma_1}$\\
$f$ & $\UU(3f_1+6f_2-3q_2-2)_{-2\tau_k-\eta_1-\eta_2}$\\
$h$ & $\UU(-2f_1-2f_2+2q_1+2q_b+1)_{2\tau_k+\gamma_2}$\\
$i$ & $\UU(2f_1+5f_2+q_1-3q_2-2)_{-\gamma_1-\gamma_2}$\\
$j$ & $\UU(-f_1-f_2+q_1+q_b)_{-2\tau_k}$\\
\end{tabular}}\\[2pt]{\small (24) Aharony on $c$}\\[1pt]{\scriptsize\begin{tabular}[t]{@{}r@{: }l@{}}
$a$ & $\UU(4f_1+2f_2-2q_1-1)_{2\tau_k-\eta_1-\gamma_2}$\\
$b$ & $\UU(2f_1+f_2-q_1-1)_{-2\tau_k}$\\
$c$ & $\UU(11f_1+17f_2+q_1-9q_2-7)_{-2\tau_k+\gamma_2}$\\
$d$ & $\UU(3f_1+5f_2+q_1-3q_2-2)_{\eta_1+\gamma_1-\gamma_2}$\\
$f$ & $\UU(3f_1+6f_2-3q_2-2)_{-2\tau_k-\eta_1-\eta_2}$\\
$h$ & $\UU(-2f_1-2f_2+2q_1+2q_b+1)_{4\tau_k}$\\
$i$ & $\UU(2f_1+5f_2+q_1-3q_2-2)_{2\tau_k-\gamma_1-2\gamma_2}$\\
$j$ & $\UU(-f_1-f_2+q_1+q_b)_{-2\tau_k}$\\
\end{tabular}}\\[2pt]{\small (25) Aharony on $d$}\\[1pt]{\scriptsize\begin{tabular}[t]{@{}r@{: }l@{}}
$a$ & $\UU(4f_1+2f_2-2q_1-1)_{2\tau_k-\eta_1-\gamma_2}$\\
$b$ & $\UU(2f_1+f_2-q_1-1)_{-2\tau_k}$\\
$c$ & $\UU(11f_1+17f_2+q_1-9q_2-7)_{-2\tau_k+\eta_1+\gamma_1}$\\
$d$ & $\UU(11f_1+17f_2+q_1-9q_2-7)_{-\eta_1-\gamma_1+\gamma_2}$\\
$f$ & $\UU(3f_1+6f_2-3q_2-2)_{-2\tau_k-\eta_1-\eta_2}$\\
$h$ & $\UU(-2f_1-2f_2+2q_1+2q_b+1)_{4\tau_k}$\\
$i$ & $\UU(2f_1+5f_2+q_1-3q_2-2)_{2\tau_k+\eta_1-3\gamma_2}$\\
$j$ & $\UU(-f_1-f_2+q_1+q_b)_{-2\tau_k}$\\
\end{tabular}}\\[2pt]{\small (26) confinement on $c$}\\[1pt]{\scriptsize\begin{tabular}[t]{@{}r@{: }l@{}}
$a$ & $\UU(4f_1+2f_2-2q_1-1)_{2\tau_k-\eta_1-\gamma_2}$\\
$b$ & $\UU(2f_1+f_2-q_1-1)_{-2\tau_k}$\\
$c$ & $\UU(11f_1+17f_2+q_1-9q_2-7)_{\eta_1+\gamma_1}$\\
$d$ & $\UU(11f_1+17f_2+q_1-9q_2-7)_{-\eta_1-\gamma_1+\gamma_2}$\\
$f$ & $\UU(3f_1+6f_2-3q_2-2)_{-2\tau_k-\eta_1-\eta_2}$\\
$i$ & $\UU(2f_1+5f_2+q_1-3q_2-2)_{2\tau_k+\eta_1-3\gamma_2}$\\
\end{tabular}}\\[2pt]{\small (27) Aharony on $c$}\\[1pt]{\scriptsize\begin{tabular}[t]{@{}r@{: }l@{}}
$a$ & $\UU(4f_1+2f_2-2q_1-1)_{2\tau_k+\gamma_1-\gamma_2}$\\
$b$ & $\UU(2f_1+f_2-q_1-1)_{-2\tau_k}$\\
$c$ & $\UU(5f_1+2f_2-2q_1-1)_{-\eta_1-\gamma_1}$\\
$d$ & $\UU(11f_1+17f_2+q_1-9q_2-7)_{\gamma_2}$\\
$f$ & $\UU(3f_1+6f_2-3q_2-2)_{-2\tau_k-\eta_1-\eta_2}$\\
$i$ & $\UU(2f_1+5f_2+q_1-3q_2-2)_{2\tau_k+\eta_1-3\gamma_2}$\\
\end{tabular}}\end{minipage}\end{center}

\paragraph{Singlet contributions.}
The factors at steps (18) and (26) cancel by the
reflection formula~\eqref{eq:mass}.
The contributions from steps (19)--(21) cancel those
from steps (12)--(14), using~\eqref{eq:Gforwardproduct}
and~\eqref{eq:GKinterval}.
Steps (22)--(24) give
$\mathcal K_{3,\ell_b}(N_{b,k-2};\gamma_2)$, with $\ell_b,N_{b,k-2}$
defined in~\eqref{eq:globalrankdata}.
The monopole pairs at steps (25) and (27) have centres
$C_C$ and $2\omega-C_A$, respectively,
as given in~\eqref{eq:GextraCE}.

\subsection{Loop (c)}

We deconfine the adjoint generated at step (27) and
apply Aharony duality along the resulting tail.
At step (33), the dualized node has $N_f=N$
and confines.

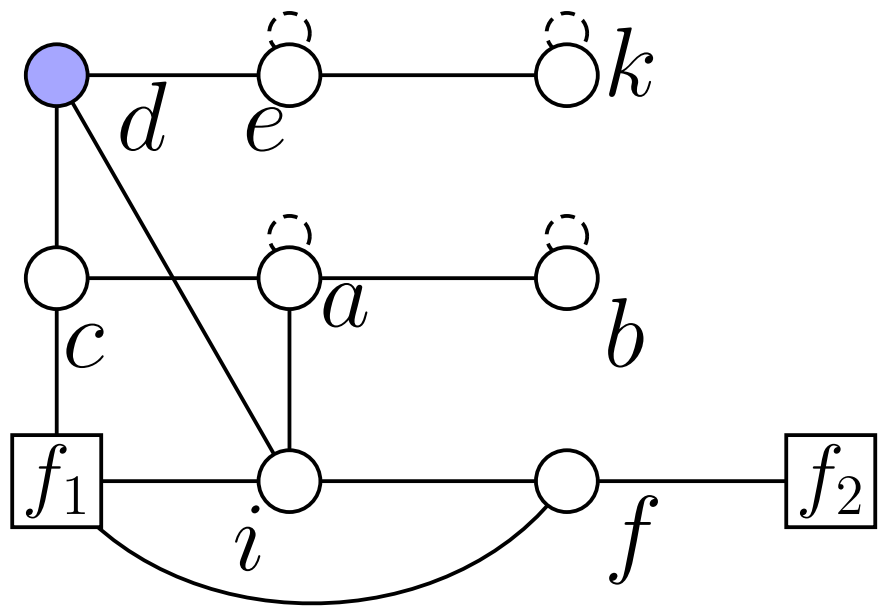
\begin{center}\begin{minipage}[t]{0.49\textwidth}\centering
\adjustbox{max width=\linewidth,max height=4.2cm}{\begin{tikzpicture}[x=1cm,y=1cm,every node/.style={font=\scriptsize}]
\draw[thick] (0.00,0.00)--(1.72,0);
\draw[thick] (5.72,0.00)--(3.77,0);
\draw[thick] (1.72,0)--(3.77,0);
\draw[thick] (1.72,0)--(1.72,1.5);
\draw[thick] (1.72,1.5)--(3.77,1.5);
\draw[thick] (0,3)--(0,0);
\draw[thick] (0,3)--(1.72,0);
\draw[thick] (0,3)--(3.77,3);
\draw[thick] (0,1.5)--(1.72,1.5);

\draw[thick] (0,0) to[out=-55,in=-125] (3.77,0);

\node[circle,draw,thick,fill=white,minimum size=13pt,inner sep=0pt] at (1.72,0) {};
\node[anchor=south,inner sep=1pt,font=\LARGE] at (1.42,-0.70) {$i$};
\node[circle,draw,thick,fill=white,minimum size=13pt,inner sep=0pt] at (3.77,0) {};
\node[anchor=south,inner sep=1pt,font=\LARGE] at (4.26,-0.80) {$f$};
\draw[thick,densely dashed,fill=white] (1.72,1.5+0.31) circle (0.15);
\node[circle,draw,thick,fill=white,minimum size=13pt,inner sep=0pt] at (1.72,1.5) {};
\node[anchor=west,inner sep=1pt,font=\LARGE] at (1.9,1.3) {$a$};
\draw[thick,densely dashed,fill=white] (3.77,1.5+0.31) circle (0.15);
\node[circle,draw,thick,fill=white,minimum size=13pt,inner sep=0pt] at (3.77,1.5) {};
\node[anchor=west,inner sep=1pt,font=\LARGE] at (4.,1.1) {$b$};
\node[circle,draw,thick,fill=white,minimum size=13pt,inner sep=0pt] at (0,1.5) {};
\node[anchor=west,inner sep=1pt,font=\LARGE] at (0.,1) {$c$};
\node[circle,draw,thick,fill=blue!35,minimum size=13pt,inner sep=0pt] at (0,3) {};
\node[anchor=west,inner sep=1pt,font=\LARGE] at (0.4,2.7) {$d$};
\draw[thick,densely dashed,fill=white] (1.72,3+0.31) circle (0.15);
\node[circle,draw,thick,fill=white,minimum size=13pt,inner sep=0pt] at (1.72,3) {};
\node[anchor=west,inner sep=1pt,font=\LARGE] at (1.33,2.6) {$e$};
\draw[thick,densely dashed,fill=white] (3.77,3+0.31) circle (0.15);
\node[circle,draw,thick,fill=white,minimum size=13pt,inner sep=0pt] at (3.77,3) {};
\node[anchor=west,inner sep=1pt,font=\LARGE] at (4,3.1) {$k$};
\node[draw,thick,fill=white,inner sep=2pt,font=\Large] at (0.00,0.00) {$f_1$};
\node[draw,thick,fill=white,inner sep=2pt,font=\Large] at (5.72,0.00) {$f_2$};
\end{tikzpicture}}\\[2pt]{\small (28) deconfinement of the adjoint of $d$}\\[1pt]{\scriptsize\begin{tabular}[t]{@{}r@{: }l@{}}
$a$ & $\UU(4f_1+2f_2-2q_1-1)_{2\tau_k+\gamma_1-\gamma_2}$\\
$b$ & $\UU(2f_1+f_2-q_1-1)_{-2\tau_k}$\\
$c$ & $\UU(5f_1+2f_2-2q_1-1)_{-\eta_1-\gamma_1}$\\
$d$ & $\UU(11f_1+17f_2+q_1-9q_2-7)_{-2\tau_k+\gamma_2}$\\
$e$ & $\UU(-2f_1-2f_2+2q_1+2q_b+1)_{4\tau_k}$\\
$f$ & $\UU(3f_1+6f_2-3q_2-2)_{-2\tau_k-\eta_1-\eta_2}$\\
$i$ & $\UU(2f_1+5f_2+q_1-3q_2-2)_{2\tau_k+\eta_1-3\gamma_2}$\\
$k$ & $\UU(-f_1-f_2+q_1+q_b)_{-2\tau_k}$\\
\end{tabular}}\end{minipage}
\hfill\begin{minipage}[t]{0.49\textwidth}\centering
\adjustbox{max width=\linewidth,max height=4.2cm}
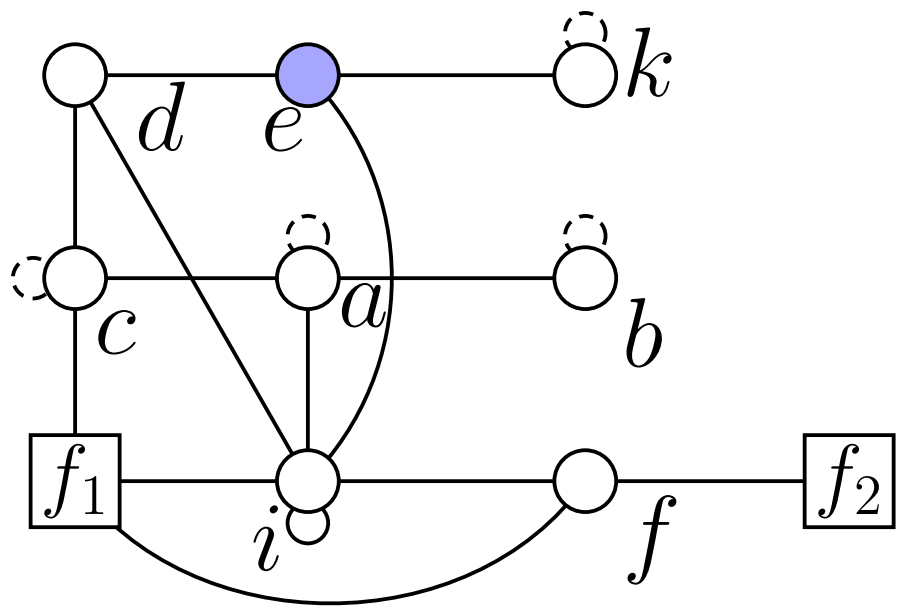
{\begin{tikzpicture}[x=1cm,y=1cm,every node/.style={font=\scriptsize}]
\draw[thick] (0.00,0.00)--(1.72,0);
\draw[thick] (5.72,0.00)--(3.77,0);
\draw[thick] (1.72,0)--(3.77,0);
\draw[thick] (1.72,0)--(1.72,1.5);
\draw[thick] (1.72,1.5)--(3.77,1.5);
\draw[thick] (0,3)--(0,0);
\draw[thick] (1.72,1.5)--(0,1.5);
\draw[thick] (0,3)--(1.72,0);
\draw[thick] (0,3)--(3.77,3);

\draw[thick] (0,0) to[out=-55,in=-125] (3.77,0);
\draw[thick] (1.72,0) to[out=45,in=-45] (1.72,3);

\draw[thick,fill=white] (1.72,-0.31) circle (0.15);
\node[circle,draw,thick,fill=white,minimum size=13pt,inner sep=0pt] at (1.72,0) {};
\node[anchor=south,inner sep=1pt,font=\LARGE] at (1.42,-0.70) {$i$};
\node[circle,draw,thick,fill=white,minimum size=13pt,inner sep=0pt] at (3.77,0) {};
\node[anchor=south,inner sep=1pt,font=\LARGE] at (4.26,-0.80) {$f$};
\draw[thick,densely dashed,fill=white] (1.72,1.5+0.31) circle (0.15);
\node[circle,draw,thick,fill=white,minimum size=13pt,inner sep=0pt] at (1.72,1.5) {};
\node[anchor=west,inner sep=1pt,font=\LARGE] at (1.9,1.3) {$a$};
\draw[thick,densely dashed,fill=white] (3.77,1.5+0.31) circle (0.15);
\node[circle,draw,thick,fill=white,minimum size=13pt,inner sep=0pt] at (3.77,1.5) {};
\node[anchor=west,inner sep=1pt,font=\LARGE] at (4.,1.1) {$b$};
\draw[thick,densely dashed,fill=white] (-0.31,1.5) circle (0.15);
\node[circle,draw,thick,fill=white,minimum size=13pt,inner sep=0pt] at (0,1.5) {};
\node[anchor=west,inner sep=1pt,font=\LARGE] at (0.1,1.1) {$c$};
\node[circle,draw,thick,fill=white,minimum size=13pt,inner sep=0pt] at (0,3) {};
\node[anchor=west,inner sep=1pt,font=\LARGE] at (0.4,2.7) {$d$};
\node[circle,draw,thick,fill=blue!35,minimum size=13pt,inner sep=0pt] at (1.72,3) {};
\node[anchor=west,inner sep=1pt,font=\LARGE] at (1.33,2.6) {$e$};
\draw[thick,densely dashed,fill=white] (3.77,3+0.31) circle (0.15);
\node[circle,draw,thick,fill=white,minimum size=13pt,inner sep=0pt] at (3.77,3) {};
\node[anchor=west,inner sep=1pt,font=\LARGE] at (4,3.1) {$k$};
\node[draw,thick,fill=white,inner sep=2pt,font=\Large] at (0.00,0.00) {$f_1$};
\node[draw,thick,fill=white,inner sep=2pt,font=\Large] at (5.72,0.00) {$f_2$};
\end{tikzpicture}}\\[2pt]{\small (29) Aharony on $d$}\\[1pt]{\scriptsize\begin{tabular}[t]{@{}r@{: }l@{}}
$a$ & $\UU(4f_1+2f_2-2q_1-1)_{2\tau_k+\gamma_1-\gamma_2}$\\
$b$ & $\UU(2f_1+f_2-q_1-1)_{-2\tau_k}$\\
$c$ & $\UU(5f_1+2f_2-2q_1-1)_{-2\tau_k-\eta_1-\gamma_1+\gamma_2}$\\
$d$ & $\UU(-6f_1-12f_2+6q_2+2q_b+5)_{2\tau_k-\gamma_2}$\\
$e$ & $\UU(-2f_1-2f_2+2q_1+2q_b+1)_{2\tau_k+\gamma_2}$\\
$f$ & $\UU(3f_1+6f_2-3q_2-2)_{-2\tau_k-\eta_1-\eta_2}$\\
$i$ & $\UU(2f_1+5f_2+q_1-3q_2-2)_{\eta_1-2\gamma_2}$\\
$k$ & $\UU(-f_1-f_2+q_1+q_b)_{-2\tau_k}$\\
\end{tabular}}\end{minipage}\end{center}

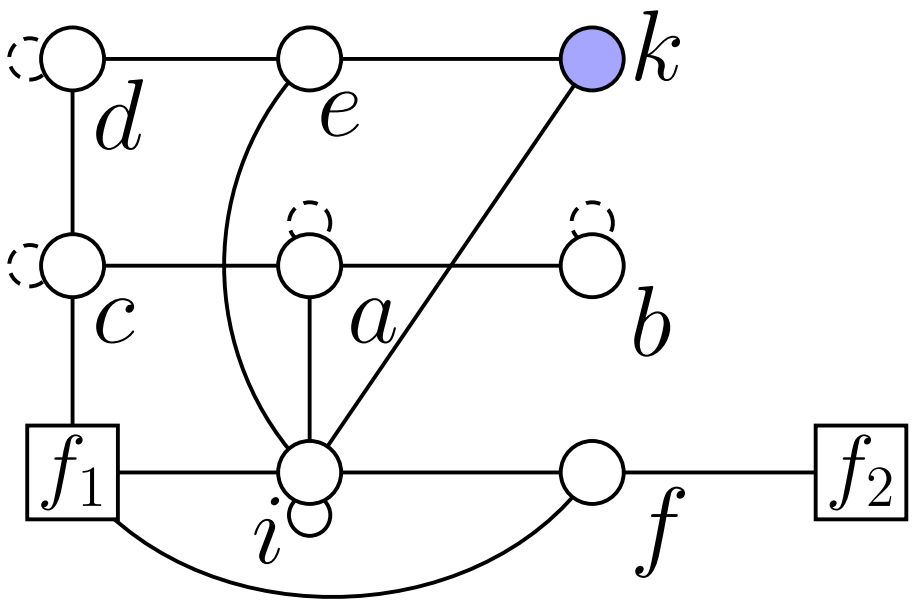
\begin{center}\begin{minipage}[t]{0.49\textwidth}\centering
\adjustbox{max width=\linewidth,max height=4.2cm}{\begin{tikzpicture}[x=1cm,y=1cm,every node/.style={font=\scriptsize}]

\draw[thick] (0.00,0.00)--(1.72,0);
\draw[thick] (5.72,0.00)--(3.77,0);
\draw[thick] (1.72,0)--(3.77,0);
\draw[thick] (1.72,0)--(1.72,1.5);
\draw[thick] (1.72,1.5)--(3.77,1.5);
\draw[thick] (0,3)--(0,0);
\draw[thick] (1.72,1.5)--(0,1.5);
\draw[thick] (3.77,3)--(1.72,0);
\draw[thick] (0,3)--(3.77,3);

\draw[thick] (0,0) to[out=-55,in=-125] (3.77,0);
\draw[thick] (1.72,0) to[out=135,in=-135] (1.72,3);

\draw[thick,fill=white] (1.72,-0.31) circle (0.15);
\node[circle,draw,thick,fill=white,minimum size=13pt,inner sep=0pt] at (1.72,0) {};
\node[anchor=south,inner sep=1pt,font=\LARGE] at (1.42,-0.70) {$i$};
\node[circle,draw,thick,fill=white,minimum size=13pt,inner sep=0pt] at (3.77,0) {};
\node[anchor=south,inner sep=1pt,font=\LARGE] at (4.26,-0.80) {$f$};
\draw[thick,densely dashed,fill=white] (1.72,1.5+0.31) circle (0.15);
\node[circle,draw,thick,fill=white,minimum size=13pt,inner sep=0pt] at (1.72,1.5) {};
\node[anchor=west,inner sep=1pt,font=\LARGE] at (1.95,1.1) {$a$};
\draw[thick,densely dashed,fill=white] (3.77,1.5+0.31) circle (0.15);
\node[circle,draw,thick,fill=white,minimum size=13pt,inner sep=0pt] at (3.77,1.5) {};
\node[anchor=west,inner sep=1pt,font=\LARGE] at (4.,1.1) {$b$};
\draw[thick,densely dashed,fill=white] (-0.31,1.5) circle (0.15);
\node[circle,draw,thick,fill=white,minimum size=13pt,inner sep=0pt] at (0,1.5) {};
\node[anchor=west,inner sep=1pt,font=\LARGE] at (0.1,1.1) {$c$};
\draw[thick,densely dashed,fill=white] (-0.31,3) circle (0.15);
\node[circle,draw,thick,fill=white,minimum size=13pt,inner sep=0pt] at (0,3) {};
\node[anchor=west,inner sep=1pt,font=\LARGE] at (0.1,2.6) {$d$};
\node[circle,draw,thick,fill=white,minimum size=13pt,inner sep=0pt] at (1.72,3) {};
\node[anchor=west,inner sep=1pt,font=\LARGE] at (1.73,2.6) {$e$};
\node[circle,draw,thick,fill=blue!35,minimum size=13pt,inner sep=0pt] at (3.77,3) {};
\node[anchor=west,inner sep=1pt,font=\LARGE] at (4,3.1) {$k$};
\node[draw,thick,fill=white,inner sep=2pt,font=\Large] at (0.00,0.00) {$f_1$};
\node[draw,thick,fill=white,inner sep=2pt,font=\Large] at (5.72,0.00) {$f_2$};

\end{tikzpicture}}\\[2pt]{\small (30) Aharony on $e$}\\[1pt]{\scriptsize\begin{tabular}[t]{@{}r@{: }l@{}}
$a$ & $\UU(4f_1+2f_2-2q_1-1)_{2\tau_k+\gamma_1-\gamma_2}$\\
$b$ & $\UU(2f_1+f_2-q_1-1)_{-2\tau_k}$\\
$c$ & $\UU(5f_1+2f_2-2q_1-1)_{-2\tau_k-\eta_1-\gamma_1+\gamma_2}$\\
$d$ & $\UU(-6f_1-12f_2+6q_2+2q_b+5)_{4\tau_k}$\\
$e$ & $\UU(-3f_1-6f_2+3q_2+q_b+2)_{-2\tau_k-\gamma_2}$\\
$f$ & $\UU(3f_1+6f_2-3q_2-2)_{-2\tau_k-\eta_1-\eta_2}$\\
$i$ & $\UU(2f_1+5f_2+q_1-3q_2-2)_{2\tau_k+\eta_1-\gamma_2}$\\
$k$ & $\UU(-f_1-f_2+q_1+q_b)_{\gamma_2}$\\
\end{tabular}}\end{minipage}
\hfill\begin{minipage}[t]{0.49\textwidth}\centering
\adjustbox{max width=\linewidth,max height=4.2cm}
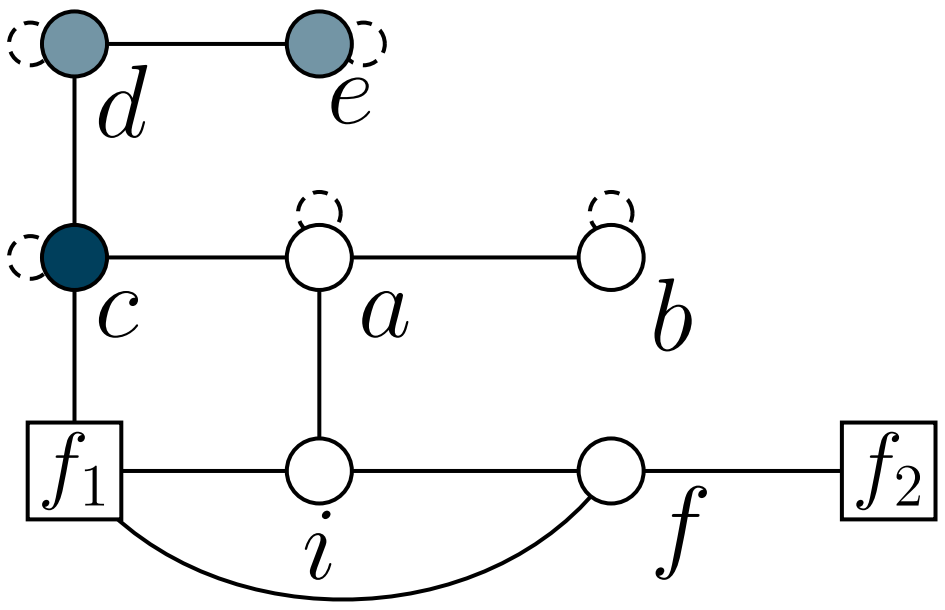
{\begin{tikzpicture}[x=1cm,y=1cm,every node/.style={font=\scriptsize}]

\draw[thick] (0.00,0.00)--(1.72,0);
\draw[thick] (5.72,0.00)--(3.77,0);
\draw[thick] (1.72,0)--(3.77,0);
\draw[thick] (1.72,0)--(1.72,1.5);
\draw[thick] (1.72,1.5)--(3.77,1.5);
\draw[thick] (0,3)--(0,0);
\draw[thick] (1.72,1.5)--(0,1.5);
\draw[thick] (1.72,3)--(0,3);
\draw[thick] (0,0) to[out=-55,in=-125] (3.77,0);

\node[circle,draw,thick,fill=white,minimum size=13pt,inner sep=0pt] at (1.72,0) {};
\node[anchor=south,inner sep=1pt,font=\LARGE] at (1.72,-0.80) {$i$};
\node[circle,draw,thick,fill=white,minimum size=13pt,inner sep=0pt] at (3.77,0) {};
\node[anchor=south,inner sep=1pt,font=\LARGE] at (4.26,-0.80) {$f$};
\draw[thick,densely dashed,fill=white] (1.72,1.5+0.31) circle (0.15);
\node[circle,draw,thick,fill=white,minimum size=13pt,inner sep=0pt] at (1.72,1.5) {};
\node[anchor=west,inner sep=1pt,font=\LARGE] at (1.95,1.1) {$a$};
\draw[thick,densely dashed,fill=white] (3.77,1.5+0.31) circle (0.15);
\node[circle,draw,thick,fill=white,minimum size=13pt,inner sep=0pt] at (3.77,1.5) {};
\node[anchor=west,inner sep=1pt,font=\LARGE] at (4.,1.1) {$b$};
\draw[thick,densely dashed,fill=white] (-0.31,1.5) circle (0.15);
\node[circle,draw,thick,fill=Confinement,minimum size=13pt,inner sep=0pt] at (0,1.5) {};
\node[anchor=west,inner sep=1pt,font=\LARGE] at (0.1,1.1) {$c$};
\draw[thick,densely dashed,fill=white] (-0.31,3) circle (0.15);
\node[circle,draw,thick,fill=Confinement!55,minimum size=13pt,inner sep=0pt] at (0,3) {};
\node[anchor=west,inner sep=1pt,font=\LARGE] at (0.1,2.6) {$d$};
\draw[thick,densely dashed,fill=white] (1.72+0.31,3) circle (0.15);
\node[circle,draw,thick,fill=Confinement!55,minimum size=13pt,inner sep=0pt] at (1.72,3) {};
\node[anchor=west,inner sep=1pt,font=\LARGE] at (1.73,2.6) {$e$};
\node[draw,thick,fill=white,inner sep=2pt,font=\Large] at (0.00,0.00) {$f_1$};
\node[draw,thick,fill=white,inner sep=2pt,font=\Large] at (5.72,0.00) {$f_2$};

\end{tikzpicture}}\\[2pt]{\small (31) Aharony on $k$}\\[1pt]{\scriptsize\begin{tabular}[t]{@{}r@{: }l@{}}
$a$ & $\UU(4f_1+2f_2-2q_1-1)_{2\tau_k+\gamma_1-\gamma_2}$\\
$b$ & $\UU(2f_1+f_2-q_1-1)_{-2\tau_k}$\\
$c$ & $\UU(5f_1+2f_2-2q_1-1)_{-2\tau_k-\eta_1-\gamma_1+\gamma_2}$\\
$d$ & $\UU(-6f_1-12f_2+6q_2+2q_b+5)_{4\tau_k}$\\
$e$ & $\UU(-3f_1-6f_2+3q_2+q_b+2)_{-2\tau_k}$\\
$f$ & $\UU(3f_1+6f_2-3q_2-2)_{-2\tau_k-\eta_1-\eta_2}$\\
$i$ & $\UU(2f_1+5f_2+q_1-3q_2-2)_{2\tau_k+\eta_1}$\\
\end{tabular}}\end{minipage}\end{center}

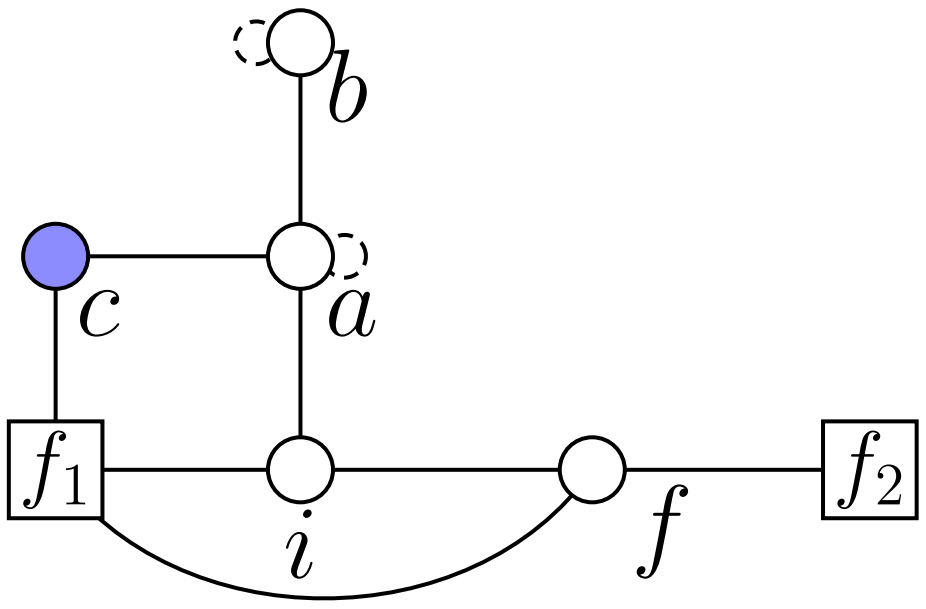
\begin{center}\begin{minipage}[t]{0.49\textwidth}\centering
\adjustbox{max width=\linewidth,max height=4.2cm}{\begin{tikzpicture}[x=1cm,y=1cm,every node/.style={font=\scriptsize}]

\draw[thick] (0.00,0.00)--(1.72,0);
\draw[thick] (5.72,0.00)--(3.77,0);
\draw[thick] (1.72,0)--(3.77,0);
\draw[thick] (1.72,0)--(1.72,1.5);
\draw[thick] (1.72,1.5)--(1.72,3);
\draw[thick] (0,1.5)--(0,0);
\draw[thick] (1.72,1.5)--(0,1.5);
\draw[thick] (0,0) to[out=-55,in=-125] (3.77,0);

\node[circle,draw,thick,fill=white,minimum size=13pt,inner sep=0pt] at (1.72,0) {};
\node[anchor=south,inner sep=1pt,font=\LARGE] at (1.72,-0.80) {$i$};
\node[circle,draw,thick,fill=white,minimum size=13pt,inner sep=0pt] at (3.77,0) {};
\node[anchor=south,inner sep=1pt,font=\LARGE] at (4.26,-0.80) {$f$};
\draw[thick,densely dashed,fill=white] (1.72+0.31,1.5) circle (0.15);
\node[circle,draw,thick,fill=white,minimum size=13pt,inner sep=0pt] at (1.72,1.5) {};
\node[anchor=west,inner sep=1pt,font=\LARGE] at (1.85,1.1) {$a$};
\draw[thick,densely dashed,fill=white] (1.72-0.31,3) circle (0.15);
\node[circle,draw,thick,fill=white,minimum size=13pt,inner sep=0pt] at (1.72,3) {};
\node[anchor=west,inner sep=1pt,font=\LARGE] at (1.85,2.7) {$b$};
\node[circle,draw,thick,fill=blue!45,minimum size=13pt,inner sep=0pt] at (0,1.5) {};
\node[anchor=west,inner sep=1pt,font=\LARGE] at (0.1,1.1) {$c$};
\node[draw,thick,fill=white,inner sep=2pt,font=\Large] at (0.00,0.00) {$f_1$};
\node[draw,thick,fill=white,inner sep=2pt,font=\Large] at (5.72,0.00) {$f_2$};

\end{tikzpicture}}\\[2pt]{\small (32) confinement on $c$}\\[1pt]{\scriptsize\begin{tabular}[t]{@{}r@{: }l@{}}
$a$ & $\UU(4f_1+2f_2-2q_1-1)_{2\tau_k+\gamma_1-\gamma_2}$\\
$b$ & $\UU(2f_1+f_2-q_1-1)_{-2\tau_k}$\\
$c$ & $\UU(5f_1+2f_2-2q_1-1)_{-\eta_1-\gamma_1+\gamma_2}$\\
$f$ & $\UU(3f_1+6f_2-3q_2-2)_{-2\tau_k-\eta_1-\eta_2}$\\
$i$ & $\UU(2f_1+5f_2+q_1-3q_2-2)_{2\tau_k+\eta_1}$\\
\end{tabular}}\end{minipage}
\hfill\begin{minipage}[t]{0.49\textwidth}\centering
\adjustbox{max width=\linewidth,max height=4.2cm}
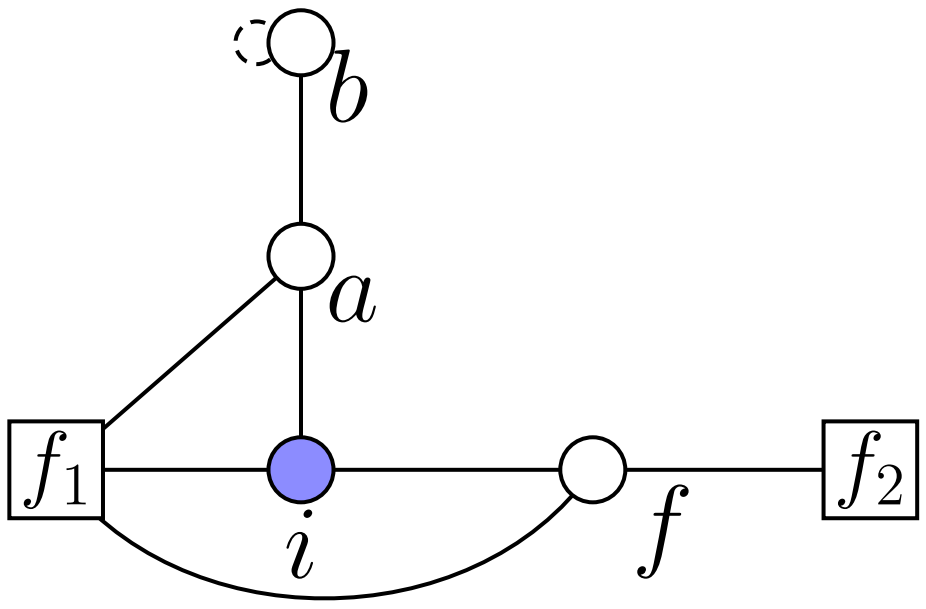
{\begin{tikzpicture}[x=1cm,y=1cm,every node/.style={font=\scriptsize}]

\draw[thick] (0.00,0.00)--(1.72,0);
\draw[thick] (5.72,0.00)--(3.77,0);
\draw[thick] (1.72,0)--(3.77,0);
\draw[thick] (1.72,0)--(1.72,1.5);
\draw[thick] (1.72,1.5)--(1.72,3);
\draw[thick] (1.72,1.5)--(0,0);
\draw[thick] (0,0) to[out=-55,in=-125] (3.77,0);

\node[circle,draw,thick,fill=blue!45,minimum size=13pt,inner sep=0pt] at (1.72,0) {};
\node[anchor=south,inner sep=1pt,font=\LARGE] at (1.72,-0.80) {$i$};
\node[circle,draw,thick,fill=white,minimum size=13pt,inner sep=0pt] at (3.77,0) {};
\node[anchor=south,inner sep=1pt,font=\LARGE] at (4.26,-0.80) {$f$};
\node[circle,draw,thick,fill=white,minimum size=13pt,inner sep=0pt] at (1.72,1.5) {};
\node[anchor=west,inner sep=1pt,font=\LARGE] at (1.85,1.2) {$a$};
\draw[thick,densely dashed,fill=white] (1.72-0.31,3) circle (0.15);
\node[circle,draw,thick,fill=white,minimum size=13pt,inner sep=0pt] at (1.72,3) {};
\node[anchor=west,inner sep=1pt,font=\LARGE] at (1.85,2.7) {$b$};
\node[draw,thick,fill=white,inner sep=2pt,font=\Large] at (0.00,0.00) {$f_1$};
\node[draw,thick,fill=white,inner sep=2pt,font=\Large] at (5.72,0.00) {$f_2$};

\end{tikzpicture}}\\[2pt]{\small (33) Aharony on $c$}\\[1pt]{\scriptsize\begin{tabular}[t]{@{}r@{: }l@{}}
$a$ & $\UU(4f_1+2f_2-2q_1-1)_{2\tau_k-\eta_1}$\\
$b$ & $\UU(2f_1+f_2-q_1-1)_{-2\tau_k}$\\
$f$ & $\UU(3f_1+6f_2-3q_2-2)_{-2\tau_k-\eta_1-\eta_2}$\\
$i$ & $\UU(2f_1+5f_2+q_1-3q_2-2)_{2\tau_k+\eta_1}$\\
\end{tabular}}\end{minipage}\end{center}

\paragraph{Singlet contributions.}
The factors at steps (28) and (32) cancel by the
reflection formula~\eqref{eq:mass}.
The six factors from steps (29)--(31) cancel those
from steps (22)--(24), using~\eqref{eq:Gforwardproduct}
and~\eqref{eq:GKinterval}.
The monopole contributions from steps (25) and (33)
cancel by the reflection formula~\eqref{eq:mass}.
At step (33), the terms $\gamma_1-\gamma_2$ and
$\gamma_2-\gamma_1$ in the FI parameters of nodes $a$ and $c$ cancel.
The gauge FI parameters, singlet contributions and background contact phase
are then independent of both $\gamma_1$ and $\gamma_2$.

\subsection{Final phase}

Aharony duality at step (34) gives the node $i$
rank $\Nt_1$. Confining the remaining $C_3$ tail
at step (35) reproduces the adjoint $y_1$.
The resulting quiver is the magnetic theory
of section~\ref{sec:duality}, with FI parameters
$(-\eta_1,-\eta_2)$.

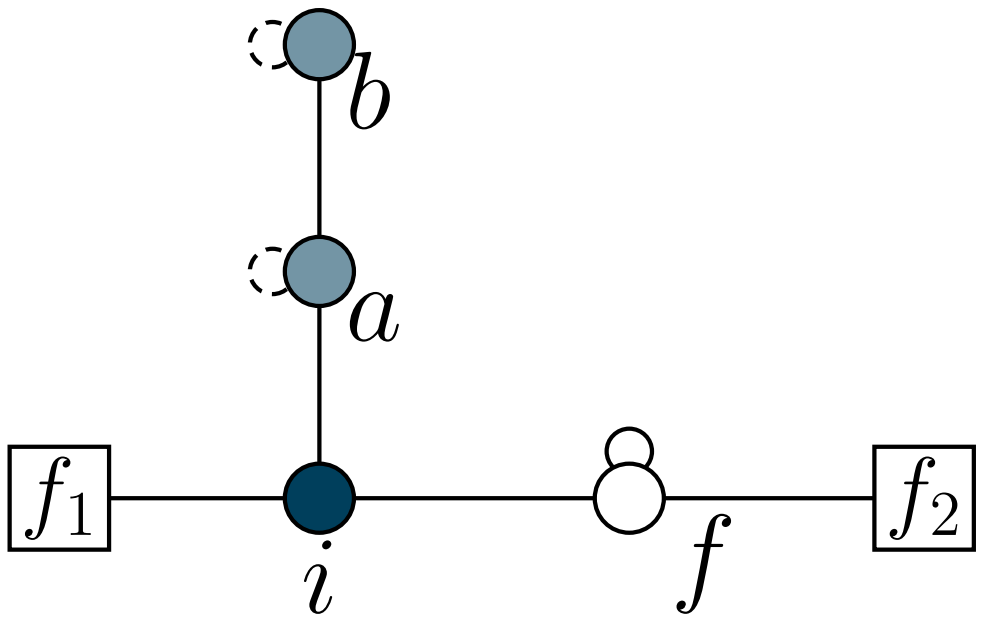
\begin{center}\begin{minipage}[t]{0.49\textwidth}\centering
\adjustbox{max width=\linewidth,max height=4.2cm}{\begin{tikzpicture}[x=1cm,y=1cm,every node/.style={font=\scriptsize}]
\draw[thick] (0.00,0.00)--(1.72,0);
\draw[thick] (5.72,0.00)--(3.77,0);
\draw[thick] (1.72,0)--(3.77,0);
\draw[thick] (1.72,0)--(1.72,1.5);
\draw[thick] (1.72,1.5)--(1.72,3);
\node[circle,draw,thick,fill=Confinement,minimum size=13pt,inner sep=0pt] at (1.72,0) {};
\node[anchor=south,inner sep=1pt,font=\LARGE] at (1.72,-0.80) {$i$};
\draw[thick,fill=white] (3.77,0.31) circle (0.15);
\node[circle,draw,thick,fill=white,minimum size=13pt,inner sep=0pt] at (3.77,0) {};
\node[anchor=south,inner sep=1pt,font=\LARGE] at (4.26,-0.80) {$f$};
\draw[thick,densely dashed,fill=white] (1.72-0.31,1.5) circle (0.15);
\node[circle,draw,thick,fill=Confinement!55,minimum size=13pt,inner sep=0pt] at (1.72,1.5) {};
\node[anchor=west,inner sep=1pt,font=\LARGE] at (1.85,1.2) {$a$};
\draw[thick,densely dashed,fill=white] (1.72-0.31,3) circle (0.15);
\node[circle,draw,thick,fill=Confinement!55,minimum size=13pt,inner sep=0pt] at (1.72,3) {};
\node[anchor=west,inner sep=1pt,font=\LARGE] at (1.85,2.7) {$b$};
\node[draw,thick,fill=white,inner sep=2pt,font=\Large] at (0.00,0.00) {$f_1$};
\node[draw,thick,fill=white,inner sep=2pt,font=\Large] at (5.72,0.00) {$f_2$};
\end{tikzpicture}}\\[2pt]{\small (34) Aharony on $i$}\\[1pt]{\scriptsize\begin{tabular}[t]{@{}r@{: }l@{}}
$a$ & $\UU(4f_1+2f_2-2q_1-1)_{4\tau_k}$\\
$b$ & $\UU(2f_1+f_2-q_1-1)_{-2\tau_k}$\\
$f$ & $\UU(3f_1+6f_2-3q_2-2)_{-\eta_2}$\\
$i$ & $\UU(6f_1+3f_2-3q_1-1)_{-2\tau_k-\eta_1}$\\
\end{tabular}}\end{minipage}
\hfill\begin{minipage}[t]{0.49\textwidth}\centering
\adjustbox{max width=\linewidth,max height=4.2cm}
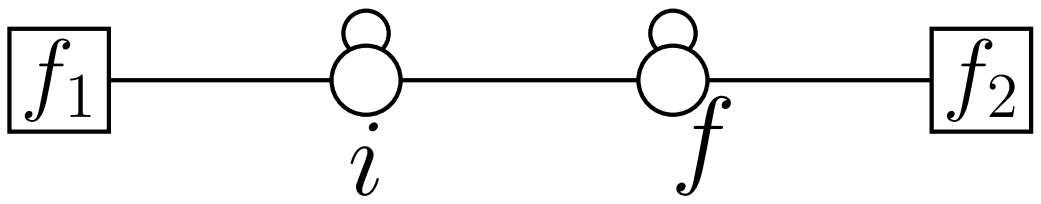
{\begin{tikzpicture}[x=1cm,y=1cm,every node/.style={font=\scriptsize}]

\draw[thick] (0.00,-0.00)--(2.03,0.00);
\draw[thick] (6.10,-0.00)--(4.06,0.00);
\draw[thick] (2.03,0.00)--(4.06,0.00);
\draw[thick,fill=white] (2.03,0.31) circle (0.15);
\node[circle,draw,thick,fill=white,minimum size=13pt,inner sep=0pt] at (2.03,0.00) {};
\node[anchor=south,inner sep=1pt,font=\LARGE] at (2.03,-0.80) {$i$};
\draw[thick,fill=white] (4.06,0.31) circle (0.15);
\node[circle,draw,thick,fill=white,minimum size=13pt,inner sep=0pt] at (4.06,0.00) {};
\node[anchor=south,inner sep=1pt,font=\LARGE] at (4.26,-0.80) {$f$};
\node[draw,thick,fill=white,inner sep=2pt,font=\Large] at (0.00,-0.00) {$f_1$};
\node[draw,thick,fill=white,inner sep=2pt,font=\Large] at (6.10,-0.00) {$f_2$};

\end{tikzpicture}}\\[2pt]{\small (35) confinement on $i$}\\[1pt]{\scriptsize\begin{tabular}[t]{@{}r@{: }l@{}}
$f$ & $\UU(3f_1+6f_2-3q_2-2)_{-\eta_2}$\\
$i$ & $\UU(6f_1+3f_2-3q_1-1)_{-\eta_1}$\\
\end{tabular}}\end{minipage}\end{center}

\paragraph{Singlet contributions.}
The monopole contributions from steps (17) and (34)
cancel by the reflection formula~\eqref{eq:mass},
using the masses in~\eqref{eq:GextraCE}.
The factors $\Gamma_h(2\tau_k)$ at step (1) and
$\Gamma_h(6\tau_k)$ at step (35) also cancel by the
reflection formula~\eqref{eq:mass}, since
$2\tau_k+6\tau_k=2\omega$.

\subsection{A local confining identity at $k=3$}\label{sec:k3local}

We evaluate the two-node sector left at the end
of section~\ref{sec:k3problem} by taking a Higgsing
residue of the $C_3$
identity~\cite{Benvenuti:2024glr,Hwang:2024hhy}.
The resulting integral identity completes the short
derivation at $k=3$.

We thank Sara Pasquetti for suggesting the argument
used in this appendix.

\subsection{The local identity}
The integration measure is defined in~\eqref{eq:measure}.
The local identity evaluates the two central gauge nodes
connecting $\UU(\Nt_1)$ and $\UU(\Nt_2)$ in the quiver
of section~\ref{sec:k3problem}.
We denote their ranks by $N_L^{\mathrm{short}},N_R^{\mathrm{short}}$, which satisfy
\begin{equation}\label{eq:k3localranks}
\Nt_1+2\Nt_2=3N_R^{\mathrm{short}}+1,\qquad N_L^{\mathrm{short}}=2N_R^{\mathrm{short}}-\Nt_2\geq0.
\end{equation}
The external integration variables are
$x=(x_1,\ldots,x_{\Nt_1})$ and
$y=(y_1,\ldots,y_{\Nt_2})$.
The two central nodes carry adjoints of mass $6\tau_k$,
and all bifundamental pairs have mass $\tau_k$.
Their partition function at fixed $x,y$ is
\begin{align}
\mathcal K_{N_L^{\mathrm{short}},N_R^{\mathrm{short}}}(x,y)
={}&\int d\mu_{N_L^{\mathrm{short}}}(u)\,d\mu_{N_R^{\mathrm{short}}}(v)\,
e^{2\pi i\tau_k\sum_i u_i-4\pi i\tau_k\sum_j v_j}
\notag\\
&\times \prod_{i,j=1}^{N_L^{\mathrm{short}}}\Gamma_h\bigl(6\tau_k+u_i-u_j\bigr)\prod_{i,j=1}^{N_R^{\mathrm{short}}}\Gamma_h\bigl(6\tau_k+v_i-v_j\bigr)
\notag\\
&\times \prod_{i=1}^{N_L^{\mathrm{short}}}\prod_{a=1}^{\Nt_1}\Gamma_h\bigl(\tau_k\pm(u_i-x_a)\bigr)\prod_{i=1}^{N_L^{\mathrm{short}}}\prod_{a=1}^{N_R^{\mathrm{short}}}\Gamma_h\bigl(\tau_k\pm(u_i-v_a)\bigr)
\notag\\
&\times\prod_{i=1}^{N_R^{\mathrm{short}}}\prod_{a=1}^{\Nt_2}\Gamma_h\bigl(\tau_k\pm(v_i-y_a)\bigr).
\end{align}
The local confining identity gives
\begin{equation}\label{eq:k3localidentity}
\begin{aligned}
\mathcal K_{N_L^{\mathrm{short}},N_R^{\mathrm{short}}}(x,y)
={} &
e^{-2\pi i\tau_k\sum_a y_a}
\Gamma_h(6\tau_k)
\\
&\times \prod_{i,j=1}^{\Nt_1}\Gamma_h\bigl(2\tau_k+x_i-x_j\bigr)\prod_{i,j=1}^{\Nt_2}\Gamma_h\bigl(2\tau_k+y_i-y_j\bigr)
\\
&\times \prod_{i=1}^{\Nt_1}\prod_{a=1}^{\Nt_2}\Gamma_h\bigl(3\tau_k\pm(x_i-y_a)\bigr).
\end{aligned}
\end{equation}
The external integration variables $x,y$ satisfy no balancing
condition. The factor $\Gamma_h(6\tau_k)$ cancels one
of the two factors $\Gamma_h(2\tau_k)$ associated
with the trace components of the adjoints, by the
reflection formula~\eqref{eq:mass}.

\subsection{Derivation by a Higgsing residue}
We use the $C_3$ identity~\eqref{eq:deconfsinglets}
with gauge group $\UU(2N_R^{\mathrm{short}})\times \UU(N_R^{\mathrm{short}})$ and flavor rank
$\Nt_1+2\Nt_2=3N_R^{\mathrm{short}}+1$:
\begin{align}
\mathcal C_{N_R^{\mathrm{short}}}(z):={}&
\int d\mu_{2N_R^{\mathrm{short}}}(w)\,d\mu_{N_R^{\mathrm{short}}}(v)\,
e^{2\pi i\tau_k\sum_i w_i-4\pi i\tau_k\sum_j v_j}
\notag\\
&\times \prod_{i,j=1}^{2N_R^{\mathrm{short}}}\Gamma_h\bigl(6\tau_k+w_i-w_j\bigr)\prod_{i,j=1}^{N_R^{\mathrm{short}}}\Gamma_h\bigl(6\tau_k+v_i-v_j\bigr)
\notag\\
&\times \prod_{i=1}^{2N_R^{\mathrm{short}}}\prod_{a=1}^{3N_R^{\mathrm{short}}+1}\Gamma_h\bigl(\tau_k\pm(w_i-z_a)\bigr)\prod_{i=1}^{2N_R^{\mathrm{short}}}\prod_{a=1}^{N_R^{\mathrm{short}}}\Gamma_h\bigl(\tau_k\pm(w_i-v_a)\bigr)
\notag\\
={}&\Gamma_h(6\tau_k)\prod_{i,j=1}^{3N_R^{\mathrm{short}}+1}\Gamma_h\bigl(2\tau_k+z_i-z_j\bigr).
\label{eq:k3localparent}
\end{align}
We specialize the flavor masses to
\begin{equation}
\begin{aligned}
z&=\bigl(x_i;\ y_a+\tau_k,\,
                 y_a-\tau_k+\epsilon_a\bigr),\\
&i=1,\ldots,\Nt_1,\qquad a=1,\ldots,\Nt_2.
\end{aligned}
\end{equation}
The Higgsing residue is the coefficient of
$\prod_{a=1}^{\Nt_2}\Gamma_h(\epsilon_a)$
as the independent regulators $\epsilon_a$ tend
to zero~\cite{Amariti:2025zgj}.

The specialized masses give the factors
\begin{equation}\label{eq:k3pinchpair}
\Gamma_h(w_i-y_a)
\Gamma_h(y_a+\epsilon_a-w_i).
\end{equation}
The contour separates their leading poles at $w_i=y_a$
and $w_i=y_a+\epsilon_a$, which collide as
$\epsilon_a\to0$.
We initially take $\omega_1,\omega_2$ with positive
imaginary parts. Nonzero lattice shifts and the positive
imaginary mass offsets of the adjoints and bifundamentals
keep the other pole families separated.
Generic external integration variables distinguish the collisions
associated with different values of $a$.

The remaining factors of the integrand, denoted by
$F(w;\epsilon)$, are regular at $w=y$, $\epsilon=0$.
The measure~\eqref{eq:measure} and the residue
normalization~\eqref{eq:residueapp} give
\begin{equation}
\lim_{\epsilon\to0}
\frac{1}{\Gamma_h(\epsilon)}
\int_{\mathcal C}
\frac{dw}{\sqrt{-\omega_1\omega_2}}\,
\Gamma_h(w-y)\Gamma_h(y+\epsilon-w)F(w;\epsilon)
=F(y;0).
\end{equation}
Each regulator $\epsilon_a$ selects one integration variable
at $w=y_a$. A collision of $p$ integration variables at the same
$y_a$ has pole degree
$2p-p(p-1)-p=p(2-p)$, including the vector-multiplet
zeros and the integration measure. Only $p=1$
produces the required simple pole.

Distinct $y_a$ therefore fix $\Nt_2$ distinct integration variables.
Permutation symmetry gives the residual Weyl factor
\begin{equation}\label{eq:k3pinchWeyl}
\frac{1}{(2N_R^{\mathrm{short}})!}\frac{(2N_R^{\mathrm{short}})!}{(2N_R^{\mathrm{short}}-\Nt_2)!}
=\frac{1}{N_L^{\mathrm{short}}!},
\qquad N_L^{\mathrm{short}}=2N_R^{\mathrm{short}}-\Nt_2.
\end{equation}
The $\UU(N_R^{\mathrm{short}})$ measure is unchanged.

The factors coupling a remaining integration variable $u_i$
to a fixed integration variable $y_a$ cancel by the reflection
formula~\eqref{eq:mass}:
\begin{equation}
\frac{\Gamma_h(6\tau_k\pm(u_i-y_a))}
     {\Gamma_h(\pm(u_i-y_a))}
\Gamma_h(\pm(u_i-y_a))
\Gamma_h(2\tau_k\pm(u_i-y_a))=1.
\end{equation}
The links from the fixed integration variables to the second node
give the bifundamental contribution $\prod_{i=1}^{N_R^{\mathrm{short}}}\prod_{a=1}^{\Nt_2}\Gamma_h\bigl(\tau_k\pm(v_i-y_a)\bigr)$.
The remaining gauge integral is therefore
$\mathcal K_{N_L^{\mathrm{short}},N_R^{\mathrm{short}}}(x,y)$.

The contribution from a single fixed integration variable reduces
by the reflection formula~\eqref{eq:mass} to
\begin{equation}
\Gamma_h(6\tau_k)\Gamma_h(2\tau_k)^2
=\Gamma_h(2\tau_k).
\end{equation}
The contribution from two fixed integration variables reduces
by the reflection formula~\eqref{eq:mass} to
\begin{equation}
\begin{aligned}
&\frac{\Gamma_h(6\tau_k\pm(y_a-y_b))}
      {\Gamma_h(\pm(y_a-y_b))}
\bigl[
\Gamma_h(\pm(y_a-y_b))
\Gamma_h(2\tau_k\pm(y_a-y_b))
\bigr]^2
\\
&\qquad=
\Gamma_h(\pm(y_a-y_b))
\Gamma_h(2\tau_k\pm(y_a-y_b)).
\end{aligned}
\end{equation}
The fixed integration variables and their couplings to $x$
give the finite factor
\begin{equation}
\begin{aligned}
P(x,y)={}&
\Gamma_h(2\tau_k)^{\Nt_2}\prod_{i=1}^{\Nt_1}\prod_{a=1}^{\Nt_2}\Gamma_h\bigl(\tau_k\pm(x_i-y_a)\bigr)
\\
&\times
\prod_{1\leq a<b\leq\Nt_2}
\Gamma_h\bigl(\pm(y_a-y_b)\bigr)
\Gamma_h\bigl(2\tau_k\pm(y_a-y_b)\bigr).
\end{aligned}
\end{equation}
The FI term contributes
$e^{2\pi i\tau_k\sum_a y_a}$.
The residue of the gauge integral is therefore
\begin{equation}\label{eq:k3localresleft}
\lim_{\epsilon_a\to0}
\frac{\mathcal C_{N_R^{\mathrm{short}}}(z)}
{\prod_{a=1}^{\Nt_2}\Gamma_h(\epsilon_a)}
=
e^{2\pi i\tau_k\sum_a y_a}
P(x,y)\mathcal K_{N_L^{\mathrm{short}},N_R^{\mathrm{short}}}(x,y).
\end{equation}
The coefficient of
$\prod_{a=1}^{\Nt_2}\Gamma_h(\epsilon_a)$
in the adjoint contribution $\prod_{i,j=1}^{3N_R^{\mathrm{short}}+1}\Gamma_h\bigl(2\tau_k+z_i-z_j\bigr)$ is
\begin{equation}
\begin{aligned}
Q(x,y)={}&
\prod_{i,j=1}^{\Nt_1}\Gamma_h\bigl(2\tau_k+x_i-x_j\bigr)\Gamma_h(2\tau_k)^{2\Nt_2}
\\
&\times \prod_{i=1}^{\Nt_1}\prod_{a=1}^{\Nt_2}\Gamma_h\bigl(\tau_k\pm(x_i-y_a)\bigr)\prod_{i=1}^{\Nt_1}\prod_{a=1}^{\Nt_2}\Gamma_h\bigl(3\tau_k\pm(x_i-y_a)\bigr)
\\
&\times
\prod_{1\leq a<b\leq\Nt_2}
\Gamma_h\bigl(2\tau_k\pm(y_a-y_b)\bigr)^2
\Gamma_h\bigl(\pm(y_a-y_b)\bigr).
\end{aligned}
\end{equation}
Each regulated pair contributes
$\Gamma_h(\epsilon_a)\Gamma_h(4\tau_k-\epsilon_a)$,
with $\Gamma_h(4\tau_k)=\Gamma_h(\omega)=1$.
The additional factors
$\Gamma_h(4\tau_k\pm(y_a-y_b))$ cancel by the
reflection formula~\eqref{eq:mass}.
Consequently,
\begin{equation}
\begin{aligned}
\frac{Q(x,y)}{P(x,y)}
={} &
\prod_{i,j=1}^{\Nt_1}\Gamma_h\bigl(2\tau_k+x_i-x_j\bigr)\prod_{i,j=1}^{\Nt_2}\Gamma_h\bigl(2\tau_k+y_i-y_j\bigr)
\\
&\times \prod_{i=1}^{\Nt_1}\prod_{a=1}^{\Nt_2}\Gamma_h\bigl(3\tau_k\pm(x_i-y_a)\bigr).
\end{aligned}
\end{equation}
Equations~\eqref{eq:k3localparent}
and~\eqref{eq:k3localresleft} then give
\eqref{eq:k3localidentity}, including its singlet
contribution and FI phase.

\subsection{The short sequence completed: rank domain}
The two central ranks are
\begin{equation}
N_L^{\mathrm{short}}=\frac{2\Nt_1+\Nt_2-2}{3},
\qquad
N_R^{\mathrm{short}}=\frac{\Nt_1+2\Nt_2-1}{3},
\end{equation}
in agreement with the quiver
of section~\ref{sec:k3problem}.
The remainders $\Nt_1\equiv2$ and $\Nt_2\equiv1\pmod3$
ensure that $N_L^{\mathrm{short}},N_R^{\mathrm{short}}>0$ whenever both magnetic ranks
are positive.

The phase in~\eqref{eq:k3localidentity} shifts the FI
parameter of $\UU(\Nt_2)$ from $-\eta_2-2\tau_k$
to $-\eta_2$. The final FI parameters are therefore
$(-\eta_1,-\eta_2)$.
The factors associated with the adjoint traces cancel
by the reflection formula~\eqref{eq:mass}:
\begin{equation}
\Gamma_h(2\tau_k)\Gamma_h(6\tau_k)
\Gamma_h(2\tau_k)\Gamma_h(6\tau_k)=1.
\end{equation}
The nine Aharony dualities produce the eighteen monopole
contributions in~\eqref{eq:monopoles}.
The meson contributions reproduce~\eqref{eq:mesons}
at $k=3$, while the elementary contact phases sum to
\begin{equation}
\Phi_{\rm bg}
=-\frac32\bigl[
(2\eta_1+\eta_2)\mathcal B_1
+(\eta_1+2\eta_2)\mathcal B_2
\bigr],
\end{equation}
as in~\eqref{eq:mainidentity}.

For positive electric and magnetic ranks, the intermediate
ranks in table~\ref{tab:k3naive} are nonnegative when
\begin{equation}
f_1-q_1+q_2\geq0.
\end{equation}
The sequence beginning at node $2$ instead requires
\begin{equation}
f_2-q_2+q_1\geq1.
\end{equation}
The two expressions satisfy
\begin{equation}
(f_1-q_1+q_2)+(f_2-q_2+q_1)=f_1+f_2\geq1.
\end{equation}
If the first condition fails, the second necessarily
holds. At least one orientation therefore has
nonnegative intermediate ranks.

The $N_f=N$ limit of Aharony duality
in section~\ref{sec:tools} removes the gauge integration
and leaves the meson and monopole contributions.
The inverse identity applies when the electric rank
is zero. In both directions we include all singlet
contributions and the background phase.
Composing the two identities gives one: the singlet
contributions cancel by the reflection
formula~\eqref{eq:mass}, and the background phases cancel.

The $C_3$ tail with flavor rank one has no gauge
integration, and its identity reduces to
\begin{equation}
\Gamma_h(6\tau_k)\Gamma_h(2\tau_k)=1
\end{equation}
by the reflection formula~\eqref{eq:mass}.

The tail with flavor rank two contains one $\UU(1)$
gauge node, two fundamental--antifundamental flavor
pairs and a neutral adjoint of mass $6\tau_k$.
The one-monopole confining
identity~\cite{Benini:2017dud,Benvenuti:2024glr} gives
\begin{equation}\label{eq:k3minimalSQED}
\int d\mu_1(w)\,e^{-4\pi i\tau_k w}
\prod_{a=1}^{2}\Gamma_h\bigl(\tau_k\pm(w-z_a)\bigr)
=
e^{-2\pi i\tau_k(z_1+z_2)}\prod_{i,j=1}^{2}\Gamma_h\bigl(2\tau_k+z_i-z_j\bigr).
\end{equation}
The field corresponding to the electric monopole has mass
$4\tau_k=\omega$, so its contribution to the partition function
is $\Gamma_h(\omega)=1$.
Multiplication by the neutral-adjoint contribution
$\Gamma_h(6\tau_k)$ gives the required tail identity.
The phase cancels the FI shift $-2\tau_k$
in~\eqref{eq:tail}.

The confining identities above complete the short
derivation of~\eqref{eq:mainidentity} for all positive
electric and magnetic ranks in the residue class
$(N_1,N_2)\equiv(1,2)\pmod3$.
Exchanging the node labels gives the corresponding
result for $(N_1,N_2)\equiv(2,1)\pmod3$.

A field-theory interpretation
of~\eqref{eq:k3localidentity} requires determining
the superpotential and the operator map.

\section{Generic $k$: derivation of the partition function identity}\label{app:B2}

In this appendix we derive the partition function identities used in section~\ref{sec:generalk} and combine them to obtain~\eqref{eq:mainidentity}.
We use Aharony duality and the confining-tail identity
of section~\ref{sec:tools}. We use the tail ranks given in~\eqref{eq:tail}. We first consider $k\geq3$, $1\leq\ell\leq k-1$ and positive gauge ranks. For an overview of the complete sequence of dualities and confinements, we refer to subsection~\ref{subsec:composition_transformations}.

\subsection{Aharony dualities along the tail}
We consider a $\UU(N)$ node with an adjoint of mass $2\tau_k$ and FI parameter $\lambda$. We denote the total ranks of the neighboring blocks on the left and right by $N_L$ and $N_R$, respectively. The bifundamental pairs connecting these blocks to $\UU(N)$ have masses $k\tau_k$ and $u$, respectively.
The block of rank $N_L$ has no adjoint.

The pair connecting the two neighboring blocks has
mass $(k+2)\tau_k-u$. It cancels the meson of mass
$k\tau_k+u$ generated by the first Aharony duality,
by the reflection formula~\eqref{eq:mass}.

We write $N=kq+\ell$ and deconfine the adjoint using
the tail ranks $N_j^{\mathrm{tail}}$ of~\eqref{eq:tail}.
Aharony duality acts first on $\UU(N)$ and then on
$\UU(N_{k-1}^{\mathrm{tail}}),\ldots,\UU(N_1^{\mathrm{tail}})$.
We number the successive Aharony dualities by $i=0,\ldots,k-1$, starting with the duality on $\UU(N)$, and denote the magnetic rank obtained at step $i$ by $N_i^{\rightarrow}$. We set $N_0^{\mathrm{tail}}=0$ in the rank relations below.
The Aharony rank rule gives
\begin{equation}
\begin{aligned}
N_0^{\rightarrow}&=N_R+N_L-N+N_{k-1}^{\mathrm{tail}},\\
N_i^{\rightarrow}&=N_R+N_{i-1}^{\rightarrow}+N_{k-i-1}^{\mathrm{tail}}-N_{k-i}^{\mathrm{tail}},
\qquad 1\leq i<k.
\end{aligned}
\end{equation}
Consequently,
\begin{equation}\label{eq:Fnormalranks}
N_i^{\rightarrow}=(i+1)N_R+N_L-N+N_{k-i-1}^{\mathrm{tail}},
\qquad 0\leq i<k.
\end{equation}
The last node has rank $N_{k-1}^{\rightarrow}=kN_R+N_L-N$.

We label these gauge nodes by $v_0,\ldots,v_{k-1}$, with $v_i$ having gauge group $\UU(N_i^{\rightarrow})$ at this step. We use the same labels when subsequent dualities change their ranks.
The bifundamental pairs along the chain, including
the pair connecting the block of rank $N_L$ to $v_0$,
have mass $\tau_k$.
The block of rank $N_L$ and the nodes
$v_0,\ldots,v_{k-2}$ carry adjoints of mass $2k\tau_k$,
while $v_{k-1}$ has no adjoint.
The pair connecting the block of rank $N_R$ to
$v_{k-1}$ has mass $2\tau_k-u$.
The mesons generated on the block of rank $N_R$
are included as additional matter.

The FI rule of section~\ref{sec:tools} gives
\begin{equation}\label{eq:FnormalFI}
\begin{aligned}
\eta_{v_i}
&=4\tau_k-2k\tau_k\delta_{i,\ell-1},
&&0\leq i\leq k-2,\\
\eta_{v_{k-1}}
&=-\lambda-2(k-\ell-1)\tau_k.
\end{aligned}
\end{equation}
The FI parameter of the neighboring block of rank $N_L$
shifts by $\lambda-2(\ell-1)\tau_k$.
The block of rank $N_R$ receives a shift $k\lambda$
when it is gauged.

\subsection{Reconstruction of a confining tail}
We apply Aharony deconfinement to the adjoint
at $v_{k-2}$. The auxiliary node has rank $N_{k-2}^{\rightarrow}$
and FI parameter $\gamma$, and is connected
to $v_{k-2}$ by a bifundamental pair of mass $k\tau_k$.
The FI parameter of $v_{k-2}$ shifts by $-\gamma$.

Aharony duality then acts in the order
\begin{equation}\label{eq:Rorder}
v_{k-2},v_{k-3},\ldots,v_0.
\end{equation}
The magnetic ranks $N_i^{\leftarrow}$ satisfy
\begin{equation}
\begin{aligned}
N_{k-2}^{\leftarrow}&=N_{k-3}^{\rightarrow}+N_{k-1}^{\rightarrow},\\
N_i^{\leftarrow}&=N_{i-1}^{\rightarrow}+N_{i+1}^{\leftarrow}+N_{k-1}^{\rightarrow}-N_i^{\rightarrow},
&&1\leq i<k-2,\\
N_0^{\leftarrow}&=N_L+N_1^{\leftarrow}+N_{k-1}^{\rightarrow}-N_0^{\rightarrow}.
\end{aligned}
\end{equation}
Equations~\eqref{eq:Fnormalranks}
and~\eqref{eq:tail} give
\begin{equation}\label{eq:Rnewranks}
N_i^{\leftarrow}=(k-i)N_{k-2}^{\rightarrow}+[\ell-i]_+,
\qquad 0\leq i\leq k-2.
\end{equation}
In particular, the node $v_0$ has rank
$N_0^{\leftarrow}=kN_{k-2}^{\rightarrow}+\ell$.

We denote the neighboring block of rank $N_L$ by $L$.
The auxiliary node and the nodes
$v_{k-2},v_{k-3},\ldots,v_1$ form a confining tail
attached to $v_0$.
Their ranks and FI parameters, ordered from the
auxiliary node, are
\begin{equation}\label{eq:Rtaildata}
\begin{aligned}
N_j^{\mathrm{tail}\prime}&=jN_{k-2}^{\rightarrow}+[j-k+\ell]_+,\\
\eta'_j&=4\tau_k-2k\tau_k\delta_{j,k-\ell},
\qquad 1\leq j\leq k-1.
\end{aligned}
\end{equation}
The bifundamental pairs have mass $\tau_k$,
and the adjoints have mass $2k\tau_k$.
These data agree with~\eqref{eq:tail} for flavor
rank $kN_{k-2}^{\rightarrow}+\ell$, equal to the rank of $v_0$.

The FI parameter immediately before the duality
at $v_i$ is
\begin{equation}\label{eq:Rbeta}
\begin{aligned}
\beta_i
&=\sum_{a=i}^{k-2}
\bigl(4\tau_k-2k\tau_k\delta_{a,\ell-1}\bigr)
-\gamma\\
&=\begin{cases}4(k-1-i)\tau_k-2k\tau_k-\gamma, & i<\ell,\\4(k-1-i)\tau_k-\gamma, & i\geq\ell.\end{cases}
\qquad 0\leq i\leq k-2.
\end{aligned}
\end{equation}
The term $-\gamma$ comes from Aharony deconfinement.
Each duality reverses the FI parameter of its node
and shifts those of its neighbors.
The final FI parameters are therefore
\begin{equation}
\begin{aligned}
\eta'_{v_i}
&=-\beta_i+\beta_{i-1}
=4\tau_k-2k\tau_k\delta_{i,\ell},
&&1\leq i\leq k-2,\\
\eta'_{\rm aux}
&=\gamma+\beta_{k-2}
=4\tau_k-2k\tau_k\delta_{\ell,k-1}.
\end{aligned}
\end{equation}
Ordering these nodes from the auxiliary node
gives the FI parameters in~\eqref{eq:Rtaildata}.

Each Aharony duality in the sequence~\eqref{eq:Rorder} changes the mass of the bifundamental pair connecting $v_i$ to its left neighbor from $\tau_k$ to $k\tau_k$.
The meson on the left neighbor has mass $2\tau_k$
and pairs with its adjoint of mass $2k\tau_k$.
Their contributions cancel by the reflection
formula~\eqref{eq:mass}, since
$2\tau_k+2k\tau_k=2\omega$.

The right neighbor instead receives an adjoint
meson of mass $2k\tau_k$.
When the left neighbor is dualized, the connecting
bifundamental pair returns to mass $\tau_k$.
These steps reconstruct the adjoints and
bifundamentals of the tail in~\eqref{eq:Rtaildata}.
The mesons connecting the left neighbor to the
reconstructed tail have mass
$(k+1)\tau_k=\omega$. The contributions of each conjugate pair
to the partition function cancel by the reflection formula~\eqref{eq:mass}.

The bifundamental pair connecting the node being
dualized to $v_{k-1}$ initially has mass $\tau_k$.
Each duality increases the mass of the meson
connecting the next node to $v_{k-1}$ by $\tau_k$.
The last duality, at $v_0$, therefore acts on a
pair of mass $(k-1)\tau_k$ and gives a dual pair
of mass $2\tau_k$.

The same duality generates a bifundamental meson
of mass $k\tau_k$ between the neighboring block
$L$ and $v_{k-1}$. The pair between $L$ and $v_0$
also has mass $k\tau_k$.
The three bifundamental masses are thus
\begin{equation}\label{eq:Rtriangle}
m_{Lv_0}=k\tau_k,\qquad
m_{v_0v_{k-1}}=2\tau_k,\qquad
m_{Lv_{k-1}}=k\tau_k.
\end{equation}

The Aharony dualities in the sequence~\eqref{eq:Rorder} generate adjoint mesons on $v_{k-1}$ with masses $2s\tau_k$, $s=1,\ldots,k-1$.
Denoting the integration variables of this node by $x$,
their combined contribution is
\begin{equation}\label{eq:Rmultipleadj}
\prod_{s=1}^{k-1}\prod_{i,j=1}^{N_{k-1}^{\rightarrow}}\Gamma_h\bigl(2s\tau_k+x_i-x_j\bigr)
=\prod_{i,j=1}^{N_{k-1}^{\rightarrow}}\Gamma_h\bigl(2\tau_k+x_i-x_j\bigr).
\end{equation}
The factors with $2\leq s\leq k-1$ cancel under
$s\leftrightarrow k+1-s$ by the reflection
formula~\eqref{eq:mass}.
For odd $k$, the adjoint with
$s=(k+1)/2$ has mass $\omega$. Its contribution to the partition
function equals one by the reflection formula~\eqref{eq:mass}
and $\Gamma_h(\omega)=1$.
The node $v_{k-1}$ therefore carries a single
adjoint of mass $2\tau_k$.
The block $L$ and the node $v_0$ have no adjoint.

The Aharony duality on $v_0$ reverses its FI parameter and shifts that of $L$ by $\beta_0$.
The node $v_{k-1}$ receives a shift $\beta_i$
at every duality.
Equation~\eqref{eq:Rbeta} therefore gives
\begin{equation}\label{eq:RoutsideFI}
\begin{aligned}
\eta'_{v_0}
&=-\beta_0,\\
\eta'_L
&=\eta_L+\beta_0,\\
\eta'_{v_{k-1}}
&=\eta_{v_{k-1}}+\sum_{i=0}^{k-2}\beta_i\\
&=\eta_{v_{k-1}}
+2k(k-1-\ell)\tau_k-(k-1)\gamma.
\end{aligned}
\end{equation}

\subsection{Exact singlet prefactor of the local move}
Aharony deconfinement at $v_{k-2}$ introduces
the singlet contribution
\begin{equation}
\Gamma_h\bigl(\omega+kN_{k-2}^{\rightarrow}\tau_k+\gamma/2\bigr)
\Gamma_h\bigl(\omega+kN_{k-2}^{\rightarrow}\tau_k-\gamma/2\bigr).
\end{equation}
Each Aharony duality in the sequence~\eqref{eq:Rorder} also generates two monopole flippers. Their mass parameters are
$c_i+\beta_i/2$ and $c_i-\beta_i/2$, where
$\beta_i$ is given in~\eqref{eq:Rbeta}.
The Aharony monopole mass formula, evaluated with
the ranks in~\eqref{eq:Fnormalranks}
and~\eqref{eq:Rnewranks}, gives
\begin{equation}\label{eq:Rmoncenter}
c_i=\begin{cases}\omega+kN_{k-2}^{\rightarrow}\tau_k+k\tau_k, & i<\ell,\\\omega+kN_{k-2}^{\rightarrow}\tau_k, & i\geq\ell,\end{cases}
\qquad 0\leq i\leq k-2.
\end{equation}
The complete singlet contribution is
\begin{equation}\label{eq:Rprefactor}
\begin{aligned}
\mathcal K_{k,\ell}(N_{k-2}^{\rightarrow};\gamma)
={}&
\Gamma_h\bigl(\omega+kN_{k-2}^{\rightarrow}\tau_k+\gamma/2\bigr)
\Gamma_h\bigl(\omega+kN_{k-2}^{\rightarrow}\tau_k-\gamma/2\bigr)
\\
&\times
\prod_{i=0}^{k-2}
\Gamma_h\left(c_i+\frac{\beta_i}{2}\right)
\Gamma_h\left(c_i-\frac{\beta_i}{2}\right).
\end{aligned}
\end{equation}
The two singlets from Aharony deconfinement and
the two monopole flippers from each of the $k-1$
dualities give $2k$ contributions.
The charged mesons are included in the matter
described above or cancel by the reflection
formula~\eqref{eq:mass}.
The contact terms give the FI shifts
in~\eqref{eq:Rtaildata} and~\eqref{eq:RoutsideFI},
with no additional background phase.

We combine the singlet contributions at generic $\gamma$
and use the reflection formula~\eqref{eq:mass}
without fixing its value.

\subsection{Reconfinement}
We denote by $v_L$ the gauge node in the neighboring block $L$ connected to both $v_0$ and $v_{k-1}$ by bifundamental pairs of mass $k\tau_k$. We apply Aharony duality to $v_L$.
This duality generates adjoint mesons of mass
$2k\tau_k$ on both nodes.
The meson on $v_{k-1}$ pairs with its adjoint
of mass $2\tau_k$.
The bifundamental meson between $v_0$ and
$v_{k-1}$ also has mass $2k\tau_k$ and pairs
with the existing bifundamental of mass $2\tau_k$.
Both cancellations follow from the reflection
formula~\eqref{eq:mass}.
The dual bifundamental pair between $v_L$ and $v_0$
has mass $\tau_k$.

The node $v_L$ is not connected to the internal
nodes of the reconstructed tail.
Its duality therefore leaves the tail unchanged.
Confinement replaces this tail by an adjoint
of mass $2\tau_k$ on $v_0$, whose contribution
cancels that of the adjoint meson of mass
$2k\tau_k$ by the reflection
formula~\eqref{eq:mass}.
The node $v_0$ consequently has no adjoint,
and Aharony duality applies.
This last duality generates an adjoint of mass
$2\tau_k$ on $v_L$.

The following FI calculation assumes $1\leq\ell<k$.
We denote by $\eta_{v_L}$ the FI parameter of $v_L$ before the sequence of Aharony dualities in~\eqref{eq:Rorder}.
Equation~\eqref{eq:RoutsideFI} gives its value
immediately before duality as
$\eta_{v_L}+\beta_0$.
The duality shifts the FI parameter of $v_0$
by this amount.
Confinement adds $2(\ell-1)\tau_k$, according
to~\eqref{eq:tail}.
The FI parameter of $v_0$ before its last
duality is therefore
\begin{equation}
-\beta_0+\eta_{v_L}+\beta_0
+2(\ell-1)\tau_k
=
\eta_{v_L}+2(\ell-1)\tau_k.
\end{equation}
The last duality then gives
\begin{equation}\label{eq:RloopFI}
\begin{aligned}
\eta_{v_L}^{\rm final}
&=-(\eta_{v_L}+\beta_0)+\eta_{v_L}+2(\ell-1)\tau_k\\
&=\gamma+2(\ell+1-k)\tau_k.
\end{aligned}
\end{equation}
The confining identity also supplies the singlet
contribution
\begin{equation}
\prod_{a=1}^{\min(\ell,k-\ell)}
\Gamma_h(2\omega-2a\tau_k).
\end{equation}
This factor belongs to the reconfinement step
and is separate from~\eqref{eq:Rprefactor}.

\subsection{Composition and rank domain}
We combine the partition function identities derived above to obtain~\eqref{eq:mainidentity}.
The ranks are those defined
in~\eqref{eq:globalrankdata}, with
$N_i=kq_i+\ell_i$ and $0\leq\ell_i<k$.
We also define
\begin{equation}\label{eq:Gdefinitions}
a=(-\ell_1-1)\bmod k,
\qquad 0\leq a<k.
\end{equation}
This integer specifies the position of the
exceptional FI parameter in the tail attached
to the node of rank $\Nt_1$.

The rank relations
\begin{equation}\label{eq:Gjoins}
\Nt_1=\Nt_2+k(q_a-f_2)+\ell_a,\qquad
N_c=kN_{b,k-1}+N_{\mathrm{conf}},\qquad
N_c\equiv N_{\mathrm{conf}}\equiv \ell_b\pmod k
\end{equation}
identify the output of each transformation
with the input of the next.

\paragraph{Rank domain.}
The confining-tail identity~\cite{Benvenuti:2024glr}
applies in the form used here when the flavor
rank is at least $k+1$.
For the sequence beginning at node $1$, the ranks defined in~\eqref{eq:globalrankdata} must satisfy
\begin{equation}\label{eq:Gparentdomain}
\begin{aligned}
\min\{N_1,\Nt_1,N_a,N_a^{\mathrm{rec}},N_b,N_c,N_{\mathrm{conf}}\}&\geq k+1,\\
\Nt_2,\ N_{\mathrm{aux}},\ N_{b,k-1}&\geq1.
\end{aligned}
\end{equation}
The ranks obtained from~\eqref{eq:Fnormalranks} in phase 0 and in loops (a) and (b) must also satisfy
\begin{equation}\label{eq:Gstagedomain}
\begin{aligned}
(i+1)f_1+N_2-N_1+N_{k-i-1}^{\mathrm{tail}}&\geq1,\\
\Nt_2+(k-1-i)(q_a-f_2)+[\ell_a-1-i]_+&\geq1,\\
N_{b,k-1}+(k-1-i)(q_b-\Nt_2)+[\ell_b-1-i]_+&\geq1,
\qquad 0\leq i<k.
\end{aligned}
\end{equation}
The tail ranks associated with $N_1$ are $N_j^{\mathrm{tail}}=jq_1+[j-k+\ell_1]_+$, for $1\leq j<k$, as in~\eqref{eq:tail}, where $[a]_+\equiv\max(a,0)$. We set $N_0^{\mathrm{tail}}=0$ in the rank relations.The three lines correspond to phase 0, loop (a) and loop (b), respectively.

Here $N_{a,k-2}$ and $N_{b,k-2}$, defined in~\eqref{eq:globalrankdata}, are the ranks of the next-to-last nodes after the Aharony dualities along the tails in loops (a) and (b), respectively.
Condition~\eqref{eq:Gparentdomain} makes the internal
ranks of all confining tails positive.
It also gives $N_{a,k-2},N_{b,k-2}\geq1$, since
$N_a^{\mathrm{rec}}=kN_{a,k-2}+\ell_a$ and $N_c=kN_{b,k-2}+\ell_b$, with
$0\leq\ell_a,\ell_b<k$.
The ranks in~\eqref{eq:Rnewranks}
are consequently positive.
Equations~\eqref{eq:Gparentdomain}
and~\eqref{eq:Gstagedomain} thus impose the required
positivity conditions on the intermediate ranks.

The last sequence of Aharony dualities gives a vanishing magnetic rank.
Indeed, $N_c=kN_{b,k-1}+N_{\mathrm{conf}}$ and $N_{\mathrm{conf}}\equiv \ell_b\pmod k$
in~\eqref{eq:Gjoins} give the ranks
\begin{equation}
(k-1-i)\left\lfloor\frac{N_{\mathrm{conf}}}{k}\right\rfloor
+[\ell_b-1-i]_+,
\qquad 0\leq i<k.
\end{equation}
These ranks are positive for $i<k-1$ and vanish
at $i=k-1$.
The remaining nodes form the confining tail
associated with $\UU(N_{\mathrm{conf}})$.

The node of rank $N_{\mathrm{conf}}$ also confines, since
its number of flavors is $N_{\mathrm{tail}}+f_1=N_{\mathrm{conf}}$.
Both steps use the confining limit of Aharony
duality, including the meson and monopole
contributions and the background phase.

The sequence beginning at node $2$ has the same
rank conditions after exchanging
$(N_1,f_1)$ and $(N_2,f_2)$.
The derivation applies whenever either orientation
satisfies~\eqref{eq:Gparentdomain}
and~\eqref{eq:Gstagedomain}.
These conditions are sufficient for this
derivation and are stronger than positivity
of the electric and magnetic ranks.
The extension to smaller tail ranks and additional
zero intermediate ranks established in
Appendix~\ref{app:B1} concerns the short $k=3$
sequence.

\paragraph{Partition-function identity.}
For every $k\ge3$ and all values of the initial electric ranks modulo $k$, whenever either orientation satisfies~\eqref{eq:Gparentdomain} and~\eqref{eq:Gstagedomain} the corresponding sequence gives
\begin{equation}\label{eq:Gtheorem}
 Z_{\rm el}=e^{i\pi\Phi_{\rm bg}}\mathcal S_{\rm mes}\mathcal S_{\rm mon}Z_{\rm mag},\qquad
 \Phi_{\rm bg}=-\frac{k}{2}\big[(2\eta_1+\eta_2)\mathcal B_1+(\eta_1+2\eta_2)\mathcal B_2\big],
\end{equation}
with precisely the two magnetic ranks, flavor masses, meson towers and $6k$ monopoles of the main identity. The $k=2$ case has its separate sequence.

\subsection{Ranks divisible by $k$}
The $C_k$ identity for $N=kq$ includes a singlet
of mass $2k\tau_k$, coupled to the monopole
with flux $(-1,0,\ldots,0)$ at every gauge node
of the tail~\cite{Benvenuti:2024glr}.
We denote the gauge integral without this singlet
contribution by $Z_{\rm bare}(x)$, where
$x=(x_1,\ldots,x_N)$ are the flavor mass parameters.
The confining identity gives
\begin{equation}
\Gamma_h(2k\tau_k)Z_{\rm bare}(x)
=
\frac{\prod_{i,j=1}^{N}\Gamma_h\bigl(2\tau_k+x_i-x_j\bigr)}{\Gamma_h(2\tau_k)}.
\end{equation}
The denominator removes the contribution
of the gauge-singlet trace from the adjoint.
The reflection formula~\eqref{eq:mass} then gives
\begin{equation}\label{eq:Gzerotrace}
Z_{\rm bare}(x)=\prod_{i,j=1}^{N}\Gamma_h\bigl(2\tau_k+x_i-x_j\bigr).
\end{equation}
The gauge integral without the monopole-flipping
singlet therefore reproduces the contribution
of the $\UU(N)$ adjoint, including its trace.
The background BF contribution is included
in the FI parameter of $\UU(N)$ when this flavor
symmetry is gauged.

The tail for $N=kq$ has ranks $N_j^{\mathrm{tail}}=jq$
and FI parameters $4\tau_k$.
Its deconfinement shifts the FI parameter
of $\UU(N)$ by $-2(k-1)\tau_k$.

Equation~\eqref{eq:Rbeta} with $\ell=0$ gives
$\beta_i=4(k-1-i)\tau_k-\gamma$.
The resulting ranks and FI parameters are
\begin{equation}\label{eq:GzeroR}
\begin{aligned}
N_i^{\leftarrow}&=(k-i)N_{k-2}^{\rightarrow},
&&0\leq i\leq k-2,\\
N_j^{\mathrm{tail}\prime}&=jN_{k-2}^{\rightarrow},\qquad \eta'_j=4\tau_k,
&&1\leq j\leq k-1,\\
\eta'_{v_0}&=\gamma-4(k-1)\tau_k,\\
\eta'_L&=\eta_L+4(k-1)\tau_k-\gamma,\\
\eta'_{v_{k-1}}
&=\eta_{v_{k-1}}+2k(k-1)\tau_k-(k-1)\gamma.
\end{aligned}
\end{equation}
The bifundamental and adjoint masses are unchanged.

Reconfinement shifts the FI parameter of $v_0$
by $2(k-1)\tau_k$.
The dualities of $v_L$ and $v_0$ therefore give
\begin{equation}
\begin{aligned}
\eta_{v_L}^{\rm final}
&=-\bigl[\eta_{v_L}+4(k-1)\tau_k-\gamma\bigr]
+\eta_{v_L}+2(k-1)\tau_k\\
&=\gamma-2(k-1)\tau_k.
\end{aligned}
\end{equation}
This agrees with~\eqref{eq:RloopFI} at $\ell=0$.

\subsection{Monopole contributions from Aharony dualities along the tail}
We consider the sequence of Aharony dualities starting at $\UU(N)$ and proceeding along the tail, with $N=kq+\ell$ and $0\leq\ell<k$.
The neighboring blocks have ranks $N_L,N_R$
and bifundamental masses $k\tau_k,u$, respectively.
The FI parameter of $\UU(N)$ before deconfinement
is $\lambda$.
We define
\begin{equation}
C=N_L\tau_k+N_R(\omega-u)-2(N-1)\tau_k,
\qquad d=(\ell-1)\bmod k.
\end{equation}
We denote by $c_i$ the common part of the two monopole flipper masses at the $i$-th Aharony duality.
The Aharony mass and FI rules give, at the
$i$-th duality,
\begin{equation}
\begin{aligned}
\lambda_i
&=
\begin{cases}
\lambda-2d\tau_k+4i\tau_k,
&0\leq i\leq d,\\
\lambda-2d\tau_k+4i\tau_k-2k\tau_k,
&d<i<k,
\end{cases}\\
c_i
&=
\begin{cases}
C+d\tau_k,
&0\leq i\leq d,\\
C+d\tau_k+k\tau_k,
&d<i<k.
\end{cases}
\end{aligned}
\end{equation}
The two monopole mass parameters are consequently
\begin{equation}\label{eq:Gforwardperm}
\begin{aligned}
c_i+\frac{\lambda_i}{2}
&=C+\frac{\lambda}{2}+2i\tau_k,\\
c_i-\frac{\lambda_i}{2}
&=C-\frac{\lambda}{2}
+2[(d-i)\bmod k]\tau_k.
\end{aligned}
\end{equation}
The map $i\mapsto(d-i)\bmod k$ permutes
$0,\ldots,k-1$.
The complete monopole contribution is therefore
\begin{equation}\label{eq:Gforwardproduct}
\mathcal F_k(C,\lambda)
=
\prod_{j=0}^{k-1}
\Gamma_h\left(C+\frac{\lambda}{2}+2j\tau_k\right)
\Gamma_h\left(C-\frac{\lambda}{2}+2j\tau_k\right).
\end{equation}
For $\ell=0$, we have $d=k-1$, so only the first
case occurs.
The same product therefore applies when $N$
is divisible by $k$.

\subsection{Composition of the transformations}\label{subsec:composition_transformations}
\paragraph{Phase 0.}
We begin with phase~0 of the sequence described
in section~\ref{sec:generalk}.
The resulting ranks are
\begin{equation}
N_j^{\mathrm{tail},0}=jq_0-\min(j,\ell_1),
\qquad 1\leq j\leq k.
\end{equation}
The last rank is $\Nt_1=kq_0-\ell_1$.
The nodes with $j<k$ form the confining tail
attached to $\UU(\Nt_1)$, whose adjacent node has
rank $N_{\mathrm{tail}}$.

The other gauge node has rank $N_a$, carries
an adjoint of mass $2\tau_k$ and has FI parameter
$\eta_2$.
The FI parameter of $\UU(\Nt_1)$ is
$-\eta_1-\eta_2-2a\tau_k$, with $a$ defined
in~\eqref{eq:Gdefinitions}.
The two nodes are connected by a bifundamental
pair of mass $k\tau_k$.

\paragraph{First loop.}
We deconfine the adjoint of $\UU(N_a)$ and apply Aharony duality first to this node and then along the tail, with neighboring ranks $N_L=\Nt_1$ and $N_R=f_2$.
The last two ranks are
\begin{equation}
N_{k-1}^{\rightarrow}=kf_2+\Nt_1-N_a=N_{a,k-1}=\Nt_2,
\qquad
N_{k-2}^{\rightarrow}=\Nt_2+q_a-f_2=N_{a,k-2}.
\end{equation}
We apply Aharony deconfinement to the adjoint at $v_{k-2}$, followed by Aharony dualities on $v_{k-2},\ldots,v_0$. These steps reconstruct a confining tail attached to a node of rank $N_a^{\mathrm{rec}}=kN_{a,k-2}+\ell_a=N_0^{\leftarrow}$.

The subsequent Aharony duality, reconfinement
and final Aharony duality give the ranks
$N_{\mathrm{aux}},N_b$ of~\eqref{eq:globalrankdata}.
The node of rank $N_b$ carries an adjoint
of mass $2\tau_k$.
It is connected to two blocks of total rank
$N_{\mathrm{tail}}+N_{\mathrm{aux}}$ by bifundamental pairs of mass $k\tau_k$,
and to $\UU(\Nt_2)$ by a pair of mass $\tau_k$.
The mesons connecting the blocks of total rank
$N_{\mathrm{tail}}+N_{\mathrm{aux}}$ to $\UU(\Nt_2)$ have mass $\omega$;
their conjugate contributions cancel by the
reflection formula~\eqref{eq:mass}.
The resulting matter content allows us to deconfine the adjoint of $\UU(N_b)$ and repeat the sequence of Aharony dualities.

\paragraph{Second loop.}
We deconfine the adjoint of $\UU(N_b)$ and apply Aharony duality first to this node and then along the tail, with neighboring ranks $N_L=N_{\mathrm{tail}}+N_{\mathrm{aux}}$ and $N_R=\Nt_2$.
The last two nodes have ranks $N_{k-1}^{\rightarrow}=N_{b,k-1}$ and $N_{k-2}^{\rightarrow}=N_{b,k-2}$.
We apply Aharony deconfinement to the adjoint at $v_{k-2}$, followed by Aharony dualities on $v_{k-2},\ldots,v_0$. These steps reconstruct a confining tail attached to a node of rank $N_c=kN_{b,k-2}+\ell_b=N_0^{\leftarrow}$.

The next Aharony duality gives magnetic rank
\begin{equation}
N_c+N_{b,k-1}+f_1-N_{\mathrm{aux}}=N_c,
\end{equation}
using $N_{b,k-1}=N_{\mathrm{aux}}-f_1$.
After reconfinement, the final Aharony duality
gives the other node rank
\begin{equation}
N_{\mathrm{tail}}+N_c+f_1-N_c=N_{\mathrm{tail}}+f_1=N_{\mathrm{conf}}.
\end{equation}
The node of rank $N_c$ carries an adjoint
of mass $2\tau_k$.
Its bifundamental pairs with $\UU(N_{\mathrm{conf}})$ and $\UU(N_{b,k-1})$
have masses $k\tau_k$ and $\tau_k$, respectively.
The contributions of the conjugate mesons
between $\UU(N_{\mathrm{conf}})$ and $\UU(N_{b,k-1})$ cancel by the
reflection formula~\eqref{eq:mass}, since
their mass is $\omega$.

\paragraph{Final confinement.}
We deconfine the adjoint of $\UU(N_c)$ and apply the last sequence of Aharony dualities, first to this node and then along the tail, with neighboring ranks $N_{\mathrm{conf}}$ and $N_{b,k-1}$.
The relation $N_c=kN_{b,k-1}+N_{\mathrm{conf}}$ gives magnetic rank zero
at its last step.
The remaining nodes form the confining tail
attached to $\UU(N_{\mathrm{conf}})$, since $N_c$ and $N_{\mathrm{conf}}$ have
the same remainder $\ell_b$ modulo $k$.

Reconfinement generates an adjoint of mass
$2\tau_k$ on $\UU(N_{\mathrm{conf}})$.
Its contribution cancels that of the adjoint
of mass $2k\tau_k$ by the reflection
formula~\eqref{eq:mass}.
The node $\UU(N_{\mathrm{conf}})$ then confines by Aharony duality,
since it has $N_{\mathrm{tail}}+f_1=N_{\mathrm{conf}}$ flavors.
Both confinements include the meson
and monopole contributions.

Aharony duality applied to $\UU(N_{b,k-1})$ gives
\begin{equation}
N_{\mathrm{tail}}+\Nt_2+f_1-N_{b,k-1}=\Nt_1.
\end{equation}
Confinement of the tail attached to $\UU(\Nt_1)$
in phase~0 reproduces its adjoint.
The resulting gauge group is
$\UU(\Nt_1)\times \UU(\Nt_2)$.
Both adjoints have mass $2\tau_k$,
and the bifundamental pair has mass $k\tau_k$.

\paragraph{FI parameters.}
The two Aharony deconfinements introduce independent FI parameters $\gamma_1,\gamma_2$. After the second loop, their coefficients in the gauge FI parameters are
\begin{center}
\begin{tabular}{lrr}
\toprule
node & coefficient of $\gamma_1$ & coefficient of $\gamma_2$\\
\midrule
$\UU(N_{\mathrm{tail}})$ & $1$ & $-1$\\
$\UU(N_{\mathrm{conf}})$ & $-1$ & $0$\\
$\UU(N_c)$ & $0$ & $1$\\
$\UU(N_{b,k-1})$ & $0$ & $-k$\\
$\UU(\Nt_2)$ & $0$ & $0$\\
\bottomrule
\end{tabular}
\end{center}
These coefficients follow by applying~\eqref{eq:RoutsideFI} and~\eqref{eq:RloopFI} at each loop. The last sequence of Aharony dualities adds the FI parameter of $\UU(N_c)$ to that of $\UU(N_{\mathrm{conf}})$, and $k$ times the same parameter to that of $\UU(N_{b,k-1})$. The dependence on $\gamma_2$ cancels at $\UU(N_{b,k-1})$, and the FI coefficients at $\UU(N_{\mathrm{conf}})$ become $(-1,1)$. Confinement of $\UU(N_{\mathrm{conf}})$ adds its FI parameter to that of $\UU(N_{\mathrm{tail}})$, cancelling the remaining dependence on both parameters. The bifundamentals between $\UU(N_{\mathrm{conf}})$ and $\UU(N_{b,k-1})$ have already been integrated out, so this confinement does not shift the FI parameter of $\UU(N_{b,k-1})$. Thus neither parameter enters the surviving gauge integrals.

The FI rules in~\eqref{eq:FnormalFI},
\eqref{eq:RoutsideFI} and~\eqref{eq:RloopFI}
give, immediately before the last Aharony duality,
\begin{equation}\label{eq:GFIcheckpoints}
\eta_{\UU(N_{b,k-1})}=\eta_1+2a\tau_k,
\qquad
\eta_{\UU(\Nt_2)}=-\eta_1-\eta_2-2a\tau_k.
\end{equation}
These expressions hold for arbitrary $\gamma_1,\gamma_2$.
The duality of $\UU(N_{b,k-1})$ reverses its FI parameter
and shifts that of $\UU(\Nt_2)$ by $\eta_1+2a\tau_k$.
The resulting values are
$-\eta_1-2a\tau_k$ and $-\eta_2$.
Confinement of the tail attached to $\UU(\Nt_1)$
adds $2a\tau_k$ to the first parameter.
The magnetic FI parameters are therefore
\begin{equation}
(\eta^{\rm mag}_1,\eta^{\rm mag}_2)
=(-\eta_1,-\eta_2).
\end{equation}

\subsection{Monopole contributions}
The electric monopole mass parameters at zero FI
are
\begin{equation}
\begin{aligned}
C_1&=f_1\omega-\mathcal M_1
+(N_2-2N_1+2)\tau_k,\\
C_2&=f_2\omega-\mathcal M_2
+(N_1-2N_2+2)\tau_k,\\
C_{12}&=(f_1+f_2)\omega-\mathcal M_1-\mathcal M_2
-(N_1+N_2-2)\tau_k.
\end{aligned}
\end{equation}
The two sequences of Aharony dualities in phase~0 generate
$\mathcal F_k(C_1,\eta_1)$ and
$\mathcal F_k(C_{12},\eta_1+\eta_2)$.
Here $\mathcal F_k$ denotes the product of $2k$ monopole-flipper contributions defined in~\eqref{eq:Gforwardproduct}.
In the first loop, the sequence of Aharony dualities starting at $\UU(N_a)$ and proceeding along the tail gives the monopole contribution $\mathcal F_k(C_2,\eta_2)$.
Their product is
\begin{equation}
\mathcal F_k(C_1,\eta_1)\,
\mathcal F_k(C_{12},\eta_1+\eta_2)\,
\mathcal F_k(C_2,\eta_2)
=\mathcal S_{\rm mon}.
\end{equation}
Equation~\eqref{eq:Gforwardproduct} identifies
these contributions with the three towers
in~\eqref{eq:monopoles}, containing $2k$
singlets each.
The result holds for every pair of electric
rank residues modulo $k$.

We keep $\gamma_1,\gamma_2$ arbitrary in the singlet contributions. In the sequence that reconstructs the confining tail, the FI parameter $\beta_i$ of $v_i$ just before its Aharony duality includes the shift $-\gamma$ introduced by Aharony deconfinement, as in~\eqref{eq:Rbeta}. The FI differences inside the reconstructed tail and the sum $\gamma+\beta_{k-2}$ do not depend on $\gamma$. Its confinement therefore applies without fixing $\gamma$.

For a reconstructed rank $N=kq+\ell$, with
$0\leq \ell<k$, the singlet contribution
in~\eqref{eq:Rprefactor} becomes
\begin{equation}\label{eq:GKinterval}
\begin{aligned}
\mathcal K_{k,\ell}(q;\gamma)
={}&\prod_{j=0}^{k-1}
\Gamma_h\left(
\omega+(kq+2j)\tau_k-\frac{\gamma}{2}
\right)\\
&\times\prod_{j=0}^{k-1}
\Gamma_h\left(
\omega+(kq+2j+2\ell-2k+2)\tau_k
+\frac{\gamma}{2}
\right).
\end{aligned}
\end{equation}
For the next sequence of Aharony dualities along the tail, the monopole contribution $\mathcal F_k(C,\lambda)$ has $C=(2-N)\tau_k$ and $\lambda=\gamma+2(\ell+1-k)\tau_k$.
Pairing index $j$ in~\eqref{eq:GKinterval}
with index $k-1-j$ in~\eqref{eq:Gforwardproduct}
gives arguments summing to $2\omega$.
The reflection formula~\eqref{eq:mass} yields
\begin{equation}
\mathcal K_{k,\ell}(q;\gamma)\,
\mathcal F_k\bigl(
(2-N)\tau_k,\,
\gamma+2(\ell+1-k)\tau_k
\bigr)=1.
\end{equation}
This cancellation applies to both loops, with
$(q,\ell,\gamma)=(N_{a,k-2},\ell_a,\gamma_1)$ and
$(N_{b,k-2},\ell_b,\gamma_2)$, including $\ell=0$.

The six remaining Aharony dualities generate
monopole pairs with mass parameters $C\pm E/2$.
We define
\begin{equation}\label{eq:GextraCE}
\begin{aligned}
C_B&=(a+4)\tau_k-C_1,
&
E_B&=-\eta_1-2a\tau_k,\\
C_A&=N_a^{\mathrm{rec}}\tau_k+C_B,
&
E_A&=-\eta_1+2(k-3-a-\ell_a)\tau_k,\\
C_C&=\omega+N_{\mathrm{tail}}\tau_k-(k-2)f_1\tau_k-\mathcal M_1,
&
E_C&=\eta_1+2(a+\ell_a-\ell_b)\tau_k.
\end{aligned}
\end{equation}

The Aharony mass formula and FI rules then give
\begin{center}
\begin{tabular}{lll}
\toprule
duality & $C$ & $E$\\
\midrule
first loop, before reconfinement
& $C_A$ & $E_A+4\tau_k-\gamma_1$\\
first loop, after reconfinement
& $C_B$ & $E_B$\\
second loop, before reconfinement
& $C_C$ & $E_C+\gamma_1-\gamma_2$\\
second loop, after reconfinement
& $2\omega-C_A$ & $-E_A+\gamma_1-4\tau_k$\\
confinement of $\UU(N_{\mathrm{conf}})$
& $2\omega-C_C$ & $-E_C-\gamma_1+\gamma_2$\\
final duality
& $2\omega-C_B$ & $-E_B$\\
\bottomrule
\end{tabular}
\end{center}
For example, the final duality gives monopole
center
\begin{equation}
\omega(\Nt_1+1)-kN_{\mathrm{tail}}\tau_k-\Nt_2\tau_k
-(2k-1)f_1\tau_k-\mathcal M_1
=2\omega-C_B,
\end{equation}
using $kN_{\mathrm{tail}}=(k-1)(\Nt_1-1)+a$.
The other entries follow from the same mass formula.

The pairs in the first and fourth rows,
the second and sixth rows, and the third and
fifth rows cancel by the reflection
formula~\eqref{eq:mass}.
These cancellations hold for independent
$\gamma_1,\gamma_2$.
Both parameters disappear from the singlet contributions at the confinement of $\UU(N_{\mathrm{conf}})$, as they do from the surviving gauge FI parameters. Neither parameter is fixed.

\paragraph{Remaining singlet contributions.}
The additional singlets in the confining-tail
identities contribute the factors
\begin{equation}
F_{\ell}=\prod_{j=1}^{\min(\ell,k-\ell)}
\Gamma_h(2j\tau_k),
\qquad 1\leq \ell<k,
\qquad F_0=1.
\end{equation}
The value $F_0=1$ follows
from~\eqref{eq:Gzerotrace}.
A deconfinement contributes $F_{\ell}$, while
reconfinement contributes its inverse.

The four deconfinements have rank remainders
$\ell_1,\ell_a,\ell_b,\ell_b$.
The four reconfinements have remainders
$\ell_a,\ell_b,\ell_b,(-\ell_1)\bmod k$.
Their combined contribution is
\begin{equation}
\frac{F_{\ell_1}F_{\ell_a} F_{\ell_b}^2}
     {F_{\ell_a} F_{\ell_b}^2F_{(-\ell_1)\bmod k}}
=1,
\end{equation}
since $F_{\ell}=F_{k-\ell}$ for $1\leq \ell<k$.
The cancellation also holds for $\ell_1=0$.

\subsection{Mesons and the background phase}
Phase~0 generates the first-node meson tower
with $2k$ entries, the first $k$ entries of the
second-node tower, and both mixed towers
with $k$ entries each.
The sequence of Aharony dualities along the tail in loop (a) generates the remaining $k$ mesons in the second-node tower.

The changes to the first-node tower concern
only the entries with $j=k-1$ and $j=2k-1$,
whose mass parameters are $\mu_a+\nu_c+2j\tau_k$.
The first loop cancels both entries, and the
second loop restores them.
Confinement of $\UU(N_{\mathrm{conf}})$ cancels the entry
with $j=2k-1$, which the final duality restores.
All these cancellations use the reflection
formula~\eqref{eq:mass}.
The second-node and mixed towers undergo
no further changes.

The final meson mass parameters are therefore
\begin{equation}
\begin{aligned}
&\mu_a+\nu_c+2j\tau_k,\qquad
\mu'_b+\nu'_d+2j\tau_k,
&&0\leq j<2k,\\
&\mu_a+\nu'_b+(k+2j)\tau_k,\qquad
\mu'_b+\nu_a+(k+2j)\tau_k,
&&0\leq j<k.
\end{aligned}
\end{equation}
They reproduce~\eqref{eq:mesons}
for arbitrary flavor mass parameters.

The Aharony background phase depends on the
baryonic mass combinations $\mathcal B_1,\mathcal B_2$,
which are unchanged by equal shifts of the
fundamental and antifundamental mass parameters.
Phase~0 contributes
\begin{equation}
\exp\left\{
-\frac{i\pi k}{2}
\bigl[
(2\eta_1+\eta_2)\mathcal B_1
+(\eta_1+\eta_2)\mathcal B_2
\bigr]
\right\}.
\end{equation}
The sum of the $k$ FI parameters $\lambda_i$, each evaluated just before the corresponding Aharony duality, is $k\lambda$, where $\lambda$ is the FI parameter of $\UU(N)$ before deconfinement.
In loop (a), the sequence of Aharony dualities starts at $\UU(N_a)$ with $\lambda=\eta_2$, so its contribution to the background phase is
\begin{equation}
\exp\left(-\frac{i\pi k\eta_2}{2}\mathcal B_2\right).
\end{equation}

The six remaining dualities contribute background
phases proportional to $\mathcal B_1$.
Their FI parameters are the six entries
in the $E$ column of the table
following~\eqref{eq:GextraCE}.
Their sum vanishes for independent
$\gamma_1,\gamma_2$, so these phases cancel.
The other dualities have no external flavors.

The total background phase is consequently
$e^{i\pi\Phi_{\rm bg}}$, with
\begin{equation}
\Phi_{\rm bg}
=-\frac{k}{2}
\bigl[
(2\eta_1+\eta_2)\mathcal B_1
+(\eta_1+2\eta_2)\mathcal B_2
\bigr],
\end{equation}
in agreement with~\eqref{eq:mainidentity}.

The resulting ranks, matter contributions,
FI parameters and background phase
reproduce~\eqref{eq:mainidentity}.
The derivation applies for $k\geq3$ whenever
either orientation satisfies
\eqref{eq:Gparentdomain} and~\eqref{eq:Gstagedomain},
including the two confinements
described above.
The separate sequence for $k=2$ is given
in section~\ref{sec:k2}.

\section{The Higgsing residue of KP duality}\label{app:C}

In this appendix we evaluate the residue of the
KP identity~\eqref{eq:KPpartitionidentity}
at the mass parameters~\eqref{eq:KPHiggsregulators}
and derive~\eqref{eq:KPHiggsidentitysec5}.
We use the notation of section~\ref{sec:higgsing}
and the normalization of Appendix~\ref{app:A}.

\subsection{The poles selected by the mass deformation}
\label{sec:Cgenericity}

We keep the integration variables $y_a$ of $\UU(N_2)$ fixed
and initially take generic mass parameters
and squashing.
The diagonal mesons $\Sigma^{00}_1$ contribute
\begin{equation}
\Gamma_h\bigl(
\mu_{f_1+a}+\nu_{f_1+a}+2\tau_k
\bigr)
=\Gamma_h(2\omega+\varepsilon_a),
\qquad 1\leq a\leq N_2.
\end{equation}
Each factor has a simple zero as
$\varepsilon_a\to0$.
The off-diagonal mesons and the other diagonal
mesons remain finite at generic parameters.

We denote the magnetic integration variables by $z_i$.
The two flavor factors associated with $y_a$ are
\begin{equation}
\Gamma_h\left(
(2-k)\tau_k+y_a-\frac{\varepsilon_a}{2}-z_i
\right)
\Gamma_h\left(
(2-k)\tau_k-y_a-\frac{\varepsilon_a}{2}+z_i
\right).
\end{equation}
Their leading poles approach the positions
$y_a+(2-k)\tau_k$ and $y_a+(k-2)\tau_k$
from opposite sides of the contour.
The adjoint factors
$\Gamma_h(2\tau_k+z_j-z_i)$
give successive poles separated by $2\tau_k$:
\begin{equation}\label{eq:Cchain}
\zeta_\ell
=y_a+(2\ell-k)\tau_k-\frac{\varepsilon_a}{2},
\qquad 1\leq\ell\leq k-1.
\end{equation}
The last position and the pole of the conjugate
flavor factor are separated by
\begin{equation}\label{eq:Cpinchsep}
\zeta_{k-1}
-\left(
y_a+(k-2)\tau_k+\frac{\varepsilon_a}{2}
\right)
=-\varepsilon_a.
\end{equation}
The conjugate flavor factor evaluated there is
\begin{equation}\label{eq:Cpinchfactor}
\Gamma_h\left(
(2-k)\tau_k-y_a-\frac{\varepsilon_a}{2}
+\zeta_{k-1}
\right)
=\Gamma_h(-\varepsilon_a).
\end{equation}
This pole cancels the diagonal meson zero
by the reflection formula~\eqref{eq:mass}:
\begin{equation}
\Gamma_h(2\omega+\varepsilon_a)
\Gamma_h(-\varepsilon_a)=1.
\end{equation}

\subsection{Selection and normalization of the residue}
\label{sec:Cscope}

We initially choose positive imaginary periods
of irrational ratio sufficiently close to one.
The two flavor factors are
\begin{equation}
\Gamma_h\left(
(2-k)\tau_k+y_a-\frac{\varepsilon_a}{2}-z
\right),
\qquad
\Gamma_h\left(
(2-k)\tau_k-y_a-\frac{\varepsilon_a}{2}+z
\right).
\end{equation}
The contour initially separates their poles.
The leading pole of the first factor is
$z=\zeta_1$.
The leading pole of the second is
$z=y_a+(k-2)\tau_k+\varepsilon_a/2$.

We define
\begin{equation}
p=\left\lceil\frac{k-1}{2}\right\rceil,
\qquad q=k-1-p.
\end{equation}
We continue the mass parameters so that, at
$\varepsilon_a=0$, the first $p$ positions
in~\eqref{eq:Cchain} lie below the real contour
and the remaining $q$ lie above it.
The imaginary part of $y_a$ can be chosen
to realize this separation.
During this continuation, the leading poles
cross the contour before any pole translated
by a nonzero period.
At each crossing we add the corresponding
residue to the integral over the fixed contour.

After taking $r$ successive residues starting
at $\zeta_1$, the factors involving a remaining
integration variable $z$ satisfy
\begin{equation}\label{eq:Cpartialtelescoping}
\begin{aligned}
&\Gamma_h(\zeta_1-z)
\prod_{j=0}^{r-1}
\frac{
\Gamma_h\bigl(2\tau_k\pm(\zeta_1+2j\tau_k-z)\bigr)
}{
\Gamma_h\bigl(\pm(\zeta_1+2j\tau_k-z)\bigr)
}
\\
&\qquad=
\Gamma_h(\zeta_1+2r\tau_k-z)
\frac{\Gamma_h(2\tau_k+z-\zeta_1)}
{\Gamma_h(z-\zeta_1-2(r-1)\tau_k)}.
\end{aligned}
\end{equation}
The first factor on the right gives the next
crossing at $z=\zeta_1+2r\tau_k$.
The other factors introduce no additional
crossing in this continuation.

The poles of the second flavor factor give
successive positions starting at
$y_a+(k-2)\tau_k+\varepsilon_a/2$
and decreasing by $2\tau_k$.
The contour expansion therefore contains terms
with $r$ residues from the first sequence and
$s$ from the second, where
$0\leq r\leq p$ and $0\leq s\leq q$.

For $r,s>0$, the adjoint factor between the
nearest positions of the two sequences is
\begin{equation}\label{eq:Cpartialgap}
\Gamma_h\bigl(
2(r+s-k+1)\tau_k-\varepsilon_a
\bigr).
\end{equation}
At generic squashing this factor supplies
$\Gamma_h(-\varepsilon_a)$ only when
$r+s=k-1$.
The bounds on $r,s$ then require $r=p$ and $s=q$.
Thus only the term occupying all $k-1$ positions
in~\eqref{eq:Cchain} cancels the diagonal meson zero.
The incomplete terms are regular and vanish
after multiplication by
$\Gamma_h(2\omega+\varepsilon_a)$.

For $k=2$, we have $p=1$ and $q=0$.
The residue at $z=\zeta_1$ gives
\begin{equation}
\Gamma_h\left(
(2-k)\tau_k-y_a-\frac{\varepsilon_a}{2}
+\zeta_1
\right)
=\Gamma_h(-\varepsilon_a),
\end{equation}
as in~\eqref{eq:Cpinchfactor}.

We now exclude residues with more than one
integration variable at any of the positions
in~\eqref{eq:Cchain}.
For a fixed $a$, let $n_\ell\geq1$ be the number
of integration variables approaching $\zeta_\ell$,
with $1\leq\ell\leq k-1$.

The two flavor factors supply
$n_1+n_{k-1}$ poles.
The adjoint factors between adjacent positions
supply $\sum_{\ell=1}^{k-2}n_\ell n_{\ell+1}$ poles.
At each position, the vector contribution has
$n_\ell(n_\ell-1)$ zeros, and the integration
differentials supply another $n_\ell$ powers
of the collision scale.
The resulting pole degree is
\begin{equation}\label{eq:Coccupationdegree}
\begin{aligned}
d
&=n_1+n_{k-1}
+\sum_{\ell=1}^{k-2}n_\ell n_{\ell+1}
-\sum_{\ell=1}^{k-1}n_\ell^2\\
&=1-\frac12\left[
(n_1-1)^2+(n_{k-1}-1)^2
+\sum_{\ell=1}^{k-2}(n_{\ell+1}-n_\ell)^2
\right].
\end{aligned}
\end{equation}
A simple pole requires $d=1$, which holds
only for $n_\ell=1$ at every position.
Each $y_a$ therefore fixes exactly $k-1$
distinct integration variables.

Generic differences $y_a-y_c$ keep the positions
associated with different labels distinct.
The $N_2$ regulated flavor pairs consequently
fix $(k-1)N_2$ integration variables, leaving
\begin{equation}\label{eq:Clength}
N'_1=N_1^{\rm KP}-(k-1)N_2.
\end{equation}
Each contour residue has unit coefficient
with the measure~\eqref{eq:measure} and
normalization~\eqref{eq:residueapp}.
The assignments of the fixed positions to
the magnetic integration variables give the Weyl factor
\begin{equation}
\frac{1}{N_1^{\rm KP}!}\,
\frac{N_1^{\rm KP}!}
     {(N_1^{\rm KP}-(k-1)N_2)!}
=\frac{1}{N'_1!}.
\end{equation}
The remaining integration therefore has
the normalized $\UU(N'_1)$ measure.

\subsection{The surviving bifundamental}
\label{sec:Ctelescoping}

We denote the remaining magnetic integration variables
by $q_i$, with $1\leq i\leq N'_1$.
After cancelling the meson zero against
$\Gamma_h(-\varepsilon_a)$, we set
$\varepsilon_a=0$ in the finite factors.
The fixed positions are then
$\zeta_\ell=y_a+(2\ell-k)\tau_k$.

The flavor factors evaluated at $q_i$, together
with the adjoint and vector contributions
between $q_i$ and the fixed positions, give
\begin{equation}\label{eq:Cqfactors}
\begin{aligned}
&\Gamma_h\bigl((2-k)\tau_k+y_a-q_i\bigr)
\Gamma_h\bigl((2-k)\tau_k-y_a+q_i\bigr)
\\
&\quad\times
\prod_{\ell=1}^{k-1}
\frac{
\Gamma_h\bigl(2\tau_k\pm(\zeta_\ell-q_i)\bigr)
}{
\Gamma_h\bigl(\pm(\zeta_\ell-q_i)\bigr)
}
\\
&\qquad=
\Gamma_h(k\tau_k+y_a-q_i)
\Gamma_h(k\tau_k-y_a+q_i).
\end{aligned}
\end{equation}
The relation
$\zeta_{\ell+1}=\zeta_\ell+2\tau_k$
cancels numerator and denominator factors
at adjacent positions.
The flavor factors have arguments
$\zeta_1-q_i$ and $q_i-\zeta_{k-1}$;
they cancel the two boundary denominators.
The remaining numerator factors are precisely
those displayed on the right.

Multiplication over the remaining integration variables
and the $N_2$ regulated flavor pairs gives
\begin{equation}\label{eq:Cbifund}
\prod_{i=1}^{N'_1}\prod_{a=1}^{N_2}
\Gamma_h\bigl(k\tau_k\pm(q_i-y_a)\bigr).
\end{equation}
The residual integral therefore contains
a bifundamental pair of mass $k\tau_k$
between $\UU(N'_1)$ and $\UU(N_2)$.

The factors involving only the fixed positions
$\zeta_1,\ldots,\zeta_{k-1}$ also contribute.
These include
$\Gamma_h(2\tau_k)^{k-1}$ from the diagonal
adjoint components, the remaining adjoint and
vector factors, and the flavor factors evaluated
at the fixed positions.

The separation $2m\tau_k$ occurs $k-1-m$ times
among these positions.
Combining the corresponding adjoint, vector
and flavor factors gives
\begin{equation}\label{eq:Cchainconst}
\begin{aligned}
&\prod_{j=1}^{k-1}\Gamma_h(2j\tau_k)
\prod_{j=1}^{k-2}\Gamma_h(-2j\tau_k)
\\
&\qquad=
\Gamma_h(2\tau_k)
\prod_{j=1}^{k-2}\Gamma_h(-2j\tau_k).
\end{aligned}
\end{equation}
The factors with $2\leq j\leq k-1$ in the
first product cancel under
$j\leftrightarrow k+1-j$ by the reflection
formula~\eqref{eq:mass}.
For odd $k$, the factor with
$j=(k+1)/2$ is $\Gamma_h(\omega)=1$.

The diagonal mesons with $j\ne1$ contribute
\begin{equation}
\begin{aligned}
&\Gamma_h(2k\tau_k)
\prod_{j=2}^{k-1}
\Gamma_h\bigl(2\omega+2(j-1)\tau_k\bigr)
\\
&\qquad=
\left[
\Gamma_h(2\tau_k)
\prod_{j=1}^{k-2}\Gamma_h(-2j\tau_k)
\right]^{-1},
\end{aligned}
\end{equation}
again by the reflection formula~\eqref{eq:mass}.
They therefore cancel~\eqref{eq:Cchainconst}.
The $j=1$ diagonal meson has already cancelled
the pole $\Gamma_h(-\varepsilon_a)$
in~\eqref{eq:Cpinchfactor}.

\subsection{Meson contributions}\label{sec:Ccancellations}

The mesons with one external flavor index
$\alpha$ and one index $a$ associated with
the bifundamentals have mass parameters
\begin{equation}
\mu_\alpha+k\tau_k-y_a+2j\tau_k,
\qquad
\nu_\alpha+k\tau_k+y_a+2j\tau_k,
\qquad 0\leq j<k.
\end{equation}
The magnetic flavor factors evaluated
at the fixed positions satisfy
\begin{equation}
\begin{aligned}
\Gamma_h(2\tau_k-\mu_\alpha+\zeta_\ell)
&=
\Gamma_h\bigl(
2\omega-\mu_\alpha-k\tau_k+y_a
-2(k-\ell)\tau_k
\bigr),\\
\Gamma_h(2\tau_k-\nu_\alpha-\zeta_\ell)
&=
\Gamma_h\bigl(
2\omega-\nu_\alpha-k\tau_k-y_a
-2\ell\tau_k
\bigr).
\end{aligned}
\end{equation}
The reflection formula~\eqref{eq:mass}
cancels these factors against the mesons
with $j=k-\ell$ and $j=\ell$, respectively.
As $\ell$ runs from $1$ to $k-1$, these
cancellations remove every entry with $j\geq1$.

The surviving $j=0$ entries contribute
\begin{equation}
\prod_{a=1}^{N_2}\prod_{\alpha=1}^{f_1}
\Gamma_h(\mu_\alpha+k\tau_k-y_a)
\Gamma_h(\nu_\alpha+k\tau_k+y_a)
=
\mathcal F_{N_2}(\mu,\nu;y).
\end{equation}
These are the new fundamental and antifundamental
flavors of $\UU(N_2)$ in~\eqref{eq:KPlocalWsec5}.
The mesons built from two external quarks
are unaffected and contribute
$\mathcal M_{f_1}(\mu,\nu)$.

We now consider two distinct integration variables $y_a$ and $y_c$ of $\UU(N_2)$, with $a\neq c$.
Their off-diagonal mesons contribute
\begin{equation}
\prod_{j=0}^{k-1}
\Gamma_h\bigl(2(k+j)\tau_k\pm(y_a-y_c)\bigr).
\end{equation}

We first combine the vector and adjoint
contributions between the two sets of fixed
positions with the magnetic flavors associated
with $c$.
Applying~\eqref{eq:Cqfactors} at each position
$\zeta_\ell^a$ gives
\begin{equation}
\prod_{\ell=1}^{k-1}
\Gamma_h\bigl(2(k-\ell)\tau_k-y_a+y_c\bigr)
\Gamma_h(2\ell\tau_k+y_a-y_c).
\end{equation}
Here $\zeta_\ell^a$ denotes~\eqref{eq:Cchain}
with integration variable $y_a$ and
$\varepsilon_a=0$.

The magnetic flavors associated with $a$,
evaluated at the positions $\zeta_\ell^c$,
give
\begin{equation}
\prod_{\ell=1}^{k-1}
\Gamma_h\bigl(y_a-y_c-2(\ell-1)\tau_k\bigr)
\Gamma_h\bigl(2(\ell+1-k)\tau_k-y_a+y_c\bigr).
\end{equation}
The reflection formula~\eqref{eq:mass}
pairs these factors with the off-diagonal mesons
of masses
$2(k+\ell)\tau_k-y_a+y_c$ and
$2(2k-\ell)\tau_k+y_a-y_c$, respectively.
This cancels all off-diagonal meson entries
with $j\geq1$.

The two $j=0$ entries have masses
$2k\tau_k\pm(y_a-y_c)$.
They cancel the factors of masses
$2\tau_k\mp(y_a-y_c)$ obtained from the vector,
adjoint and magnetic flavor contributions,
by the reflection formula~\eqref{eq:mass}.
The remaining product is
\begin{equation}
\prod_{j=2}^{k-1}
\Gamma_h(2j\tau_k-y_a+y_c)
\Gamma_h(2j\tau_k+y_a-y_c)=1,
\end{equation}
where the reflection formula~\eqref{eq:mass}
pairs $j$ with $k+1-j$.
Thus all contributions involving two distinct
indices $a,c$ cancel.

\subsection{Monopole contributions and background phase}

The regulated flavor pairs satisfy
\begin{equation}
\sum_{a=1}^{N_2}
\bigl(\mu_{f_1+a}+\nu_{f_1+a}\bigr)
=
2kN_2\tau_k+\sum_{a=1}^{N_2}\varepsilon_a.
\end{equation}
Using $N=N_1$ and $N_f=f_1+N_2$
in~\eqref{eq:KPmonopoles}, we obtain
\begin{equation}
\begin{aligned}
\lim_{\varepsilon_a\to0}m_{v_j^\pm}
={}&
\pm\frac{\eta_1}{2}
+f_1\omega
-\frac12\sum_{\alpha=1}^{f_1}
(\mu_\alpha+\nu_\alpha)\\
&+(N_2-2N_1+2+2j)\tau_k,
\qquad 0\leq j<k.
\end{aligned}
\end{equation}
The monopole contribution is therefore
$\mathcal V_{N_1,N_2,f_1}(\mu,\nu;\eta_1)$
in~\eqref{eq:KPHiggsfactors}.

The baryonic mass sum entering the KP phase is
\begin{equation}
\sum_{\alpha=1}^{f_1+N_2}(\mu_\alpha-\nu_\alpha)
=
\mathcal B_1+2\sum_{a=1}^{N_2}y_a.
\end{equation}
The fixed integration variables also contribute to the
magnetic FI exponential.
Their sum for each index $a$ is
\begin{equation}
\lim_{\varepsilon_a\to0}
\sum_{\ell=1}^{k-1}\zeta_\ell
=
(k-1)y_a
+\tau_k\sum_{\ell=1}^{k-1}(2\ell-k)
=(k-1)y_a.
\end{equation}
Since the magnetic FI parameter is $-\eta_1$,
multiplication of its fixed integration variable contribution
by the KP background phase gives
\begin{equation}
\begin{aligned}
&\exp\left[
-\frac{i\pi k\eta_1}{2\omega_1\omega_2}
\left(\mathcal B_1+2\sum_a y_a\right)
\right]
\exp\left[
\frac{i\pi\eta_1}{\omega_1\omega_2}
(k-1)\sum_a y_a
\right]\\
&\qquad=
\exp\left[
-\frac{i\pi\eta_1}{\omega_1\omega_2}
\left(\frac{k}{2}\mathcal B_1+\sum_a y_a\right)
\right].
\end{aligned}
\end{equation}
This is the phase in~\eqref{eq:KPHiggsidentitysec5}.

\subsection{The resulting identity}

The remaining gauge integration has rank $N'_1$,
flavor mass parameters
$2\tau_k-\nu_\alpha$, $2\tau_k-\mu_\alpha$,
FI parameter $-\eta_1$ and bifundamental mass
$k\tau_k$.
It is therefore
$\mathcal I_{N'_1}
(2\tau_k-\nu,2\tau_k-\mu;y;-\eta_1)$.

The meson, monopole and additional flavor
contributions are
$\mathcal M_{f_1}(\mu,\nu)$,
$\mathcal V_{N_1,N_2,f_1}(\mu,\nu;\eta_1)$
and $\mathcal F_{N_2}(\mu,\nu;y)$.
Together with the phase computed above,
they reproduce~\eqref{eq:KPHiggsidentitysec5}.

The calculation uses generic squashing.
At values where additional poles or zeros
coincide, we take the limit of the complete
identity after combining its factors.

\subsection{Gauging the second node}
\label{sec:Djointgauging}

We multiply both sides
of~\eqref{eq:KPHiggsidentitysec5}
by the $\UU(N_2)$ measure, adjoint and external
flavor contributions, and FI exponential,
and integrate over $y$.
The phase proportional to $\sum_a y_a$
shifts the second-node FI parameter by $\eta_1$.
The resulting two-node identity has FI parameters
$(-\eta_1,\eta_2+\eta_1)$.

\section{Asymptotic phases of the real mass flow}
\label{app:flowphase}\label{sec:flowphase}

In this appendix we compute the background contact phase generated by the real mass flow
of section~\ref{sec:4d3d}. We include the contributions of the heavy fields, the classical
FI terms and the phase produced by confinement of the additional magnetic sector.

We keep $\omega_1,\omega_2$ independent. The asymptotic formula~\eqref{eq:asymptotics}
expresses the heavy-field contributions as $\exp[i\pi P/(\omega_1\omega_2)]$.
A pair $\Gamma_h(s+a)\Gamma_h(-s+b)$, with $s\to+\infty$ and fixed $a,b$,
has cancelling powers of $\zeta$ and gives
\begin{equation}\label{eq:flowpair}
\begin{aligned}
P
&=\frac12\big[(s+a-\omega)^2-(-s+b-\omega)^2\big]
\\
&=(a+b-2\omega)\left(s+\frac{a-b}{2}\right).
\end{aligned}
\end{equation}
The quadratic terms in $s$ therefore cancel within each pair. The inverse gamma functions
in the vector-multiplet measure contribute with the opposite sign.

We use the combinations $d_r,h_r$ defined in~\eqref{eq:flowheavymasscombinations},
with $d_r=\eta'_r-\eta_r$. The axial and baryonic mass sums are $\mathcal M_r$
and $\mathcal B_r$, defined in~\eqref{eq:M12} and~\eqref{eq:baryonicmasses}.

The balancing conditions~\eqref{eq:balancingsec6} and the magnetic ranks~\eqref{eq:dualranks} give
\begin{equation}\label{eq:flowbalance}
\begin{aligned}
2\mathcal M_1+2f_1\bigl[\omega-(2-k)\tau_k\bigr]
&=d_1+2\tau_k(2\Nt_1-\Nt_2),
\\
2\mathcal M_2+2f_2\bigl[\omega-(2-k)\tau_k\bigr]
&=d_2+2\tau_k(2\Nt_2-\Nt_1).
\end{aligned}
\end{equation}
These relations determine the cancellations between the heavy flavor contributions
and those of the adjoints and bifundamentals.

The table collects the heavy-field contributions to $P$~\eqref{eq:flowpair}.
The magnetic integration variables follow~\eqref{eq:magneticmassflowsec6}, with color indices suppressed. The electric integration variables are denoted by $\sigma_r$.
\begin{center}
\renewcommand{\arraystretch}{1.4}
\begin{tabular}{@{}ll@{}}
\toprule
Fields & Contribution to $P$\\
\midrule
Electric flavor at $\sigma_r$ & $-d_r(s+\sigma_r-h_r/2)$\\
Magnetic flavor at $x_r$ & $(d_r-6k\tau_k)(s+x_r-h_r/2)$\\
Adjoint and vector multiplet & $4\tau_k(s+x_r-y_r)$\\
Bifundamentals & $-2\tau_k(s+x_r-y_{3-r})$\\
\bottomrule
\end{tabular}
\end{center}

The adjoint and vector contributions connect the two color blocks at the same node.
The bifundamental contributions connect blocks with different shifts at opposite nodes.
Their coefficients follow from~\eqref{eq:flowpair}:
\begin{equation}
2(2\tau_k-\omega)+2\omega=4\tau_k,
\qquad
2(k\tau_k-\omega)=-2\tau_k.
\end{equation}

A magnetic flavor pair associated with $\mu_a,\nu_a$, evaluated at $y_1-s$, contributes
\begin{equation}
P=-\bigl[\mu_a+\nu_a+(4k-2)\tau_k\bigr]
\left(s-y_1+\frac{\mu_a-\nu_a}{2}\right).
\end{equation}
This contribution occurs for each of the $3k$ integration variables $y_{1,a}$.

The mesons containing the same flavor and a heavy flavor contribute through the two towers
in~\eqref{eq:mesons}. The tower with both flavor indices at node $1$ has $2k$ terms,
with mass shifts $2j\tau_k$. The mixed tower has $k$ terms, with mass shifts $(k+2j)\tau_k$.
The mean shift is $(2k-1)\tau_k$ in both cases. Their summed contribution is therefore
\begin{equation}
\begin{aligned}
P={}&2k\bigl[\mu_a+\nu_a+(4k-2)\tau_k-d_1\bigr]
\left(s+\frac{\mu_a-\nu_a-h_1}{2}\right)
\\
&+k\bigl[\mu_a+\nu_a+(4k-2)\tau_k-d_2\bigr]
\left(s+\frac{\mu_a-\nu_a-h_2}{2}\right).
\end{aligned}
\end{equation}
The contributions associated with $\mu'_b,\nu'_b$ follow by exchanging the two nodes.

The terms proportional to $(\mu_a+\nu_a)(\mu_a-\nu_a)$ cancel between the $3k$
magnetic flavor contributions and the $2k+k$ meson contributions.
The same cancellation holds at the second node.

The electric contribution proportional to $\sigma_r$ is $-d_r\sigma_r$.
On the magnetic side, the coefficient of $x_r$ is
\begin{equation}
(d_r-6k\tau_k)+12k\tau_k-6k\tau_k=d_r.
\end{equation}
The three terms come from the heavy flavor, the adjoint and vector multiplet,
and the bifundamentals, respectively.

The coefficient of $y_r$ is
\begin{equation}
2\mathcal M_r+(4k-2)f_r\tau_k
-4\tau_k\Nt_r+2\tau_k\Nt_{3-r}=d_r,
\qquad r=1,2,
\end{equation}
where the equality follows from~\eqref{eq:flowbalance}.
Combining these contributions with the classical FI terms gives
$\eta'_r=\eta_r+d_r$ on the electric side and $-\eta'_r$ on both magnetic blocks,
as in~\eqref{eq:etaprimesec6}.

We denote by $\Delta P$ the difference between the magnetic and electric heavy-field
contributions after extracting the FI shifts. The terms linear in $s$ sum to
\begin{equation}
\begin{aligned}
s\bigl\{&d_1\bigl[N_1+\Nt_1-k(2f_1+f_2)\bigr]
\\
&+d_2\bigl[N_2+\Nt_2-k(f_1+2f_2)\bigr]\bigr\}=0,
\end{aligned}
\end{equation}
by~\eqref{eq:dualranks}. The remaining terms, collected using~\eqref{eq:flowbalance}, give
\begin{equation}\label{eq:flowheavysumapp}
\begin{aligned}
\Delta P=-\frac{k}{2}\bigl[&(2d_1+d_2)(\mathcal B_1+h_1)
\\
&+(d_1+2d_2)(\mathcal B_2+h_2)\bigr].
\end{aligned}
\end{equation}
This reproduces~\eqref{eq:flowheavysum}.

The baryonic mass sums before the flow are $\mathcal B_r+h_r-2s$.
Their substitution in the UV background phase produces the term $3ks(\eta_1+\eta_2)$,
which cancels the classical FI contribution from the shifted magnetic variables.
Confinement of the additional magnetic sector contributes $\Phi_{\rm bg}(-\eta',h)$.
The finite terms therefore satisfy
\begin{equation}\label{eq:flowfinalphaseapp}
\Phi_{\rm bg}(\eta,\mathcal B+h)+\Delta P+\Phi_{\rm bg}(-\eta',h)
=\Phi_{\rm bg}(\eta',\mathcal B),
\end{equation}
where $\eta'_r=\eta_r+d_r$.
The surviving phase is thus
$\exp[i\pi\Phi_{\rm bg}(\eta',\mathcal B)/(\omega_1\omega_2)]$,
as in~\eqref{eq:flowfinalphase}. The calculation also applies when a magnetic rank vanishes,
with the corresponding integration block absent.

\bibliographystyle{JHEP}
\bibliography{references}

\end{document}